\documentclass[twocolumn]{article}

\usepackage[english]{babel}
\usepackage[a4paper,top=2cm,bottom=2cm,left=1.5cm,right=1.5cm,marginparwidth=3cm]{geometry}
\usepackage[style=numeric-comp, sorting=none, backend=biber]{biblatex}

\usepackage{amsmath}
\usepackage{amsthm}
\usepackage{amssymb}
\usepackage{graphicx}
\usepackage[colorlinks=true, allcolors=blue]{hyperref}
\usepackage{amsfonts}
\usepackage{bm}
\usepackage{braket}
\usepackage{csquotes}
\usepackage{orcidlink}
\usepackage{adjustbox}

\usepackage{etoc}

\usepackage{aligned-overset}

\usepackage{mathtools}
\usepackage{authblk}
\usepackage[version=4]{mhchem}
\usepackage{booktabs}
\usepackage[most]{tcolorbox}
\DeclareFieldFormat{pages}{#1}

\renewbibmacro*{volume+number+eid}{%
  \printfield[bold]{volume}%
  \setunit{\addcomma\space}%
  \printfield{pages}%
}

\renewbibmacro*{issue+date}{%
  \printtext[parens]{\printfield{year}}%
}

\DeclareBibliographyDriver{article}{%
  \usebibmacro{author}%
  \setunit{\labelnamepunct}\newblock
  \usebibmacro{title}%
  \newunit\newblock
  \printfield{journaltitle}%
  \setunit{\space}%
  \usebibmacro{volume+number+eid}%
  \setunit{\space}%
  \usebibmacro{issue+date}%
  \setunit{\addperiod\space}%
  \printfield{doi}%
  \finentry
}
\tcbset{
    thmbox/.style={
        enhanced,
        breakable,
        colback=blue!5,
        colframe=blue!60!black,
        boxrule=0.8pt,
        arc=2mm,
        left=2mm,
        right=2mm,
        top=1mm,
        bottom=1mm
    }
}

\makeatletter
\newcommand{\thmtoclevel}{%
    \ifnum\value{section}=0 section%
    \else\ifnum\value{subsection}=0 subsection%
    \else\ifnum\value{subsubsection}=0 subsubsection%
    \else paragraph%
    \fi\fi\fi
}
\newcommand{\thmtocentry}[3]{%
    \addtocontents{toc}{%
        \protect\contentsline{\thmtoclevel}%
            {#1 #2\@ifnotempty{#3}{: #3}}%
            {\thepage}{\@currentHref}\protected@file@percent}%
}
\makeatother

\newtheoremstyle{boxed}%
    {0pt}{0pt}
    {\normalfont}{}
    {\bfseries}{.}{ }
    {\thmname{#1}\thmnumber{ #2}\thmnote{ {\mdseries(#3)}}\thmtocentry{#1}{#2}{#3}}

\theoremstyle{boxed}
\newtheorem{theorem}{Theorem}
\newtheorem{lemma}{Lemma}
\newtheorem{definition}{Definition}

\tcolorboxenvironment{theorem}{thmbox}
\tcolorboxenvironment{lemma}{thmbox}
\tcolorboxenvironment{definition}{thmbox}

\newcommand{\stirling}[2]{\genfrac{\{}{\}}{0pt}{}{#1}{#2}}

\newcommand{\GenSym}[5][]{%
  \overset{%
    \scalebox{0.5}{%
      {%
        \begingroup
          \color{%
            \if\relax\detokenize{#1}\relax
              black%
            \else
              #1%
            \fi
          }%
          ($#2$)%
        \endgroup
      }%
    }%
  }{#5}{}_{#3}^{#4}%
}

\newcommand{\G}[4][]{\GenSym[#1]{#2}{#3}{#4}{G}}
\newcommand{\C}[4][]{\GenSym[#1]{#2}{#3}{#4}{C}}
\renewcommand{\H}[2][]{\GenSym[#1]{#2}{}{}{H}}

\newcommand{\CS}[4][]{\GenSym[#1]{\bm{#2}}{\bm{#3}}{\bm{#4}}{\mathcal{C}}}
\newcommand{\GS}[4][]{\GenSym[#1]{\bm{#2}}{\bm{#3}}{\bm{#4}}{\mathcal{G}}}

\newcommand{\NS}[2]{\mathcal{N}_{{#1}}^{{#2}}}
\newcommand{\NSbar}[2]{\bar{\mathcal{N}}_{{#1}}^{{#2}}}
\newcommand{\ZS}[2]{\mathcal{Z}_{{#1}}^{{#2}}}

\newcommand{\GA}[2]{
    \Gamma_{#1}^{#2}
}

\newcommand{\GAS}[3][]{
    \overset{#1}{\bm{\Gamma}}{}_{\bm{#2}}^{\bm{#3}}
}

\newcommand{\LA}[2]{
            \lambda_{#1}^{#2}
}

\newcommand{\LAB}[3][]{
        \begingroup
          \color{%
            \if\relax\detokenize{#1}\relax
              black%
            \else
              #1%
            \fi
            }
            \bm{\lambda}_{\bm{#2}}^{\bm{#3}}
        \endgroup
}

\newcommand{\MU}[2]{
    \pi(#1,#2)
}

\newcommand{\ETA}[2]{
    \eta_{#1}^{#2}
}

\newcommand{\choices}[3][]{%
    \begingroup 
    \color{%
      \if\relax\detokenize{#1}\relax
        black%
      \else
        #1%
      \fi
    }%
     \left(%
        \substack{#2 \\ #3}%
        \right)%
    \endgroup 
}
\DeclareMathAlphabet{\mathbbold}{U}{bbold}{m}{n}

\date{\vspace{-5ex}}

\title{Classical Simulation of Fermionic Quantum Circuits using\\Excitation Propagation}
\author[]{Erik Schultheis\orcidlink{0009-0007-4728-7124}$^{*\textrm{†}}$}
\author[]{Thierry N. Kaldenbach\orcidlink{0009-0008-5607-4427}$^{*\textrm{‡}}$}
\affil[]{Institute for Frontier Materials on Earth and in Space, German Aerospace Center (DLR), Cologne, Germany}

\begin{document}

\twocolumn[
    \maketitle
    \vspace{-0.7cm}
    \begin{center}
            \begin{minipage}{0.8\textwidth}
                The need to assess the performance of quantum algorithms at scales beyond current hardware capabilities has driven rapid progress in the field of classical quantum circuit simulation.
                Approximate Heisenberg evolution techniques such as Pauli Propagation and its adaptation to fermionic problems Majorana Propagation have recently gained wide popularity.
                In this work, we present a new classical simulation framework, Excitation Propagation, that leverages the cubic relation of excitation generators $G^3=G$ to simulate quantum circuits build from fermionic excitations. 
                We show that propagating a fermionic observable through one such fermionic excitation only takes one propagation step while producing at most two new operators. 
                This holds regardless of the order of the excitation, unlike for Majorana Propagation, where the number of propagation steps scales exponentially in the order. 
                Our algorithm exactly preserves the fermionic circuits' symmetries in the presence of truncation schemes such as coefficient- or weight truncation. This is not the case for Majorana Propagation, where truncations can introduce small symmetry violations.  
                We present exact analytical results for pairing probabilities to motivate various truncation strategies.
                Further, we present energy errors for deep ground state preparation circuits on systems of up to 52 spin orbitals and 90 double excitations to showcase the convergence of Excitation Propagation based on various truncation parameters. 
            \end{minipage}
    \end{center}
    \vspace{0.5cm}
]

\footnotetext[1]{Both authors contributed equally.}
\footnotetext[2]{\href{mailto:erik.schultheis@dlr.de}{erik.schultheis@dlr.de}}
\footnotetext[3]{\href{mailto:thierry.kaldenbach@dlr.de}{thierry.kaldenbach@dlr.de}}

\begin{figure*}[t]
    \centering
    \includegraphics[width=0.98\textwidth]{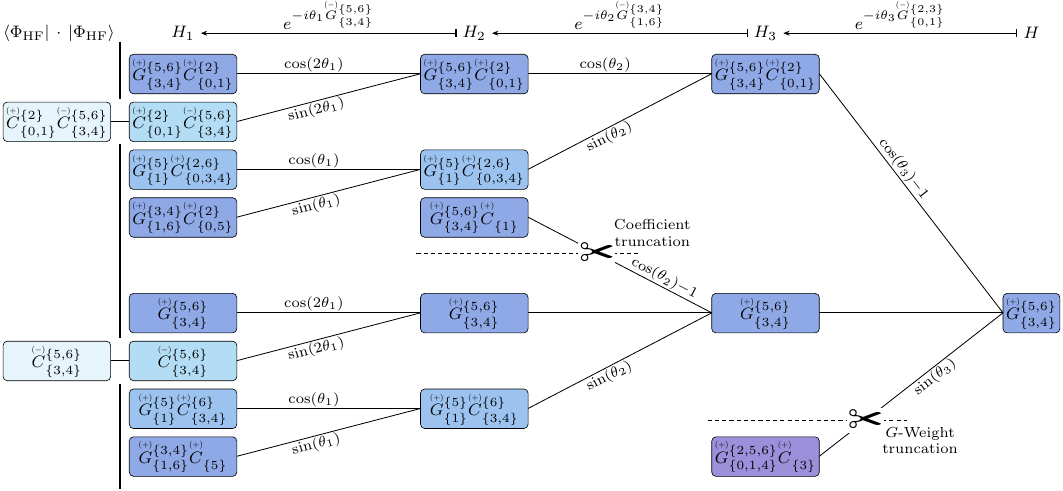}
    \caption{
    Illustration of Excitation Propagation using the ternary tree representation~(cf.~Sec.~\ref{sec:excitation_prop_algorithm}).
    The observable $H$ is a single excitation operator that is propagated from right to left through three excitation gates.
    At each gate a string can branch into new strings based on the index overlap between the operator and the excitation gate.
    The box color gives the number of $G$ indices in an operator string, from blue (C-only strings) to purple (six $G$ indices).
    The figure further shows two truncation events:
    $\G{+}{\{3,4\}}{\{5,6\}}\C{+}{\{1\}}{}$ is truncated because its coefficient is small, and $\G{+}{\{0,1,4\}}{\{2,5,6\}}\C{+}{\{3\}}{}$ is truncated since its $G$-weight exceeds four.
    Truncated strings are not propagated further.
    In the final computation of the energy with respect to the Hartree-Fock state, only operator strings contribute that hold only $C$ operators.}
    \label{fig:graphical_abstract}
\end{figure*}

\section{Introduction}

Simulating fermionic quantum systems classically is a central challenge in quantum chemistry and condensed-matter physics.
A particularly important task is the evaluation of expectation values
\begin{equation}
    f(\bm\theta) = \braket{\psi_0 | U^\dagger(\bm\theta) H U(\bm\theta) | \psi_0}
\end{equation}
of a fermionic Hamiltonian $H$ with respect to a parameterized unitary
$U(\bm\theta) = \prod_{j=1}^L e^{-i\theta_j G_j}$,
where $\ket{\psi_0}$ is some initial reference state and $G_j$ are generators of the individual unitaries.
This evaluation lies at the heart of the variational quantum eigensolver (VQE),
in which the angles $\bm\theta$ are optimized on a classical computer while $f(\bm\theta)$ is queried on a quantum device.
A fast, accurate classical evaluation of $f(\bm\theta)$ enables optimization to be performed without quantum hardware, making classical circuit simulation an indispensable tool both as a stand-alone solver and as a subroutine for, e.g., reference-state preparation or error mitigation.

The Unitary Coupled Cluster (UCC) ansatz is a physically motivated and widely used variational circuit for quantum chemistry.
Its gates are generated by fermionic excitation operators $G_j$ of the form $i(\prod_m a^\dagger_{v_m} \prod_n a_{o_n} - \mathrm{H.c.})$,
which satisfy the cubic relation $G_j^3 = G_j$ and preserve key physical symmetries such as particle number.
The algebraic structure of these generators leads to an energy landscape $f(\bm\theta)$ with a known second-order trigonometric form in each parameter, a property that has been exploited for efficient quantum-aware optimization~\cite{Jaeger2025Fast, Feniou2025Greedy, Haas2026Efficient}.
Despite the structural simplicity of individual gates, computing $f(\bm\theta)$ for UCC circuits that are deep and/or encompass a large number of qubits remains hard, and scalable classical simulation strategies for this class of circuits are needed.

Widespread simulation techniques are based on Schr\"odinger evolution: The state vector $\ket{\psi(\bm\theta)} = U(\bm\theta)\ket{\psi_0}$ is evolved explicitly by applying each gate to the state vector, and the expectation value is obtained as $f(\bm\theta) = \braket{\psi(\bm\theta)|H|\psi(\bm\theta)}$ using matrix-vector-operations.
However, the dimension of the Fock space grows exponentially in the number of fermionic modes $N$, making state vector simulations intractable for larger systems.
Even when tracking only the determinants that are reachable by the given ansatz and building a tree of determinants~\cite{Chen2021QuantumInspired}, this simulation technique quickly hits its limits.
Additionally, keeping the observable error bounded in Schr\"odinger evolution where determinants are removed from the constructed tree remains challenging~\cite{Mullinax2025LargeScale}.
To avoid storing the full state vector, tensor-network methods such as matrix product states (MPS) factorize the wave function into smaller tensors and can represent states with limited entanglement compactly~\cite{Orus2014APractical}.
However, increasing entanglement during circuit evolution can require large bond dimensions, making accurate MPS simulation computationally demanding~\cite{Vidal2003Efficient}.

Alternatively, one can perform classical circuit simulation in the Heisenberg picture:
Instead of evolving the state $\ket{\psi_0}$, one back-propagates the observable $H$ through the sequence of gates, and at the end computes the expectation value of the propagated observable with respect to the reference state.
Pauli Propagation (PP)~\cite{Rall2019Simulation, Rudolph2023Classical, Rudolph2025Pauli} uses Heisenberg evolution for qubit systems by expanding $H$ in the Pauli operator basis.
Majorana Propagation~\cite{Miller2025Simulation, DAnna2026Majorana, Chakraborty2026Scalable} extended Heisenberg evolution to fermionic systems by representing $H$ as a sum of Majorana monomials
$M_{\bm b} \propto m_1^{b_1} \cdots m_{2N}^{b_{2N}}$ and propagating them through the circuit.
In both propagation techniques one can truncate terms that are expected to have a low contribution to the final result while introducing a controllable error.

However, the Majorana monomial basis is not the natural description of UCC circuits.
Consider a single UCC excitation gate $e^{-i\theta G}$ with generator $G$ and $M$ being the order of the excitation with, e.g., $M=1$ representing a single excitation and $M=2$ a double excitation.
Then, $G$ is decomposed into $4^M/2$ Majorana operators, so propagating an observable through an UCC excitation entails a number of propagation steps that scale exponentially in the excitation order.
Recent work has derived exact closed-form expressions for the Heisenberg evolution of operators under individual fermionic excitation rotations~\cite{Evangelista2025ExactClosedForm, Jayakumar2026}, and has exploited such exact transformations to perform efficient operator selection in adaptive VQE~\cite{Rossi2026ResourceEfficient}.
These developments collectively suggest that a propagation algorithm operating natively in the fermionic excitation language could be both more efficient and more physically transparent than Majorana-based approaches for UCC circuits.

In this work we introduce \emph{Excitation Propagation}, a Heisenberg-picture classical simulation algorithm that operates directly in the basis of fermionic excitation operators $G$ and fermionic control operators $C$, together with their products. Propagating an observable through one excitation is only one propagation step, independent of the excitation order.
Figure~\ref{fig:graphical_abstract} illustrates this while also showing approximate propagation using truncation.
We derive an exact, closed-form formula (Eq.~\eqref{eq:WorldFormula}) for the action of an arbitrary UCC excitation gate $e^{-i\theta \G{-}{o}{v}}$ on any control-excitation observable string, showing that each basis element branches into at most three terms, a ternary propagation tree (when allowing arbitrary control-excitation strings), and into at most five terms, a quinary propagation tree (when using simple canonicalization).
We introduce length- and weight-based truncation strategies for this basis and analyze their accuracy through averaged pairing probabilities with the Hartree-Fock reference state.
We compare Excitation Propagation with Majorana Propagation on chemically relevant systems and show that the controlled-excitation basis is the effective representation for UCC circuits leading to a lower number of terms .

The remainder of this work is structured as follows.
Section~\ref{sec:preliminaries} introduces the controlled-excitation operator basis, the electronic structure Hamiltonian in this basis, and the unitary coupled cluster ansatz.
Section~\ref{sec:excitation_prop_algorithm} presents the Excitation Propagation algorithm with its propagation formula using different representations as well as analytical results on the pairing probability. Further, exact and approximate truncation strategies are introduced.
Section~\ref{sec:results} presents results on empirical transition and pairing probabilities, energy errors using different truncation strategies and comparing them to Majorana Propagation, and investigates the symmetry violation introduced by truncation when using Majorana Propagation.
Section~\ref{sec:discussion} discusses the results and gives an outlook on future work.

\section{Preliminaries} \label{sec:preliminaries}
In this section, we introduce notation and concepts used to define the propagation of fermionic operators. We define the operator notation, the electronic structure Hamiltonian and excitation gates used in the propagation algorithm.

\subsection{Definitions} \label{sec:definitions}

\paragraph{Fermionic Excitation Generators:}
Let $p = \{p_1, p_2,\dots, p_N\}$ and $q = \{q_1, q_2,\dots, q_M\}$ denote two disjoint \textit{ordered} index sets of fermionic spin orbital indices, which can differ in size and may be empty. In this work we focus on the case $N=M$. We define the \textit{symmetrized} and \textit{antisymmetrized} fermionic excitation generators using fermionic creation and annihilation operators as
\begin{align}
    \G{+}{p}{q} &\coloneqq \prod_m a^\dagger_{q_m} \prod_n a_{p_n} +\mathrm{H.c.}\,, \label{eq:G_PLUS}\\
    \G{-}{p}{q} &\coloneqq i \left(\prod_m a^\dagger_{q_m} \prod_n a_{p_n} - \mathrm{H.c.}\right)\,, \label{eq:G_MINUS}
\end{align}
which are both Hermitian and the products are defined from right to left, i.e.~$\prod_n a^{(\dagger)}_{p_n} \coloneqq a^{(\dagger)}_{p_N}\dots a^{(\dagger)}_{p_2} a^{(\dagger)}_{p_1}$. With $\mathrm{H.c}$ we denote the Hermitian conjugate of the preceding term. Unless explicitly stated otherwise, this order holds for every expression within this work. If a set is empty, we define the product to be the identity operator $\mathbbold{1}$. In particular  $\G{+}{\varnothing}{\varnothing} = 2\cdot\mathbbold{1}$ and $\G{-}{\varnothing}{\varnothing} = 0$.
The excitation generators satisfy the relation 
\begin{align}
    \G{\pm}{p}{q} = \pm (-1)^{\lfloor N/2 \rfloor + \lfloor M/2 \rfloor} \G{\pm}{q}{p}\,,
\end{align}
simplifying to $\G{\pm}{p}{q} = \pm \G{\pm}{q}{p}$ for particle-number-preserving excitations with $N=M$. 
We define the \textit{weight} of an excitation generator $\G{\pm}{p}{q}$ as $|p|+|q|=N+M$.

\paragraph{Fermionic Controls:}
For $p\cup q\neq\varnothing$, the fermionic excitation generators $\G{\pm}{p}{q}$ satisfy $(\G{\pm}{p}{q})^2 = \C{+}{p}{q}$, where
\begin{align}
    \C{+}{p}{q} \coloneqq \prod_m n_{q_m} \prod_n  (\mathbbold{1}-n_{p_n}) + \prod_m  (\mathbbold{1}-n_{q_m}) \prod_n n_{p_n}\,,
\end{align}
is called a \textit{symmetrized} fermionic control and $n_{i}=a^{\dagger}_{i} a_{i}$ is the fermionic number operator for spin orbital $i$.
The corresponding \textit{antisymmetrized} version is defined as 
\begin{align}
    \C{-}{p}{q} \coloneqq \prod_m n_{q_m} \prod_n  (\mathbbold{1}-n_{p_n}) - \prod_m  (\mathbbold{1}-n_{q_m}) \prod_n n_{p_n}\,,
\end{align}
for which $\C{-}{p}{q} = \frac{i}{2} [\G{+}{p}{q}, \G{-}{p}{q}]$ holds when $p\cup q\neq\varnothing$. Here $[A,B]=AB-BA$ denotes the commutator.
Again, if a set used in the products above is empty, we define the product to be the identity operator $\mathbbold{1}$, giving $\C{+}{\varnothing}{\varnothing} = 2\cdot\mathbbold{1}$ and $\C{-}{\varnothing}{\varnothing} = 0$.
The controls satisfy the relation $\C{\pm}{p}{q} = \pm \C{\pm}{q}{p}$.
Analogously to the excitation generators, we define the weight of a control $\C{\pm}{p}{q}$ as $|p|+|q|=N+M$. The action of the fermionic controls can be interpreted as follows: The symmetrized controls satisfy $(\C{+}{p}{q})^2=\C{+}{p}{q}$, they are projectors onto the subspace of electronic configurations that can be excited by an excitation $\G{\alpha}{p}{q}$. The antisymmetrized controls fulfill $\C{-}{p}{q}=\C{-}{p}{q}\C{+}{p}{q}$, hence they act as involutions on the same subspace.   

\paragraph{Fermionic Excitation Strings:}
We define an excitation string of length $L$ as
\begin{align}
    \GS{\alpha}{p}{q} \coloneqq \prod_{l=1}^{L} \G{\bm \alpha_l}{\bm p_l}{\bm q_l}\,,
\end{align}
where each excitation generator $\G{\bm \alpha_l}{\bm p_l}{\bm q_l}\neq \G{\bm \alpha_l}{\varnothing}{\varnothing}$. 
Here, $\bm p$ and $\bm q$ are lists of length $L$ holding ordered index sets of arbitrary size, and $\bm \alpha$ is a vector of length $L$ containing the symmetries of the excitations. We define $\GS{\alpha}{p}{q}=\mathbbold{1}$ for $L=0$. 
The following conditions are required to hold:
\begin{align}
   \bm p_l \cap \bm q_l = \varnothing \,,\label{eq:strings_indices_disjoint1}
\end{align}
for every $l\in\{1, \ldots,L\}$ and 
\begin{align}
    (\bm p_l \cup \bm q_l) \cap (\bm p_k \cup \bm q_k) = \varnothing\,,\label{eq:strings_indices_disjoint2}
\end{align}
for every $l\neq k$. This means that every index appears at most once in the whole string.
The weight of an excitation string $\GS{\alpha}{p}{q}$ is the sum of the weights of the individual excitation generators in that string, namely $\sum_l |\bm p_l|+|\bm q_l|$.

\paragraph{Fermionic Control Strings:}
Analogously, we define a control string of length $L$ as
\begin{align}
    \CS{\alpha}{p}{q} \coloneqq \prod_{l=1}^{L} \C{\bm \alpha_l}{\bm p_l}{\bm q_l}\,,
\end{align}
where each control $\C{\bm \alpha_l}{\bm p_l}{\bm q_l}\neq \C{\bm \alpha_l}{\varnothing}{\varnothing}$.
Again, $\bm p$ and $\bm q$ are lists of length $L$ holding ordered index sets of arbitrary size, and $\bm \alpha$ is a vector of length $L$ containing the symmetries of the controls. We define $\CS{\alpha}{p}{q}=\mathbbold{1}$ for $L=0$. The index sets also satisfy Eq.~\eqref{eq:strings_indices_disjoint1} and Eq.~\eqref{eq:strings_indices_disjoint2}.
The weight of a control string $\CS{\alpha}{p}{q}$ is the sum of the weights of the individual controls in that string, namely $\sum_l |\bm p_l|+|\bm q_l|$.

\paragraph{Controlled-Excitation Strings:}
We define a controlled-excitation string as a product $\GS{\alpha}{p}{q} \CS{\beta}{r}{s}$ with $L_\mathcal{G}$ excitation factors and $L_\mathcal{C}$ control factors:
\begin{align}
    \GS{\alpha}{p}{q} \CS{\beta}{r}{s} \coloneqq \prod_{l=1}^{L_\mathcal{G}}  \G{\bm \alpha_l}{\bm p_l}{\bm q_l}  \prod_{l=1}^{L_\mathcal{C}}\C{\bm \beta_l}{\bm r_l}{\bm s_l}\,,
    \label{eq:control_excitation_string}
\end{align}
where each factor $\G{\bm \alpha_l}{\bm p_l}{\bm q_l}\neq \G{\bm \alpha_l}{\varnothing}{\varnothing}$ and $\C{\bm \beta_l}{\bm p_l}{\bm q_l}\neq \C{\bm \beta_l}{\varnothing}{\varnothing}$, and every pair of $\bm p$, $\bm q$, $\bm r$, $\bm s$ fulfills Eq.~\eqref{eq:strings_indices_disjoint1} and Eq.~\eqref{eq:strings_indices_disjoint2}.
The total weight $W$ of a controlled-excitation string $\GS{\alpha}{p}{q} \CS{\beta}{r}{s}$ is the sum of the weights of the individual excitation generators and controls in that string, namely $W = W_\mathcal{G} + W_\mathcal{C}$ with the excitation generator weight $W_\mathcal{G} = \sum_{l=1}^{L_\mathcal{G}} \left( |\bm p_l|+|\bm q_l| \right)$ and the control weight $W_\mathcal{C} = \sum_{l=1}^{L_\mathcal{C}} \left(|\bm r_l|+|\bm s_l|\right)$.

\subsection{The Electronic Structure Hamiltonian} \label{sec:hamiltonian}

In an orthonormal orbital basis, we define the electronic structure Hamiltonian with one- and two-body terms as
\begin{align}
    H_\mathrm{el.} =& \sum_{ij} \sum_\sigma h^\sigma_{ij}~a^\dagger_{i^\sigma} a_{j^\sigma} + \frac{1}{2} \sum_{ijkl} \sum_{\sigma \tau} h^{\sigma\tau}_{ijkl}~a^\dagger_{i^\sigma} a^\dagger_{j^\tau} a_{k^\tau} a_{l^\sigma}\nonumber\\
    &+ E_\mathrm{const.}\,,
    \label{eq:hamiltonian_spin}
\end{align}
where $E_\mathrm{const.}$ is a scalar energy offset, $\sigma,\tau\in\{\uparrow, \downarrow\}$ and $i^\sigma$ denotes the spin orbital constructed from the spatial orbital $i$ with spin $\sigma$. The matrix elements obey $h^\sigma_{ij} = (h^\sigma_{ji})^*$, and $h^{\sigma\tau}_{ijkl} = h^{\tau\sigma}_{jilk} = (h^{\tau\sigma}_{klij})^* = (h^{\sigma\tau}_{lkji})^*$.

\paragraph{Rewriting in the controlled-excitation basis:}

We exploit the symmetries of the matrix elements to rewrite the electronic Hamiltonian as $H_{\mathrm{el.}} = \H{+} + \H{-} + E_\mathrm{const.}$, with the antisymmetrized Hamiltonian $\H{-}$ and symmetrized Hamiltonian $\H{+}$:
\begin{align}
    \H{+} =\;& \tfrac12\sum_{i\sigma}h^\sigma_{ii}\,\mathbbold{1}
      + \sum_{m}\alpha_{m}\,\C{-}{\varnothing}{\{m\}}
      + \sum_{mn}\alpha_{mn}\,\C{+}{\varnothing}{\{m,n\}}\nonumber\\
        &+ \sum_{pq}\Re(\beta_{pq})\,\G{+}{q}{p}
      + \sum_{mno}\Re(\gamma_{mno})\,\C{-}{\varnothing}{\{o\}}\,\G{+}{\{n\}}{\{m\}}\,,  \label{eq:SymmetrizedHamiltonian} \\
    \H{-} =\;& \sum_{pq}\Im(\beta_{pq})\,\G{-}{q}{p}
      + \sum_{mno}\Im(\gamma_{mno})\,\C{-}{\varnothing}{\{o\}}\,\G{-}{\{n\}}{\{m\}}  \label{eq:AntisymmetrizedHamiltonian} \,,
\end{align}
where $i$ denotes spatial-orbital indices, $m$, $n$, $o$ denote pairwise distinct spin-orbital indices, and $p$, $q$ denote ordered disjoint spin-orbital index sets with $|p|=|q|\in\{1,2\}$. With this, the $\beta$-terms in $\H{-}$ and $\H{+}$ cover both excitations with two and four total indices. All sums run independently over ordered indices, so that both orderings $(m,n)$ and $(n,m)$, both excitation operators $\G{\pm}{q}{p}$ and $\G{\pm}{p}{q}$, and all internal orderings of $p$ and $q$ appear as separate summands, each carrying its own coefficient. The coefficients $\alpha_{m}$, $\alpha_{mn}$, $\beta_{pq}$, $\gamma_{mno}$ are defined in Appendix~\ref{app:ham_in_controlled_excitation_basis}. For real-valued matrix elements, $\H{-}=0$.

\subsection{The Unitary Coupled Cluster Ansatz} \label{sec:ucc}
The unitary coupled cluster (UCC) ansatz~\cite{Bartlett1989Alternative, Taube2006New} is a physically motivated variational state preparation scheme for electronic structure problems.
A generator $\G{-}{o}{v}$, where $o$ and $v$ are index sets and $|o|=|v|=K$, generates an order-$K$ excitation: order 1 corresponds to a single excitation moving one electron from an occupied spin orbital to a virtual one, order 2 to a double excitation, and so on.
We apply excitations to a reference state $\ket{\psi_0}$, typically the Hartree-Fock (HF) state, where spin orbitals in $\mathcal{O}$ and $\mathcal{V}$ are occupied and unoccupied, respectively. The UCC ansatz truncated at order $M$ is
\begin{equation}
    \ket{\psi(\bm\theta)}
    = \exp\!\left(
        -i\sum_{K=1}^{M}
        \sum_{\substack{|o|=|v|=K \\ o \subseteq \mathcal{O},\; v \subseteq \mathcal{V}}}
        \theta_{o v}\,\G{-}{o}{v}
      \right)\ket{\psi_0}\,,
    \label{eq:UCCexact}
\end{equation}
where the parameter vector $\bm \theta$ contains the real parameters $\theta_{o v}\in\mathbb{R}$ and we additionally restrict the antisymmetrized excitation generators $\G{-}{o}{v}$, defined in Eq.~\eqref{eq:G_MINUS}, to preserve particle number and spin projection $S_z$ of $\ket{\psi_0}$. 
Truncating at $M=2$ retains only single ($K=1$) and double ($K=2$) excitations and defines the unitary coupled cluster singles and doubles (UCCSD) ansatz.
Because excitation generators with different index pairs $(o, v)$ generally do not commute, the exponential of their sum in Eq.~\eqref{eq:UCCexact} is expensive to implement on quantum hardware.
In practice, we approximate the exponential by a first-order Trotter-Suzuki product decomposition~\cite{Trotter1959OnTheProduct, Suzuki1976Generalized}, giving the unitary
\begin{equation}
    U(\bm\theta)
    = \prod_{K=1}^{M}
      \prod_{\substack{|o|=|v|=K \\ o \subseteq \mathcal{O},\; v \subseteq \mathcal{V}}}
      e^{-i\theta_{o v}\,\G{-}{o}{v}}\,,
    \label{eq:UCCansatz}
\end{equation}
where the order of the product needs to be fixed but can be chosen freely. When the reference state $\ket{\psi_0}$ is a Hartree-Fock state, double excitations are applied first since excitations of different order cannot lower the energy of the ansatz. In practice, we apply doubles first or adaptively determine the order of excitations using, e.g., ADAPT-VQE~\cite{Grimsley2019AnAdaptive} or energy sorting~\cite{Haas2026Efficient}.
The generators are Hermitian and satisfy the cubic relation $\bigl(\G{-}{o}{v}\bigr)^3 = \G{-}{o}{v}$, which yields the analytic trigonometric expression
\begin{align}
    e^{-i\theta\,\G{-}{o}{v}}
    &= \mathbbold{1}
    + (\cos(\theta) - 1)\bigl(\G{-}{o}{v}\bigr)^2
    - i\sin(\theta)\,\G{-}{o}{v} \nonumber\\
    &= \mathbbold{1}
    + (\cos(\theta) - 1)\, \C{+}{o}{v}
    - i\sin(\theta)\,\G{-}{o}{v} \,.
    \label{eq:UCCgate}
\end{align}
This further implies that the energy $f(\bm\theta)=\braket{\psi_0|U^\dagger(\bm\theta) H_\mathrm{el.} U(\bm\theta)|\psi_0}$ is a second-order Fourier series in each parameter $\theta_{o v}$ when all others are held fixed~\cite{Jaeger2025Fast, Evangelista2019ExactParameterization, Chen2021QuantumInspired}.
This structural property is exploited by quantum-aware optimizers such as ExcitationSolve~\cite{Jaeger2025Fast} and is central to the Excitation Propagation algorithm introduced in this work.
It was also shown that for an individual fermionic monomial in the Hamiltonian, e.g.~$a^\dagger_{i^\sigma} a_{j^\sigma}$, the Fourier series in each parameter only entails single frequencies ($\theta$-terms) or only double frequencies ($2\theta$-terms), never both~\cite{Evangelista2025ExactClosedForm, Rossi2026ResourceEfficient}. We find the same property in our propagation formulas which we present in the next section.

\section{The Excitation Propagation Algorithm} \label{sec:excitation_prop_algorithm}

\begin{figure*}[t!]
\refstepcounter{equation}
\begin{align}
    &R_{\G{\sigma}{a}{b}}(\theta)[H] 
    = e^{+i\theta \G{\sigma}{a}{b}} H e^{-i\theta \G{\sigma}{a}{b}} \nonumber\\
    &=
    \begin{adjustbox}{width=0.97\linewidth}
    $
    \left\{
    \begin{array}{llllllll}
    \GS{\alpha}{p}{q} & + & \frac12 \sin(2\theta) & \G{-\sigma \alpha}{p \setminus b}{q \setminus a}
    \C{-}{a}{b}
    & + & \frac12 (\cos(2\theta)-1) & \G{-\sigma \alpha}{p \setminus b}{q \setminus a} \G{-\sigma}{b}{a} 
    & \quad \textrm{if $a \subseteq q$ and $b \subseteq p$}, 
    \nonumber \\
    \CS{\beta}{r}{s} & + & \frac12 \sin(2\theta) & \G{-\sigma}{a}{b} 
    \C{-\beta}{r \setminus b}{s \setminus a}  
    & + & \frac12 (\cos(2\theta)-1) & \C{-}{a}{b} 
    \C{-\beta}{r \setminus b}{s \setminus a}
    & \quad \textrm{if $p = \varnothing$ and $q = \varnothing$}, 
    \\
    \GS{\alpha}{p}{q} \CS{\beta}{r}{s} & + & \sin(\theta) & \G{-\sigma \alpha}{(a \setminus q) \cup (p \setminus b)}{(b \setminus p) \cup (q \setminus a)}
    \C{\beta \ETA{a,p}{b,q}}{(a \cap q) \cup (r \setminus b)}{(b \cap p) \cup (s \setminus a)}
    & + & (\cos(\theta)-1) & \G{\alpha}{p}{q} \C{\beta}{(b \setminus p) \cup (r\setminus b)}{(a \setminus q) \cup (s \setminus a)} 
    & \quad \textrm{else.}
    \end{array}
    \right\}
    $
    \end{adjustbox}
    \tag{\theequation}
\end{align}
\label{eq:WorldFormula}
\end{figure*}

In this section we present the closed-form analytic expression for propagating a fermionic observable through a fermionic excitation with generator $\G{\sigma}{a}{b}$ with $|b|=|a|$ and parameter $\theta$.
We represent one term $H=\GS{\alpha}{p}{q} \CS{\beta}{r}{s}$ of a fermionic observable as a controlled-excitation string.
We consider the case where some indices in $H$ overlap with some indices in $\G{\sigma}{a}{b}$ and we assume this overlap is such that lower indices in $H$, $\bm p \cup \bm r$, only overlap with $b$ and upper indices in $H$, $\bm q \cup \bm s$, only overlap with $a$.
If this index overlap is turned around such that that lower indices in $H$ only overlap with $a$ and upper indices in $H$ only overlap with $b$, we first swap the lower and upper indices in $H$, introducing possible sign changes.
We note that any other type of index overlap will result in a propagation step that acts as the identity.
Eq.~\eqref{eq:WorldFormula} shows a simplified version of the resulting propagation formula where we omit the sign of each term.
There we use symmetry labels $\alpha\in\{+1,-1\}$ in place of $\{+,-\}$ for all operators.
We also define $\alpha \coloneqq \prod_n \bm \alpha_n$ and $\beta \coloneqq \prod_n \bm \beta_n$.
In Appendix~\ref{app:propagation_derivation} we present the full propagation formula. The result of the propagation can be split into three distinct cases:
\begin{enumerate}
    \item $a \subseteq q$ and $b \subseteq p$, meaning that there are no indices in the generator $\G{\sigma}{a}{b}$ that are not in the union of excitation indices $p$ and $q$. This also means that $r = \varnothing$ and $s = \varnothing$ and the observable string consists only of excitations.
    \item $p = \varnothing$ and $q = \varnothing$, meaning that the observable string consists only of controls.
    \item everything else, which also includes the case where $r = \varnothing$ and $s = \varnothing$ but $a \supset q$ or $b \supset p$ which is not covered by the first case above.
\end{enumerate}
So, at every propagation step the observable branches into at most two new terms plus the observable itself. Without loss of generality, we can assume that $H$ does not entail control and excitation operators that have no index overlaps with the generator. If that was the case all such control and excitation operators commute with the generator, since $|b|=|a|$, and can be safely multiplied to each branch of the propagation result.

Repeating the propagation for multiple generators spans a ternary tree. Each node in this tree carries a controlled-excitation string and a coefficient determined by predetermined angular values $\theta$. Alternatively, we can build a surrogate model by representing the coefficients symbolically and saving the complete $\sin$-$\cos$-history of each node. Although this leads to a substantial increase in memory usage and computational time, this offers the possibility to evaluate the energy for arbitrary angles after propagation with little overhead. 

The \emph{exact} Heisenberg evolution via the ternary tree representations, despite its minimal branching per term, poses a significant computational challenge in memory. For a fermionic system with $N$ spin-orbitals and sufficiently deep circuits, the evolved observable can in the worst case entail all distinct $\mathcal{G}\mathcal{C}$ operators, and the number of those scales superexponentially in $N$ (cf.~Appendix~\ref{app:BasisSizes}). However, in practice we typically perform \emph{approximate} Heisenberg evolution, which permits us to keep the number of operators much smaller than that. 

Our result from Eq.~\eqref{eq:WorldFormula} can be easily adapted for other kinds of fermionic operators, importantly also those that form a smaller spanning set of the fermionic operator space. In the following two subsections, we will detail some of those approaches. 

\subsection{Quinary Tree Representation} \label{sec:excitation_prop_algorithm_quinary}
We can reduce any control- or excitation-string to a sum of single control $\C{\pm}{}{}$ or single excitation $\G{\pm}{}{}$ operators.
For any control- or excitation-string of length $L=2$, we find that
\begin{align}
    \C{\alpha}{p}{q} \C{\beta}{r}{s} &= \C{\alpha\beta}{p\cup r}{q\cup s} + \beta \C{\alpha\beta}{p\cup s}{q\cup r} \,,
    \label{eq:control_string_to_control}
    \\
    \G{\alpha}{p}{q} \G{\beta}{r}{s} &= i^{\Theta(-\alpha) + \Theta(-\beta) - \Theta(-\alpha\beta)} (-1)^{|q|\cdot|s|} \nonumber\\
    &\times\left[ \G{\alpha\beta}{p\cup r}{q\cup s} + \beta \G{\alpha\beta}{p\cup s}{q\cup r} \right] \,,
    \label{eq:excitation_string_to_excitation}
\end{align}
where $\Theta(\cdot)$ is the Heaviside step function, $(p \cup q)\cap(r \cup s) = \varnothing$, and $|p| = |q|$ as well as $|r| = |s|$. 
Here, the unions of two index sets, namely $p \cup r$, $q\cup s$, $p\cup s$, and $q\cup r$, are assumed to be concatenations without any reordering.
From Eqs~\eqref{eq:control_string_to_control} and \eqref{eq:excitation_string_to_excitation}, it immediately follows that any control-excitation-string with total length $L>0$ can be rewritten as a sum of $2^{L-1}$ control-excitations.

Applying these formulas once after each propagation step using Eq.~\eqref{eq:WorldFormula} limits the reachable operator space to controls $\C{\pm}{}{}$, excitations $\G{\pm}{}{}$, and controlled excitations $\C{\alpha}{}{}\G{\beta}{}{}$. 
This leads to a branching into a maximum of five operators instead of three operators at each propagation step. Therefore, we span a quinary tree instead of a ternary tree when performing the propagation. 

For a fermionic system with $N$ spin-orbitals and $M$ electrons, leading to a filling fraction of $\nu=M/N$, the number of all distinct $GC$ operators in the worst case, which is the vicinity of half filling $2/5 \leq \nu \leq 3/5$, scales as $\mathcal{O}(5^N/\sqrt{N})$. For other values of $\nu$, their number scales favorably as $\mathcal{O}(x^N/N)$ with $2 < x <5$. Both regimes no longer exhibit super-exponential scaling like the ternary tree representation. Still, we preserve the compelling feature that any operator branches into at most five new operators. 

It is not immediately obvious that the quinary tree approach is beneficial since the number of branches per propagation increases although the total number of unique operators stays smaller.
For a shallow fermionic circuit, the ternary tree representation typically generates fewer unique terms than the quinary tree representation.
As the circuit depth increases, this relation eventually reverses and the ternary tree term count exceeds that of the quinary tree representation.
Both representations can therefore be beneficial, depending on the width and depth of the fermionic circuit. 
For exact Heisenberg evolution through deep circuits, this has a clear memory scaling advantage over the ternary tree representations. Once approximations are allowed, the ternary tree can still be favorable. 

In any case, even the $\mathcal{O}(5^N/\sqrt{N})$ scaling is still larger than the $4^N$ from the Majorana basis, or the $\mathcal{O}(4^N/N)$ from a Fock basis. In the following section, we present two classes of fermionic operators that scale at most as $\mathcal{O}(4^N/\sqrt{N})$. We refer to those as \emph{minimal} basis representations as they exhibit optimal exponential $4^N$ scaling, though strictly speaking they are still overcomplete to varying extent.

\subsection{From Quinary Trees to a Minimal Basis Representation} \label{sec:excitation_prop_algorithm_minimal_basis}
The reason why the quinary tree basis is still exponentially overcomplete is that some of the control operators $\C{-}{p}{q}$ are linearly dependent, e.g., $\C{-}{\varnothing}{\{m,n\}} = \tfrac12\big(\C{-}{\varnothing}{\{m\}} + \C{-}{\varnothing}{\{n\}}\big)$. To transform the quinary tree representation to a smaller one, we can rewrite the control operators in terms of particle-number-, or hole-number-strings
\begin{align}
     \NS{}{s} \coloneqq \prod_{n} {n}_{s_n}, \quad \text{and } \quad \bar{\mathcal{N}}^{s} \coloneqq \prod_{n} (1-{n}_{s_n}),
\end{align}
or in terms of paired Majorana-strings
\begin{align}
    \ZS{r}{} = \prod_{n} (1-2n_{r_n}).
    \label{eq:ZS}
\end{align}
The operator bases are then using $\G{\alpha}{p}{q} \NS{}{s}$, $\G{\alpha}{p}{q} \NSbar{}{s}$, and $\G{\alpha}{p}{q} \ZS{r}{}$ where $p\cap q = \varnothing$ by definition of Eqs.~\eqref{eq:G_PLUS} and \eqref{eq:G_MINUS}, and $(p \cup q) \cap s = \varnothing$ and $(p \cup q) \cap r = \varnothing$ since the controls' index sets are disjoint from the excitation (cf.~Eq.~\eqref{eq:control_excitation_string}). 
In Appendix~\ref{app:minimal_basis_prop}, we present the propagation formulas for these three bases. 

In Appendix~\ref{app:BasisSizes}, we show that the size of all three of these operator bases scale as $\mathcal{O}({4^N}/\sqrt{N})$ at half filling. 
We further show that the number of $G\mathcal{N}/G\bar{\mathcal{N}}$ operators that can have non-zero contributions given a reference state with fixed filling $\nu$ is smaller for the $G\mathcal{N}$ basis below half filling, and smaller for the $G\bar{\mathcal{N}}$ basis above half filling. 
By choosing the smaller basis depending on the filling $\nu\neq 1/2$, one finds the asymptotically optimal $\mathcal{O}(x^N/N)$ scaling with $1 < x < 4$. This is the same scaling one finds by counting the operators in the Fock basis. 
The $G\mathcal{Z}$ basis exhibits the $\mathcal{O}({4^N}/\sqrt{N})$ scaling not only at half filling, but in the filling range $1/4 < \nu < 3/4$. For other values of $\nu$ it transitions to scale as $\mathcal{O}({x^N}/N)$, but with a base $2 < x < 4$.

When using one of the presented minimal basis sets, terms like $\C{-}{a}{b}$ still appear in the propagation formulas and need to be multiplied out into either $\NS{}{s}$ or $\NSbar{}{s}$ or $\ZS{r}{}$ terms.
For a control $\C{\pm}{a}{b}$ with weight $W_C=|a|+|b|$ this generally yields $2^{W_C}$ $\NS{}{s}$ or $\NSbar{}{s}$ terms, or $2^{2W_C-1}$ $\ZS{r}{}$ terms, leading to a propagation tree with exponentially many branches in each step.
The latter is the same exponential scaling as when performing Majorana Propagation.
The difference in our protocol is that each new term preserves particle number and spin projection $S_z$, whereas intermediate steps in Majorana Propagation can produce terms that may not.
In addition, Excitation Propagation still only uses one propagation step, regardless of the fermionic excitation order. 

It is worth pointing out that one could also employ the Excitation Propagation algorithm to perform the evolution in the Fock basis with basis elements $i^{\Theta(-\alpha)} (\ket{n}\bra{m}+\alpha \ket{m}\bra{n})$, as these can be rewritten as $\G{\alpha}{p}{q}\mathcal{N}^r \bar{\mathcal{N}}^s$. These operators have full weight, that is they act on every spin-orbital.
However, rewriting the electronic structure Hamiltonian in this basis already introduces an exponential number of terms before any propagation step, whereas the other representations exhibit the desired quartic term scaling governed by the two-electron terms. This exponential blowup occurs since all the Fock basis operators $\G{\alpha}{p}{q}\mathcal{N}^r \bar{\mathcal{N}}^s$ have full weight, that is they act globally on every spin-orbital. Rewriting a low-weight term from the Hamiltonian then introduces an exponential number of global terms. 
Hence this approach would immediately fail for large systems. 

We note that we can switch between operator bases during propagation.
For example, when reaching a pre-defined threshold of number of operators when using the quinary tree, we can switch to a minimal basis by rewriting all control operators in terms of $\ZS{r}{}=\CS{-}{r}{\varnothing}$ where each index set $\bm r_n$ only holds one index ($|\bm r_n|=1$ for all $n$).
Although initial expansion first increases the number of terms, this may reduce the number of unique terms during propagation and allows further propagation to use either the ternary tree or minimal basis propagation protocols.

Finally, we note that the asymptotic scaling of the basis sizes changes once the spin-$Z$ symmetry is taken into account. 
Then for any valid excitation $\G{\alpha}{p}{q}$ the index sets $p$ and $q$ must contain the same amount of spin-up and spin-down modes.
In Appendix~\ref{app:BasisSizes}, we show that the asymptotic scaling reduces from $\mathcal{O}(x^N/N^p)$, where $p=0, 1/2, 1$ depending on the filling regime, down to $\mathcal{O}(x^N/N^{2p})$, which is a constant, square root, or linear reduction. 
The basis size can be further shrunk if the electronic structure Hamiltonian is real-valued (then it only contains symmetrized excitations $\G{+}{p}{q}$), and the ansatz is constructed from only antisymmetric excitations $\G{-}{a}{b}$ as in Eq.~\eqref{eq:UCCansatz}. 
Then the backpropagated observable is real-valued by construction, and the number of antisymmetric $\G{-}{p_l}{q_l}$
in an excitation-string $\GS{\alpha}{p}{q}$ must be even. Asymptotically, this reduces the number of operators by a factor of $1/2$ for all bases. 
This same reduction occurs in statevector-based approaches since only real-valued amplitudes have to be saved.
We note that all fermionic Hamiltonians and UCC circuits considered in this work exhibit the spin-$Z$ symmetry and reality.

\subsection{Pairing Probability} \label{sec:pairing_probabilities}

Once the observable has been propagated through the entire circuit via the Excitation Propagation formula, the fully Heisenberg-evolved observable is known, and its expectation value with respect to a single reference state, e.g.~ the Hartree-Fock state, has to be determined.
At this stage, only diagonal operators, namely $\CS{\pm}{r}{s}$ control-strings in the ternary tree representations, $\C{\pm}{r}{s}$ controls in the quinary representation, or the minimal basis operators $\NS{}{s}$, $\NSbar{}{s}$, or $\ZS{r}{}$ can contribute. Any term entailing a fermionic excitation generator $\G{\pm}{p}{q}$ will either destroy the reference state, or map it to an orthogonal state yielding a vanishing expectation value in both cases. 

While $\ZS{r}{}$ operators will always contribute to the expectation value as $\pm 1$, operators $\C{\pm}{r}{s}$ can only contribute if they pair with the Hartree-Fock state, meaning $r$ is a subset of the occupied (virtual) orbitals, and $s$ is a subset of the virtual (occupied) orbitals. For a control-string $\CS{\beta}{r}{s}$ every $(r,s)\in (\bm r, \bm s)$ must pair with the Hartree-Fock state to contribute to the expectation value. Number operator strings $\NS{}{s}$ ($\NSbar{}{s}$) only contribute to the expectation value if $s$ is a subset of the occupied (unoccupied) orbitals.

In Appendix~\ref{app:Pairing}, we show that the average probability for a random control-string $\CS{\pm}{r}{s}$ with length $L$ and weight $W$ to pair, is exactly given by
\begin{align}
    P(L, W) = 2^{L-W}.
\end{align}
In the following, we refer to this quantity as the \emph{pairing probability}.
Note that the averaging is performed over all distinguishable control-strings, namely those that cannot be transformed into each other by swapping control operators in a string, since they commute, or by swapping index sets, which introduces at most a phase.
Importantly, under Eq.~\eqref{eq:WorldFormula} the weight $W$ of an operator is the same in both the ternary- and quinary-tree representation and grows monotonically during propagation. Meanwhile, in the quinary tree basis we always have $L=1$ for controls, and hence the pairing probability simply scales as $P(W)\propto 2^{-W}$. The exponential suppression of the pairing probability in the monotonically growing weight motivates our weight-based truncation strategy, which we introduce in the next section. 
As a comparison, the pairing probability for a randomly chosen Majorana monomial of even length $L$ in Majorana Propagation involving $N$ modes is
\begin{equation}
    P(L) = \binom{N}{L/2}\bigg/\binom{2N}{L},
\end{equation}
which exponentially decreases in $N$ when both $L$ and $2N-L$ scale linearly with $N$, reaching a minimum of order $\mathcal{O}(2^{-N})$ at $L = N$~\cite{Miller2025Simulation}.
Note that for Pauli- and Majorana-strings, the terminologies \enquote{weight} and \enquote{length} often refer to the same structural property, whereas for our control-excitation-strings, they have separate meanings.

\subsection{Truncation Strategies} \label{subsec:Truncation}
\begin{figure}[t]
  \centering
  \includegraphics[width=0.48\textwidth]{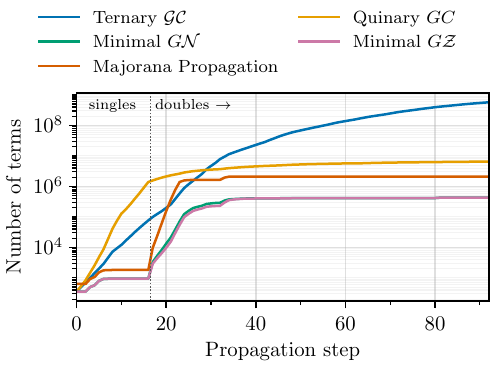}
  \caption{Number of terms after each propagation step when performing exact (no truncation) propagation of the \ce{LiH} Hamiltonian in the STO-3G basis through an optimized UCCSD circuit. Different operator bases used for propagation are shown in different colors.}
  \label{fig:lih_exact_uccsd}
\end{figure}

To investigate how the number of terms grows during propagation, we propagate the electronic structure Hamiltonian of \ce{LiH} in the STO-3G basis through an optimized UCCSD circuit without truncation. Figure~\ref{fig:lih_exact_uccsd} shows the number of terms after each propagation step for the different operator bases. When comparing the quinary and ternary tree representations, we see that early in the propagation the ternary tree representation has to handle fewer terms. At around $30$ propagation steps this reverses, and the number of terms in the quinary tree representation quickly saturates while the number of terms in the ternary tree representation keeps growing. The ordering of the different bases at the end of propagation with respect to the number of terms follows their asymptotic sizes derived in Appendix~\ref{app:BasisSizes}. To keep the number of terms manageable, we introduce exact and approximate truncation strategies.

The number of operator strings grows exponentially with the number of propagation steps. Available computational time and memory limit the number of operator strings we can propagate.
Truncation schemes keep the number of terms manageable by discarding propagation branches whose contribution to the final expectation value is likely negligible.
We group the truncation strategies into coefficient-based truncation, which drops strings whose accumulated scalar weight falls below a threshold, and structural truncation, which discards strings whose operator complexity exceeds a fixed limit and can be exact.

Appendix~\ref{app:truncation_strategies} presents further truncation strategies not used in the results we show in this work.

\subsubsection{Exact Truncation Strategies} \label{subsec:ExactTruncation}

\emph{Exact} truncation strategies remove operators without impacting the final expectation value.

For circuit-aware truncations, we consider not only the symmetries of the reference state, but also the remaining circuit, i.e., the remaining excitations we propagate through.

For our first such truncation strategy we may use the index sets of the remaining excitation gates and the occupations of the Hartree-Fock state $\ket{\psi_0}$ to identify controlled-excitation strings whose contribution must vanish. In the Hartree-Fock state, spin orbitals in $\mathcal{O}$ and $\mathcal{V}$ are occupied and unoccupied, respectively. Let $\{\G{-}{\bm p_1}{\bm q_1}, \G{-}{\bm p_2}{\bm q_2}, \ldots, \G{-}{\bm p_{T}}{\bm q_{T}}\}$ be the list of all excitation generators that generate the remaining excitation gates at propagation step $k$. Then we define
\begin{align}
    \mathcal{A}_k=\mathcal{O}\cap\bigcup_{l=1}^{T}(\bm p_l\cup\bm q_l) \quad\mathrm{and}\quad \mathcal{B}_k=\mathcal{V}\cap\bigcup_{l=1}^{T}(\bm p_l\cup\bm q_l) \nonumber
\end{align}
as the sets of spin orbitals that occur in these excitation generators and are occupied and unoccupied in $\ket{\psi_0}$, respectively.
A string containing an excitation generator $\G{\pm}{p}{q}$ can be truncated if $(p\cup q)\setminus(\mathcal{A}_k\cup\mathcal{B}_k)\neq\varnothing$. Such a generator changes the occupation of an orbital untouched by the remaining excitations, so the contribution to the expectation value of any string containing such a generator must vanish.
This criterion also applies in the $\G{\alpha}{p}{q} \NS{}{s}$, $\G{\alpha}{p}{q} \NSbar{}{s}$, and $\GS{\alpha}{p}{q} \ZS{r}{}$ bases.
A string containing a control $\C{\pm}{r}{s}$ can be truncated if both
\begin{align}
    \bigl((r\cap\mathcal{O})\setminus\mathcal{A}_k\bigr)
    \cup \bigl((s\cap\mathcal{V})\setminus\mathcal{B}_k\bigr)
    &\neq\varnothing\,,\mathrm{\ and}\nonumber\\
    \bigl((s\cap\mathcal{O})\setminus\mathcal{A}_k\bigr)
    \cup \bigl((r\cap\mathcal{V})\setminus\mathcal{B}_k\bigr)
    &\neq\varnothing \nonumber\,.
\end{align}
The first condition identifies an orbital in $r\cap\mathcal{O}$ or $s\cap\mathcal{V}$ whose occupation cannot be changed by the remaining excitations.
This makes the product $\prod_{j\in s}n_j\prod_{i\in r}(\mathbbold{1}-n_i)$ vanish when evaluated with $\ket{\psi_0}$.
The second condition makes the other product in $\C{\pm}{r}{s}$ vanish by the same argument with $r$ and $s$ exchanged.
Thus, the contribution to the expectation value of any string containing such a control must vanish.
A $\G{\alpha}{p}{q} \NS{}{s}$ or $\G{\alpha}{p}{q} \NSbar{}{s}$ string can also be truncated if its diagonal factor includes an orbital untouched by the remaining excitations that is unoccupied or occupied in the reference state, respectively.
In the $\GS{\alpha}{p}{q} \ZS{r}{}$ basis, a $\ZS{r}{}$ operator contributes only a sign and therefore yields no additional criterion.
These checks are applied to newly generated strings during propagation and to all retained strings after each propagation step, since the shrinking number of remaining excitation gates can make previously retained strings removable.
We call this exact truncation strategy \emph{dooming}.

Separately we may include the exact electronic configurations present in the state $\ket{\psi}$ generated by the remaining circuit. If we propagate up to a specific fermionic excitation in the circuit, we can determine, using the Schrödinger picture, which electronic configurations may be present in the remainder of the circuit. Starting from Eq.~\eqref{eq:UCCgate} and the Hartree–Fock state $\ket{\psi_0}$, we can span all electronic configurations by applying the excitations to the existing configurations in the order of the circuit, that is $\ket{\psi_0}, G_1 \ket{\psi_0}, G_2 \ket{\psi_0}, G_2 G_1 \ket{\psi_0}, \dots$, and so on. This typically results in an exponential number of configurations. However, as the amplitudes do not need to be stored, in our calculations this takes up a negligible amount of memory compared to the propagated operator. 

Now, at each step of the propagation for each operator, it can be checked whether a contribution is possible with respect to the spanned subspace.

For a controlled-excitation string $\GS{\alpha}{p}{q}\CS{\beta}{r}{s}$, there must exist at least one electronic configuration among the spanned configurations that satisfies the occupation conditions of all excitations and controls simultaneously.
For each excitation in $\GS{\alpha}{p}{q}$, this configuration must have either electrons in all $\bm p_l$ orbitals and holes in all $\bm q_l$ orbitals, or holes in all $\bm p_l$ orbitals and electrons in all $\bm q_l$ orbitals.
The choice between these two occupation patterns is independent for each individual excitation in $\GS{\alpha}{p}{q}$.
The corresponding excited configuration, obtained by applying all excitations in $\GS{\alpha}{p}{q}$ to this initial configuration, must also belong to the spanned configurations.
For each control in $\CS{\beta}{r}{s}$, the same initial configuration must have electrons in all $\bm r_l$ orbitals and holes in all $\bm s_l$ orbitals, or vice versa.
This occupation pattern is again independent for each individual control in $\CS{\beta}{r}{s}$.
If no such configuration and corresponding excited configuration exist, the string can be safely truncated.
In the $\G{\alpha}{p}{q} \NS{}{s}$ or $\G{\alpha}{p}{q} \NSbar{}{s}$ basis, the initial configuration must additionally have all $s$ orbitals occupied or unoccupied, respectively. In the $\GS{\alpha}{p}{q} \ZS{r}{}$ basis, the $\ZS{r}{}$ operator string contributes only a sign and therefore imposes no additional occupation condition.
We call this exact truncation strategy \emph{CI-dooming}.

Circuit-aware methods can save on many operators, particularly towards the end of the simulation when the remaining circuit involves fewer excitation operators which can no longer span the full configuration space. In most practical cases the remaining circuit is known, allowing both dooming and CI-dooming to be applied.

\subsubsection{Approximate Truncation Strategies} \label{subsubsec:ApproximateTruncation}

In the following, we describe various approximate methods which introduce errors. In practice, all approximate methods are combined with the exact methods described previously. Here, we make a fundamental distinction between two methods, which are already known in a similar form from other propagation algorithms: On the one hand, we use operator-weight-based methods that exclude operators based on their structure. On the other hand, we use coefficient-based methods in which operators with a small coefficient are neglected. Coefficient-based methods can optionally be extended to hybrid Schrödinger-Heisenberg simulations to further shrink the reference subspace (see Appendix~\ref{app:truncation_strategies}). Importantly, unlike in Majorana Propagation, our truncation schemes are guaranteed to preserve the particle-number, and spin-Z symmetry if the input term and the excitation generator commute with $S_z$.

\begin{figure*}[t]
    \centering
    \includegraphics[width=\linewidth]{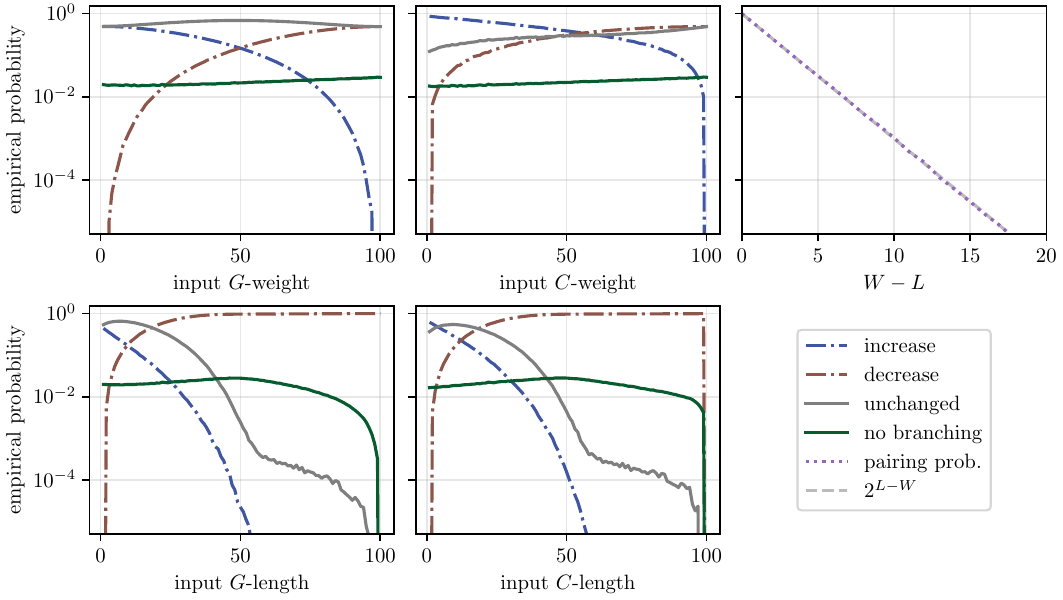}
    \caption{Empirical transition and pairing probabilities for ternary trees.
    The top row shows changes in $G$-weight (left) and $C$-weight (middle) as over of their respective input weights.
    The bottom row shows changes in $G$-length (left) and $C$-length (middle) as over of their respective input lengths.
    For each of these four panels, we use $200,000$ random operator strings on $100$ fermionic modes, each propagated independently through $300$ random double excitations.
    In these panels, strings are sampled uniformly over the input weight or length shown on the respective horizontal axis.
    The top-right panel shows the pairing probability estimated separately for strings consisting only of controls, together with the analytic pairing probability $P(L,W)=2^{L-W}$.}
    \label{fig:ternary_transitions}
\end{figure*}

\begin{figure*}[t]
    \centering
    \begin{minipage}[t]{0.45\textwidth}
        \centering
        \includegraphics[width=\linewidth]{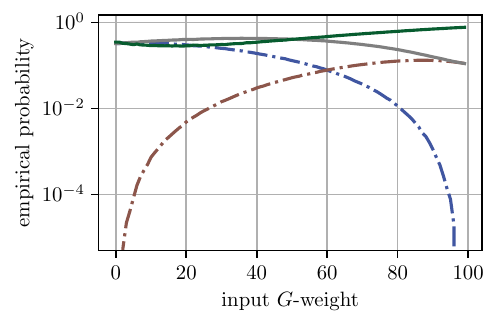}
    \end{minipage}
    \hfill
    \begin{minipage}[t]{0.45\textwidth}
        \centering
        \includegraphics[width=\linewidth]{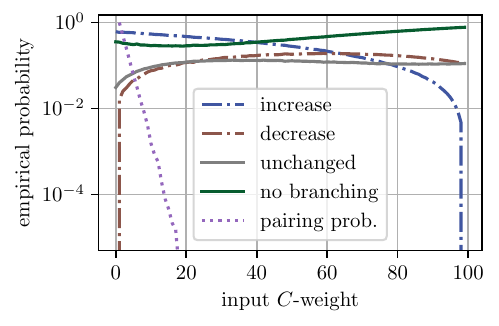}
    \end{minipage}

    \caption{Empirical transition probabilities for quinary trees: changes in $G$-weight (left) as a function of input $G$-weight and $C$-weight (right) as a function of input $C$-weight.
    We used $200\,000$ random operators on $100$ fermionic modes, each propagated independently through $300$ random double excitations.
    Operators are sampled uniformly over the input weight shown on the respective horizontal axis.
    The dotted curve in the right plot shows the pairing probability estimated separately for single-control operators.}
    \label{fig:quinary_weight_transitions}
\end{figure*}

\paragraph{Coefficient truncation:}
Each controlled-excitation (string) carries a scalar coefficient that accumulates sine and cosine factors from the rotation angles as the observable is propagated through the excitation generators in the circuit.
We truncate strings whose coefficient magnitude falls below a fixed threshold $\epsilon > 0$.

Coefficient truncation can additionally take the $G$-weight $W_G$ and length $L_{\mathcal{G}}$ of a controlled-excitation string into account.
For $W_G>0$, we discard a generated term with coefficient $c$ if $|c|\,2^{L_{\mathcal{G}}-W_G}\leq\epsilon$, such that for $W_G=0$ we have $L_{\mathcal{G}}=0$ and use $|c|\leq\epsilon$.
We note that the factor $2^{L_{\mathcal{G}}-W_G}$ is the coefficient magnitude of each of the $2^{W_G-L_{\mathcal{G}}}$ Majorana monomials in the expansion of the excitation part of the controlled-excitation string.
We apply this truncation directly to the operators in Eq.~\eqref{eq:WorldFormula} and call it \emph{$G$-weighted coefficient truncation}.

\paragraph{Operator structure truncation schemes:}
Typical propagation algorithms like Pauli Propagation~\cite{Rudolph2025Pauli} or Majorana Propagation~\cite{Miller2025Simulation, DAnna2026Majorana, Chakraborty2026Scalable} truncate operators based on their weight, that is, the number of non-identity Pauli operators or Majorana operators in a string, respectively.

In the case of Excitation Propagation the basic elements are controlled-excitation strings $\GS{\alpha}{p}{q} \CS{\beta}{r}{s}$ with length $L$, total weight $W$, and individual G- and C-length ($L_{\mathcal G}$ and $L_{\mathcal C}$) and -weight ($W_G$ and $W_C$). Note that $L \leq W$ always holds.

\subparagraph{Weight truncation:}
We truncate all terms where $W$ exceeds a specified limit $W^\ast$. We call this total-weight truncation, while truncating based on the weight $W_G$ and $W_C$ of only excitations and controls is called $G$- and $C$-weight truncation, respectively. We denote equivalent weight limits for $G$- and $C$-weight with $W_G^\ast$ and $W_C^\ast$, respectively. 

\subparagraph{Length Truncation:}
We truncate all terms where a controlled-excitation string exceeds a specified length.
We call this total-length truncation, while truncating based on the length $L_{\mathcal G}$ and $L_{\mathcal C}$ of only excitations and controls is called $G$- and $C$-length truncation.
This truncation technique is most useful for the ternary tree representation since in the quinary tree, we only obtain strings with length $L\leq2$.

\section{Results} \label{sec:results}

In this section, we first present how the length and weight of operators change when propagated through one excitation generator, as well as how the pairing probability depends on the $C$-weight and $C$-length. We then investigate energy errors when propagating electronic structure Hamiltonians describing different electronic systems through sequences of double-excitation gates. We compare these energy errors across different truncation thresholds and truncation strategies, and also against results using Majorana Propagation. We end this section with an examination on how truncation in Majorana Propagation introduces violations in particle number and spin-Z symmetries.

\begin{figure*}[ht]
\centering
 \includegraphics[width=0.95\textwidth]{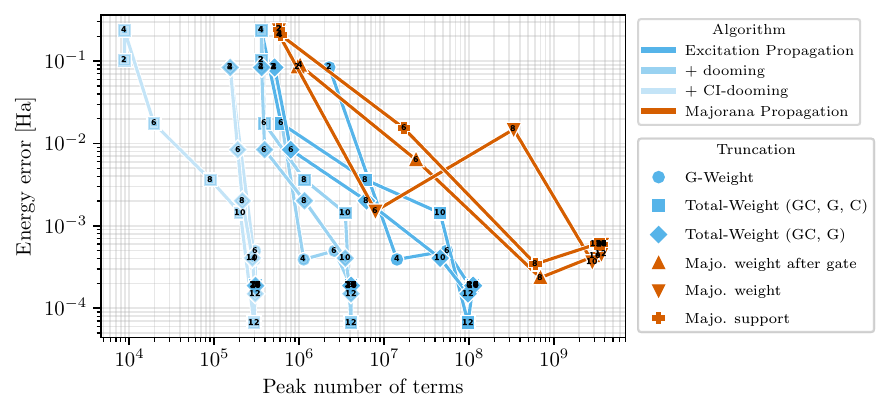}
\caption{Absolute energy error versus peak number of terms during Excitation Propagation and Majorana Propagation for \ce{RuO2} with 90 fermionic double excitations with fixed angles.
The error is measured relative to the exact expectation value of the respective circuit.
Excitation Propagation uses the ternary tree representation and $G$-weighted coefficient truncation.
Majorana Propagation uses Majorana-weight truncation after each Majorana rotation or after each complete fermionic gate.
Majorana support denotes the number of distinct spin orbitals appearing in a monomial and its truncation is applied after each Majorana rotation.
All calculations use a coefficient threshold $\epsilon=10^{-8}$.
Numbers inside the data points indicate the truncation thresholds of the used structural truncation.
Each line connects results obtained with different truncation thresholds for the same truncation strategy.
}
\label{fig:pareto_ruo2}
\end{figure*}

\begin{figure*}[ht]
\centering
 \includegraphics[width=0.95\textwidth]{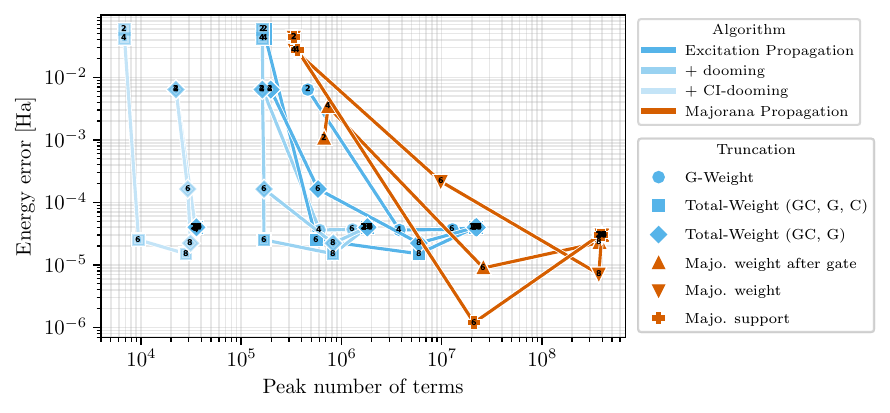}
\caption{Absolute energy error versus peak number of terms during Excitation Propagation and Majorana Propagation for \ce{C2H4} with 70 fermionic double excitations with fixed angles.
The error is measured relative to the exact expectation value of the respective circuit.
Excitation Propagation uses the ternary tree representation and $G$-weighted coefficient truncation.
Majorana Propagation uses Majorana-weight truncation after each Majorana rotation or after each complete fermionic gate.
Majorana support denotes the number of distinct spin orbitals appearing in a monomial and its truncation is applied after each Majorana rotation.
All calculations use a coefficient threshold $\epsilon=10^{-8}$.
Numbers inside the data points indicate the truncation thresholds of the used structural truncation.
Each line connects results obtained with different truncation thresholds for the same truncation strategy.}
\label{fig:pareto_c2h4}
\end{figure*}

\begin{figure*}[ht]
\centering
 \includegraphics[width=0.95\textwidth]{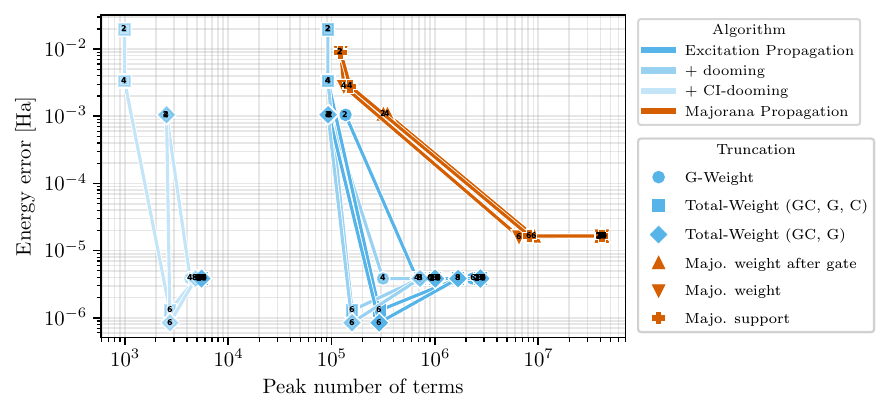}
\caption{Absolute energy error versus peak number of terms during Excitation Propagation and Majorana Propagation for the Fermi-Hubbard lattice with 50 fermionic double excitations with fixed angles.
The error is measured relative to the exact expectation value of the respective circuit.
Excitation Propagation uses the ternary tree representation and $G$-weighted coefficient truncation.
Majorana Propagation uses Majorana-weight truncation after each Majorana rotation or after each complete fermionic gate.
Majorana support denotes the number of distinct spin orbitals appearing in a monomial and its truncation is applied after each Majorana rotation.
All calculations use a coefficient threshold $\epsilon=10^{-8}$.
Numbers inside the data points indicate the truncation thresholds of the used structural truncation.
Each line connects results obtained with different truncation thresholds for the same truncation strategy.}
\label{fig:pareto_fh_u8_uhf}
\end{figure*}

\subsection{Empirical Transition and Pairing Probabilities} \label{sec:empirical_probs}

In this section, we investigate how the weight and length of random controlled-excitation strings change when propagated through one fermionic double excitation.
For a Hartree-Fock reference state, a contributing string must have $W_G=0$ and every control must pair with the reference state~(cf.~Sec.~\ref{sec:pairing_probabilities}).
We examine the empirical transition and pairing probabilities to motivate the weight- and length-based truncation strategies.

For each input weight or length, we count newly generated sine and cosine branches (cf.~Eq.~\eqref{eq:WorldFormula}) separately according to whether their weight or length increases, decreases, or remains unchanged.
When propagation produces no new branch, we count this as a no-branching event.
We divide these four counts by their sum to obtain the empirical transition probabilities.
The input string, which also appears on the right hand side of Eq.~\eqref{eq:WorldFormula}, is excluded from these counts.
The probabilities do not account for the coefficients of the sampled operators and therefore do not describe their contributions to the energy.

We use $200\,000$ random strings on $100$ spin orbitals, each propagated independently through $300$ random double excitations.
The generated operators are not used as the input to the next gate.
We sample the input $G$-weight uniformly and then sample the $C$-weight uniformly between zero and the number of remaining spin orbitals, or vice versa when sampling uniformly over $C$-weight.
Distinct orbital indices are then assigned randomly to the lower and upper index sets of the excitations and controls.
For the investigation of length changes, we separately sample strings with uniformly distributed input $G$- or $C$-length and allow different weights for the individual excitations and controls.
The sampled strings are not restricted to particle-number- and spin-preserving operators and therefore do not necessarily appear during propagation of a particular electronic structure Hamiltonian through a UCC circuit.

We estimate the pairing probability separately using $200,000$ strings consisting only of controls, for which we sample $W-L$ uniformly from ${0,\ldots,25}$ and $L$ uniformly from ${1,\ldots,75}$, and add the $W-L$ additional indices one at a time to randomly chosen controls.
Each string is checked against the same $300$ randomly sampled reference states.
For each reference, we sample the number of occupied spin orbitals uniformly from $\{0,\ldots,99\}$ and select that many distinct spin orbitals uniformly without replacement.
At each value of $W-L$, we divide the number of pairings by the number of sampled operators at that value times $300$, the number of reference states.
Input values with no sampled strings and estimates of zero are omitted.

We first consider the ternary tree representation, where each controlled-excitation string can have arbitrary length.
Figure~\ref{fig:ternary_transitions} shows changes in weight in the top row, changes in length in the bottom row, and the pairing probability in the top-right panel.
For both $G$-weight and $C$-weight, increasing branches are more probable at small input weights, whereas decreasing branches are more probable at large input weights.
The increase and decrease probabilities become equal near $W_G=50$ and slightly above $W_C=50$.
For $G$-weight, the probability of a decrease falls rapidly as the input weight decreases, while the probability of an increase falls rapidly as the input weight increases.
These fall-offs are less pronounced for $C$-weight.
This suggests that $G$-weight may accumulate more strongly at intermediate to large values than $C$-weight.
Although large $G$-weights can decrease, reaching $W_G=0$ requires further decreases in a region where increasing branches are more probable.
This suggests that reaching $W_G=0$ becomes more difficult with larger initial $G$-weight.
These observations reflect our numerical findings, in which $C$-weight truncation introduces large energy errors even at loose truncation thresholds, while $G$-weight truncation results in a controllable trade-off between energy error and number of terms.

The bottom row of Figure~\ref{fig:ternary_transitions} shows that decreases in both $G$- and $C$-length become more probable as the input length grows.
However, a decrease in length does not necessarily reduce the weight, since propagation can produce operators with the same indices written as a product of fewer excitations or controls.
Thus, decreasing $G$-length does not guarantee that $W_G$ decreases, and decreasing $C$-length does not guarantee pairing.
The top-right panel shows that the empirical pairing probability exponentially decreases with $W-L$ and agrees with the analytic pairing probability $P(L,W)=2^{L-W}$ from Sec.~\ref{sec:pairing_probabilities}.

We next consider the quinary tree representation, where each operator contains at most one excitation and one control.
Figure~\ref{fig:quinary_weight_transitions} shows the same qualitative dependence of weight changes, but the increase and decrease probabilities become equal at larger input weights than in the ternary tree representation.
The probability assigned to no-branching events is substantially larger than in Figure~\ref{fig:ternary_transitions}, particularly at large input weights.
Although the quinary tree representation permits up to five branches instead of three, the probability that no branching occurs is increased.
This behavior complements the smaller operator basis size of the quinary tree representation discussed in Sec.~\ref{sec:excitation_prop_algorithm_quinary}.
This also supports our numerical findings, where the quinary tree representation allows propagation for systems where the ternary representation produces an unmanageable number of terms.

For single-control operators, the pairing probability decreases exponentially with $C$-weight, consistent with $P(1,W_C)=2^{1-W_C}$ from Section~\ref{sec:pairing_probabilities}.
Thus, even for strings with $W_G=0$, a large control weight $W_C$ can suppress pairing with the reference state.
However, propagation can decrease $W_C$, allowing an operator that initially does not pair to generate branches that pair after further propagation.

These results motivate examining weight and length as separate truncation criteria, although the shown probabilities do not establish the propagation behavior through an entire circuit or determine the final energy contributions.
The following section assesses the accuracy and computational cost of truncation in the quinary tree representation.

\subsection{Energy Error} \label{sec:results_energy_error}

We benchmark three systems to assess the feasibility of Excitation Propagation at scale: a two-dimensional Fermi-Hubbard lattice with $100$ spin orbitals and $50$ electrons, the \ce{C2H4} molecule in the cc-pVDZ basis with $96$ spin orbitals and $16$ electrons, and the \ce{RuO2} material with $80$ spin orbitals and $56$ electrons.
For the Fermi-Hubbard lattice, we use $U=8t$ and set $t=1$ \cite{LeBlanc2015Solutions}.
The Fermi-Hubbard and \ce{C2H4} calculations use PySCF~\cite{Sun2020PySCF}, with unrestricted and restricted Hartree-Fock reference states, respectively.
The \ce{RuO2} Hamiltonian is constructed from a Quantum ESPRESSO density-functional theory calculation~\cite{Giannozzi2009Quantum, Giannozzi2017Advanced, Giannozzi2020Quantum} using Dopyqo~\cite{Schultheis2025ManyBody} and $40$ spatial Kohn-Sham orbitals.
We then perform a restricted Hartree-Fock calculation for \ce{RuO2} to obtain the reference occupations and transform the Hamiltonian into the Hartree-Fock orbital basis.

We perform fixed-angle energy evaluations for circuits with $50$, $70$, and $90$ fermionic double excitations for the Fermi-Hubbard, \ce{C2H4}, and \ce{RuO2} systems, respectively.
The excitations are ranked using the energy-sorting criterion of Ref.~\cite{Haas2026Efficient}, and their parameters are set to the corresponding 1-dimensional optimal angles.
These parameters are held fixed throughout all propagation results.
Each double excitation is generated by one fermionic operator $\G{-}{o}{v}$ corresponding to eight Majorana generators.

Since the selected double excitations do not involve every spin orbital in the three systems, we apply a frozen core approximation to all spin orbitals that are not touched by these excitations, which does not change the energies.
After applying the frozen core approximation, the Fermi-Hubbard lattice with $50$ double excitations has $22$ spatial orbitals and $22$ electrons.
The \ce{C2H4} molecule with $70$ double excitations has $26$ spatial orbitals and $12$ electrons.
The \ce{RuO2} system with $90$ double excitations has $27$ spatial orbitals and $40$ electrons.

We use a coefficient threshold $\epsilon=10^{-8}$ for all Excitation Propagation and Majorana Propagation results.
For all Excitation Propagation results, we use the ternary tree representation and $G$-weighted coefficient truncation.
We vary the weight truncation thresholds from $2$ to $20$ in steps of $2$, considering $G$-weight truncation and total-weight truncation.
Total-weight truncation is applied either to all non-identity terms ($\mathcal{G}\mathcal{C}$-, $\mathcal{G}$-, $\mathcal{C}$-terms) or only to terms containing a $G$ operator ($\mathcal{G}\mathcal{C}$-, $\mathcal{G}$-terms) keeping pure controls regardless of their weight.
For each choice, we compare propagation without circuit-aware truncation, with dooming, and with CI-dooming as described in Section~\ref{subsec:ExactTruncation}.
We compare these results with the Majorana Propagation code provided alongside Refs.~\cite{Miller2025Simulation, Miller2026Monoprop}, using the same Hamiltonian, reference state, circuit, and angles.
For Majorana Propagation, we truncate based on the Majorana weight, which is the number of Majorana operators in a monomial, while fully paired monomials are never truncated.
We compare Majorana-weight truncation applied after each Majorana generator and after each complete fermionic excitation gate while coefficient truncation is always applied after each Majorana generator.
We also truncate based on the number of spin orbitals appearing in a Majorana monomial, denoted as \enquote{Majorana support} in the following result.
For \ce{RuO2}, Majorana-weight truncation after each fermionic excitation gate is limited to thresholds up to $10$ due to memory limitations.
A structural truncation threshold has a different meaning in the two operator bases, so we compare the achieved energy error and peak number of terms.

The reference energy is the exact expectation value of the selected circuit at the fixed angles.
We evaluate it with an exact in-house sparse UCC simulator using methods from Ref.~\cite{Chen2021QuantumInspired}, based on TenCirChem~\cite{Li2023TenCirChem} and PySCF~\cite{Sun2020PySCF}.
For either propagation method, we report the absolute energy error against the maximum number of terms during propagation.
This number determines how many terms must be stored, although the memory per term and the computational time per propagation step differ between representations.
Nevertheless, we note that the computational time of our Excitation Propagation simulations are competitive with the Majorana Propagation at similar maximum number of terms.

The absolute energy error we plot describes the error of the classical circuit simulation and does not include the error from selecting a fixed number of excitations or using angles that have not been optimized together.
Therefore, we note that this classical circuit simulation reference energy is not the full configuration interaction (FCI) ground state energy.
The propagation results show how accurately the energy of each selected circuit can be evaluated.

Figures~\ref{fig:pareto_ruo2}, \ref{fig:pareto_c2h4}, and~\ref{fig:pareto_fh_u8_uhf} show the energy error over the peak number of terms for \ce{RuO2}, \ce{C2H4}, and the Fermi-Hubbard lattice, respectively.
The number of terms are recorded after merging of same operators and truncation at every propagation step.
Across all three systems, Excitation Propagation requires smaller peak number of terms at a converged energy error.
For the \ce{RuO2} and the Fermi-Hubbard systems, Excitation Propagation also achieves a lower converged energy error.
For the Fermi-Hubbard system Excitation Propagation achieves smaller energy errors at a given peak number of terms and requires fewer peak terms for a given accuracy compared to Majorana Propagation.
These results show that the controlled-excitation basis is beneficial for the molecule, lattice, and material Hamiltonians considered here.

We attribute these results to the fact that Excitation Propagation propagates through each double excitation in one step and preserves the particle-number and spin-projection symmetries in every term.
Majorana Propagation decomposes the same gate into eight generator rotations, producing intermediate terms before propagation through the full excitation is complete.
The excitation representation also distinguishes terms containing excitation generators from controls that may pair with the reference state, allowing truncation based directly on this operator structure.
These properties can explain the smaller energy errors and peak numbers of terms, although the comparison does not determine how much each aspect contributes.

Both dooming and CI-dooming reduce the peak number of terms, with the reduction depending on the system and truncation threshold.
For the \ce{C2H4} and \ce{RuO2} systems, the reductions are significant while for the Fermi-Hubbard model only CI-dooming leads to a significant reduction.
In every case both methods leave the energy unchanged.
This is expected since (CI-)dooming removes terms whose contribution must vanish given the remaining circuit.
Both strategies therefore remove terms without introducing an error and can be combined with approximate weight and coefficient truncation.

The remaining energy error depends on the approximate truncation thresholds.
Increasing a weight truncation threshold keeps more branches and leads to convergence of the energy error, but is not variational and does not necessarily reduce the absolute error monotonically.
Since terms can contribute with different signs, keeping more terms can either increase or decrease the absolute energy error.
For all three systems and propagation methods, our results converge with increasing weight truncation thresholds.
To further reduce the energy error, we need to decrease the coefficient threshold.

Reducing the peak number of terms is particularly useful because terms that cannot contribute can otherwise require memory throughout much of the propagation.
For all three systems we see significantly less terms when using Excitation Propagation compared to Majorana Propagation at a converged energy error, even when not using (CI-)dooming.
At a structural truncation threshold of $20$, Excitation Propagation without dooming reduces the peak number of terms relative to Majorana Propagation by factors of approximately $33$, $18$, and $15$ for \ce{RuO2}, \ce{C2H4}, and the Fermi-Hubbard lattice, respectively.
In our numerical calculations, this corresponds to reductions in peak memory usage by factors of approximately $7$, $4$, and $2$, respectively.
Dooming further reduces the peak number of terms by factors of $27$, $12$, and $3$, while using CI-dooming yields reductions by factors of $370$, $620$, and $500$ for \ce{RuO2}, \ce{C2H4}, and the Fermi-Hubbard lattice, respectively.
However, the peak number of terms alone does not determine the computational time.
For example, CI-dooming must also generate and check the electronic configurations spanned by the remaining circuit, whose number can grow exponentially with circuit depth.
We see this in practice where, depending on the system and number of configurations, computational wall clock time per propagation step increases while peak memory usage decreases when using CI-dooming compared to not using it.

We note that using the quinary tree representation or the presented minimal bases, we observe very similar convergence behavior in terms of truncation thresholds and peak number of terms. All our approaches outperform the peak term count from using Majorana Propagation.  
A detailed comparison between all four presented fermionic operator bases ($\mathcal{G}\mathcal{C}$, $GC$, $G\mathcal{N}$, $G\mathcal{Z}$) using Excitation Propagation, and the Majorana operator basis using Majorana Propagation, is provided in Appendix~\ref{app:energy_error_all_bases} for all three systems. 

\subsection{Symmetry Violation} \label{sec:results_symmetry_violation}

Exact propagation through the selected fermionic excitations preserves particle number and the $S_z$ spin projection.
Excitation Propagation preserves both symmetries exactly during propagation, even when removing individual controlled-excitation strings by structural or coefficient truncation strategies.
In Majorana Propagation, these symmetries can depend on cancellations between different Majorana monomials that individually would violate the symmetry.
Truncation can prevent these cancellations, so the propagated observable can violate either symmetry even after a complete fermionic gate.
In this section we assess how the symmetry violation evolves during Majorana Propagation.

Let $O_k$ denote the propagated Hamiltonian after $k$ fermionic gates, with its identity contribution removed.
We quantify symmetry violation by the distance to the closest operator that conserves both particle number and spin projection,
\begin{equation}
  \delta_k = \|O_k-\Pi O_k\|
\end{equation}
where $\Pi$ is the orthogonal projection onto the space of operators commuting with both $N$ and $S_z$.
We use $\|A\|^2=2^{-n}\operatorname{Tr}(A^\dagger A)$, with $n$ spin orbitals.
We evaluate the projection by decomposing $O_k$ into mutually orthogonal components $O_{k,d_\alpha,d_\beta}$ that can hold multiple Majorana monomials and change the numbers of $\alpha$- and $\beta$-spin electrons by $d_\alpha$ and $d_\beta$, respectively.
This decomposition can be obtained directly from the Majorana monomials using the relations between Majorana operators and fermionic creation and annihilation operators.
The projection $\Pi$ then retains only the component with $d_\alpha=d_\beta=0$, which conserves both particle number and spin projection.
We compute $\delta_k^2$ as the sum of the squared norms of all components with $(d_\alpha,d_\beta)\neq(0,0)$.
We remove the identity in every $O_k$ since this leaves $\delta_k$ unchanged but prevents a constant energy offset from reducing the reported relative violation $\delta_k/\|O_k\|$.

We plot $\delta_k/\|O_k\|$, which vanishes when both symmetries are preserved.
\begin{figure}[t]
  \centering
  \includegraphics[width=0.95\columnwidth]{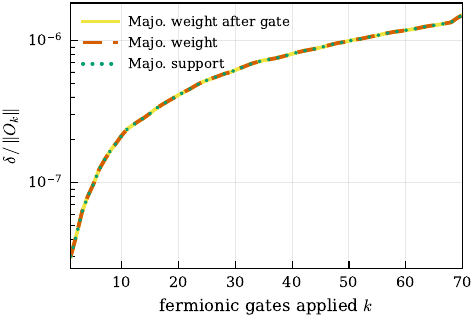}
  \caption{
  Relative symmetry violation $\delta_k/|O_k|$ during Majorana Propagation for \ce{C2H4} with $70$ double excitations at the energy-sorted angles.
  All three truncation strategies use a threshold of $20$ and a coefficient threshold $\epsilon=10^{-8}$.
  Majorana-weight truncation is applied after each Majorana rotation or after each complete fermionic gate, while Majorana-support truncation is applied after each Majorana rotation.
  Coefficient truncation is applied after each Majorana rotation.
  The relative violation is evaluated after each complete fermionic gate.}
  \label{fig:symdist_C2H4_nd70_cap20_delta_over_O}
\end{figure}
Figure~\ref{fig:symdist_C2H4_nd70_cap20_delta_over_O} shows that the relative violation for the \ce{C2H4} molecule (cf.~Sec.~\ref{sec:results_energy_error}) increases from approximately $3\times10^{-8}$ after the first gate to $1.5\times10^{-6}$ after all $70$ gates.
All three truncation strategies give the same distances in these calculations.
In particular, delaying Majorana-weight truncation until the end of each fermionic gate (denoted as \textit{Majo. weight after gate}) does not reduce the violation.
This truncation alone does preserve the symmetries, but coefficient truncation can still lead to violation.
At fixed coefficient threshold $\epsilon=10^{-8}$ as the weight and support truncation thresholds increase, all three strategies converge to the same symmetry-violation curve shown in Figure~\ref{fig:symdist_C2H4_nd70_cap20_delta_over_O}.
This convergence indicates that the remaining violation is dominated by coefficient truncation.
Increasing the structural truncation thresholds alone therefore does not remove the symmetry violation.

Appendix~\ref{app:symmetry_violation} shows the relative violations $\delta_k/|O_k|$ for different weight and support truncation thresholds and for the \ce{RuO2} and Fermi-Hubbard systems.
Although the relative violation remains small, the results show that Majorana Propagation violates both symmetries and this violation increases throughout propagation but does not directly determine the energy error.
Excitation Propagation preserves both symmetries for the excitations considered here, so applying any structural or coefficient truncation preserves them as well.

\section{Discussion} \label{sec:discussion}

We have introduced Excitation Propagation, a Heisenberg-picture classical simulation algorithm that propagates fermionic observables through fermionic excitation circuits in a basis of controls and excitation operators.
The closed-form Eq.~\eqref{eq:WorldFormula} propagates a controlled-excitation string through a complete excitation gate with a fixed number of branches, independent of the excitation order.
In comparison, Majorana Propagation requires $4^M/2$ Majorana rotations for an $M$-electron excitation.
A recent related method from Ref.~\cite{Broers2026LargeScale} also propagates through complete single- and double-excitation gates in one step, using normal-ordered strings of creation and annihilation operators.
Our closed-form rule covers number-conserving excitations of arbitrary rank in the different fermionic operator basis representations.
The ternary and quinary representations provide different ways to express the generated operators, with different numbers of branches and unique terms.
Minimal basis representation exist that reduce the operator basis size below the size of the Majorana basis.

For the Fermi-Hubbard lattice, \ce{C2H4}, and \ce{RuO2}, Excitation Propagation requires smaller peak number of terms at the converged energy errors than Majorana Propagation.
These comparisons use the ternary representation and $G$-weighted coefficient truncation for Excitation Propagation.
Propagation through complete fermionic excitations, preservation of symmetries in each term, and truncation based on the control and excitation structure contribute combined to this advantage.
The present comparisons do not determine the individual contribution of each property or establish the same advantage for arbitrary fermionic circuits.
Dooming and CI-dooming further reduce the peak number of terms while leaving the energy unchanged.
Their benefit follows from using the remaining circuit and the reference occupations to remove operators that cannot contribute to the expectation value.
CI-dooming additionally uses the electronic configurations generated by the remaining circuit, allowing additional terms to be removed.
We note that dooming and CI-dooming are not restricted to the controlled-excitation basis and can also be formulated for Majorana Propagation using the remaining fermionic circuit and the reference state.
Although we show that the exact ternary tree representation can become infeasible~(see Fig.~\ref{fig:lih_exact_uccsd}), it remains unclear when to choose which basis~(see Sec.~\ref{sec:excitation_prop_algorithm}) for approximate propagation.
For now, we suggest comparing the results for different bases and choosing the basis that performs best. 
Our software supports all presented basis sets out of the box. 
Future work could investigate the different computational regimes where each basis is favorable.

Symmetry preservation is a further benefit of the controlled-excitation basis.
For the excitations considered here, each retained term conserves particle number and spin projection, so structural and coefficient truncation preserve these symmetries as well.
In Majorana Propagation, truncation can lead to violation of both symmetries:
At fixed coefficient threshold, increasing the weight and support thresholds makes the three truncation strategies converge to the same symmetry-violation curve for each system, indicating that coefficient truncation dominates the remaining violation.
The symmetry violation does not directly determine the energy error, and the shown results do not isolate its contribution to the difference between the two propagation methods.

The analytical as well as empirical transition and pairing probabilities motivate structural truncation but do not provide a bound on the accumulated energy error.
Developing analytical error bounds that relate weight and length thresholds to the accuracy of Excitation Propagation therefore remains an important direction for future work.
In practice, convergence must be assessed by varying both structural and coefficient thresholds, since increasing the weight threshold alone can leave an error due to coefficient truncation.

The peak number of terms measures an important part of the computational effort, but the memory per term and the computational time per propagation step depend on the representation.
CI-dooming also requires generating and examining electronic configurations, whose number can grow exponentially with circuit depth.
Further comparisons of computational time and memory usage are therefore needed to determine when each exact truncation strategy is most beneficial.
The data structures developed for Majorana Propagation in Ref.~\cite{Miller2026Monoprop} could help to improve the implementation of Excitation Propagation.
Stochastic resampling after merging identical strings, as in Monte Carlo Pauli propagation~\cite{Rudolph2026Pushing}, could further help limit the number of terms stored during Excitation Propagation.

The calculations presented here evaluate selected double-excitation circuits at fixed angles.
They establish the accuracy of classical circuit evaluation, while ground-state calculations additionally require parameter optimization and an assessment of the ansatz error.
A direct next step is to optimize the selected double excitations together and investigate whether adding single excitations improves the resulting energies.
Excitation Propagation could also be used to evaluate energies and gradients within VQE or an adaptive ansatz construction such as ADAPT-VQE~\cite{Grimsley2019AnAdaptive}, following related approaches using Majoaran Propagation~\cite{Chakraborty2026Scalable}.
Comparisons with other ground-state methods, such as DMRG where applicable, would then assess the accuracy of the optimized circuits beyond their propagation error in regimes where exact diagonalization via FCI is computationally infeasible.

Symbolic propagation offers another route to repeated energy and gradient evaluations during optimization.
Retaining the sine and cosine dependence of the coefficients produces a surrogate model that can be evaluated at different angles without repeating the propagation.
However, storing this dependence increases memory usage and computational time.
The practical benefit of surrogate models therefore depends on their construction cost, size, truncation error, and the number of subsequent evaluations.

Alternative operator representations may reduce the computational effort for deeper circuits.
The quinary tree representation and the minimal bases discussed above reduce the maximum number of unique operators, but their practical benefit depends on the increased branching during propagation and whether truncation strategies can keep the number of peak terms smaller than in the ternary tree representation.
Comparing these bases, developing tailored truncation strategies, and investigating when switching representations is beneficial, are natural next steps.
A further extension is time evolution using electronic structure Hamiltonians, which would require propagation through gates generated by controls and controlled excitations in addition to the excitation generators considered here. 

Our algorithms should be easy to adapt to hardcore-bosonic systems, where the modified commutation relations even simplify keeping track of the signs during the propagation. This could further enable the study of qubit-excitation-based circuits, where the Hamiltonian is still fermionic but the circuit is not. 

Another closely related application lies in simulating the quantum alternating operator ansatz (QAOA) with Hamming-weight-preserving mixer Hamiltonians such as $XY$ mixers. These could also be framed as hardcore-bosonic systems. A major additional difficulty would however arise from the reference state, which here would typically be a Dicke state. Once the initial state entails all computational basis states that are valid solutions, our concept of pairing probabilities and weight truncations breaks down. Only coefficient truncation can be applied here.

Finally, we note that our algorithm must not be restricted to a purely classical simulation. One may also propagate the observable through only an end piece of the circuit, which yields a new and typically much larger observable, which in return can be estimated on a quantum computer from the remaining shallower circuit. This methodology introduces a trade-off between circuit depth and sampling overhead, and has already been proposed and demonstrated on real hardware in Ref.~\cite{Fuller2026Improved} using Pauli Propagation. 

\section*{Acknowledgments}
E.S. thanks Jakob Kottmann for fruitful discussions and pointing out reference literature.

\section*{Author Contributions}
T.N.K. and E.S. conceived Excitation Propagation and formalized the initial theory for the propagation of excitations and controls.
Both authors devised the coefficient truncation strategy and the methods to quantify symmetry violation.
They selected the systems and the corresponding circuits, including the double excitations and their angles.
Both authors analyzed and interpreted the numerical results, produced the figures, and contributed to scientific discussions and the writing of the manuscript.
E.S. took the lead in writing the main text, and T.N.K. wrote most parts of the Appendix.

E.S. proposed the quinary tree representation and dooming.
E.S. implemented Excitation Propagation and performed all Excitation Propagation and Majorana Propagation simulations.
E.S. developed the G-weighted coefficient truncation strategy and the total-weight truncation strategy that leaves pure control-strings untruncated.
E.S. performed the empirical transition and pairing probability calculations, implemented the symmetry-violation analysis, and performed the corresponding calculations.

T.N.K. proposed the controlled-excitation basis and generalized the theory to controlled-excitation strings, with analytical and numerical validation by E.S..
T.N.K. derived the propagation formulas for the ternary, quinary, and minimal basis representations, and the formulas for converting ternary trees into quinary trees. 
T.N.K. derived the exact and asymptotic operator basis sizes for all presented Excitation Propagation representations with major assistance from generative AI tools. 
T.N.K. derived the analytical pairing probabilities and developed the length- and weight-based truncation strategies.
T.N.K. proposed CI-dooming and the frozen core approximation for spin orbitals not involved in the fermionic circuit.

\section*{AI Usage Statement}

The authors acknowledge the use of generative AI tools (Claude Code, Codex) for drafting, iterating and reviewing parts of the manuscript. The theoretical framework was entirely developed by the authors, with AI tools used to numerically and analytically check proofs for correctness step-by-step. 
An initial Python implementation based on OpenFermion \cite{McClean2020OpenFermion} hand-written by the authors was used to verify the initial algorithm.
Claude Code and Codex helped implement, improve performance and memory usage, and verify the Rust code and benchmarks while data structures and code structure were conceived by the authors.
Claude Code was used to implement the extensions to the Majorana Propagation code \cite{Miller2025Simulation, Miller2026Monoprop} required for the comparisons in this work.
AI was not used to generate scientific content, algorithms, references, or conclusions, and the author checked all content for accuracy.
All AI-assisted content was reviewed, verified, and revised by the authors, who take full responsibility for the content of this work.

\section*{Code availability}
    The source code of Excitation Propagation
    is available on GitHub: \url{https://github.com/dlr-wf/ExcitationPropagation}. This includes the algorithm with fixed parameters as well as the surrogate model. Some minimal examples are provided to make the experiments conducted in this work reproducible.
    
\section*{Funding}
    This work was made possible by the DLR Quantum Computing Initiative and the Federal Ministry for Research, Technology and Space through the project QuantiCoM (\url{https://qci.dlr.de/quanticom}).

\section*{Competing interests}
    The authors declare no financial or non-financial competing interests.

\newpage
\printbibliography

\clearpage
\appendix

\part*{Appendix}
\addcontentsline{toc}{part}{Appendix}
\localtableofcontents

\onecolumn
\section{The Electronic Structure Hamiltonian in the Controlled-Excitation Basis} \label{app:ham_in_controlled_excitation_basis}

We start from the Hamiltonian in Eq.~\eqref{eq:hamiltonian_spin} to present the electronic structure Hamiltonian in the controlled-excitation basis. The one-body term $a^\dagger_{i^\sigma}a_{j^\sigma}$, when $i=j$, is the number operator $a^\dagger_{i^\sigma}a_{i^\sigma}=n_{i^\sigma}$. When $i\neq j$, it is a single excitation $T^\sigma_{ij}=a^\dagger_{i^\sigma}a_{j^\sigma}$. A two-body term $a^\dagger_{i^\sigma}a^\dagger_{j^\tau}a_{k^\tau}a_{l^\sigma}$ vanishes if the two creation operators or the two annihilation operators act on the same spin orbital. The remaining terms have two, one, or zero indices in common between the creation and annihilation pairs. These three cases are
\begin{align*}
    a^\dagger_{i^\sigma}a^\dagger_{j^\tau}a_{j^\tau}a_{i^\sigma}
      &= n_{i^\sigma}n_{j^\tau} &&\text{(two shared indices)},\\
    a^\dagger_{i^\sigma}a^\dagger_{k^\tau}a_{k^\tau}a_{j^\sigma}
      &= n_{k^\tau}T^\sigma_{ij} &&\text{(one shared index)},\\
    a^\dagger_{i^\sigma}a^\dagger_{j^\tau}a_{k^\tau}a_{l^\sigma}
      &\eqqcolon D^{\sigma\tau}_{ijkl} &&\text{(disjoint indices)}.
\end{align*}
Here $D^{\sigma\tau}_{ijkl}$ is a double excitation. Swapping two annihilation or creation operators changes the sign. For example, with equal spins, the first line gives $n_{i^\sigma}n_{j^\sigma}$, while swapping the last two annihilation operators gives $-n_{i^\sigma}n_{j^\sigma}$. Collecting these two terms gives the difference $h^{\sigma\sigma}_{ijji}-h^{\sigma\sigma}_{ijij}$.

The control definitions in Sec.~\ref{sec:definitions} give, for distinct spin orbitals $m$ and $n$,
\begin{align*}
    n_m &= \tfrac12\bigl(\mathbbold{1} + \C{-}{\varnothing}{\{m\}}\bigr)\,,\\
    n_m n_n &= \tfrac12\C{+}{\varnothing}{\{m,n\}}
      + \tfrac14\bigl(\C{-}{\varnothing}{\{m\}} + \C{-}{\varnothing}{\{n\}}\bigr)\,,\\
    n_{k^\tau}T^\sigma_{ij} &= \tfrac12 T^\sigma_{ij}
      + \tfrac12\C{-}{\varnothing}{\{k^\tau\}}T^\sigma_{ij}\,.
\end{align*}
To express the single- and double-excitation monomials $T^\sigma_{ij}$ and $D^{\sigma\tau}_{ijkl}$ in terms of the generators $\G{\pm}{q}{p}$, we pair each excitation monomial $A$ with its Hermitian adjoint $A^\dagger$. If $A$ has creation indices $p$, annihilation indices $q$, and coefficient $z\in\mathbb{C}$, then
\begin{align*}
    zA+z^*A^\dagger
      &= \Re(z)(A+A^\dagger)+\Im(z)\,i(A-A^\dagger)\\
      &= \Re(z)\,\G{+}{q}{p} + \Im(z)\,\G{-}{q}{p}\,.
\end{align*}
For $A=T^\sigma_{ij}=a^\dagger_{i^\sigma}a_{j^\sigma}$, the generators are $\G{\pm}{\{j^\sigma\}}{\{i^\sigma\}}$. For $A=D^{\sigma\tau}_{ijkl}$, they are $\G{\pm}{\{k^\tau,l^\sigma\}}{\{i^\sigma,j^\tau\}}$.
The real and imaginary parts contribute to $\H{+}$ and $\H{-}$, respectively.

The sums in the Hamiltonian in Eq.~\eqref{eq:hamiltonian_spin} already contain both $zA$ and $z^*A^\dagger$, requiring a factor of $1/2$ when using generators $\G{\pm}{q}{p}$. For double excitations, this factor multiplies the $1/2$ in the two-body sum of Eq.~\eqref{eq:hamiltonian_spin}, giving the $1/4$ in front of the double-excitation terms below. With this we can construct the electronic structure Hamiltonian in the controlled-excitation basis:

\begin{align}
    \H{+} =& \frac{1}{2}\sum_{i\sigma}\Re(h^\sigma_{ii})\,\mathbbold{1}
    + \sum_{i\sigma}\Big[\frac{1}{2}\Re(h^\sigma_{ii})
      + \frac{1}{4}\sum_{\substack{j\tau\\ j^\tau\neq i^\sigma}}\Re\big(h^{\sigma\tau}_{ijji}-\delta_{\sigma\tau}h^{\sigma\sigma}_{ijij}\big)\Big]\,
      \C{-}{\varnothing}{\{i^\sigma\}} \nonumber\\
    &+ \frac{1}{4}\sum_{\substack{ij,\,\sigma\tau\\ i^\sigma\neq j^\tau}}
      \Re\big(h^{\sigma\tau}_{ijji}-\delta_{\sigma\tau}h^{\sigma\sigma}_{ijij}\big)\,
      \C{+}{\varnothing}{\{i^\sigma\!,\,j^\tau\}} \nonumber\\
    &+ \frac{1}{2}\sum_{\sigma}\sum_{i\neq j}\Big[\Re(h^\sigma_{ij})
      + \frac{1}{2}\sum_{\substack{k\tau\\ k^\tau\notin\{i^\sigma,j^\sigma\}}}\Re\big(h^{\sigma\tau}_{ikkj}-\delta_{\sigma\tau}h^{\sigma\sigma}_{ikjk}\big)\Big]\,
      \G{+}{\{j^\sigma\}}{\{i^\sigma\}} \nonumber\\
    &+ \frac{1}{4}\sum_{\sigma}\sum_{i\neq j}\sum_{\substack{k\tau\\ k^\tau\notin\{i^\sigma,j^\sigma\}}}
      \Re\big(h^{\sigma\tau}_{ikkj}-\delta_{\sigma\tau}h^{\sigma\sigma}_{ikjk}\big)\,
      \C{-}{\varnothing}{\{k^\tau\}}\,\G{+}{\{j^\sigma\}}{\{i^\sigma\}} \nonumber\\
    &+ \frac{1}{4}\sideset{}{'}\sum_{ijkl,\,\sigma\tau}\Re(h^{\sigma\tau}_{ijkl})\,
      \G{+}{\{k^\tau\!,\,l^\sigma\}}{\{i^\sigma\!,\,j^\tau\}}\,, \\[4pt]
    \H{-} =& \frac{1}{2}\sum_{\sigma}\sum_{i\neq j}\Big[\Im(h^\sigma_{ij})
      + \frac{1}{2}\sum_{\substack{k\tau\\ k^\tau\notin\{i^\sigma,j^\sigma\}}}\Im\big(h^{\sigma\tau}_{ikkj}-\delta_{\sigma\tau}h^{\sigma\sigma}_{ikjk}\big)\Big]\,
      \G{-}{\{j^\sigma\}}{\{i^\sigma\}} \nonumber\\
    &+ \frac{1}{4}\sum_{\sigma}\sum_{i\neq j}\sum_{\substack{k\tau\\ k^\tau\notin\{i^\sigma,j^\sigma\}}}
      \Im\big(h^{\sigma\tau}_{ikkj}-\delta_{\sigma\tau}h^{\sigma\sigma}_{ikjk}\big)\,
      \C{-}{\varnothing}{\{k^\tau\}}\,\G{-}{\{j^\sigma\}}{\{i^\sigma\}} \nonumber\\
    &+ \frac{1}{4}\sideset{}{'}\sum_{ijkl,\,\sigma\tau}\Im(h^{\sigma\tau}_{ijkl})\,
      \G{-}{\{k^\tau\!,\,l^\sigma\}}{\{i^\sigma\!,\,j^\tau\}}\,,
\end{align}
where $\sum'$ restricts to $i^\sigma\neq j^\tau$, $k^\tau\neq l^\sigma$ and
$\{i^\sigma,j^\tau\}\cap\{k^\tau,l^\sigma\}=\varnothing$.

Comparing with Eqs.~\eqref{eq:SymmetrizedHamiltonian} and \eqref{eq:AntisymmetrizedHamiltonian} of Sec.~\ref{sec:hamiltonian}, the coefficients are
\begin{align}
    \alpha_{i^\sigma} &= \frac{1}{2}h^\sigma_{ii}
      + \frac{1}{4}\sum_{\substack{j\tau\\ j^\tau\neq i^\sigma}}\big(h^{\sigma\tau}_{ijji}-\delta_{\sigma\tau}h^{\sigma\sigma}_{ijij}\big)\,,\\
    \alpha_{i^\sigma j^\tau} &= \frac{1}{4}\big(h^{\sigma\tau}_{ijji}-\delta_{\sigma\tau}h^{\sigma\sigma}_{ijij}\big)\,,\\
    \beta_{\{i^\sigma\}\{j^\sigma\}} &= \frac{1}{2}h^\sigma_{ij}
      + \frac{1}{4}\sum_{\substack{k\tau\\ k^\tau\notin\{i^\sigma,j^\sigma\}}}\big(h^{\sigma\tau}_{ikkj}-\delta_{\sigma\tau}h^{\sigma\sigma}_{ikjk}\big)\,,\\
    \beta_{\{i^\sigma,j^\tau\}\{k^\tau,l^\sigma\}} &= \frac{1}{4}h^{\sigma\tau}_{ijkl}\,,\\
    \gamma_{i^\sigma j^\sigma k^\tau} &= \frac{1}{4}\big(h^{\sigma\tau}_{ikkj}-\delta_{\sigma\tau}h^{\sigma\sigma}_{ikjk}\big)\,,
\end{align}
where all $\alpha$-coefficients are real given the symmetries of $h^\sigma_{ij}$ and $h^{\sigma\tau}_{ijkl}$.
All coefficients whose spin labels do not match these patterns covered in the above equation vanish.
\section{Propagation in Minimal Bases}\label{app:minimal_basis_prop}
In this section we explain how to apply the Excitation Propagation formula from Eq.~\eqref{eq:WorldFormula} to a minimal basis representation.
We start with the $G\ZS{}{}$ basis
\begin{align}
    \{\G{\pm}{p}{q} \ZS{r}{} ~|~(p \cup q) \cap r = \varnothing\},
    \label{eq:GZS_Basis_app}
\end{align}
where 
\begin{align}
    \ZS{r}{} = \prod_{r \in \bm r} Z_{r}, 
    \label{eq:ZS_app}
\end{align}
Since the minimal basis entails only excitations $\G{\alpha}{p}{q}$ and no excitation-strings $\GS{\alpha}{p}{q}$, it is most natural to start from the quinary tree representation.
But instead of the backpropagation of some controlled-excitation $\G{\alpha}{p}{q} \C{\beta}{r}{s}$, we are now concerned with terms like $\G{\alpha}{p}{q} \ZS{r}{}$.
This problem can be directly related to our previous results by using the identity $1-2n_i = \C{-}{\{i\}}{}$, such that we simply need to backpropagate $\G{\alpha}{p}{q}\CS{-}{r}{}$.
To apply Eq.~\eqref{eq:WorldFormula}, we must account for the possibility that indices in $r$ can overlap with both $a$ and $b$.
We therefore write 
\begin{align}
    \ZS{r}{s} = (-1)^{|s|} \ZS{r}{} \ZS{s}{} = \prod_{(r,s) \in \bm r,\bm s} \C{-}{r}{s} = \CS{-}{r}{s}.
\end{align}
where in $|r \cup s| = 1$ for every $r$ and $s$ in $\bm r$ and $\bm s$.
We compactly state the propagation formulas for the $\G{\pm}{p}{q} \ZS{r}{}$ basis in Eq.~\eqref{eq:WorldFormulaGZ}, where we omit the signs and have $r\setminus b = \varnothing$, $s\setminus a = \varnothing$ and $\beta=(-1)^{|r|+|s|}$.
The signs are the same as for the quinary tree representation.
We explicitly leave some terms such as $\C{-}{a}{b}$, as they need to be multiplied out and have no convenient compact form afterwards.
This conversion works via 
\begin{align}
    n_i = \frac{1-Z_i}{2}, \quad \textrm{and} \quad
    1-n_i = \frac{1+Z_i}{2},
\end{align}
which for an $n$-mode control $\C{\pm}{r}{s}$ with $n=|r|+|s|$ generally yields $2^{2n-1}$ $\mathcal{Z}$-strings.
This is the same exponential scaling known from Jordan-Wigner mapping of fermionic excitations, and also the required number of truncation-free propagation steps in Majorana Propagation to avoid symmetry violations.
The difference in our protocol is that each new term remains in the minimal basis, whereas intermediate steps in Majorana Propagation can exit the physical subspace.
In addition, Excitation Propagation still only uses one backpropagation step, regardless of the fermionic excitation order.
\begin{align}
\label{eq:WorldFormulaGZ}
    &R_{\G{\sigma}{a}{b}}(\theta)[H] 
    = e^{+i\theta \G{\sigma}{a}{b}} H e^{-i\theta \G{\sigma}{a}{b}} \nonumber\\
    &= \left\{
    \begin{array}{llllllll}
    \G{\alpha}{p}{q} & + & \frac12 \sin(2\theta) & \G{-\sigma \alpha}{p \setminus b}{q \setminus a}
    \C{-}{a}{b}
    & + & \frac12 (\cos(2\theta)-1) & \G{-\sigma \alpha}{p \setminus b}{q \setminus a} \G{-\sigma}{b}{a} 
    & \quad \textrm{if $a \subseteq q$ and $b \subseteq p$}, 
    \nonumber \\
    \ZS{r}{s} & + & \frac12 \sin(2\theta) & \G{-\sigma}{a}{b} 
    \C{-\beta}{r \setminus b}{s \setminus a}  
    & + & \frac12 (\cos(2\theta)-1) & \C{-}{a}{b} 
    \C{-\beta}{r \setminus b}{s \setminus a}
    & \quad \textrm{if $p = \varnothing$ and $q = \varnothing$}, 
    \\
    \G{\alpha}{p}{q} \ZS{r}{s} & + & \sin(\theta) & \G{-\sigma \alpha}{(a \setminus q) \cup (p \setminus b)}{(b \setminus p) \cup (q \setminus a)}
    \C{\beta \ETA{a,p}{b,q}}{a \cap q}{b \cap p}
    & + & (\cos(\theta)-1) & \G{\alpha}{p}{q} \C{\beta}{b \setminus p}{a \setminus q} 
    & \quad \textrm{else.}
    \end{array}
    \right\}
    \tag{\theequation}
\end{align}
For the $G\mathcal{N}$ basis, we use the relations
\begin{align}
    \NS{}{s}=\frac12 \big(\C{+}{\varnothing}{s} + \C{-}{\varnothing}{s}\big), 
    \quad 
    \bar{\mathcal{N}}^s = -\frac12 \big(\C{+}{\varnothing}{s} - \C{-}{\varnothing}{s}\big), \quad \text{and } \quad \frac12 \big(\C{+}{r}{s}+\C{-}{r}{s}\big) = \bar{\mathcal{N}}^r \NS{}{s}
\end{align}
to propagate $\G{\alpha}{p}{q}\C{+}{\varnothing}{s}$ and $\G{\alpha}{p}{q}\C{-}{\varnothing}{s}$ separately and reassemble. This immediately implies that for a non-trivial result, we must have $s\cap a \neq \varnothing$ and $s\cap b = \varnothing$, or $s\cap b \neq \varnothing$ and $s\cap a = \varnothing$. Without loss of generality, we may as usual assume 
that $s$ overlaps only with $a$ while $s\cap b = \varnothing$. When inserting this in Eq.~\eqref{eq:WorldFormula} we obtain the propagation formulas for the $G\NS{}{}$ minimal basis:
\begin{align}
    &R_{\G{\sigma}{a}{b}}(\theta)[H]
    = e^{+i\theta \G{\sigma}{a}{b}}
      H e^{-i\theta \G{\sigma}{a}{b}}
    \nonumber\\
    &=
    \left\{
    \begin{array}{lll}
      \displaystyle
      \G{\alpha}{p}{q}
      &
      \displaystyle
      {}+ \frac12 \sin(2\theta)
        \G{-\sigma \alpha}{p \setminus b}{q \setminus a}
        \C{-}{a}{b}
      \mspace{160mu} + \frac12 (\cos(2\theta)-1)
        \G{\sigma \ETA{a, p}{b, q}}{b}{a}
        \G{-\sigma \alpha}{p \setminus b}{q \setminus a}
      &
      \text{if } a \subseteq q \text{ and } b \subseteq p,
      \\[1ex]
      \displaystyle
      \NS{}{s}
      &
      \displaystyle
      {}+ \frac12 \sin(2\theta)
        \G{-\sigma}{a}{b} \NS{}{s \setminus a}
      \mspace{164mu} + \frac12 (\cos(2\theta)-1)
        \C{-}{a}{b} \NS{}{s \setminus a}
      &
      \text{if } p = \varnothing \text{ and } q = \varnothing,
      \\[1ex]
      \displaystyle
      \G{\alpha}{p}{q} \NS{}{s}
      &
      \displaystyle
      {}+ \sin(\theta)
        \G{-\sigma \alpha}
          {(a \setminus q) \cup (p \setminus b)}
          {(b \setminus p) \cup (q \setminus a)}
        \NSbar{}{a \cap q}
        \NS{}{(b \cap p) \cup (s \setminus a)}
      \quad + (\cos(\theta)-1)
        \G{\alpha}{p}{q}
        \NSbar{}{b \setminus p}
        \NS{}{(a \setminus q) \cup (s \setminus a)}
      &
      \text{otherwise.}
    \end{array}
    \right\},
    \label{eq:WorldFormulaGN}
\end{align}
where the new control $\C{-}{a}{b}$ that arises from the propagation still needs to be rewritten in terms of $\mathcal{N}$ or $\bar{\mathcal{N}}$. When using the $G\NSbar{}{}$ minimal basis we simply interchange the roles $\NS{}{} \leftrightarrow \NSbar{}{}$ in Eq.~\eqref{eq:WorldFormulaGN}.
\section{Additional Truncation Strategies}
\label{app:truncation_strategies}
\paragraph{Circuit-agnostic truncation:}

Given any state $\ket{\psi}$, potentially multi-configurational, prepared by a symmetry-preserving fermionic circuit that satisfies certain symmetries – in our case, the particle-number and spin-Z symmetries.
In what follows, we restrict ourselves to pure particle number conservation for explanatory purposes. We assume a system with $n$ electrons in $N$ fermionic modes resulting in $N-n$ holes. For a fermionic excitation $\G{\alpha}{p}{q}$ to contribute to the expected value $\braket{\psi|\G{\alpha}{p}{q}|\psi}$, the order of the excitation $m=|p|=|q|$ must not exceed the minimum number of electrons or holes in the system, namely $m\leq n$ and $m\leq N-n$.
For a fermionic control operator $\C{\beta}{r}{s}$ with index set sizes $|r|$ and $|s|$, the following must always hold for a possible contribution: $|r|\leq n$ , or $|r|\leq N-n$ and $|s| \leq N-n$, or $|s|\leq n$. As soon as an index set violates this condition, the string containing this operator can also be safely removed. For controlled excitations $\G{\alpha}{p}{q}\C{\beta}{r}{s}$ with excitation order $m=|p|=|q|$ both the control operator and the excitation operator must contribute. Since the index sets are disjoint, the following condition applies to the control operator: $|r|\leq n-m$, or $|r|\leq N-n-m$ and $|s| \leq N-n-m $, or $|s|\leq n-m$. As soon as the listed conditions are not met by an operator, its contribution to the expectation value automatically vanishes.

Although these strategies are always applicable, they make a rather negligible contribution to term reduction in the computationally most challenging vicinity of half-filling. However, for systems with only few electrons or holes, this is already a strong exact truncation. We note that dooming, presented in Sec.~\ref{subsec:ExactTruncation}, is at least as strong as this truncation but requires information about the excitations present in the circuit.

\paragraph{Coefficient truncation schemes:}

\subparagraph{Heisenberg coefficient truncation:}

Each controlled-excitation (string) carries a scalar coefficient that accumulates sine and cosine factors from the rotation angles as the observable is propagated through the excitation generators in the circuit.
When working with fixed angles, the most straightforward truncation strategy is to drop any string whose coefficient falls below a fixed absolute threshold $\epsilon > 0$.
The error incurred by one coefficient truncation is bounded by the absolute value of the dropped coefficient while the final energy error is bounded by the sum of absolute values of all truncated terms.
Coefficient truncation is the most universally applicable strategy since it requires no structural assumptions about the operator strings, generators or the reference state. It can also be used within surrogate models where the symbolic $\sin$-$\cos$-history is used.  For the $\sin(2\theta)$ and $\cos(2\theta)$ branches we multiply the exiting coefficient by a factor of $\frac12$, so depending on how often a coefficient will hit these branches it will become more and more negligible. For arbitrary angles $\bm \theta$ one can always upper bound the coefficients magnitude since the trigonometric string is trivially bounded. In many applications, one may further assume that the angles $\bm \theta$ are small, then a second order Taylor expansion yields $\frac12 \sin(2\theta)\approx \theta + \mathcal{O}(\theta^3)$, $\sin(\theta) = \theta + \mathcal{O}(\theta^3)$, and likewise $\frac12 (\cos(2\theta)-1)=-\theta^2 + \mathcal{O}(\theta^4)$, and $\cos(\theta)-1=-\frac12 \theta^2 + \mathcal{O}(\theta^4)$. In this case, one can track the accumulated power of the angles or again track the power of $\frac12$ in the history, which now only originates from the $\cos(\theta)-1$ term.

\subparagraph{Schrödinger coefficient truncation:}

Schrödinger coefficient truncation can be regarded as an approximate extension of the exact circuit-aware truncation we call CI-dooming.
Besides considering the configurations in the reference state, attention is now also paid to the amplitude of these configurations.
Here a threshold $\epsilon > 0$ can be defined, below which configurations are neglected.
All remaining configurations are used in the same way as in CI-dooming.

\subparagraph{Schrödinger-Heisenberg coefficient truncation:}

When we track the amplitudes of every configuration and an operator is not truncated by CI-dooming, we can use the amplitudes combined with the coefficient of the operator to truncate it.
For this we consider an operator $H=\GS{\alpha}{p}{q}\CS{\beta}{r}{s}$ with coefficient $c$.
Let $V$ be the set of all configurations the remaining circuit spans from the Hartree-Fock state, and let $\ket{\Psi}=\sum_{I\in V} c_I\ket{\psi_I}$ be the state it prepares, with amplitudes $c_I$.
Since the factors of $H$ act on disjoint orbitals, $H$ maps every configuration $\ket{\psi_I}$ either to zero or to exactly one configuration $\ket{\psi_J}$.
Let $W_H\subseteq V$ be the set of all configurations $\ket{\psi_I}$ with $\bra{\psi_J}H\ket{\psi_I}\neq0$ and $\ket{\psi_J}\in V$.
Then we can truncate $H$ if
\begin{equation}
    \left| c \cdot \sum_{I\in W_H} c_J c_I \bra{\psi_J}H\ket{\psi_I} \right| < \epsilon\,,
\end{equation}
where the left-hand side is the absolute contribution of $H$ to the energy and $\epsilon$ is the truncation threshold.
This criterion can truncate $H$ even if $H$ would not be truncated by CI-dooming.
CI-dooming corresponds to truncating $H$ only if $W_H=\varnothing$.
\section{Symmetry Violation at Different Structural Truncation Thresholds}
\label{app:symmetry_violation}

\begin{figure*}[t]
  \centering
  \includegraphics[width=\textwidth]{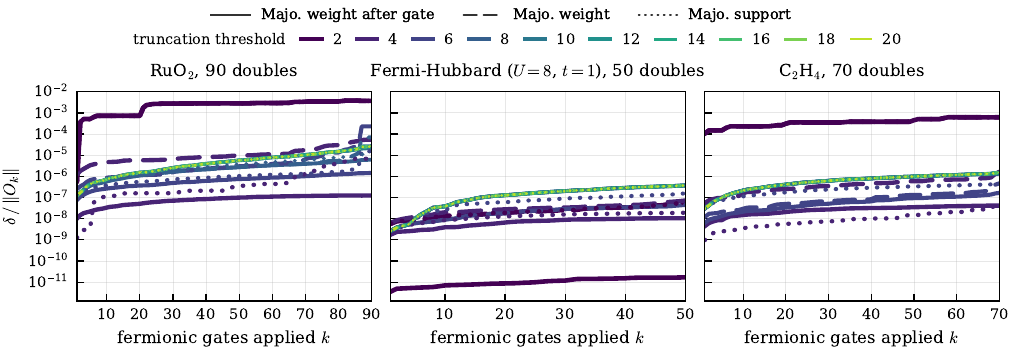}
  \caption{Relative symmetry violation $\delta_k/\|O_k\|$ during Majorana Propagation for \ce{RuO2} with $90$ double excitations, the Fermi-Hubbard lattice with $50$, and \ce{C2H4} with $70$, using the energy-sorted angles and coefficient threshold $\epsilon=10^{-8}$.
  For \ce{RuO2}, Majorana-weight truncation after each fermionic gate is shown for thresholds up to $10$.}
  \label{fig:symdist_systems}
\end{figure*}

Figure~\ref{fig:symdist_systems} presents the symmetry-violation results for all three systems and to weight and support truncation thresholds from $2$ to $20$.
We note that Majorana-weight truncation after each fermionic gate for \ce{RuO2} is limited to thresholds up to $10$ due to memory limitations.
We show the same $\delta_k/\|O_k\|$ values as in the results section, with the identity contribution removed from $O_k$.
At fixed coefficient threshold $\epsilon=10^{-8}$, increasing the weight and support thresholds makes all three truncation strategies converge for each system.
The final relative violations are approximately $3\times10^{-5}$ for \ce{RuO2}, $4\times10^{-7}$ for the Fermi-Hubbard lattice, and $1.5\times10^{-6}$ for \ce{C2H4}.
This convergence supports the interpretation that coefficient truncation dominates the remaining symmetry violation.

At smaller thresholds, the violation depends on both the truncation strategy and the system.
Increasing the threshold does not necessarily decrease the violation, since removing more terms can also remove symmetry-violating contributions.
A smaller projection distance therefore does not by itself imply a smaller energy error.

\section{Energy Error using Different Operator Bases for Propagation} \label{app:energy_error_all_bases}

In this section we show energy errors for different structural truncation thresholds and different bases for the three systems used in Sec.~\ref{sec:results_energy_error}. Like in Section~\ref{sec:results_energy_error}, we plot the absolute energy error over the peak number of terms during propagation. In addition to the results using the ternary tree representation and Majorana Propagation we also show results using the $G\mathcal{N}$- and the $G\mathcal{Z}$-basis.

\begin{figure*}[ht]
    \centering
    \includegraphics[width=0.99\textwidth]{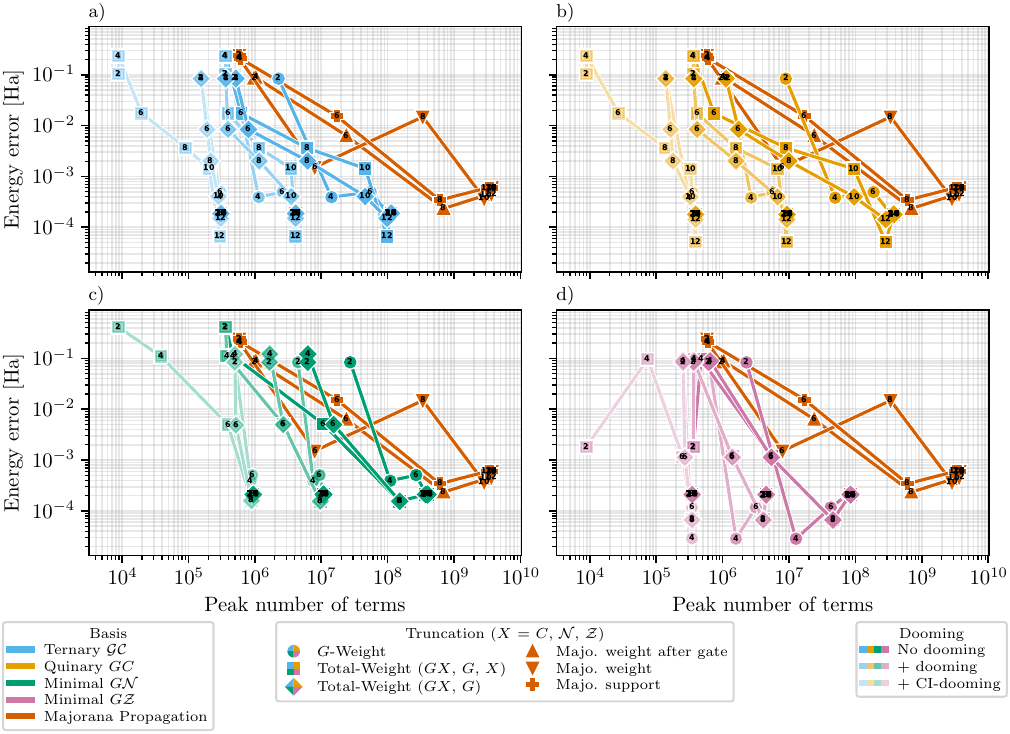}
    \caption{Absolute energy error versus peak number of terms during Excitation Propagation using different operator bases and Majorana Propagation for \ce{RuO2} with 90 fermionic double excitations with fixed angles.
    Numbers inside the data points indicate the truncation thresholds of the used structural truncation.
    Each line connects results obtained with different truncation thresholds for the same truncation strategy.}
    \label{fig:app_ruo2}
\end{figure*}

\begin{figure*}[ht]
    \centering
    \includegraphics[width=0.99\textwidth]{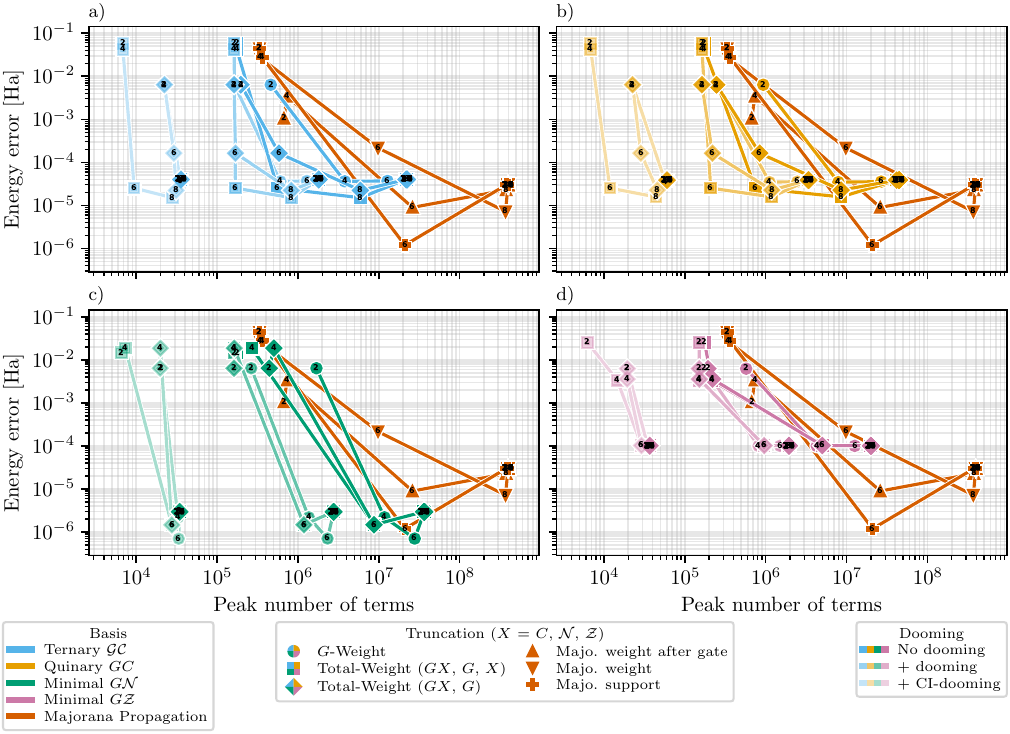}
    \caption{Absolute energy error versus peak number of terms during Excitation Propagation using different operator bases and Majorana Propagation for \ce{C2H4} with 70 fermionic double excitations with fixed angles.
    Numbers inside the data points indicate the truncation thresholds of the used structural truncation.
    Each line connects results obtained with different truncation thresholds for the same truncation strategy.}
    \label{fig:app_c2h4}
\end{figure*}

\begin{figure*}[ht]
    \centering
    \includegraphics[width=0.99\textwidth]{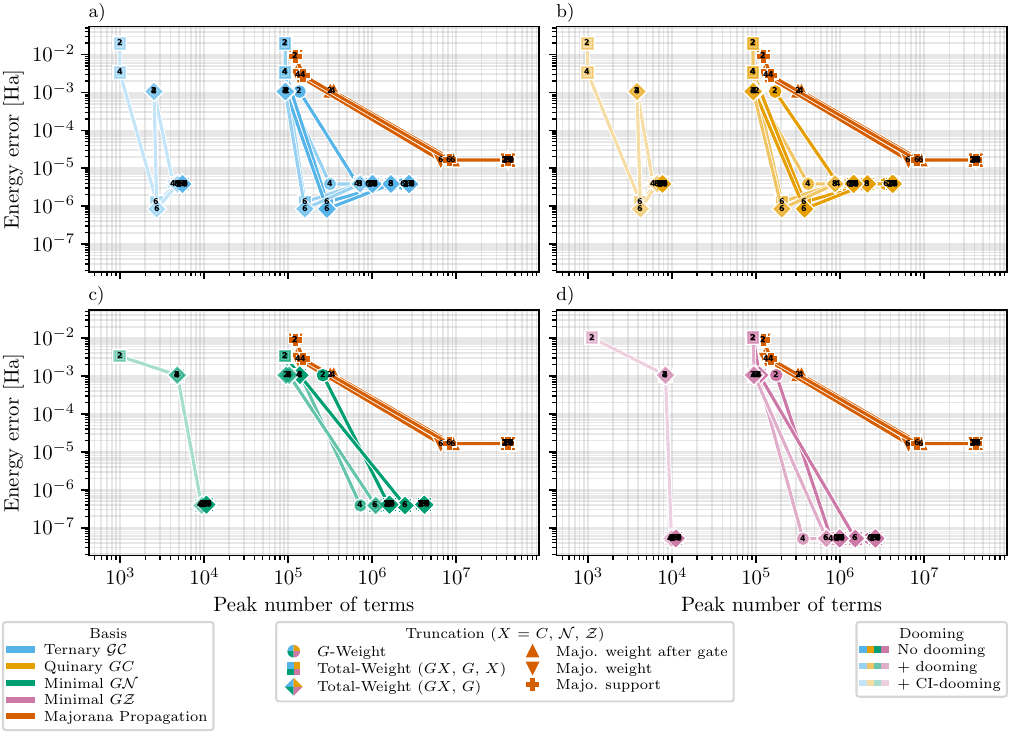}
    \caption{Absolute energy error versus peak number of terms during Excitation Propagation using different operator bases and Majorana Propagation for the Fermi-Hubbard system with 50 fermionic double excitations with fixed angles.
    Numbers inside the data points indicate the truncation thresholds of the used structural truncation.
    Each line connects results obtained with different truncation thresholds for the same truncation strategy.}
    \label{fig:app_fh}
\end{figure*}

We show one figure per system. Figure~\ref{fig:app_ruo2} shows the results for the \ce{RuO2} system, Figure~\ref{fig:app_c2h4} for the \ce{C2H4} molecule, and Figure~\ref{fig:app_fh} for the Fermi-Hubbard lattice.
We use the same systems and circuit as described in Sec.~\ref{sec:results_energy_error}.
Excitation Propagation always uses $G$-weighted coefficient truncation.
Majorana Propagation uses Majorana-weight truncation after each Majorana rotation or after each complete fermionic gate.
Majorana support denotes the number of distinct spin orbitals appearing in a monomial and its truncation is applied after each Majorana rotation.
The error is measured relative to the exact expectation value of the respective circuit.
All calculations use a coefficient threshold $\epsilon=10^{-8}$.
$G$-weight truncation can be applied in each operator basis.
Total weight truncation is applied either to all non-identity terms ($GX$-, $G$-, $X$-terms) or only to terms containing a $G$ operator ($GX$-, $G$-terms) keeping pure controls, $\mathcal{N}$-, or $\mathcal{Z}$-strings regardless of their weight.
Here $X$ represents a different operator class depending on the used operator basis: for the ternary and quinary tree representation we mean the $\mathcal{C}$-strings and $C$-operator, respectively. For the $G\mathcal{N}$- and $G\mathcal{Z}$-basis $X$ represents $\mathcal{N}$- and $\mathcal{Z}$-strings, respectively.

\section{Heisenberg Evolution via Excitations} \label{app:excitationsolve}

To propagate a fermionic observable $H$ through a fermionic excitation generated by $\G{\sigma}{a}{b}$ we need to compute
\begin{equation}
    R_{\G{\sigma}{a}{b}}(\theta)[H] = e^{+i\theta \G{\sigma}{a}{b}} H e^{{\pm} i\theta \G{\sigma}{a}{b}}\,.
\end{equation}
In the following we omit the sign, lower and upper indices of the excitation and use a Hermitian generator $G$ with $G^3 = G$ and let $H$ be an arbitrary operator.
We compute
\begin{equation}
    R_{G}(\theta)[H] = e^{+i\theta G} H e^{{\pm} i\theta G}\,.
\end{equation}
and use
\begin{equation}
    \left[X, Y\right]_{\pm} := XY \,{\pm}\, YX\,,
\end{equation}
so that $[X,Y]_- = [X,Y]$ is the commutator and $[X,Y]_+ = \lbrace X, Y\rbrace$ the anticommutator.
The lower sign recovers $U^\dagger(\theta) H\, U(\theta)$ with $U(\theta) = e^{-i\theta G}$ used in Ref.~\cite{Jaeger2025Fast}.
Because $G^3 = G$, the exponential series simplifies to the Euler formula
\begin{equation}\label{eq:euler_pm}
    e^{{\pm} i\theta G} = I + \left(\cos(\theta) - 1\right)G^2 \,{\pm}\, i\sin(\theta) G ,
\end{equation}
where we used that $\cos$ is even and $\sin$ is odd.
Inserting Eq.~\eqref{eq:euler_pm} for both exponentials yields
\begin{align}
    e^{+i\theta G} H e^{{\pm} i\theta G}
    &= \left(I + \left(\cos(\theta) - 1\right)G^2 + i\sin(\theta) G \right) H \nonumber\\
    &\mathrel{\phantom{=}} \times \left(I + \left(\cos(\theta) - 1\right)G^2 \,{\pm}\, i\sin(\theta) G \right) \\
    &= \phantom{+} \left(H G^2 + G^2 H\right)\left(\cos(\theta) - 1\right)
        + G^2 H G^2 \left(\cos(\theta) - 1\right)^2 \nonumber\\
        &\mathrel{\phantom{=}} + i\left( GHG^2 \,{\pm}\, G^2 H G \right)\left(\cos(\theta) - 1\right)\sin(\theta) \nonumber\\
        &\mathrel{\phantom{=}} + i\left( GH \,{\pm}\, HG \right) \sin(\theta)
        \,{\mp}\, GHG \sin^2(\theta) \nonumber\\
        &\mathrel{\phantom{=}} + H \\
    &= \phantom{+} \left\lbrace H, G^2\right\rbrace \left(\cos(\theta) - 1\right)
        + G^2 H G^2 \left(\cos(\theta) - 1\right)^2 \nonumber\\
        &\mathrel{\phantom{=}} + i\left[ GHG, G \right]_{\pm} \left(\cos(\theta) - 1\right)\sin(\theta) \nonumber\\
        &\mathrel{\phantom{=}} + i\left[ G, H \right]_{\pm} \sin(\theta)
        \,{\mp}\, GHG \sin^2(\theta) \nonumber\\
        &\mathrel{\phantom{=}} + H ,
\end{align}
where in the last step we used $GHG^2 \,{\pm}\, G^2HG = \left[GHG, G\right]_{\pm}$.
The \textit{double-angle formula} $\sin(\theta)\cos(\theta) = \sin(2\theta)/2$, the \textit{power-reduction formulas} $\sin^2(\theta) = \left(1 - \cos(2\theta)\right)/2$ and $\cos^2(\theta) = \left(1 + \cos(2\theta)\right)/2$ give
\begin{align}
    \left(\cos(\theta) - 1\right)^2 &= \tfrac{1}{2}\left(\cos(2\theta) - 1\right) - 2\left(\cos(\theta) - 1\right), \\
    \left(\cos(\theta) - 1\right)\sin(\theta) &= \tfrac{1}{2}\sin(2\theta) - \sin(\theta), \\
    \sin^2(\theta) &= -\tfrac{1}{2}\left(\cos(2\theta) - 1\right).
\end{align}
Inserting these identities and collecting terms, we obtain
\begin{align}
    e^{+i\theta G} H e^{{\pm} i\theta G}
    &= \phantom{+} \left(\left\lbrace H, G^2\right\rbrace -2 G^2 H G^2\right) (\cos(\theta) - 1) \nonumber \\
    &\mathrel{\phantom{=}}+ \tfrac{1}{2}\left(G^2 H G^2 \,{\pm}\, G H G \right) (\cos(2\theta) - 1) \nonumber\\
    &\mathrel{\phantom{=}} + i\left(\left[ G, H \right]_{\pm} - \left[ GHG, G \right]_{\pm} \right) \sin(\theta) \nonumber\\
    &\mathrel{\phantom{=}} + \tfrac{1}{2}i\left[ GHG, G \right]_{\pm} \sin(2\theta) \nonumber \\
    &\mathrel{\phantom{=}} + H \,. \label{eq:WorldFormula0}
\end{align}

The above equation is the basis for the Excitation Propagation algorithm.
Now we have to find closed form analytic expressions for each operator in front of the trigonometric functions.
We note that each such operator is expressed as a sum in Eq.~\ref{eq:WorldFormula0} which makes it not immediately obvious that we can write each as a simple product of operators and that at most two trigonometric terms do not vanish.
The latter property has already been discussed in the literature~\cite{Evangelista2025ExactClosedForm, Rossi2026ResourceEfficient}.

\subsection{Imaginary-time evolution}
We consider the upper sign in Eq.~\eqref{eq:WorldFormula0}, $e^{+i\theta G} H e^{+i\theta G}$, and substitute $\theta \to i\theta$, such that
\begin{equation}
    e^{+i\theta G} H e^{+i\theta G} \;\xrightarrow{\theta \to i\theta}\; e^{-\theta G} H e^{-\theta G}\,.
\end{equation}
The right-hand side of this equation represent imaginary-time evolution.
With
\begin{equation}
    \cos(i\theta) = \cosh(\theta), \qquad \sin(i\theta) = i\sinh(\theta)\,,
\end{equation}
and analogously for $2\theta$, the factors $i\sin(\theta) \to -\sinh(\theta)$ and $\tfrac{1}{2}i\sin(2\theta) \to -\tfrac{1}{2}\sinh(2\theta)$ become real. We obtain
\begin{align}
    e^{-\theta G} H e^{-\theta G}
    &= \phantom{+} \left(\left\lbrace H, G^2\right\rbrace -2 G^2 H G^2\right) (\cosh(\theta) - 1) \nonumber \\
    &\mathrel{\phantom{=}}+ \tfrac{1}{2}\left(G^2 H G^2 + G H G \right) (\cosh(2\theta) - 1) \nonumber\\
    &\mathrel{\phantom{=}} - \left(\left\lbrace G, H \right\rbrace - \left\lbrace GHG, G \right\rbrace \right) \sinh(\theta) \nonumber\\
    &\mathrel{\phantom{=}} - \tfrac{1}{2}\left\lbrace GHG, G \right\rbrace \sinh(2\theta) \nonumber \\
    &\mathrel{\phantom{=}} + H \,. \label{eq:WorldFormula_ImagTime}
\end{align}
We note that the operators in front of the hyperbolic functions remain unchanged compared to Eq.~\eqref{eq:WorldFormula0}.
Equivalently, Eq.~\eqref{eq:WorldFormula_ImagTime} follows directly from the hyperbolic Euler formula
\begin{equation}
    e^{-\theta G} = I + \left(\cosh(\theta) - 1\right)G^2 - \sinh(\theta) G\,,
\end{equation}
with $G^3 = G$.
\section{Pairing Probabilities of Control-Strings} \label{app:Pairing}

In this Appendix, we derive the average pairing probabilities of control-strings $\CS{\beta}{r}{s}$ given some reference state $\ket{\psi}$ that is described by a single Slater determinant. The reference state is a fixed Slater determinant of $N$ spin-orbitals with $M$ electrons, i.e., $M$ of its spin-orbitals are occupied and $N-M$ are unoccupied.

Formally speaking, by average pairing probabilities we refer to the following quantity: Given only the control-string's length $L$ and weight $W$, and the reference state's number of spin-orbitals $N$ and electrons $M$, what is the probability that the control-string pairs with the reference state, that is
\begin{align}
    \braket{\psi|\CS{\beta}{r}{s}|\psi} \neq 0.
\end{align}
We assume that the control-string is uniformly drawn from the set of all distinct realizations of control-strings with length $L$ and weight $W$, that is those that cannot be transformed into each other by swapping the upper and lower index set of a control $(r_l, s_l) \leftrightarrow (s_l, r_l)$, or by swapping the order of any two controls in the string, $(r_l, s_l), (r_m, s_m) \leftrightarrow (r_m, s_m), (r_l, s_l)$. The swap $(r_l, s_l) \leftrightarrow (s_l, r_l)$ is understood up to a global sign, and symmetrized and antisymmetrized controls $\C{\pm}{r}{s}$ are counted as distinct operators (see Appendix~\ref{app:PairSizeDistribution}). We generally assume that the control-string's indices are contained within the $N$ spin-orbitals, such that for the weight we have $W\leq N$.

Throughout this Appendix, we denote the pairing probability by
\begin{align*}
    \mathbb{P}_{\mathrm{pair}}(N, M; \,\cdot\,) \coloneqq \mathbb{P}\big[\braket{\psi|\CS{\beta}{r}{s}|\psi} \neq 0 \,\big|\, \cdot\,\big],
\end{align*}
where the argument after the semicolon specifies what we condition on, i.e., the index set sizes of the controls or, in Appendix~\ref{app:PairingProbabilities}, only the weight $W$ and length $L$ of the control-string.
Since the index sets $r_l$ and $s_l$ of the control-string are random and averaged over, $\mathbb{P}_{\mathrm{pair}}$ depends on them only through the sizes we condition on, and it does not depend on the symmetries $\beta_l$ at all, since these do not affect whether a control pairs.

Our derivation is split into three parts. In Appendix~\ref{app:PairingProbabilitiesPairSizes}, we first derive the pairing probability of a control-string with fixed index set sizes $|r_l|, |s_l|$. For illustrative purposes, we first consider only one control $\C{\pm}{r}{s}$, and from there generalize to arbitrary control-strings $\CS{\beta}{r}{s}$. Then in Appendix~\ref{app:PairSizeDistribution}, we derive the probability distribution of the control sizes. Namely, given some $L$ and $W$, what is the probability that a random realization exhibits index set sizes $|r_1|,|s_1|,\dots, |r_L|,|s_L|$. Finally, in Appendix~\ref{app:PairingProbabilities}, we combine both results by averaging the pairing probability of control-strings with fixed index set sizes over all distinct realizations of a given weight and length.

\subsection{Pairing Probabilities for Fixed Control Sizes} \label{app:PairingProbabilitiesPairSizes}
\paragraph{A Single Control:} We start by illustrating the derivation of the pairing probabilities at hand of a single control operator $\C{\pm}{r}{s}$ and a reference state with $N$ spin-orbitals and $M$ electrons. The operator has two disjoint index sets $r, s$, and the condition for pairing, i.e.~$\braket{\psi|\C{\pm}{r}{s}|\psi}\neq 0$, is that either $r \subseteq \mathcal{O}$ is a subset of the $M=|\mathcal{O}|$ occupied spin-orbitals and $s \subseteq \mathcal{V}$ is a subset of the $N-M=|\mathcal{V}|$ virtual spin-orbitals, or that $s \subseteq \mathcal{O}$ is a subset of the $M$ occupied spin-orbitals and $r \subseteq \mathcal{V}$ is a subset of the $N-M$ virtual spin-orbitals.
\begin{lemma}[Pairing Probability of Random Controls with Fixed Sizes] \label{lemma:control_pairing_prop}
Let $\C{\pm}{r}{s}$ be a random control with fixed index set sizes $|r|$ and $|s|$, and $\ket{\psi}$ a fixed Slater determinant of $N$ spin-orbitals with $M$ electrons. Then the pairing probability is given by:
\begin{align}
    \mathbb{P}_{\mathrm{pair}}(N, M; |r|, |s|)
    &= \frac{(M)_{|r|} (N-M)_{|s|} + (M)_{|s|} (N-M)_{|r|}}{(N)_{|r|+|s|}},
\end{align}
where $(x)_n \coloneqq x(x-1)\cdots(x-n+1)$ denotes the falling factorial.
\end{lemma}
\begin{proof}
For the proof, we must count the number of distinct controls with sizes $|r|$ and $|s|$ that pair, and the total number of distinct controls with the same sizes. The fraction yields the pairing probability. The symmetry of the control does not play a role here, and we can reformulate the problem in terms of counting (pairing) subsets of sizes $|r|$ and $|s|$.

The number of ways to choose an unordered subset $r\subseteq \mathcal{O}$ of size $|r|$ is given by $\binom{M}{|r|}$. Likewise, for the unoccupied spin-orbitals we get $\binom{N-M}{|s|}$ choices to pick a subset of size $|s|$. The total number of choices is hence $\binom{M}{|r|}\binom{N-M}{|s|}$, and the opposite choice of pairing yields $\binom{M}{|s|}\binom{N-M}{|r|}$. Meanwhile, the total number of ways to pick two disjoint unordered subsets of sizes $|r|$ and $|s|$ from the $N$ spin-orbitals is given by $\binom{N}{|r|+|s|}\binom{|r|+|s|}{|r|}$, where the first term counts the unordered subsets of size $|r|+|s|$, whereas the second term accounts for all possible bipartitions of those subsets. The pairing probability then corresponds to the fraction of pairing choices, and we just simplify it in terms of the falling factorial.
\begin{align*}
    \mathbb{P}_{\mathrm{pair}}(N, M; |r|, |s|)
    &=
    \frac{\binom{M}{|r|}\binom{N-M}{|s|} + \binom{M}{|s|}\binom{N-M}{|r|}}{\binom{N}{|r|+|s|}\binom{|r|+|s|}{|r|}}
    \\
    &=
    \frac{\frac{M!}{|r|!(M-|r|)!}\frac{(N-M)!}{|s|!(N-M-|s|)!}
    + \frac{M!}{|s|!(M-|s|)!}\frac{(N-M)!}{|r|!(N-M-|r|)!}}{\frac{N!}{(|r|+|s|)!(N- (|r|+|s|))!}\frac{(|r|+|s|)!}{|r|!|s|!}}
    \\
    &=
    \frac{\frac{M!}{(M-|r|)!}\frac{(N-M)!}{(N-M-|s|)!}
    + \frac{M!}{(M-|s|)!}\frac{(N-M)!}{(N-M-|r|)!}}{\frac{N!}{(N- (|r|+|s|))!}}
    \\
    &=
    \frac{(M)_{|r|} (N-M)_{|s|} + (M)_{|s|} (N-M)_{|r|}}{(N)_{|r|+|s|}}
\end{align*}
\end{proof}

\paragraph{A Control-String:}
For a control-string to pair, i.e.~$\braket{\psi|\CS{\beta}{r}{s}|\psi}\neq 0$, every control in it must pair, i.e.~$\braket{\psi|\C{\beta_l}{r_l}{s_l}|\psi}\neq 0$ for all $l$, because the controls act on disjoint sets of spin-orbitals and $\ket{\psi}$ is an occupation-number basis state, such that $\braket{\psi|\CS{\beta}{r}{s}|\psi} = \prod_{l=1}^L \braket{\psi|\C{\beta_l}{r_l}{s_l}|\psi}$. Since the index sets of all controls in the string are disjoint, the pairing of one control, e.g.~$\C{\pm}{r_1}{s_1}$ with either $r_1 \subseteq \mathcal{O}, s_1 \subseteq \mathcal{V}$ or $r_1 \subseteq \mathcal{V}, s_1 \subseteq \mathcal{O}$, restricts the number of spin-orbitals with which the subsequent controls may pair. If we start pairing with $l=1$ and then consider $l=2$, then, depending on the pairing of $l=1$, we have $r_2 \subseteq \mathcal{O} \setminus r_1, s_2 \subseteq \mathcal{V} \setminus s_1$, or $r_2 \subseteq \mathcal{O} \setminus s_1, s_2 \subseteq \mathcal{V} \setminus r_1$, or $r_2 \subseteq \mathcal{V} \setminus r_1, s_2 \subseteq \mathcal{O} \setminus s_1$, or finally $r_2 \subseteq \mathcal{V} \setminus s_1, s_2 \subseteq \mathcal{O} \setminus r_1$. In general, we need to take into account $2^L$ of those possible pairings, which is what we formalize in the following theorem and its proof.
\begin{theorem}[Pairing Probability of Random Control-Strings with Fixed Index Set Sizes] \label{theorem:control_string_pairing_prop_rs}
Let $\CS{\beta}{r}{s}$ be a random control-string with fixed index set sizes $|r_l|,|s_l|, l=1,\dots,L$, and weight $W=\sum_{l=1}^L (|r_l|+|s_l|)$, and $\ket{\psi}$ a fixed Slater determinant of $N$ spin-orbitals with $M$ electrons. Then the pairing probability is given by
\begin{align}
    \mathbb{P}_\mathrm{pair}(N, M; \{|r_l|\}, \{|s_l|\}) &=
    \sum_{R=0}^W d_R \frac{(M)_R (N-M)_{W-R}} %
    {(N)_W},
\end{align}
where the degeneracy $d_R$ is defined as
\begin{align}
    d_R \coloneqq |\{\epsilon \in \{0,1\}^L~|~\sum_{l=1}^{L} [(1-\epsilon_l) |r_l| + \epsilon_l |s_l|] = R\}|,
\end{align}
i.e., the number of ways to pair the controls with the reference state such that exactly $R$ of the $W$ spin-orbitals lie in $\mathcal{O}$.
\end{theorem}
\begin{proof}
As outlined above, to count all the unordered subsets of sizes $|r_l|, |s_l|$, we must sum over the $2^L$ possible combinations which arise from picking $r_l, s_l$ from either the remaining spin-orbitals in $\mathcal{O}$ or $\mathcal{V}$. For that, we introduce the binary vector $\epsilon \in \{0, 1\}^L$, where $\epsilon_l = 0$ specifies that $r_l \subseteq \mathcal{O}$, and $s_l \subseteq \mathcal{V}$, whereas $\epsilon_l = 1$ means that $r_l \subseteq \mathcal{V}$, and $s_l \subseteq \mathcal{O}$.
For a fixed $\epsilon$ and $l$, we pick $(1-\epsilon_l) |r_l| + \epsilon_l |s_l|$ spin-orbitals from $\mathcal{O}$ and $(1-\epsilon_l) |s_l| + \epsilon_l |r_l|$ spin-orbitals from $\mathcal{V}$.
Bearing in mind that the index sets are disjoint, and assuming that we start counting the number of ways to choose the control's unordered subsets from $l=1$ to $l=L$, we draw these spin-orbitals exclusively from the remaining $M-\sum_{k=1}^{l-1} [(1-\epsilon_k) |r_k| + \epsilon_k |s_k|]$ occupied, and $N-M-\sum_{k=1}^{l-1} [(1-\epsilon_k) |s_k| + \epsilon_k |r_k|]$ virtual spin-orbitals.
Hence, taking the sum over all $2^L$ possible $\epsilon$, and the product over all $l$, we can count all pairing control-strings.
To count all possible control-strings, including non-pairing ones, we consider the $\binom{N}{W}$ choices to draw the $W$ spin-orbitals, and then the number of choices to partition them into subsets of sizes $|r_l|, |s_l|$, where we first choose the $|r_l|$ from the $W-\sum_{k=1}^{l-1}|r_k|$ spin-orbitals, and then the $|s_l|$ from the remaining $W-\sum_{k=1}^{L}|r_k|-\sum_{k=1}^{l-1}|s_k|$ spin-orbitals. The pairing probability of a random control-string is then given by the fraction of pairing control-strings over all control-strings. With the presented counting techniques, we obtain
\begin{align*}
    &\mathbb{P}_\mathrm{pair}(N, M; \{|r_l|\}, \{|s_l|\}) \\
    &=
    \frac{\sum_{\epsilon \in \{0, 1\}^L} \prod_{l=1}^L \binom{M-\sum_{k=1}^{l-1} [(1-\epsilon_k) |r_k| + \epsilon_k |s_k|]}{(1-\epsilon_l) |r_l| + \epsilon_l |s_l|} \binom{N-M-\sum_{k=1}^{l-1} [(1-\epsilon_k) |s_k| + \epsilon_k |r_k|]}{(1-\epsilon_l) |s_l| + \epsilon_l |r_l|}}{\binom{N}{W} \prod_{l=1}^L \binom{W -\sum_{k=1}^{l-1} |r_k|}{|r_l|} \binom{W - \sum_{k=1}^{L} |r_k| -\sum_{k=1}^{l-1} |s_k|}{|s_l|}}
    \\
    &=
    \frac{\sum_{\epsilon \in \{0, 1\}^L} \frac{M!}{(M-\sum_{l=1}^{L} [(1-\epsilon_l) |r_l| + \epsilon_l |s_l|])!} \frac{(N-M)!}{(N-M-\sum_{l=1}^{L} [(1-\epsilon_l) |s_l| + \epsilon_l |r_l|])!} \prod_{l=1}^L \frac{1}{((1-\epsilon_l) |r_l| + \epsilon_l |s_l|)!((1-\epsilon_l) |s_l| + \epsilon_l |r_l|)!}} %
    {\frac{N!}{(N-W)!W!} \frac{W!}{\prod_{l=1}^L |r_l|!|s_l|!}}
    \\
    &=
    \frac{\sum_{\epsilon \in \{0, 1\}^L} \frac{M!}{(M-\sum_{l=1}^{L} [(1-\epsilon_l) |r_l| + \epsilon_l |s_l|])!} \frac{(N-M)!}{(N-M-\sum_{l=1}^{L} [(1-\epsilon_l) |s_l| + \epsilon_l |r_l|])!}} %
    {\frac{N!}{(N-W)!}}.
\end{align*}
To get rid of the binary vectors $\epsilon$, we instead reframe the result in terms of the degeneracy $d_R$ which denotes the number of binary vectors $\epsilon$ such that $\sum_{l=1}^{L} [(1-\epsilon_l) |r_l| + \epsilon_l|s_l|] = R$. Note that for every such choice of $R$, we have $\sum_{l=1}^{L} [(1-\epsilon_l) |s_l| + \epsilon_l |r_l|] = S = W - R$:
\begin{align*}
    \mathbb{P}_\mathrm{pair}(N, M; \{|r_l|\}, \{|s_l|\})
    &=
    \frac{\sum_{R=0}^W d_R \frac{M!}{(M-R)!} \frac{(N-M)!}{(N-M-S)!}} %
    {\frac{N!}{(N-W)!}}
    \\
    &=
    \sum_{R=0}^W d_R \frac{(M)_R (N-M)_S} %
    {(N)_W}
    \\
    &=
    \sum_{R=0}^W d_R \frac{(M)_R (N-M)_{W-R}} %
    {(N)_W}.
\end{align*}
Note that the proof again counts ordered tuples $(r_1, s_1, \dots, r_L, s_L)$ rather than distinct control-strings. Nevertheless, both counts yield the same probability, since every distinct control-string with the given index set sizes is represented by the same number of tuples.
\end{proof}

Next we reformulate the above theorem in terms of a different description of the index set sizes in the control-string. Instead of specifying each index set size $|r_l|, |s_l|$ individually, we label each control by its control size $(u,v)$, i.e., by its sorted index set sizes $u=\min(|r_l|,|s_l|) \leq v=\max(|r_l|,|s_l|)$, and introduce their multiplicities $\pi(u,v)$ that specify the number of controls in the string with control size $(u,v)$. This is no loss of generality, since the pairing probability of Theorem~\ref{theorem:control_string_pairing_prop_rs} is invariant under swapping $|r_l|\leftrightarrow |s_l|$ (which merely flips $\epsilon_l$). To facilitate future discussions, we introduce the domain $P$ of valid control sizes, the set of multiplicity assignments $\Pi$ on the domain $P$, and finally the constrained set of multiplicity assignments $\Pi(W, L)$ that yield control-strings with weight $W$ and length $L$:
\begin{align*}
    P &= \{(u,v)~|~u \in \mathbb{N}_0, v \in \mathbb{N}, u\leq v\},
    \\
    \Pi &= \{\pi : P \to \mathbb{N}_0\},
    \\
    \Pi(W, L) &= \{\pi : P \to \mathbb{N}_0 | \sum_{(u,v)\in P} \pi(u,v) = L, \sum_{(u,v) \in P} (u+v)\pi(u,v) = W\}.
\end{align*}
In the previous theorem, we used binary vectors $\epsilon$ to describe which index set pairs with which set of spin-orbitals. Here, we introduce a function $\kappa: P \to \mathbb{N}_0$ (depending on $\pi$ such that $\kappa \leq \pi$) that for each control size $(u,v)$ specifies how many of the controls with this control size take their $v$ spin-orbitals from the occupied and their $u$ spin-orbitals from the virtual spin-orbitals.
We call these $\kappa(u,v)$ controls cross-paired, and the remaining $\pi(u,v)-\kappa(u,v)$ controls, which take $u$ spin-orbitals from the $M$ occupied and $v$ spin-orbitals from the $N-M$ virtual spin-orbitals, parallel-paired.
The set of those functions $K(\pi)$, including the constraint to a total choice of $R$ spin-orbitals, are defined below:
\begin{align}
    K(\pi) &= \{\kappa : P \to \mathbb{N}_0 | \kappa(u,v) \leq \pi(u,v)\},
    \\
    K(R, \pi) &= \{\kappa : P \to \mathbb{N}_0 | \kappa(u,v) \leq \pi(u,v), \sum_{(u,v)\in P} \left[(\pi(u,v) - \kappa(u,v)) u + \kappa(u,v) v\right] = R\}.
\end{align}
This permits us to restate the previous theorem as follows:

\begin{theorem}[Pairing Probability of Random Control-Strings with Fixed Control-Size Multiplicities] \label{theorem:control_string_pairing_prop_mult}
Let $\CS{\beta}{r}{s}$ be a random control-string with weight $W$ and length $L$ whose numbers of controls with control sizes $(u,v)\in P$ are described by the multiplicity function $\pi \in \Pi(W,L)$, and $\ket{\psi}$ a fixed Slater determinant of $N$ spin-orbitals with $M$ electrons. Then the pairing probability is given by
\begin{align}
    \mathbb{P}_\mathrm{pair}(N, M; \pi) &=
    \sum_{R=0}^W d_R(\pi) \frac{(M)_R (N-M)_{W-R}} %
    {(N)_W},
\end{align}
where the degeneracy $d_R(\pi)$ is defined as
\begin{align}
    d_R(\pi) =  \sum_{\kappa \in K(R, \pi)} \prod_{(u,v)\in P} \binom{\pi(u,v)}{\kappa(u,v)}.
\end{align}
\end{theorem}
\begin{proof}
For the proof, we take Theorem~\ref{theorem:control_string_pairing_prop_rs} and rewrite the degeneracy $d_R$ in terms of the control sizes $(u,v)$, their multiplicities $\pi(u,v)$, and the number $\kappa(u,v)$ of controls with control sizes $(u,v)$ that are cross-paired instead of parallel-paired.
Clearly, for each $(u,v)$ there are $\binom{\pi(u,v)}{\kappa(u,v)}$ choices to select the $\kappa(u,v)$ cross-paired controls out of the $\pi(u,v)$ controls.
Taking the product over all $(u,v)\in P$ and the sum over all possible choices of cross-pairs, we obtain
\begin{align*}
    d_R(\pi) =  \sum_{\kappa \in K(R, \pi)} \prod_{(u,v)\in P} \binom{\pi(u,v)}{\kappa(u,v)}.
\end{align*}
\end{proof}
Now that we have expressed the pairing probability in terms of the system size $N$ and $M$, and the multiplicities $\pi(u,v)$, we need to know what is the probability that a random control-string with weight $W$ and length $L$ exhibits the multiplicities $\pi$, which leads us to the next section.

\subsection{Control-Size Distribution} \label{app:PairSizeDistribution}

For the probability distribution of control-size multiplicities, we must consider that control operators can appear in both their symmetrized form $\C{+}{r}{s}$ and their antisymmetrized form $\C{-}{r}{s}$, which here we count as distinct operators. This cannot simply be treated as a degeneracy of 2 since there exists one type of control operator for which only the antisymmetrized form is allowed. Namely, for the control size $(u,v)=(0,1)$, we can only have antisymmetrized controls $\C{-}{}{\{c\}} = - \C{-}{\{c\}}{} = 2n_c - \mathbbold{1}$, whereas a symmetrized control $\C{+}{}{\{c\}} = \C{+}{\{c\}}{} = \mathbbold{1}$ is just an identity which we do not count in here.
This leads us to the (not yet normalized) probability distribution in the following lemma.
\begin{lemma}[Unnormalized Control-Size Distribution] \label{lemma:multiplicity_profile}
Let $\CS{\beta}{r}{s}$ be a random control-string drawn from the set of all distinct control-strings of weight $W$ and length $L$, then the probability distribution that its control sizes assume the multiplicities $\pi$, with $\pi \in \Pi(W,L)$, is proportional to
\begin{align}
    p_{W,L}(\pi)  \propto
    \prod_{(u,v) \in P}
    \frac{1}{2^{\pi(u,v) (\delta_{u, v} + \delta_{u,0} \delta_{v,1})} (u!v!)^{\pi(u,v)} \pi(u,v)!}
    \label{eq:control_string_size_distribution}
\end{align}
\end{lemma}
\begin{proof}
To motivate the structure of the probability distribution, we count the number of distinct control-strings with given multiplicities $\pi \in \Pi(W,L)$ on $N$ spin-orbitals. First, there are $\binom{N}{W}$ ways to choose the $W$ spin-orbitals the control-string acts on. Next, we fix an arbitrary order of the $L$ controls that is compatible with $\pi$, and distribute the $W$ spin-orbitals onto the $2L$ index sets $r_1, s_1, \dots, r_L, s_L$ with sizes $|r_l| = u_l$ and $|s_l| = v_l$. This can be done in
\begin{align*}
    \frac{W!}{\prod_{l=1}^L u_l!\, v_l!} = \frac{W!}{\prod_{(u,v)\in P} (u!v!)^{\pi(u,v)}}
\end{align*}
ways. However, this overcounts the distinct realizations. Permuting the $\pi(u,v)$ controls with equal control size $(u,v)$ yields the same control-string, which gives a factor $1/\pi(u,v)!$. For $u = v$, also swapping $(r_l, s_l) \leftrightarrow (s_l, r_l)$ leaves the control sizes invariant, which gives an additional factor $1/2^{\pi(u,v)}$. For $u < v$, the swapped control has control size $(v,u)$ and is never generated, since we fixed $u \leq v$. Finally, every control can appear in its symmetric and antisymmetric form, except for $(u,v) = (0,1)$, which yields a factor $2^{L - \pi(0,1)}$. Altogether, the number of distinct control-strings with multiplicities $\pi$ is
\begin{align*}
    \binom{N}{W} W!\, 2^L \prod_{(u,v) \in P} \frac{1}{2^{\pi(u,v) (\delta_{u, v} + \delta_{u,0} \delta_{v,1})} (u!v!)^{\pi(u,v)} \pi(u,v)!}.
\end{align*}
Since the control-string is drawn uniformly, $p_{W,L}(\pi)$ is proportional to this number, and the prefactor $\binom{N}{W} W!\, 2^L$ drops out upon normalization.
This proves the lemma.
\end{proof}

\begin{theorem}[Control-Size Distribution of Random Control-Strings] \label{theorem:multiplicity_distribution}
Let $\CS{\beta}{r}{s}$ be a random control-string drawn from the set of all distinct control-strings of weight $W$ and length $L$, then the probability that its control sizes assume the multiplicities $\pi$ is given by
\begin{align}
    p_{W, L}(\pi)  = \frac{1}{Z(W,L)}
    \prod_{(u,v) \in P}
    \frac{1}{2^{\pi(u,v) (\delta_{u, v} + \delta_{u,0} \delta_{v,1})} (u!v!)^{\pi(u,v)} \pi(u,v)!},
    \label{eq:control_string_size_distribution_normalized}
\end{align}
where the normalization $Z(W,L)$ is given by
\begin{align}
    Z(W,L) = \frac{1}{W!2^{L-W}} \sum_{k=0}^L \left(-\frac{1}{2}\right)^{k} \stirling{W-k}{L-k} \binom{W}{k},
\end{align}
where $\stirling{n}{k}$ is the Stirling number of the second kind.
\end{theorem}
\begin{proof}
We normalize the probability distribution by summing over all possible multiplicities $\pi\in \Pi(W,L)$ that satisfy the weight and length constraints, such that the quantity of interest is:
\begin{align*}
    Z(W,L) \coloneqq \sum_{\pi \in \Pi(W, L)}
    \prod_{(u,v)\in P}
    \frac{1}{2^{\pi(u,v) (\delta_{u, v} + \delta_{u,0} \delta_{v,1})} (u!v!)^{\pi(u,v)} \pi(u,v)!}.
\end{align*}
To explicitly solve $Z(W,L)$, we compute its generating function $G(x, y) \coloneqq \sum_{W, L} Z(W, L) x^W y^L$. This procedure will allow us to remove the constraint $\pi\in \Pi(W,L)$ by absorbing it into the exponents of $x$ and $y$, such that instead we must only consider $\pi \in \Pi$ which is much simpler to compute. The first steps consist of rewriting the weight and length according to $W= \sum_{(u,v) \in P} (u+v)\pi(u,v)$, and $L = \sum_{(u,v)\in P} \pi(u,v)$. After rewriting $W$ and $L$ and slightly simplifying the result, we exploit that $\sum_{W = 0}^\infty \sum_{L = 0}^\infty\sum_{\pi \in \Pi(W, L)} = \sum_{\pi \in \Pi}$, which means that we can sum over all distinct multiplicity functions without worrying about the constraints anymore. These steps are illustrated below:
\begin{align*}
    G(x, y) &=
    \sum_{W = 0}^\infty \sum_{L = 0}^\infty\sum_{\pi \in \Pi(W, L)}
    \prod_{(u,v)\in P}
    \frac{x^W y^L}{2^{\pi(u,v) (\delta_{u, v} + \delta_{u,0} \delta_{v,1})} (u!v!)^{\pi(u,v)} \pi(u,v)!}
    \\
    &=
    \sum_{W = 0}^\infty \sum_{L = 0}^\infty\sum_{\pi \in \Pi(W, L)}
    \prod_{(u,v)\in P}
    \frac{1}{2^{\pi(u,v) (\delta_{u, v} + \delta_{u,0} \delta_{v,1})} (u!v!)^{\pi(u,v)} \pi(u,v)!} x^{\sum_{(u,v) \in P} (u+v)\pi(u,v)} y^{\sum_{(u,v)\in P} \pi(u,v)}
    \\
    &=
    \sum_{W = 0}^\infty \sum_{L = 0}^\infty\sum_{\pi \in \Pi(W, L)}
    \prod_{(u,v)\in P}
    \frac{1}{2^{\pi(u,v) (\delta_{u, v} + \delta_{u,0} \delta_{v,1})} (u!v!)^{\pi(u,v)} \pi(u,v)!} \prod_{(u,v) \in P} x^{ (u+v)\pi(u,v)} y^{\pi(u,v)}
    \\
    &=
    \sum_{W = 0}^\infty \sum_{L = 0}^\infty\sum_{\pi \in \Pi(W, L)}
    \prod_{(u,v)\in P}
    \frac{(x^{u+v}y)^{\pi(u,v)}}{2^{\pi(u,v) (\delta_{u, v} + \delta_{u,0} \delta_{v,1})} (u!v!)^{\pi(u,v)} \pi(u,v)!}
    \\
    &=
    \sum_{\pi \in \Pi}
    \prod_{(u,v)\in P}
    \frac{(x^{u+v}y)^{\pi(u,v)}}{2^{\pi(u,v) (\delta_{u, v} + \delta_{u,0} \delta_{v,1})} (u!v!)^{\pi(u,v)} \pi(u,v)!}
\end{align*}
The next trick permits us to get rid of the sum of the set of multiplicity functions $\sum_{\pi \in \Pi}$ entirely. We use that $\sum_{\pi \in \Pi} \prod_{(u,v)\in P}$ is the same as $\prod_{(u,v)\in P} \sum_{\pi(u,v)=0}^\infty$, which lets us replace the functions $\pi$ by scalars. The remaining steps then simply consist of explicitly solving the generating function using standard series expansions. All manipulations are understood as identities between formal power series in $x$ and $y$.
\begin{align*}
    G(x, y) &=
    \prod_{(u,v)\in P} \sum_{\pi(u,v)=0}^\infty
    \frac{(x^{u+v}y)^{\pi(u,v)}}{2^{\pi(u,v) (\delta_{u, v} + \delta_{u,0} \delta_{v,1})} (u!v!)^{\pi(u,v)} \pi(u,v)!}
    \\
    &=
    \prod_{(u,v)\in P} \sum_{\pi(u,v)=0}^\infty
    \frac{\left(\frac{x^{u+v}y}{2^{\delta_{u, v} + \delta_{u,0} \delta_{v,1}}(u!v!)}\right)^{\pi(u,v)}}{\pi(u,v)!}
    \\
    &= \prod_{(u,v)\in P} \exp\left(\frac{x^{u+v}y}{2^{\delta_{u, v} + \delta_{u,0} \delta_{v,1}}u!v!}\right)
    \\
    &= \exp\left(\sum_{(u,v)\in P} \frac{x^{u+v}}{2^{\delta_{u, v} + \delta_{u,0} \delta_{v,1}}u!v!} y\right)
    \\
    &= \exp\left(\sum_{\substack{u=0, v=1 \\ u\leq v}} \frac{x^{u+v}}{2^{\delta_{u, v} + \delta_{u,0} \delta_{v,1}}u!v!} y\right)
    \\
    &= \exp\left(\left[-\frac{x}{2} + \sum_{\substack{u=0, v=1 \\ u\leq v}} \frac{x^{u+v}}{2^{\delta_{u, v}}u!v!}\right] y\right)
    \\
    &= \exp\left(\left[-\frac{x}{2} + \sum_{v=1}^\infty \frac{x^v}{v!} + \sum_{\substack{u=1, v=1 \\ u \leq v}}^\infty \frac{x^{u+v}}{2^{\delta_{u,v}}u!v!}\right] y\right)
    \\
    &= \exp\left(\left[-\frac{x}{2} + \sum_{v=1}^\infty \frac{x^v}{v!} + \frac{1}{2} \sum_{u,v=1}^\infty \frac{x^{u+v}}{u!v!}\right] y\right)
    \\
    &= \exp\left(\left[-\frac{x}{2} + \sum_{v=1}^\infty \frac{x^v}{v!} + \frac{1}{2} \left[\sum_{u=1}^\infty \frac{x^u}{u!}\right]^2\right] y\right)
    \\
    &= \exp\left(\left[-\frac{x}{2} + e^x - 1 + \frac{(e^x-1)^2}{2}\right] y\right)
    \\
    &= \exp\left(\frac{e^{2x}-x-1}{2} y\right)
\end{align*}
Finally, we extract the solution $Z(W,L)$ by rewriting the generating function in terms of power $x^W y^L$. Note that for the series expansion in $x^W$, we first apply the binomial theorem, and then use a series expansion of $(e^{2x}-1)^k/k!$ in terms of Stirling numbers of the second kind, $(e^{t}-1)^k/k! = \sum_{j=k}^\infty \stirling{j}{k} \frac{t^j}{j!}$.
\begin{align*}
    G(x, y) &=
    \sum_{L=0}^\infty \frac{1}{L!} \left(\frac{e^{2x} - x - 1}{2}\right)^L y^L
    \\
    &= \sum_{L=0}^\infty \frac{1}{2^L L!} \sum_{k=0}^L L! \frac{(e^{2x}-1)^k}{k!} \frac{(-x)^{L-k}}{(L-k)!} y^L
    \\
    &= \sum_{L=0}^\infty \frac{1}{2^L} \sum_{k=0}^L \sum_{j=k}^\infty \stirling{j}{k} \frac{(2x)^j}{j!} \frac{(-x)^{L-k}}{(L-k)!} y^L
    \\
    &= \sum_{L=0}^\infty \frac{1}{2^L} \sum_{k=0}^L \sum_{j=k}^\infty \frac{(-1)^{L-k}}{(L-k)!} \stirling{j}{k} \frac{2^j}{j!} x^{L+j-k} y^L
\end{align*}
Then, we substitute $W=L+j-k$ to recover the series expansion in $x^W$.
\begin{align*}
    G(x,y) &= \sum_{W=0}^\infty \sum_{L=0}^W \frac{1}{2^L} \sum_{k=0}^L \frac{(-1)^{L-k}}{(L-k)!} \stirling{W+k-L}{k} \frac{2^{W+k-L}}{(W+k-L)!} x^W y^L
    \\
    &= \sum_{W=0}^\infty \sum_{L=0}^W \frac{1}{2^L} \sum_{k=0}^L \frac{(-1)^{k}}{k!} \stirling{W-k}{L-k} \frac{2^{W-k}}{(W-k)!} x^W y^L
    \\
    &= \sum_{W=0}^\infty \sum_{L=0}^W \frac{1}{W!2^{L-W}} \sum_{k=0}^L \left(-\frac{1}{2}\right)^{k} \stirling{W-k}{L-k} \binom{W}{k} x^W y^L
\end{align*}
The solution can now be read off as $Z(W, L) = [x^W y^L]G(x,y)$, where $[x^W y^L]$ denotes the coefficient of $x^W y^L$, which yields:
\begin{align*}
    Z(W, L) = \frac{1}{W!2^{L-W}} \sum_{k=0}^L \left(-\frac{1}{2}\right)^{k} \stirling{W-k}{L-k} \binom{W}{k}.
\end{align*}
\end{proof}

\subsection{Averaged Pairing Probabilities} \label{app:PairingProbabilities}
Having derived the normalized probability distribution of multiplicities, and the average pairing probability for a given multiplicity assignment, it only remains to compute the expectation value of the pairing probability given the multiplicity distribution.
\begin{theorem}[Averaged Pairing Probability of Random Control-Strings] \label{theorem:control_string_pairing_prop_average}
Let $\CS{\beta}{r}{s}$ be a random control-string with length $L$ and weight $W$, drawn uniformly from all distinct realizations, and $\ket{\psi}$ a fixed Slater determinant of $N$ spin-orbitals with $M$ electrons. Then the average pairing probability is given by:
\begin{align}
    \overline{\mathbb{P}}_{\mathrm{pair}}(N, M; W, L) = \mathbb{E}_{\pi \sim p_{W,L}}\big[\mathbb{P}_{\mathrm{pair}}(N, M; \pi)\big] = 2^{L-W} = \overline{\mathbb{P}}_{\mathrm{pair}}(W, L).
\end{align}
\end{theorem}
Remarkably, the averaged pairing probability depends neither on the number of spin-orbitals $N$ nor on the number of electrons $M$.
\begin{proof}
We compute the expectation value of the pairing probability from Theorem~\ref{theorem:control_string_pairing_prop_mult} with respect to the multiplicity distribution from Theorem~\ref{theorem:multiplicity_distribution}. In the first step, we insert both results and denote the normalization of Theorem~\ref{theorem:multiplicity_distribution} by $Z(W,L)$.
\begin{align*}
    \overline{\mathbb{P}}_{\mathrm{pair}}(N, M; W, L)
    &=
    \sum_{\pi \in \Pi(W, L)}
    \mathbb{P}_{\mathrm{pair}}(N, M; \pi)
    p_{W, L}(\pi)
    \\
    &=
    \frac{1}{Z(W,L)}
    \sum_{\pi \in \Pi(W,L)}
    \sum_{R=0}^W d_R(\pi) \frac{(M)_R (N-M)_{W-R}}{(N)_W}
    \prod_{(u,v) \in P}
    \frac{1}{2^{\pi(u,v) (\delta_{u, v} + \delta_{u,0} \delta_{v,1})} (u!v!)^{\pi(u,v)} \pi(u,v)!}
\end{align*}
Next, we pull all factors that do not depend on $R$ in front of the sums, insert the definition of the degeneracy $d_R(\pi)$, and simplify, using the convention $1/n! = 0$ for negative integers $n$, which reflects $(M)_R = 0$ for $R > M$:
\begin{align*}
    \overline{\mathbb{P}}_{\mathrm{pair}}(N, M; W, L)
    &=
    \frac{1}{Z(W,L)} \frac{(N-W)!}{\binom{N}{M}}
    \sum_{\pi \in \Pi(W,L)}
    \sum_{R=0}^W  \frac{d_R(\pi)}{(M-R)!(N-M-(W-R))!}
    \\
    &\hphantom{=~}\times
    \prod_{(u,v)}\frac{1}{2^{\pi(u,v) (\delta_{u, v} + \delta_{u,0} \delta_{v,1})} (u!v!)^{\pi(u,v)} \pi(u,v)!}
    \\
    &=
    \frac{1}{Z(W,L)} \frac{(N-W)!}{\binom{N}{M}}
    \sum_{\pi \in \Pi(W,L)}
    \sum_{R=0}^W \frac{1}{(M-R)!(N-M-(W-R))!}
    \left[\sum_{\kappa\in K(R, \pi)} \prod_{(u,v)\in P} \binom{\pi(u,v)}{\kappa(u,v)}\right]
    \\
    &\hphantom{=~} \times \prod_{(u,v)\in P} \frac{1}{2^{\pi(u,v) (\delta_{u, v} + \delta_{u,0} \delta_{v,1})} (u!v!)^{\pi(u,v)} \pi(u,v)!}
    \\
    &=
    \frac{1}{Z(W,L)} \frac{(N-W)!}{\binom{N}{M}}
    \sum_{R=0}^W \frac{1}{(M-R)!(N-M-(W-R))!}
    \\
    &\hphantom{=~} \times
    \sum_{\pi \in \Pi(W,L)}
    \sum_{\kappa\in K(R, \pi)} \prod_{(u,v)\in P} \binom{\pi(u,v)}{\kappa(u,v)}
    \frac{1}{2^{\pi(u,v) (\delta_{u, v} + \delta_{u,0} \delta_{v,1})} (u!v!)^{\pi(u,v)} \pi(u,v)!}
\end{align*}
We once again solve the inner expression using the generating function method. This time, we have
\begin{align*}
    Z(W, L, R) \coloneqq \sum_{\pi \in \Pi(W,L)}
    \sum_{\kappa\in K(R, \pi)} \prod_{(u,v)\in P} \binom{\pi(u,v)}{\kappa(u,v)}
    \frac{1}{2^{\pi(u,v) (\delta_{u, v} + \delta_{u,0} \delta_{v,1})} (u!v!)^{\pi(u,v)} \pi(u,v)!}
\end{align*}
and we compute the generating function $G(x,y,z)=\sum_{W=0}^\infty \sum_{L=0}^W \sum_{R=0}^W Z(W, L, R) x^W y^L z^R$, such that we can recover $Z(W, L, R)=[x^W y^L z^R]G(x,y,z)$. We first get rid of the constraints by rewriting $W$, $L$, and $R$ in terms of $(u,v), \pi(u,v)$, and $\kappa(u,v)$. Then we use the same trick as before to interchange the product and sums which permits us to replace the summations over functions by scalars.
\begin{align*}
    G(x,y,z)
    &=
    \sum_{W=0}^\infty \sum_{L=0}^W \sum_{R=0}^W \sum_{\pi \in \Pi(W,L)}
    \sum_{\kappa\in K(R, \pi)} \prod_{(u,v)\in P} \binom{\pi(u,v)}{\kappa(u,v)}
    \frac{1}{2^{\pi(u,v) (\delta_{u, v} + \delta_{u,0} \delta_{v,1})} (u!v!)^{\pi(u,v)} \pi(u,v)!} x^W y^L z^R
    \\
    &=
    \sum_{\pi \in \Pi}
    \sum_{\kappa\in K(\pi)} \prod_{(u,v)\in P} \binom{\pi(u,v)}{\kappa(u,v)}
    \frac{x^{ (u+v)\pi(u,v)} y^{\pi(u,v)} z^{(\pi(u,v)-\kappa(u,v))u + \kappa(u,v) v}}{2^{\pi(u,v) (\delta_{u, v} + \delta_{u,0} \delta_{v,1})} (u!v!)^{\pi(u,v)} \pi(u,v)!}
    \\
    &=
    \prod_{(u,v)\in P} \sum_{\pi(u,v)=0}^\infty \sum_{\kappa(u,v)=0}^{\pi(u,v)} \binom{\pi(u,v)}{\kappa(u,v)}
    \frac{x^{ (u+v)\pi(u,v)} y^{\pi(u,v)} z^{(\pi(u,v)-\kappa(u,v))u + \kappa(u,v) v}}{2^{\pi(u,v) (\delta_{u, v} + \delta_{u,0} \delta_{v,1})} (u!v!)^{\pi(u,v)} \pi(u,v)!}
\end{align*}
We next solve the sum over $\kappa$ by employing the binomial theorem.
\begin{align*}
    G(x,y,z)
    &=
    \prod_{(u,v)\in P} \sum_{\pi(u,v)=0}^\infty
    \frac{x^{ (u+v)\pi(u,v)} y^{\pi(u,v)} z^{\pi(u,v)u}}{2^{\pi(u,v) (\delta_{u, v} + \delta_{u,0} \delta_{v,1})} (u!v!)^{\pi(u,v)} \pi(u,v)!} \sum_{\kappa(u,v)=0}^{\pi(u,v)} \binom{\pi(u,v)}{\kappa(u,v)} z^{\kappa(u,v)(v-u)}
    \\
    &=
    \prod_{(u,v)\in P} \sum_{\pi(u,v)=0}^\infty
    \frac{x^{ (u+v)\pi(u,v)} y^{\pi(u,v)} z^{\pi(u,v)u}}{2^{\pi(u,v) (\delta_{u, v} + \delta_{u,0} \delta_{v,1})} (u!v!)^{\pi(u,v)} \pi(u,v)!} (1+z^{v-u})^{\pi(u,v)}
\end{align*}
The sum over $\pi$ is then processed using the series expansion of the exponential function.
\begin{align*}
    G(x,y,z)
    &=
    \prod_{(u,v)\in P} \sum_{\pi(u,v)=0}^\infty
    \frac{\left(\frac{x^{u+v} y (z^u+z^v)}{2^{\delta_{u, v} + \delta_{u,0} \delta_{v,1}} (u!v!)}\right)^{\pi(u,v)}}{\pi(u,v)!}
    \\
    &=
    \prod_{(u,v)\in P} \exp\left(\frac{x^{u+v} y (z^u+z^v)}{2^{\delta_{u, v} + \delta_{u,0} \delta_{v,1}} (u!v!)}\right)
\end{align*}
Writing the product over $(u,v)$ as a single exponential and evaluating the sum in the exponent as in the proof of Theorem~\ref{theorem:multiplicity_distribution} then yields the generating function.
\begin{align*}
    G(x,y,z) &=
    \exp\left(y\sum_{(u,v)\in P}
    \frac{x^{(u+v)}  (z^u+z^v)}{2^{\delta_{u, v}+\delta_{u,0}\delta_{v,1}} (u!v!)}\right)
    \\
    &=
    \exp\left(y\sum_{\substack{u=0, v=1 \\ u \leq v}}
    \frac{x^{(u+v)}  (z^u+z^v)}{2^{\delta_{u, v}+\delta_{u,0}\delta_{v,1}} (u!v!)}\right)
    \\
    &=
    \exp\left(y\left[-\frac{x(z+1)}{2} + \sum_{\substack{u=0, v=1 \\ u \leq v}}
    \frac{x^{(u+v)}  (z^u+z^v)}{2^{\delta_{u, v}} (u!v!)}\right]\right)
    \\
    &=
    \exp\left(y\left[-\frac{x(z+1)}{2} + \sum_{v=1}^\infty \frac{x^v(1+z^v)}{v!} + \sum_{\substack{u=1, v=1 \\ u \leq v}}
    \frac{x^{(u+v)}  (z^u+z^v)}{2^{\delta_{u, v}} (u!v!)}\right]\right)
    \\
    &=
    \exp\left(y\left[-\frac{x(z+1)}{2} + e^x - 1 + e^{xz} - 1 + \frac{1}{2} \sum_{u,v=1}^\infty
    \frac{x^{(u+v)}  (z^u+z^v)}{(u!v!)}\right]\right)
    \\
    &=
    \exp\left(y\left[-\frac{x(z+1)}{2} + e^x + e^{xz} - 2 + \sum_{u,v=1}^\infty
    \frac{x^{(u+v)} z^u}{(u!v!)}\right]\right)
    \\
    &=
    \exp\left(y\left[-\frac{x(z+1)}{2} + e^x + e^{xz} - 2 + \sum_{u=1}^\infty
    \frac{(xz)^{u}}{u!} \sum_{v=1}^\infty
    \frac{x^{v}}{v!}\right]\right)
    \\
    &=
    \exp\left(y\left[-\frac{x(z+1)}{2} + e^x + e^{xz} - 2 +
    (e^{xz}-1) (e^x-1)\right]\right)
    \\
    &=
    \exp\left(y\left[e^{x(z+1)} -1 - \frac{x(z+1)}{2}\right]\right)
\end{align*}
Comparing with the generating function of Theorem~\ref{theorem:multiplicity_distribution}, $G(x,y) = \exp\big(\frac{e^{2x}-x-1}{2} y\big)$, we recognize that $G(x,y,z) = G\big(\frac{x(z+1)}{2}, 2y\big)$. Hence, we can reuse the expansion of $G(x,y)$ in powers of $x$ and $y$ and apply the binomial theorem to $(z+1)^W$:
\begin{align*}
    G(x,y,z)
    &= G\big(\frac{x(z+1)}{2}, 2y\big)
    \\
    &= \sum_{W=0}^\infty \sum_{L=0}^W Z(W,L) \left(\frac{x(z+1)}{2}\right)^W (2y)^L
    \\
    &= \sum_{W=0}^\infty \sum_{L=0}^W Z(W,L)\, 2^{L-W} x^W y^L (z+1)^W
    \\
    &= \sum_{W=0}^\infty \sum_{L=0}^W \sum_{R=0}^W 2^{L-W} \binom{W}{R} Z(W,L)\, x^W y^L z^R,
\end{align*}
such that $Z(W,L,R) = 2^{L-W}\binom{W}{R} Z(W,L)$.
Inserting $Z(W,L,R)$ into the averaged pairing probability, the normalization $Z(W,L)$ cancels.
\begin{align*}
    \overline{\mathbb{P}}_{\mathrm{pair}}(N, M; W, L)
    &=
    \frac{1}{Z(W,L)} \frac{(N-W)!}{\binom{N}{M}}
    \sum_{R=0}^{W} \frac{Z(W, L, R)}{(M-R)!(N-M-(W-R))!}
    \\
    &=
    \frac{2^{L-W}}{Z(W,L)} \frac{(N-W)!}{\binom{N}{M}}
    \sum_{R=0}^{W} \frac{Z(W, L)}{(M-R)!(N-M-(W-R))!} \binom{W}{R}
\end{align*}
The remaining sum over $R$ is evaluated by rewriting the factorials as a binomial coefficient and applying Vandermonde's identity $\sum_{R} \binom{N-W}{M-R}\binom{W}{R} = \binom{N}{M}$:
\begin{align*}
    \overline{\mathbb{P}}_{\mathrm{pair}}(N, M; W, L)
    &=
    2^{L-W} \frac{(N-W)!}{\binom{N}{M}}
    \sum_{R=0}^{W} \frac{1}{(M-R)!(N-M-(W-R))!} \binom{W}{R}
    \\
    &=
    2^{L-W} \frac{(N-W)!}{\binom{N}{M}}
    \sum_{R=0}^{W} \frac{1}{(N-W)!} \binom{N-W}{M-R}\binom{W}{R}
    \\
    &=
    2^{L-W} \frac{1}{\binom{N}{M}}
    \sum_{R=0}^{W} \binom{N-W}{M-R}\binom{W}{R}
    \\
    &=
    2^{L-W} \frac{1}{\binom{N}{M}}
    \binom{N}{M}
    \\
    &=
    2^{L-W}
    \\
    &= \overline{\mathbb{P}}_{\mathrm{pair}}(W, L)
\end{align*}
\end{proof}
\section{Derivation of Propagation Rules} \label{app:propagation_derivation}
In this Appendix, we derive the propagation rules presented in Sec.~\ref{sec:excitation_prop_algorithm}. In Appendix~\ref{app:definitions_and_properties}, we first introduce some auxiliary definitions and properties that we then employ to derive the Excitation Propagation formula in Appendix~\ref{app:propagation_strings}.

\subsection{Useful Definitions and Properties} \label{app:definitions_and_properties}

The centerpiece of our derivation of the Excitation Propagation formula is a novel product decomposition of excitations $\G{\pm}{p}{q}$ in terms of a control $\C{\pm}{p}{q}$ and an even Majorana operator string $\GA{p}{q}$ (cf.~Definition~\ref{def:majorana_string}). Note that our definition of Majorana operator strings is only a subset of the definition used in Majorana Propagation as we only employ the real-valued Majorana operators $\gamma_{2p}$, and not the imaginary $\gamma_{2p+1}$ ones.
Here and below, \enquote{even} refers to the even-indexed Majorana operators $\gamma_{2p}$,
not to the number of operators in the string.

\begin{definition}[Even Majorana-Strings] \label{def:majorana_string}
Next, we introduce the even Majorana operator strings $\GA{p}{q}$, which again are defined via two disjoint ordered index sets $p = \{p_1, p_2,\dots, p_{|p|}\}$ and $q = \{q_1, q_2,\dots, q_{|q|}\}$, referring to two sets of even Majorana operators $\gamma_{2p}=a_p^\dagger + a_p$.
\begin{align}
    \Gamma_{p}^{q} \coloneqq \prod_m \gamma_{2q_m} \prod_n \gamma_{2p_n}
\end{align}
We assume the same product ordering as in the definition of fermionic excitations (cf.~Eqs.~\eqref{eq:G_PLUS}, \eqref{eq:G_MINUS}).
\end{definition}

A product of multiple even Majorana-strings with disjoint index sets can be compactly described as a string of even Majorana-strings, and is described in Definition~\ref{def:majorana_string_string}.
\begin{definition}[Strings of Even Majorana-Strings] \label{def:majorana_string_string}
Let $p_1, q_1, \dots, p_N, q_N$ be pairwise disjoint ordered index sets with $p = \bigcup_n p_n$ and $q = \bigcup_n q_n$.
We define the string of even Majorana-strings $\GAS{p}{q}$ as the ordered product of even Majorana-strings $\GA{p_n}{q_n}$,
\begin{align}
    \GAS{p}{q} \coloneqq \prod_{n=1}^{N} \GA{p_n}{q_n} = \GA{p_1}{q_1} \GA{p_2}{q_2} \cdots \GA{p_N}{q_N},
\end{align}
and denote the same product in reversed order by $\GAS[\leftarrow]{p}{q} \coloneqq \GA{p_N}{q_N} \cdots \GA{p_2}{q_2} \GA{p_1}{q_1}$.
\end{definition}

When two even Majorana-strings entail the same Majorana-operators, they must be equal up to a $\pm$ sign (cf.~Definition~\ref{def:majorana_parity}). We frequently employ this definition to keep track of the sign that arises from reordering fermionic operators.
\begin{definition}[Parity of Majorana Reorderings] \label{def:majorana_parity}
Let $A$ and $B$ be two products of even Majorana operators, e.g., (strings of) even Majorana-strings, which are equal up to a sign.
We define their relative parity $\MU{A}{B} \in \{\pm 1\}$ via
\begin{align}
    A = \MU{A}{B}\, B.
    \label{eq:majorana_parity}
\end{align}
Hence, $\MU{A}{B} = (-1)^{N}$, where $N$ is the number of swaps of two neighboring, distinct Majorana operators needed to transform $A$ into $B$, after cancelling pairs $\gamma_{2i}\gamma_{2i} = 1$.
Since $A$ and $B$ are invertible, this sign is unique and does not depend on the chosen sequence of swaps.
For instance, $\MU{\GA{p}{q}}{\GA{q}{p}} = (-1)^{|p||q|}$, and $\MU{\GAS{p}{q}}{\GAS[\leftarrow]{p}{q}}$ is the parity of reversing the order of the Majorana-strings in Definition~\ref{def:majorana_string_string}.
The latter equals $1$ if every $\GA{p_n}{q_n}$ contains an even number $|p_n| + |q_n|$ of Majorana operators, e.g., for particle-number preserving excitations with $|p_n| = |q_n|$.
\end{definition}

The following Theorem~\ref{theorem:ExcToConMaj} connects the fermionic excitations, controls, and even Majorana-strings. In the proofs, we will frequently employ it at the beginning to decompose excitations into controls and even Majorana-strings, but also at the end of the proof to reassemble products of controls and even Majorana-strings back into excitations.
\begin{theorem}[Excitations as Controlled Majorana-Strings]
\label{theorem:ExcToConMaj}
Any fermionic excitation $\G{\alpha}{p}{q}$ (not necessarily particle-number preserving) can be decomposed as
\begin{subequations}
\begin{align}
    \G{\alpha}{p}{q}
    =
    i^{\Theta(-\alpha)} \C{\alpha \LA{p}{q}}{p}{q} \GA{p}{q}
    , \quad \textrm{where} \quad
    \LA{p}{q} \coloneqq (-1)^{|\bm p||\bm q| + \lfloor \frac{|p|}{2} \rfloor + \lfloor \frac{|q|}{2} \rfloor},
    \label{eq:ExcToConMaj}
\end{align}
where $\Theta(\cdot)$ is the Heaviside function, $\C{\alpha \LA{p}{q}}{p}{q}$ is a control, and $\GA{p}{q}$ is an even Majorana-string. Conversely,
if we want to identify an excitation from an existing product of controls and Majoranas, we can use
\begin{align}
    \C{\alpha}{p}{q} \GA{p}{q} = (-i)^{\Theta(-\alpha \LA{p}{q})}\G{\alpha \LA{p}{q}}{p}{q}.
    \label{eq:ConMajToExc}
\end{align}
\end{subequations}
\end{theorem}

\begin{proof}
We first insert the definition of the control and even Majorana-string, and arrange all terms in pairs of particle numbers and even Majorana operators. Note that for the second half of the expression, we interchange the index sets $p$ and $q$ via $\GA{p}{q}=(-1)^{|p||q|}\GA{q}{p}$, which naturally holds due to the anticommutation of Majorana operators. In the following, we abbreviate the notation by defining the hole number operator $\bar n_i \coloneqq 1-n_i$.
\begin{align*}
    \C{\alpha}{p}{q} \GA{p}{q}
    &=
    \left[
    \prod_{i \in q} n_i \prod_{i \in p} \bar n_i + \alpha \prod_{i \in p} n_i \prod_{i \in q} \bar n_i
    \right]
    \prod_{i \in q} \gamma_{2i} \prod_{i \in p} \gamma_{2i}
    \\
    &=
    \prod_{i \in q} n_i \prod_{i \in p} \bar n_i \prod_{i \in q} \gamma_{2i} \prod_{i \in p} \gamma_{2i}
    + \alpha (-1)^{|p||q|}
    \prod_{i \in p} n_i \prod_{i \in q} \bar n_i  \prod_{i \in p} \gamma_{2i} \prod_{i \in q} \gamma_{2i}
    \\
    &=
    \prod_{i \in q} n_i \gamma_{2i} \prod_{i \in p} \bar n_i \gamma_{2i}
    + \alpha (-1)^{|p||q|}
    \prod_{i \in p} n_i \gamma_{2i} \prod_{i \in q} \bar n_i \gamma_{2i}
\end{align*}
Next we insert the definition of the even Majorana operators $\gamma_{2i}$, and then use that $a_i^\dagger a_i a_i^\dagger = a_i^\dagger$ and $a_i a_i^\dagger a_i = a_i$.
\begin{align*}
    \C{\alpha}{p}{q} \GA{p}{q}
    &=
    \prod_{i \in q} a_i^\dagger a_i (a_i^\dagger + a_i) \prod_{i \in p} a_i a_i^\dagger (a_i^\dagger + a_i)
    + \alpha (-1)^{|p||q|}
    \prod_{i \in p} a_i^\dagger a_i (a_i^\dagger + a_i) \prod_{i \in q} a_i a_i^\dagger (a_i^\dagger + a_i)
    \\
    &=
    \prod_{i \in q} a_i^\dagger \prod_{i \in p} a_i
    + \alpha (-1)^{|p||q|}
    \prod_{i \in p} a_i^\dagger \prod_{i \in q} a_i
\end{align*}
The expression now already strongly resembles the definition of an excitation. To fully identify the excitation, we must write the second half as the Hermitian conjugate of the first half. For that, we reverse the product order, which yields a prefactor due to anticommutation of the creation and annihilation operators. Assuming we have a product over $|p|$ ($|q|$) creation (annihilation) operators, and we want to reverse the product order, we have one operator that is anticommuted through $|p|-1$ operators, then another through $|p|-2$ operators, and so on. In total, we have $\sum_{i=1}^{|p|} |p|-i = |p|(|p| - 1)/2$ swaps, introducing a parity of $(-1)^{|p|(|p| - 1)/2} = (-1)^{\lfloor \frac{|p|}{2} \rfloor}$.
\begin{align*}
    \C{\alpha}{p}{q} \GA{p}{q}
    &=
    \prod_{i \in q} a_i^\dagger \prod_{i \in p} a_i
    + \alpha (-1)^{|p||q| + \lfloor \frac{|p|}{2} \rfloor + \lfloor \frac{|q|}{2} \rfloor}
    \prod_{i \in p}^{\textrm{rev.}} a_i^\dagger \prod_{i \in q}^{\textrm{rev.}} a_i
    \\
    &=
    \prod_{i \in q} a_i^\dagger \prod_{i \in p} a_i
    + \alpha \LA{p}{q}
    ~ \textrm{H.c.}
    \\
    &= (-i)^{\Theta(-\alpha \LA{p}{q})} \G{\alpha \LA{p}{q}}{p}{q}
\end{align*}
\end{proof}

Given that all excitations can be decomposed into controls and Majorana-strings, and that all controls naturally commute with each other, the task of interchanging an excitation with another one boils down to commuting an even Majorana-string through a control. The rule for that is described in the following Lemma~\ref{lem:MajConSwap}.
\\
\begin{lemma}[Majorana-Control Exchange Rule]
\label{lem:MajConSwap}
Let us consider the even Majorana-string $\GA{a}{b}$ and the control $\C{\alpha}{p}{q}$. We then have
\begin{align}
    \GA{a}{b}~\C{\alpha}{p}{q}
    &=
    \C{\alpha}{(p \setminus (a \cup b)) \cup (q \cap (a \cup b))}{(q \setminus (a \cup b)) \cup (p \cap (a \cup b))}~\GA{a}{b}.
    \label{eq:MajConSwap}
\end{align}
When commuting the even Majorana-strings through the control, it raises (lowers) the lower (upper) indices of the control that overlap with the index set of the Majorana-strings.
\end{lemma}

\begin{proof}
The proof is based on the simple property $\gamma_{2i} n_i = \bar n_i \gamma_{2i}$, which can be shown as follows:
\begin{align*}
    \gamma_{2i} n_i
    = (a_i^\dagger + a_i) a_i^\dagger a_i
    = a_i a_i^\dagger a_i
    = a_i
    = a_i a_i^\dagger a_i
    = a_i a_i^\dagger (a_i^\dagger + a_i)
    = \bar n_i \gamma_{2i}
\end{align*}
The proof then directly follows from the definitions and the property we just introduced:
\begin{align*}
    &\GA{a}{b}~\C{\alpha}{p}{q}
    \\
    &=
    \prod_{i \in b} \gamma_{2i} \prod_{i \in a} \gamma_{2i}
    \left[
    \prod_{i \in q} n_i \prod_{i \in p} \bar n_i + \alpha \prod_{i \in p} n_i \prod_{i \in q} \bar n_i
    \right]
    \\
    &=
    \left[
    \prod_{i \in q \setminus (a \cup b)} n_i \prod_{i \in q \cap (a \cup b)} \bar n_i \prod_{i \in p \setminus (a \cup b)} \bar n_i \prod_{i \in p \cap (a \cup b)} n_i
    + \alpha
    \prod_{i \in p \setminus (a \cup b)} n_i \prod_{i \in p \cap (a \cup b)} \bar n_i \prod_{i \in q \setminus (a \cup b)} \bar n_i \prod_{i \in q \cap (a \cup b)} n_i
    \right] \prod_{i \in b} \gamma_{2i} \prod_{i \in a} \gamma_{2i}
    \\
    &=
    \left[
    \prod_{i \in q \setminus (a \cup b)} n_i \prod_{i \in p \cap (a \cup b)} n_i \prod_{i \in p \setminus (a \cup b)} \bar n_i \prod_{i \in q \cap (a \cup b)} \bar n_i
    + \alpha
    \prod_{i \in p \setminus (a \cup b)} n_i \prod_{i \in q \cap (a \cup b)} n_i \prod_{i \in p \cap (a \cup b)} \bar n_i \prod_{i \in q \setminus (a \cup b)} \bar n_i
    \right] \prod_{i \in b} \gamma_{2i} \prod_{i \in a} \gamma_{2i}
    \\
    &=
    \left[
    \prod_{i \in (q \setminus (a \cup b)) \cup (p \cap (a \cup b))} n_i
    \prod_{i \in (p \setminus (a \cup b)) \cup (q \cap (a \cup b))} \bar n_i
    + \alpha
    \prod_{i \in (p \setminus (a \cup b)) \cup (q \cap (a \cup b))} n_i
    \prod_{i \in (q \setminus (a \cup b)) \cup (p \cap (a \cup b))} \bar n_i
    \right] \prod_{i \in b} \gamma_{2i} \prod_{i \in a} \gamma_{2i}
    \\
    &=
    \C{\alpha}{(p \setminus (a \cup b)) \cup (q \cap (a \cup b))}{(q \setminus (a \cup b)) \cup (p \cap (a \cup b))} \GA{a}{b}.
\end{align*}
\end{proof}

The decomposition of excitations is then naturally generalized to a decomposition of excitation-strings into a product of control-strings and strings of even Majorana-strings, as outlined in Lemma~\ref{lem:ExcStrToConMaj}.
\begin{lemma}[Excitation-Strings as Products of Control-Strings of Even Majorana-Strings] \label{lem:ExcStrToConMaj}
Let $\GS{\alpha}{p}{q}$ be an excitation-string, then the following decomposition holds:
\begin{align}
    \GS{\alpha}{p}{q} = i^{\sum_n \Theta(-\alpha_n)} \CS{\alpha \LA{p}{q}}{p}{q} \GAS{p}{q},
    \label{eq:ExcStrToConMaj}
\end{align}
where the sign vector is defined via $(\alpha \LA{p}{q})_n \coloneqq \alpha_n \LA{p_n}{q_n}$, such that the control reads $\CS{\alpha \LA{p}{q}}{p}{q} \coloneqq \prod_n \C{\alpha_n \LA{p_n}{q_n}}{p_n}{q_n}$, and $\GAS{p}{q}$ is the string of even Majorana-strings from Definition~\ref{def:majorana_string_string}.
\end{lemma}

\begin{proof}
We decompose each excitation into a control and an even Majorana-string with Eq.~\eqref{eq:ExcToConMaj},
\begin{align*}
    \GS{\alpha}{p}{q}
    = \prod_n i^{\Theta(-\alpha_n)} \C{\alpha_n \LA{p_n}{q_n}}{p_n}{q_n} \GA{p_n}{q_n}
    = i^{\sum_n \Theta(-\alpha_n)}
    \C{\alpha_1 \LA{p_1}{q_1}}{p_1}{q_1} \GA{p_1}{q_1}
    \C{\alpha_2 \LA{p_2}{q_2}}{p_2}{q_2} \GA{p_2}{q_2}
    \cdots
    \C{\alpha_N \LA{p_N}{q_N}}{p_N}{q_N} \GA{p_N}{q_N}.
\end{align*}
Since the index sets are pairwise disjoint, Eq.~\eqref{eq:MajConSwap} leaves every control unchanged when a Majorana-string $\GA{p_n}{q_n}$ with $n \neq m$ is moved through $\C{\alpha_m \LA{p_m}{q_m}}{p_m}{q_m}$.
We can therefore move all controls to the left without changing the order of the controls or of the Majorana-strings, which yields
\begin{align*}
    \GS{\alpha}{p}{q}
    = i^{\sum_n \Theta(-\alpha_n)}
    \C{\alpha_1 \LA{p_1}{q_1}}{p_1}{q_1} \cdots \C{\alpha_N \LA{p_N}{q_N}}{p_N}{q_N}
    \GA{p_1}{q_1} \cdots \GA{p_N}{q_N}
    = i^{\sum_n \Theta(-\alpha_n)} \CS{\alpha \LA{p}{q}}{p}{q} \GAS{p}{q}.
\end{align*}
\end{proof}

If two controls share some indices, they can be either simplified into one control, or they cancel out. The rule for that is described in Lemma~\ref{lem:ConFus}.
\begin{lemma}[Control-Control Fusion Rule]
\label{lem:ConFus}
Let us consider two controls $\C{\alpha}{p}{q}$ and $\C{\sigma}{a}{b}$. Since both operators contain only particle number operators, they always commute. Here, we are concerned with the simplifications one can make in case that the orbitals overlap:
\begin{align}
    \C{\sigma}{a}{b} \C{\alpha}{p}{q} =
    \begin{cases}
     \C{\alpha}{p}{q} \C{\sigma}{a}{b}
     &
     \mathrm{if~} (a \cup b) \cap (p \cup q) = \varnothing,
     \\
     \C{\sigma \alpha }{a \cup p}{b \cup q}
     &
     \textrm{else if } (a \cap q) \cup  (b \cap p) = \varnothing,
     \\
     \alpha \C{\sigma \alpha}{a \cup q}{b \cup p} = \sigma \C{\sigma \alpha}{b \cup p}{a \cup q}
     &
     \textrm{else if } (a \cap p) \cup  (b \cap q) = \varnothing,
     \\
     0
     & \mathrm{else}.
    \end{cases}
    \label{eq:ConFus}
\end{align}
\end{lemma}

\begin{proof}
The first case without any index overlap is trivial. For the second case, namely $a\cap p \neq \varnothing$ or $b \cap q \neq \varnothing$ while $(a \cap q) \cup  (b \cap p) = \varnothing$, we use that $n_i^2 = n_i$, $\bar n_i^2 = \bar n_i$, and $n_i \bar n_i = 0$. Then we have
\begin{align*}
    \C{\sigma}{a}{b} \C{\alpha}{p}{q}
    &=
    \left[
    \prod_{i \in b} n_i \prod_{i \in a} \bar n_i + \sigma \prod_{i \in a} n_i \prod_{i \in b} \bar n_i
    \right]
    \left[
    \prod_{i \in q} n_i \prod_{i \in p} \bar n_i + \alpha \prod_{i \in p} n_i \prod_{i \in q} \bar n_i
    \right]
    \\
    &= \prod_{i \in b \Delta q} n_i \prod_{i \in b \cap q} n_i^2 \prod_{i \in a \Delta p} \bar n_i \prod_{i \in a \cap p} \bar n_i^2
    + \sigma \alpha
    \prod_{i \in a \Delta p} n_i \prod_{i \in a \cap p} n_i^2 \prod_{i \in b \Delta q} \bar n_i \prod_{i \in b \cap q} \bar n_i^2
    \\
    &\phantom{=~}
    +
    \sigma
    \prod_{i \in a \setminus p} n_i \prod_{i \in a \cap p} n_i \bar n_i \prod_{i \in p \setminus a} \bar n_i
    \prod_{i \in b \setminus q} \bar n_i \prod_{i \in b \cap q} \bar n_i n_i \prod_{i \in q \setminus b} n_i
    +
    \alpha
    \prod_{i \in b \setminus q} n_i \prod_{i \in b \cap q} n_i \bar n_i \prod_{i \in q \setminus b} \bar n_i
    \prod_{i \in a \setminus p} \bar n_i \prod_{i \in a \cap p} \bar n_i n_i \prod_{i \in p \setminus a} n_i
    \\
    &=
    \prod_{i \in b \Delta q} n_i \prod_{i \in b \cap q} n_i \prod_{i \in a \Delta p} \bar n_i \prod_{i \in a \cap p} \bar n_i
    + \sigma \alpha
    \prod_{i \in a \Delta p} n_i \prod_{i \in a \cap p} n_i \prod_{i \in b \Delta q} \bar n_i \prod_{i \in b \cap q} \bar n_i
    \\
    &=
    \prod_{i \in b \cup q} n_i \prod_{i \in a \cup p} \bar n_i
    + \sigma \alpha
    \prod_{i \in a \cup p} n_i \prod_{i \in b \cup q} \bar n_i
    \\
    &= \C{\sigma \alpha }{a \cup p}{b \cup q}.
\end{align*}
The third case can be reduced to the second one by simply using $\C{\pm}{r}{s}=\pm \C{\pm}{s}{r}$.
For the fourth and last case, it has to be that $(a \cap q) \cup (b \cap p) \neq \varnothing$ and $(a \cap p) \cup (b \cap q) \neq \varnothing$.
Then we have
\begin{align*}
    \C{\sigma}{a}{b} \C{\alpha}{p}{q}
    &=
    \left[
    \prod_{i \in b} n_i \prod_{i \in a} \bar n_i + \sigma \prod_{i \in a} n_i \prod_{i \in b} \bar n_i
    \right]
    \left[
    \prod_{i \in q} n_i \prod_{i \in p} \bar n_i + \alpha \prod_{i \in p} n_i \prod_{i \in q} \bar n_i
    \right]
    \\
    &=
    \prod_{i \in (b \cup q) \setminus p} n_i
    \prod_{i \in b \cap p} n_i \bar n_i
    \prod_{i \in (a \cup p) \setminus q} \bar n_i
    \prod_{i \in a \cap q } \bar n_i n_i
    +
    \sigma \alpha
    \prod_{i \in (a \cup p) \setminus q} n_i
    \prod_{i \in a \cap q} n_i \bar n_i
    \prod_{i \in (b \cup q) \setminus p} \bar n_i
    \prod_{i \in b \cap p } \bar n_i n_i
    \\
    &\phantom{=~}
    +
    \sigma
    \prod_{i \in (a \cup q) \setminus p} n_i
    \prod_{i \in a \cap p} n_i \bar n_i
    \prod_{i \in (b \cup p) \setminus q} \bar n_i
    \prod_{i \in b \cap q } \bar n_i n_i
    +
    \alpha
    \prod_{i \in (b \cup p) \setminus q} n_i
    \prod_{i \in b \cap q} n_i \bar n_i
    \prod_{i \in (a \cup q) \setminus p} \bar n_i
    \prod_{i \in a \cap p } \bar n_i n_i
    \\
    &= 0,
\end{align*}
where in the last step we used that for each of the four expressions, at least one of the products $n_i \bar n_i$ or $\bar n_i n_i$ causes the expression to vanish.
\end{proof}

At this point, if we were given some expression entailing excitation-strings and/or control-strings, we could decompose the excitations into controls and even Majorana-strings (cf.~Lemma~\ref{lem:ExcStrToConMaj}), and then manipulate the expression based on the Majorana-control exchange rule (cf.~Lemma~\ref{lem:MajConSwap}) and the control-fusion rule (cf.~Lemma~\ref{lem:ConFus}). What remains is a rule to interchange even Majorana-strings.
Since Majorana-operators do either commute or anticommute, the same can be said about even Majorana-strings. An equation that characterizes the commutation is provided in Lemma~\ref{lem:MajSwap}.
\begin{lemma}[Majorana-Majorana Commutation Rule]
\label{lem:MajSwap}
Let $\GA{p}{q}$ and $\GA{r}{s}$ be two even Majorana-strings, then the following property holds:
\begin{align}
    [\GA{r}{s}, \GA{p}{q}]_{\ETA{p, r}{q, s}} = 0
    , \quad \textrm{with} \quad
    \ETA{p, r}{q, s} \coloneqq (-1)^{1 + (|\bm p| + |\bm q|)(|\bm r| + |\bm s|) - |(\bm p \cup \bm q)\cap (\bm r \cup \bm s)|},
    \label{eq:MajSwap}
\end{align}
where $\eta=+1$ denotes anticommutation, while $\eta=-1$ denotes commutation.
\end{lemma}

\begin{proof}
The proof directly follows from the anticommutation property $\{\gamma_{2i}, \gamma_{2j}\} = 2\delta_{ij}$. Hence, when interchanging $\GA{r}{s}$ with $\GA{p}{q}$, we must flip the sign for each $\gamma_{2i} \in \GA{r}{s}$ that passes a $\gamma_{2j} \in \GA{p}{q}$ with $i \neq j$, which is precisely $|\bm p| + |\bm q|)(|\bm r| + |\bm s|) - |(\bm p \cup \bm q)\cap (\bm r \cup \bm s)|$ times. Hence,
\begin{align*}
    \GA{r}{s}\GA{p}{q} &= (-1)^{(|\bm p| + |\bm q|)(|\bm r| + |\bm s|) - |(\bm p \cup \bm q)\cap (\bm r \cup \bm s)|}\GA{p}{q}\GA{r}{s} \\
    &\eqqcolon -\ETA{p, r}{q, s}~\GA{p}{q}\GA{r}{s}.
\end{align*}
Rewriting as $\GA{r}{s}\GA{p}{q} + \ETA{p, r}{q, s}~\GA{p}{q}\GA{r}{s}= 0$, and using the short $[~\cdot~]_\pm=0$ for commutation (-) and anticommutation (+) concludes the proof.
\end{proof}

For two disjoint excitations, which in practice frequently arise if some of the observable's excitations do not overlap with the excitation generator, we can show that the (anti-)commutator boils down to the (anti-)commutator of the underlying even Majorana-strings (cf.~Lemma~\ref{lem:DisjointCommutation}). Note that this only plays a practical role in the more niche use-case of particle-number violating excitations.
\begin{lemma}[(Anti-)Commutation of Disjoint Excitations] \label{lem:DisjointCommutation}
Let $\G{\alpha}{p}{q}$ be an excitation whose index sets are disjoint from those of a second excitation $\G{\sigma}{a}{b}$, i.e., $(p \cup q) \cap (a \cup b) = \varnothing$.
Then the excitations (anti-)commute iff the even Majorana-strings $\GA{p}{q}$ and $\GA{a}{b}$ (anti-)commute, that is
\begin{align}
    [\G{\alpha}{p}{q}, \G{\sigma}{a}{b}]_{\ETA{p,a}{q,b}} = 0.
    \label{eq:DisjointSwap}
\end{align}
Consequently, the excitation generator $\G{\alpha}{p}{q}$ can be interchanged with an excitation generated by $\G{\sigma}{a}{b}$ using
\begin{align}
    \G{\alpha}{p}{q}~e^{- i\theta \G{\sigma}{a}{b}}
    = e^{i \ETA{p,a}{q,b} \theta \G{\sigma}{a}{b}}~\G{\alpha}{p}{q},
    \label{eq:DisjointExp}
\end{align}
where anticommutation effectively flips the sign of the parameterized excitation.
A control $\C{\beta}{r}{s}$ with $(r \cup s) \cap (a \cup b) = \varnothing$ commutes with $\G{\sigma}{a}{b}$.
\end{lemma}

\begin{proof}
For the (anti-)commutator $[\G{\alpha}{p}{q}, \G{\sigma}{a}{b}]_\pm$, we use the decomposition into even Majorana-strings and controls from Eq.~\eqref{eq:ExcToConMaj}.
Since all index sets are disjoint, the controls commute with each other and, by Eq.~\eqref{eq:MajConSwap}, with both Majorana-strings, and therefore
\begin{align*}
    [\G{\alpha}{p}{q}, \G{\sigma}{a}{b}]_\pm
    \overset{\eqref{eq:ExcToConMaj}}&{=}
    i^{\Theta(-\alpha)+\Theta(-\sigma)}   [\C{\alpha\LA{p}{q}}{p}{q}\GA{p}{q}, \C{\sigma\LA{a}{b}}{a}{b}\GA{a}{b}]_\pm
    \\
    \overset{\eqref{eq:MajConSwap}, \eqref{eq:ConFus}}&{=} i^{\Theta(-\alpha)+\Theta(-\sigma)} \C{\alpha\LA{p}{q}}{p}{q} \C{\sigma\LA{a}{b}}{a}{b} [\GA{p}{q}, \GA{a}{b}]_\pm.
\end{align*}
Equation~\eqref{eq:DisjointSwap} then follows immediately with Eq.~\eqref{eq:MajSwap}.
Hence, $\G{\alpha}{p}{q} (\G{\sigma}{a}{b})^k = (-\ETA{p,a}{q,b})^k (\G{\sigma}{a}{b})^k \G{\alpha}{p}{q}$ for every power $k$, and inserting this into the exponential series yields Eq.~\eqref{eq:DisjointExp}.
The control $\C{\beta}{r}{s}$ commutes with $\C{\sigma\LA{a}{b}}{a}{b}$ and, by Eq.~\eqref{eq:MajConSwap}, with $\GA{a}{b}$, and hence with $\G{\sigma}{a}{b}$.
\end{proof}

In the following Theorem~\ref{theorem:Annihilation}, we establish a condition under which products of the generator and observable always vanish. Under those conditions, the Heisenberg evolution does not change the observable. Therefore in the proofs in Appendix~\ref{app:propagation_strings}, we only need to focus on the cases where those conditions are not fulfilled, which we refer to as \emph{pairing}.
\begin{theorem}[Annihilation by Excitations] \label{theorem:Annihilation}
Let $\G{\sigma}{a}{b}$ be an excitation generator and $H$ a control-excitation-string that contains an excitation $\G{\alpha}{p}{q}$ or a control $\C{\beta}{p}{q}$ with
\begin{align}
    (a \cap p) \cup (b \cap q) \neq \varnothing
    \quad \textrm{and} \quad
    (a \cap q) \cup (b \cap p) \neq \varnothing.
    \label{eq:AnnihilationCondition}
\end{align}
Then $\G{\sigma}{a}{b}$ annihilates $H$ from both sides, that is $\G{\sigma}{a}{b} H = H \G{\sigma}{a}{b} = 0$. Consequently, for an excitation $e^{- i\theta \G{\sigma}{a}{b}}$ we have $H e^{- i\theta \G{\sigma}{a}{b}} = e^{- i\theta \G{\sigma}{a}{b}} H = H$.
\end{theorem}

\begin{proof}
Using the decomposition from Eq.~\eqref{eq:ExcToConMaj}, we can write the excitation generator as $\G{\sigma}{a}{b} = i^{\Theta(-\sigma)} \C{\sigma \LA{a}{b}}{a}{b} \GA{a}{b}$. Using the rule from Eq.~\eqref{eq:MajConSwap}, we can equivalently write $\G{\sigma}{a}{b} = i^{\Theta(-\sigma)} \GA{a}{b} \C{\sigma \LA{a}{b}}{b}{a}$. The same decompositions apply to the observable $H$ if it is an excitation $\G{\alpha}{p}{q}$. Hence the products $\G{\sigma}{a}{b}H$ and $H\G{\sigma}{a}{b}$ can always be written as a product $\C{\sigma}{a}{b}\C{\alpha}{p}{q}$ up to a scalar and Majorana operators $\GA{a}{b}$ (and $\GA{p}{q}$ if $H=\G{\alpha}{p}{q}$). The product of two controls is then evaluated using the control-control fusion rule from Eq.~\eqref{eq:ConFus}. The condition that the index sets have both parallel overlap $(a \cap p) \cup (b \cap q) \neq \varnothing$ and cross-overlap $(a \cap q) \cup (b \cap p) \neq \varnothing$ corresponds to the \enquote{else} case from the Lemma, therefore $\C{\sigma}{a}{b}\C{\alpha}{p}{q}=0$, and consequently $\G{\sigma}{a}{b} H = H \G{\sigma}{a}{b} = 0$. The statement about $e^{- i\theta \G{\sigma}{a}{b}}$ immediately follows from the power series expansion, where only the power $(\G{\sigma}{a}{b})^0 = \mathbbold{I}$ survives.
\end{proof}

The following four identities (Lemmas~\ref{lem:ConSum1},~\ref{lem:ConSum2},~\ref{lem:ConSum3}, and~\ref{lem:ConSum4}) combine the sum of two controls, which differ by an exchange of some of their indices, into a product of two controls.
They are used in Appendix~\ref{app:propagation_strings} to simplify the terms that arise when the generator is commuted through a control-excitation-string.
Here and below, we allow for empty index sets, where empty products are the identity, such that $\C{\beta}{\varnothing}{\varnothing} = (1 + \beta)\cdot \mathbbold{1}$, and $\G{\alpha}{\varnothing}{\varnothing} = (1 + \alpha) \cdot \mathbbold{1}$.

\begin{subequations}

\begin{lemma}[Control Sum-to-Product Rule 1]
\label{lem:ConSum1}
Let $a, b, p, q$ be index sets with $a\cap b = \varnothing$, $p \cap q = \varnothing$, $a \subseteq q$ and $b \subseteq p$. Then for a sum of two controls $\C{\lambda}{(p \setminus b) \cup a}{(q \setminus a) \cup b}$ and $\C{\lambda}{p}{q} $, the following factorization holds:
\begin{equation}
    \C{\lambda}{(p \setminus b) \cup a}{(q \setminus a) \cup b}
    + \eta
    \C{\lambda}{p}{q}
    =
    \C{\eta}{a}{b} \C{\eta \lambda}{p \setminus b}{q \setminus a}
    \label{eq:ConSum1}
\end{equation}
Since the proof below holds verbatim for empty index sets, Eq.~\eqref{eq:ConSum1} also covers $p = b$ and $q = a$, where $p \setminus b = q \setminus a = \varnothing$ and $\C{\eta \lambda}{\varnothing}{\varnothing} = (1 + \eta\lambda)\cdot \mathbbold{1}$.
\end{lemma}

\begin{proof}
We insert the definition of the controls and use $a \subseteq q$ and $b \subseteq p$ to split $\prod_{i \in q} n_i = \prod_{i \in a} n_i \prod_{i \in q \setminus a} n_i$, and likewise for $p$ and for $\bar n_i$.
Collecting the terms proportional to $\prod_{b} n_i \prod_{a} \bar n_i$ and to $\prod_{a} n_i \prod_{b} \bar n_i$ then yields the product of two controls.
\begin{align*}
    &
    \C{\lambda}{(p \setminus b) \cup a}{(q \setminus a) \cup b}
    + \eta
    \C{\lambda}{p}{q}
    \\
    &=
    \prod_{b} n_i \prod_{q \setminus a} n_i \prod_{a} \bar n_i \prod_{p \setminus b} \bar n_i
    +
    \lambda  \prod_{a} n_i \prod_{p \setminus b} n_i \prod_{b} \bar n_i \prod_{q \setminus a} \bar n_i
    + \eta
    \left[
    \prod_{a} n_i \prod_{q \setminus a} n_i \prod_{b} \bar n_i \prod_{p \setminus b} \bar n_i
    +
    \lambda \prod_{b} n_i \prod_{p \setminus b} n_i \prod_{a} \bar n_i \prod_{q \setminus a} \bar n_i
    \right]
    \\
    &=
    \prod_{b} n_i \prod_{a} \bar n_i
    \left[
    \prod_{q \setminus a} n_i \prod_{p \setminus b} \bar n_i
    + \eta \lambda
    \prod_{p \setminus b} n_i \prod_{q \setminus a} \bar n_i
    \right]
    +
    \prod_{a} n_i \prod_{b} \bar n_i
    \left[
    \lambda
    \prod_{p \setminus b} n_i \prod_{q \setminus a} \bar n_i
    + \eta
    \prod_{q \setminus a} n_i \prod_{p \setminus b} \bar n_i
    \right]
    \\
    &=
    \left[
    \prod_{b} n_i \prod_{a} \bar n_i + \eta \prod_{a} n_i \prod_{b} \bar n_i
    \right]
    \left[
    \prod_{q \setminus a} n_i \prod_{p \setminus b} \bar n_i
    + \eta \lambda
    \prod_{p \setminus b} n_i \prod_{q \setminus a} \bar n_i
    \right]
    \\
    &= \C{\eta}{a}{b} \C{\eta \lambda}{p \setminus b}{q \setminus a}
\end{align*}
\end{proof}

\begin{lemma}[Control Sum-to-Product Rule 2]
\label{lem:ConSum2}
Let $a, b, r, s$ be index sets with $a \cap b = \varnothing$, $r \cap s = \varnothing$, $a \cap r = \varnothing$ and $b \cap s = \varnothing$.
Then the following factorization holds:
\begin{equation}
    \C{\lambda}{a \cup (r \setminus b)}{b \cup (s \setminus a)}
    + \eta
    \C{\lambda}{a \cup s}{b \cup r}
    =
    \C{\eta \lambda}{a}{b} \C{\eta}{r \setminus b}{s \setminus a}
    \label{eq:ConSum2}
\end{equation}
Since the proof below holds verbatim for empty index sets, Eq.~\eqref{eq:ConSum2} also covers $r = b$ and $s = a$, where $r \setminus b = s \setminus a = \varnothing$ and $\C{\eta}{\varnothing}{\varnothing} = (1 + \eta)\cdot \mathbbold{1}$.
\end{lemma}
\begin{proof}
We expand both controls and split $b \cup r = b \cup (r \setminus b)$ and $a \cup s = a \cup (s \setminus a)$ into disjoint parts.
Collecting the terms proportional to $\prod_{b} n_i \prod_{a} \bar n_i$ and to $\prod_{a} n_i \prod_{b} \bar n_i$ again yields a product of two controls.
\begin{align*}
    &
    \C{\lambda}{a \cup (r \setminus b)}{b \cup (s \setminus a)}
    + \eta
    \C{\lambda}{a \cup s}{b \cup r}
    \\
    &=
    \prod_{b} n_i \prod_{s \setminus a} n_i \prod_{a} \bar n_i \prod_{r \setminus b} \bar n_i
    +
    \lambda  \prod_{a} n_i \prod_{r \setminus b} n_i \prod_{b} \bar n_i \prod_{s \setminus a} \bar n_i
    + \eta
    \left[
    \prod_{b} n_i \prod_{r \setminus b} n_i \prod_{a} \bar n_i \prod_{s \setminus a} \bar n_i
    +
    \lambda \prod_{a} n_i \prod_{s \setminus a} n_i \prod_{b} \bar n_i \prod_{r \setminus b} \bar n_i
    \right]
    \\
    &=
    \prod_{b} n_i \prod_{a} \bar n_i
    \left[
    \prod_{s \setminus a} n_i \prod_{r \setminus b} \bar n_i
    + \eta
    \prod_{r \setminus b} n_i \prod_{s \setminus a} \bar n_i
    \right]
    +
    \prod_{a} n_i \prod_{b} \bar n_i
    \left[
    \lambda
    \prod_{r \setminus b} n_i \prod_{s \setminus a} \bar n_i
    + \eta \lambda
    \prod_{s \setminus a} n_i \prod_{r \setminus b} \bar n_i
    \right]
    \\
    &=
    \left[
    \prod_{b} n_i \prod_{a} \bar n_i
    + \eta \lambda
    \prod_{a} n_i \prod_{b} \bar n_i
    \right]
    \left[
    \prod_{s \setminus a} n_i \prod_{r \setminus b} \bar n_i
    + \eta
    \prod_{r \setminus b} n_i \prod_{s \setminus a} \bar n_i
    \right]
    \\
    &=
    \C{\eta \lambda}{a}{b} \C{\eta}{r \setminus b}{s \setminus a}
\end{align*}
\end{proof}

\begin{lemma}[Control Sum-to-Product Rule 3]
\label{lem:ConSum3}
Let $a, b$ be disjoint index sets and $p, q, r, s$ pairwise disjoint index sets with $a \cap r = \varnothing$ and $b \cap s = \varnothing$.
Then the following factorization holds:
\begin{equation}
    \C{\lambda}{((p \cup r) \setminus b) \cup a}{((q \cup s) \setminus a) \cup b}
    + \eta
    \C{\lambda}{(p \cup s) \cup (a \setminus q)}{(q \cup r) \cup (b \setminus p)} =
    \C{\eta \lambda}{(a \setminus q) \cup (p \setminus b)}{(b \setminus p) \cup (q \setminus a)} \C{\eta}{(a \cap q) \cup (r \setminus b)}{(b \cap p) \cup (s \setminus a)}
    \label{eq:ConSum3}
\end{equation}
\end{lemma}

\begin{proof}
We expand both controls and split the index sets of the generator into the parts inside and outside of the excitation, e.g., $b = (b \cap p) \cup (b \setminus p)$ and $a = (a \cap q) \cup (a \setminus q)$.
The terms then group into the two brackets of the second to last line, which are the two controls on the right-hand side.
\begin{align*}
    &
    \C{\lambda}{((p \cup r) \setminus b) \cup a}{((q \cup s) \setminus a) \cup b}
    + \eta
    \C{\lambda}{(p \cup s) \cup (a \setminus q)}{(q \cup r) \cup (b \setminus p)}
    \\
    &=
    \prod_{b} n_i \prod_{s \setminus a} n_i \prod_{q \setminus a} n_i
    \prod_{a} \bar n_i \prod_{r \setminus b} \bar n_i \prod_{p \setminus b} \bar n_i
    + \lambda
    \prod_{a} n_i \prod_{r \setminus b} n_i \prod_{p \setminus b} n_i
    \prod_{b} \bar n_i \prod_{s \setminus a} \bar n_i \prod_{q \setminus a} \bar n_i
    \\
    &
    +\eta
    \left[
    \prod_{r \setminus b} n_i \prod_{q} n_i \prod_{b \setminus p} n_i
    \prod_{s \setminus a} \bar n_i \prod_{p} \bar n_i \prod_{a \setminus q} \bar n_i
    + \lambda
    \prod_{s \setminus a} n_i \prod_{p} n_i \prod_{a \setminus q} n_i
    \prod_{r \setminus b} \bar n_i \prod_{q} \bar n_i \prod_{b \setminus p} \bar n_i
    \right]
    \\
    \\
    &=
    \prod_{b \cap p} n_i \prod_{b \setminus p} n_i \prod_{s \setminus a} n_i \prod_{q \setminus a} n_i
    \prod_{a \cap q} \bar n_i \prod_{a \setminus q} \bar n_i \prod_{r \setminus b} \bar n_i \prod_{p \setminus b} \bar n_i
    + \lambda
    \prod_{a \cap q} n_i \prod_{a \setminus q} n_i \prod_{r \setminus b} n_i \prod_{p \setminus b} n_i
    \prod_{b \cap p} \bar n_i \prod_{b \setminus p} \bar n_i \prod_{s \setminus a} \bar n_i \prod_{q \setminus a} \bar n_i
    \\
    &
    +\eta
    \left[
    \prod_{r \setminus b} n_i \prod_{q \cap a} n_i \prod_{q \setminus a} n_i \prod_{b \setminus p} n_i
    \prod_{s \setminus a} \bar n_i \prod_{p \cap b} \bar n_i \prod_{p \setminus b} \bar n_i \prod_{a \setminus q} \bar n_i
    + \lambda
    \prod_{s \setminus a} n_i \prod_{p \cap b} n_i \prod_{p \setminus b} n_i \prod_{a \setminus q} n_i
    \prod_{r \setminus b} \bar n_i \prod_{q \cap a} \bar n_i \prod_{q \setminus a} \bar n_i \prod_{b \setminus p} \bar n_i
    \right]
    \\
    \\
    &=
    \prod_{b \setminus p} n_i \prod_{q \setminus a} n_i \prod_{a \setminus q} \bar n_i \prod_{p \setminus b} \bar n_i
    \left[
    \prod_{b \cap p} n_i \prod_{s \setminus a} n_i
    \prod_{a \cap q} \bar n_i \prod_{r \setminus b} \bar n_i
    + \eta
    \prod_{r \setminus b} n_i \prod_{q \cap a} n_i
    \prod_{s \setminus a} \bar n_i \prod_{p \cap b} \bar n_i
    \right]
    \\
    &
    + \lambda
    \prod_{a \setminus q} n_i \prod_{p \setminus b} n_i \prod_{b \setminus p} \bar n_i \prod_{q \setminus a} \bar n_i
    \left[
    \prod_{a \cap q} n_i \prod_{r \setminus b} n_i
    \prod_{b \cap p} \bar n_i \prod_{s \setminus a} \bar n_i
    + \eta
    \prod_{s \setminus a} n_i \prod_{p \cap b} n_i
    \prod_{r \setminus b} \bar n_i \prod_{q \cap a} \bar n_i
    \right]
    \\
    &=
    \left[
    \prod_{b \setminus p} n_i \prod_{q \setminus a} n_i \prod_{a \setminus q} \bar n_i \prod_{p \setminus b} \bar n_i
    + \eta \lambda
    \prod_{a \setminus q} n_i \prod_{p \setminus b} n_i \prod_{b \setminus p} \bar n_i \prod_{q \setminus a} \bar n_i
    \right]
    \left[
    \prod_{b \cap p} n_i \prod_{s \setminus a} n_i
    \prod_{a \cap q} \bar n_i \prod_{r \setminus b} \bar n_i
    + \eta
    \prod_{r \setminus b} n_i \prod_{q \cap a} n_i
    \prod_{s \setminus a} \bar n_i \prod_{p \cap b} \bar n_i
    \right]
    \\
    &= \C{\eta \lambda}{(a \setminus q) \cup (p \setminus b)}{(b \setminus p) \cup (q \setminus a)} \C{\eta}{(a \cap q) \cup (r \setminus b)}{(b \cap p) \cup (s \setminus a)}
\end{align*}
\end{proof}

\begin{lemma}[Control Sum-to-Product Rule 4]
\label{lem:ConSum4}
Let $a, b$ be disjoint index sets and $p, q, r, s$ pairwise disjoint index sets with $a \cap (p \cup r) = \varnothing$ and $b \cap (q \cup s) = \varnothing$.
Then the following factorization holds:
\begin{equation}
    \C{\lambda}{b \cup p \cup r}{a \cup q \cup s}
    +
    \eta
    \C{\lambda}{(a \setminus q) \cup p \cup s}{(b \setminus p) \cup q \cup r}
    =
    \C{\eta \lambda}{p}{q}
    \C{\eta}{(b \setminus p) \cup (r\setminus b)}{(a \setminus q) \cup (s \setminus a)}
    \label{eq:ConSum4}
\end{equation}
\end{lemma}

\begin{proof}
As before, we expand both controls and split $a \cup q \cup s = (a \setminus q) \cup q \cup (s \setminus a)$ and $b \cup p \cup r = (b \setminus p) \cup p \cup (r \setminus b)$ into disjoint parts.
Factoring out $\prod_{q} n_i \prod_{p} \bar n_i$ and $\prod_{p} n_i \prod_{q} \bar n_i$ yields the two controls.
\begin{align*}
    &
    \C{\lambda}{b \cup p \cup r}{a \cup q \cup s}
    +
    \eta
    \C{\lambda}{(a \setminus q) \cup p \cup s}{(b \setminus p) \cup q \cup r}
    \\
    &=
    \prod_{a \setminus q} n_i \prod_{q} n_i \prod_{s \setminus a} n_i
    \prod_{b \setminus p} \bar n_i \prod_{p} \bar n_i \prod_{r\setminus b} \bar n_i
    + \lambda
    \prod_{b \setminus p} n_i \prod_{p} n_i \prod_{r \setminus b} n_i
    \prod_{a \setminus q} \bar n_i \prod_{q} \bar n_i \prod_{s \setminus a} \bar n_i
    \\
    &+ \eta
    \left[
    \prod_{b \setminus p} n_i \prod_{q} n_i \prod_{r \setminus b} n_i
    \prod_{a \setminus q} \bar n_i \prod_{p} \bar n_i \prod_{s\setminus a} \bar n_i
    + \lambda
    \prod_{a \setminus q} n_i \prod_{p} n_i \prod_{s \setminus a} n_i
    \prod_{b \setminus p} \bar n_i \prod_{q} \bar n_i \prod_{r \setminus b} \bar n_i
    \right]
    \\
    &=
    \prod_{q} n_i \prod_{p} \bar n_i
    \left[
    \prod_{a \setminus q} n_i \prod_{s \setminus a} n_i
    \prod_{b \setminus p} \bar n_i \prod_{r\setminus b} \bar n_i
    + \eta
    \prod_{b \setminus p} n_i \prod_{r \setminus b} n_i
    \prod_{a \setminus q} \bar n_i \prod_{s\setminus a} \bar n_i
    \right] \\
    &+ \lambda
    \prod_{p} n_i \prod_{q} \bar n_i
    \left[
    \prod_{b \setminus p} n_i \prod_{r \setminus b} n_i
    \prod_{a \setminus q} \bar n_i \prod_{s \setminus a} \bar n_i
    + \eta
    \prod_{a \setminus q} n_i \prod_{s \setminus a} n_i
    \prod_{b \setminus p} \bar n_i \prod_{r \setminus b} \bar n_i
    \right]
    \\
    &=
    \left[
    \prod_{q} n_i \prod_{p} \bar n_i
    + \eta \lambda
    \prod_{p} n_i \prod_{q} \bar n_i
    \right]
    \left[
    \prod_{a \setminus q} n_i \prod_{s \setminus a} n_i
    \prod_{b \setminus p} \bar n_i \prod_{r\setminus b} \bar n_i
    + \eta
    \prod_{b \setminus p} n_i \prod_{r \setminus b} n_i
    \prod_{a \setminus q} \bar n_i \prod_{s\setminus a} \bar n_i
    \right]
    \\
    &= \C{\eta \lambda}{p}{q} \C{\eta}{(b \setminus p) \cup (r\setminus b)}{(a \setminus q) \cup (s \setminus a)}
\end{align*}
\end{proof}

\end{subequations}

During the proofs, we frequently accumulate $\lambda$-factors (cf.~Eq.~\eqref{eq:ExcToConMaj}) and (anti-)commutation factors $\eta$ (cf.~Lemma~\ref{lem:MajConSwap}) from decomposing or reassembling excitation operators. In Lemma~\ref{lemma:SignRule}, we introduce a useful identity that is frequently employed to cancel such factors $\lambda$ and $\eta$.
\begin{lemma}[$\lambda$-Product Rule]
\label{lemma:SignRule}
Let $a,b,p,q$ be index sets with $a\cap b = \varnothing$, $p \cap q = \varnothing$ and $(a \cap p) \cup (b \cap q) = \varnothing$, then the parameters $\lambda$ from the excitation decomposition in Eq.~\eqref{eq:ExcToConMaj} and the commutation parameter $\ETA{a,p}{b,q}$ are related via
\begin{equation}
    - \LA{a}{b} \LA{p}{q}  \LA{(a \setminus q) \cup (p \setminus b)}{(b \setminus p) \cup (q \setminus a)} \ETA{a, p}{b, q} = 1.
    \label{eq:SignRule}
\end{equation}
\end{lemma}

\begin{proof}
The proof works by taking the definitions of the $\lambda$'s and manipulating the expression to obtain $\eta$.
\begin{align*}
    & \LA{a}{b} \LA{p}{q}  \LA{(a \setminus q) \cup (p \setminus b)}{(b \setminus p) \cup (q \setminus a)}
    \\
    &=
    (-1)^{
     |a||b| + \lfloor \frac{|a|}{2} \rfloor + \lfloor \frac{|b|}{2} \rfloor
     +
     |p||q| + \lfloor \frac{|p|}{2} \rfloor + \lfloor \frac{|q|}{2} \rfloor +
     |(a \setminus q) \cup (p \setminus b)||(b \setminus p) \cup (q \setminus a)| + \lfloor \frac{|(a \setminus q) \cup (p \setminus b)|}{2} \rfloor + \lfloor \frac{|(b \setminus p) \cup (q \setminus a)|}{2} \rfloor}
    \\
    &=
    (-1)^{
    |a||b| + \lfloor \frac{|a|}{2} \rfloor + \lfloor \frac{|b|}{2} \rfloor
    +
    |p||q| + \lfloor \frac{|p|}{2} \rfloor + \lfloor \frac{|q|}{2} \rfloor +
     (|a \setminus q| + |p \setminus b|)(|b \setminus p| + |q \setminus a|) + \lfloor \frac{|a \setminus q| + |p \setminus b|}{2} \rfloor + \lfloor \frac{|b \setminus p| + |q \setminus a|}{2} \rfloor}
    \\
    &=
    (-1)^{
    (|a\setminus q| + |a \cap q|)(|b \setminus p| + |b \cap p|) + \lfloor \frac{|a\setminus q| + |a \cap q|}{2} \rfloor + \lfloor \frac{|b \setminus p| + |b \cap p|}{2} \rfloor
    +
    (|p \setminus b| + |b \cap p|)(|q \setminus a| + |a \cap q|) + \lfloor \frac{|p \setminus b| + |b \cap p|}{2} \rfloor + \lfloor \frac{|q \setminus a| + |a \cap q|}{2} \rfloor
    }
    \\
    &\times
    (-1)^{
    (|a \setminus q| + |p \setminus b|)(|b \setminus p| + |q \setminus a|) + \lfloor \frac{|a \setminus q| + |p \setminus b|}{2} \rfloor + \lfloor \frac{|b \setminus p| + |q \setminus a|}{2} \rfloor
    }
    \\
    &=
    (-1)^{
    |a \setminus q||q \setminus a| + |b \setminus p||p \setminus b| + |a \cap q|(|b \setminus p| + |p \setminus b|) + |b \cap p|(|a \setminus q| + |q \setminus a|)
    }
    \\
    &\times (-1)^{
    \frac{|a\setminus q|^2 - |a\setminus q| + 2|a\setminus q||a \cap q| + |a \cap q|^2- |a \cap q| + |b\setminus p|^2 - |b\setminus p| + 2|b\setminus p||b \cap p| + |b \cap p|^2- |b \cap p|}{2}
    }
    \\
    &\times (-1)^{
    \frac{
    |q\setminus a|^2 - |q\setminus a| + 2|q\setminus a||a \cap q| + |a \cap q|^2- |a \cap q| + |p\setminus b|^2 - |p\setminus b| + 2|p\setminus b||b \cap p| + |b \cap p|^2- |b \cap p|
    }{2}
    }
    \\
    &\times (-1)^{
    \frac{
    |a \setminus q|^2 - |a \setminus q| + 2 |a \setminus q||p \setminus b| + |p \setminus b|^2 - |p \setminus b|
    +
    |b \setminus p|^2 - |b \setminus p| + 2|b \setminus p||q \setminus a| + |q \setminus a|^2 - |q \setminus a|
    }{2}
    }
    \\
    &=
    (-1)^{
    |a \setminus q||q \setminus a| + |b \setminus p||p \setminus b| + |a \cap q||b \Delta p| + |b \cap p||a \Delta q|
    }
    \\
    &\times (-1)^{|a\setminus q|^2 - |a\setminus q| + |q\setminus a|^2 - |q\setminus a| + |a \cap q|^2- |a \cap q| + |b\setminus p|^2 - |b\setminus p| + |p\setminus b|^2 - |p\setminus b| + |b \cap p|^2- |b \cap p|
    +
    |a\cap q||a \Delta q| + |b \cap p||b \Delta p| + |a \setminus q||p \setminus b| + |b \setminus p||q \setminus a|
    }
    \\
    &= (-1)^{
    |a \setminus q||q \setminus a| + |b \setminus p||p \setminus b| + |a \cap q||b \Delta p| + |b \cap p||a \Delta q| + |a\cap q||a \Delta q| + |b \cap p||b \Delta p| + |a \setminus q||p \setminus b| + |b \setminus p||q \setminus a|
    }
    \\
    &= (-1)^{
    (|a \setminus q|+|b \setminus p|)(|q \setminus a| + |p \setminus b|) + (|a \cap q|+|b \cap p|)(|a \Delta q| + |b \Delta p|)
    }
    \\
    &= (-1)^{
    (|a|+ |b|)(|q| + |p|) + (|a \cap q|+|b \cap p|)
    }
    \\
    &= - \ETA{a, p}{b, q}
\end{align*}
\end{proof}

When contracting a control-string with a generator, we frequently encounter products of $\lambda$-factors $\prod_n \LA{p_n}{q_n}$, which we can then relate to the flattened $\LA{p}{q}$ and the Majorana-parity of the reversal $\MU{\GAS{p}{q}}{\GAS[\leftarrow]{p}{q}}$ (cf.~Definition~\ref{def:majorana_parity}) by using Lemma~\ref{lem:LambdaProduct}.
\begin{lemma}[\texorpdfstring{$\bm{\lambda}$}{lambda}-String Product Rule]
\label{lem:LambdaProduct}
Let $p_1, q_1, \dots, p_N, q_N$ be pairwise disjoint index sets, and $p = \bigcup_n p_n$, $q = \bigcup_n q_n$.
Then the parameters $\lambda$ from Eq.~\eqref{eq:ExcToConMaj} satisfy
\begin{equation}
    \prod_{n} \LA{p_n}{q_n} = \LA{p}{q}~\MU{\GAS{p}{q}}{\GAS[\leftarrow]{p}{q}} = \LA{p}{q} (-1)^{\frac{(|p|+|q|)^2 - \sum_n (|p_n|+|q_n|)^2}{2}},
    \label{eq:LambdaProduct}
\end{equation}
where $\GAS{p}{q}$ and $\GAS[\leftarrow]{p}{q}$ are defined in Definition~\ref{def:majorana_string_string}, and $\MU{\cdot}{\cdot}$ in Definition~\ref{def:majorana_parity}.
Here and below, for two products $A$ and $B$ of the same Majorana operators, $\MU{A}{B} \in \{\pm 1\}$ denotes the sign with $A = \MU{A}{B}\, B$.
\end{lemma}
\begin{proof}
We insert the definition of $\lambda$, use $(-1)^{\lfloor n/2 \rfloor} = (-1)^{n(n-1)/2}$, and express the sums over $n$ in terms of $|p| = \sum_n |p_n|$ and $|q| = \sum_n |q_n|$.
The remaining sign is the one from reversing the order of the disjoint Majorana-strings $\GA{p_n}{q_n}$, each of which contains $|p_n|+|q_n|$ Majorana operators.
\begin{align*}
    \prod_{n} \LA{p_n}{q_n}
    &=
    \prod_n (-1)^{|p_n||q_n| + \lfloor \frac{|p_n|}{2} \rfloor + \lfloor \frac{|q_n|}{2}
    \rfloor}
    \\
    &=
    (-1)^{\sum_n |p_n||q_n| + \lfloor \frac{|p_n|}{2} \rfloor + \lfloor \frac{|q_n|}{2}\rfloor}
    \\
    &=
    (-1)^{\sum_n |p_n||q_n| + \frac{|p_n|^2 - |p_n| + |q_n|^2 - |q_n|}{2}}
    \\
    &=
    (-1)^{(\sum_n |p_n|)(\sum_n |q_n|) - \sum_{n\neq m} |p_n||q_m| + \frac{(\sum_n |p_n|)^2 - \sum_{n \neq m} |p_n||p_m| -  \sum_n |p_n| + (\sum_n |q_n|)^2 - \sum_{n \neq m} |q_n||q_m| - \sum_n |q_n|}{2}}
    \\
    &=
    (-1)^{(\sum_n |p_n|)(\sum_n |q_n|) + \frac{(\sum_n |p_n|)^2 -  \sum_n |p_n|}{2} + \frac{(\sum_n |q_n|)^2 - \sum_n |q_n|}{2}
    - \sum_{n\neq m} |p_n||q_m| - \frac{\sum_{n \neq m} |p_n||p_m| + |q_n||q_m|}{2}}
    \\
    &=
    \LA{p}{q} (-1)^{-\sum_{n < m} |p_n||q_m| + |q_n||p_m| + |p_n||p_m| + |q_n||q_m|}
    \\
    &=
    \LA{p}{q} (-1)^{-\sum_{n < m} (|p_n|+|q_n|)(|p_m|+|q_m|)}
    \\
    &=
    \LA{p}{q} \MU{\GA{p_1}{q_1} \GA{p_2}{q_2} \cdots \GA{p_N}{q_N}}{\GA{p_N}{q_N} \cdots \GA{p_2}{q_2} \GA{p_1}{q_1}}
    \\
    &=
    \LA{p}{q}~\MU{\GAS{p}{q}}{\GAS[\leftarrow]{p}{q}}
    \\
    &=
    \LA{p}{q} (-1)^{-\frac{\left(\sum_n |p_n|+|q_n|\right)^2 - \sum_n (|p_n|+|q_n|)^2}{2}}
    \\
    &=
    \LA{p}{q} (-1)^{-\frac{\left(|p|+|q|\right)^2 - \sum_n (|p_n|+|q_n|)^2}{2}}
\end{align*}
\end{proof}

\subsection{Propagation of Control-Excitation-Strings} \label{app:propagation_strings}

To derive the backpropagation equations, we revisit the Heisenberg evolution (cf.~Appendix~\ref{app:excitationsolve}) of an arbitrary observable $H$ through some fermionic excitation generated by $\G{\sigma}{a}{b}$, and specify the observable by some arbitrary control-excitation-string $H = \GS{\alpha'}{p'}{q'} \CS{\beta'}{r'}{s'}$. We are hence concerned with either the Heisenberg evolution or quantum imaginary time evolution, which we can subsume under $e^{+i\theta \G{\sigma}{a}{b}} \GS{\alpha'}{p'}{q'} \CS{\beta'}{r'}{s'} e^{\pm i\theta \G{\sigma}{a}{b}}$ up to a substitution $\theta \to i \theta$, as outlined in Appendix~\ref{app:excitationsolve}.

Without loss of generality, we may assume that the controlled-excitation-string $\GS{\alpha'}{p'}{q'} \CS{\beta'}{r'}{s'}$ can be decomposed into a part $\GS{\alpha}{p}{q}  \CS{\beta}{r}{s}$ where every excitation and control overlaps with the generator $\G{\sigma}{a}{b}$, and a second part $\GS{\alpha''}{p''}{q''}  \CS{\beta''}{r''}{s''}$ which does not overlap, i.e., all its index sets are disjoint from $a \cup b$.
\begin{align}
    \GS{\alpha'}{p'}{q'} \CS{\beta'}{r'}{s'} = \zeta \GS{\alpha}{p}{q}  \CS{\beta}{r}{s} \times \GS{\alpha''}{p''}{q''}  \CS{\beta''}{r''}{s''}
\end{align}
We note that the reordering of $\GS{\alpha'}{p'}{q'}$ into $\GS{\alpha}{p}{q} \GS{\alpha''}{p''}{q''}$ may induce a minus sign in case of particle-number violating excitations. The sign $\zeta \in \{\pm 1\}$ collects this reordering sign and the signs from orienting the elements.
Since $\zeta$ is a global prefactor, we omit it in the following.

Hence, for the Heisenberg evolution of the control-excitation-string, we can use Eq.~\eqref{eq:DisjointExp} for each of its non-overlapping elements, i.e.,
\begin{align*}
    e^{+i\theta \G{\sigma}{a}{b}} \GS{\alpha}{p}{q}  \CS{\beta}{r}{s} \GS{\alpha''}{p''}{q''}  \CS{\beta''}{r''}{s''} e^{\pm i\theta \G{\sigma}{a}{b}}
    = e^{+i\theta \G{\sigma}{a}{b}} \GS{\alpha}{p}{q} \CS{\beta}{r}{s}  e^{\mp i\ETA{a, p''}{b,q''}\theta \G{\sigma}{a}{b}} \GS{\alpha''}{p''}{q''}  \CS{\beta''}{r''}{s''},
\end{align*}
such that the non-trivial part of the derivation boils down to computing $e^{+i\theta \G{\sigma}{a}{b}} \GS{\alpha}{p}{q} \CS{\beta}{r}{s} e^{\pm i\theta \G{\sigma}{a}{b}}$.
Here, the signs of the individual elements multiply to $\prod_n (-\ETA{a, p_n''}{b, q_n''}) = (-1)^{(|a|+|b|)(|p''|+|q''|)} = -\ETA{a,p''}{b, q''}$, since none of their index sets overlap with $a \cup b$.
Since $\mp\ETA{a,p''}{b, q''}$ is again one of the two signs, it suffices to derive the four terms for $H = \GS{\alpha}{p}{q} \CS{\beta}{r}{s}$ and both signs $\pm$ of the right unitary.
For the full string, one inserts the effective sign $\mp\ETA{a,p''}{b, q''}$ in place of $\pm$ and multiplies by $\GS{\alpha''}{p''}{q''}  \CS{\beta''}{r''}{s''}$ from the right.
For a particle-number preserving remainder, $|p''|+|q''|$ is even, such that $\ETA{a,p''}{b,q''} = -1$ and the sign does not change.

We note one particular edge case, namely an observable none of whose elements overlaps with the generator.
Then the reduced string is empty, and the evolution reduces to $e^{+i\theta \G{\sigma}{a}{b}} e^{\mp i\ETA{a,p''}{b,q''}\theta \G{\sigma}{a}{b}} \GS{\alpha''}{p''}{q''} \CS{\beta''}{r''}{s''}$, where the generator commutes with the observable if $(|a|+|b|)(|p''|+|q''|)$ is even, e.g., for a particle-number preserving generator or observable, and anticommutes with it otherwise.
If the effective sign $\mp\ETA{a,p''}{b,q''}$ is $-$, i.e., for a commuting generator in real-time evolution or an anticommuting one in imaginary-time evolution, the two exponentials cancel and the observable does not change.
If it is $+$, i.e., for an anticommuting generator in real-time evolution or a commuting one in imaginary-time evolution, the evolved observable is $e^{2i\theta \G{\sigma}{a}{b}} H$ instead of $H$.
Its operator strings follow directly from the Euler formula of Eq.~\eqref{eq:euler_pm} with $\theta$ replaced by $2\theta$, i.e., $e^{2i\theta \G{\sigma}{a}{b}} H = H + i\sin(2\theta)\G{\sigma}{a}{b} H + (\cos(2\theta)-1)\C{+}{a}{b} H$, where $(\G{\sigma}{a}{b})^2=\C{+}{a}{b}$, and after the substitution $\theta \to i\theta$ for imaginary-time evolution, $e^{-2\theta \G{\sigma}{a}{b}} H = H - \sinh(2\theta)\G{\sigma}{a}{b} H + (\cosh(2\theta)-1)\C{+}{a}{b} H$.
Since the index sets are disjoint, these products are again control-excitation-strings.

From here on, $H$ denotes the reduced string, every element of which overlaps with the generator.
Furthermore, we fix the orientation of every overlapping excitation and control with respect to the generator $\G{\sigma}{a}{b}$.
Using $\G{\alpha_n}{p_n}{q_n} = \alpha_n (-1)^{|p_n||q_n|}\G{\alpha_n}{q_n}{p_n}$ and $\C{\beta_l}{r_l}{s_l} = \beta_l \C{\beta_l}{s_l}{r_l}$, we choose the orientation such that the lower index set $a$ of the generator only overlaps with upper index sets of the string, and its upper index set $b$ only with lower index sets, i.e., $a \cap (p \cup r) = \varnothing$ and $b \cap (q \cup s) = \varnothing$.
We refer to this as \emph{cross pairing}, as opposed to \emph{parallel pairing}, where lower (upper) indices of the generator overlap with lower (upper) indices of the string.
All theorems and proofs below assume cross pairing, which is used, e.g., when simplifying $p \setminus (a \cup b) = p \setminus b$ after applying Eq.~\eqref{eq:MajConSwap}, and in the sign rule~\eqref{eq:SignRule}.
An overlap cannot be brought into this form only if a single index set of an excitation or control overlaps with both $a$ and $b$, or if both of its index sets overlap with $a$ (or both with $b$).
In these cases, following Theorem~\ref{theorem:Annihilation}, the excitation generator annihilates the control-excitation-string from both sides, $\G{\sigma}{a}{b} H = H \G{\sigma}{a}{b} = 0$, such that $e^{+i\theta \G{\sigma}{a}{b}} H e^{\pm i\theta \G{\sigma}{a}{b}} = H$ and all four terms below vanish for both signs. Note that this is stronger than commutation which would only give $e^{+i\theta \G{\sigma}{a}{b}} H e^{- i\theta \G{\sigma}{a}{b}} = H$.

The theorems and proofs below distinguish three cases:
\begin{itemize}
    \item \textit{Case 1:} The index sets of the excitation generator $\G{\sigma}{a}{b}$ are fully covered by the index sets of the overlapping excitation-string $\GS{\alpha}{p}{q}$, that is $a \subseteq q$ and $b \subseteq p$. Then no control can overlap with the generator, i.e., $r=s=\varnothing$ and hence $H = \GS{\alpha}{p}{q}\CS{\beta}{\varnothing}{\varnothing} = \GS{\alpha}{p}{q}\mathbbold{1} = \GS{\alpha}{p}{q}$.
    \item \textit{Case 2:} Only controls overlap with the excitation generator, i.e., $p=q=\varnothing$ and hence $H = \GS{\alpha}{\varnothing}{\varnothing}\CS{\beta}{r}{s} = \mathbbold{1}\CS{\beta}{r}{s} = \CS{\beta}{r}{s}$.
    \item \textit{Case 3:} The excitation generator $\G{\sigma}{a}{b}$ is not fully covered by the excitation-string $\GS{\alpha}{p}{q}$, i.e.,~$a \subsetneq q$ or $b \subsetneq p$. This can happen for observables where the excitation generator only overlaps with an excitation-string, i.e.,~$H = \GS{\alpha}{p}{q}$, or those where an overlap occurs with both an excitation- and control-string, i.e.~$H = \GS{\alpha}{p}{q} \CS{\beta}{r}{s}$. We will see that both cases are always consistently described by one equation when assuming that $\beta=1$ for $r=s=\varnothing$, therefore we do not split into a fourth case.
\end{itemize}
Each of the following theorems treats one of the four terms of the propagation formula derived in Appendix~\ref{app:excitationsolve}.

\begin{theorem}[$\sin(2\theta)$ Term]
Let $\G{\sigma}{a}{b}$ be an excitation generator and $H$ be an overlapping excitation-string $\GS{\alpha}{p}{q}$, an overlapping control-string $\CS{\beta}{r}{s}$, or an overlapping control-excitation-string $\GS{\alpha}{p}{q} \CS{\beta}{r}{s}$, oriented as above.
Then the $\sin(2\theta)$ term of $e^{+i\theta \G{\sigma}{a}{b}} H e^{\pm i\theta \G{\sigma}{a}{b}}$ is given by
\begin{align}
    &\frac{i}{2}
    \left[
    \G{\sigma}{a}{b} H \G{\sigma}{a}{b}, \G{\sigma}{a}{b}
    \right]_\pm
    \\
    &=
    \frac{1}{2}
    \left\{
    \begin{array}{lll}
    i^{1+\Theta(-\sigma) + \sum_n\Theta(-\alpha_n) - \Theta(\mp \sigma \alpha \MU{\GAS{p}{q}}{\GAS[\leftarrow]{p}{q}})}
    \MU{\GA{a}{b}\GAS{p}{q}}{\GA{p \setminus b}{q \setminus a}}
    &
    \G{\pm \sigma \alpha \MU{\GAS{p}{q}}{\GAS[\leftarrow]{p}{q}}}{p \setminus b}{q \setminus a}
    \C{\mp \ETA{a,p}{b,q}}{a}{b}
    & \quad \textrm{if $a \subseteq q$ and $b \subseteq p$},
    \nonumber
    \\
    i^{1+\Theta(-\sigma)-\Theta(\mp \sigma)}
    &
    \G{\pm \sigma}{a}{b}
    \C{\pm \beta}{r \setminus b}{s \setminus a}
    & \quad \textrm{if $p = \varnothing$ and $q = \varnothing$},
    \\
    0
    &
    & \quad \textrm{else.}
    \end{array}
    \right\}.
\end{align}
For particle number preserving excitation generators $\G{\sigma}{a}{b}$ and excitation-strings $\GS{\alpha}{p}{q}$, the result can be further simplified using $\MU{\GAS{p}{q}}{\GAS[\leftarrow]{p}{q}}=1$.
\end{theorem}

\begin{proof}
\textbf{The $i[GHG, G]_\pm$ term:}
We start by deriving a general expression for the $i[GHG, G]$ term, which we then further simplify based on the three different cases. For a cross-pairing control-excitation-string, we can write:
\begin{align*}
    &i\left[\G{\sigma}{a}{b} \GS{\alpha}{p}{q}  \CS{\beta}{r}{s} \G{\sigma}{a}{b}, \G{\sigma}{a}{b} \right]_\pm
    \\
    &=
    i
    \left[
    \G{\sigma}{a}{b}\GS{\alpha}{p}{q}  \CS{\beta}{r}{s} \C{+}{a}{b}
    \pm
    \C{+}{a}{b} \GS{\alpha}{p}{q}  \CS{\beta}{r}{s} \G{\sigma}{a}{b}
    \right]
    \\
    \overset{\eqref{eq:ExcToConMaj}}&{=}
    i^{1+\Theta(-\sigma) + \sum_n\Theta(-\alpha_n)}
    \left[
    \C{\sigma \LA{a}{b}}{a}{b} \GA{a}{b} \CS{\alpha \LA{p}{q}}{p}{q} \GAS{p}{q} \CS{\beta}{r}{s} \C{+}{a}{b}
    \pm
    \C{+}{a}{b} \CS{\alpha \LA{p}{q}}{p}{q}\GAS{p}{q} \CS{\beta}{r}{s} \C{\sigma \LA{a}{b}}{a}{b} \GA{a}{b}
    \right]
    \\
    \overset{\eqref{eq:MajConSwap}}&{=}
    i^{1+\Theta(-\sigma) + \sum_n\Theta(-\alpha_n)}
    \left[
    \C{\sigma \LA{a}{b}}{a}{b} \CS{\alpha \LA{p}{q}}{(p\setminus \textit{b}) \cup (q \cap \textit{a})}{(q \setminus \textit{a}) \cup (p \cap \textit{b})} \CS{\beta}{(r\setminus \textit{b}) \cup (s \cap \textit{a})}{(s \setminus \textit{a}) \cup (r \cap \textit{b})} \C{+}{(a \setminus q) \cup (b \cap p)}{(b \setminus p) \cup (a \cap q)} \GA{a}{b} \GAS{p}{q}
    \pm
    \C{+}{a}{b} \CS{\alpha \LA{p}{q}}{p}{q} \CS{\beta}{r}{s} \C{\sigma \LA{a}{b}}{(a\setminus q) \cup (b \cap p)}{(b \setminus p) \cup (a \cap q)} \GAS{p}{q} \GA{a}{b}
    \right]
    \\
    \overset{\eqref{eq:MajSwap}}&{=}
    i^{1+\Theta(-\sigma) + \sum_n\Theta(-\alpha_n)}
    \left[
    \C{\sigma \LA{a}{b}}{a}{b} \CS{\alpha \LA{p}{q}}{(p\setminus \textit{b}) \cup (q \cap \textit{a})}{(q \setminus \textit{a}) \cup (p \cap \textit{b})} \CS{\beta}{(r\setminus \textit{b}) \cup (s \cap \textit{a})}{(s \setminus \textit{a}) \cup (r \cap \textit{b})} \C{+}{(a \setminus q) \cup (b \cap p)}{(b \setminus p) \cup (a \cap q)}
    \mp \ETA{a, p}{b, q}
    \C{+}{a}{b} \CS{\alpha \LA{p}{q}}{p}{q} \CS{\beta}{r}{s} \C{\sigma \LA{a}{b}}{(a\setminus q) \cup (b \cap p)}{(b \setminus p) \cup (a \cap q)}
    \right] \GA{a}{b} \GAS{p}{q}
    \\
    \overset{\eqref{eq:majorana_parity}}&{=}
    i^{1+\Theta(-\sigma) + \sum_n\Theta(-\alpha_n)}
    \MU{\GAS{p}{q}}{\GA{p}{q}}
    \left[
    \C{\sigma \LA{a}{b}}{a}{b} \CS{\alpha \LA{p}{q}}{(p\setminus \textit{b}) \cup (q \cap \textit{a})}{(q \setminus \textit{a}) \cup (p \cap \textit{b})} \CS{\beta}{(r\setminus \textit{b}) \cup (s \cap \textit{a})}{(s \setminus \textit{a}) \cup (r \cap \textit{b})} \C{+}{(a \setminus q) \cup (b \cap p)}{(b \setminus p) \cup (a \cap q)}
    \mp \ETA{a, p}{b, q}
    \C{+}{a}{b} \CS{\alpha \LA{p}{q}}{p}{q} \CS{\beta}{r}{s} \C{\sigma \LA{a}{b}}{(a\setminus q) \cup (b \cap p)}{(b \setminus p) \cup (a \cap q)}
    \right] \GA{a}{b} \GA{p}{q}.
\end{align*}

\textit{Case 1:} The cross-overlapping observable is an excitation-string $H=\GS{\alpha}{p}{q}$, and the index sets of the excitation generator $\G{\sigma}{a}{b}$ are fully contained within the excitation-string, i.e.,~$a \subseteq q$ and $b \subseteq p$.
Consequently, we have $r=s=\varnothing$ such that $\CS{\beta}{(r\setminus \textit{b}) \cup (s \cap \textit{a})}{(s \setminus \textit{a}) \cup (r \cap \textit{b})} = \CS{\beta}{r}{s} = \mathbbold{1}$:
\begin{align*}
    i\left[\G{\sigma}{a}{b} \GS{\alpha}{p}{q} \G{\sigma}{a}{b}, \G{\sigma}{a}{b} \right]_\pm
    &=
    i^{1+\Theta(-\sigma) + \sum_n\Theta(-\alpha_n)}
    \MU{\GAS{p}{q}}{\GA{p}{q}}
    \left[
    \C{\sigma \LA{a}{b}}{a}{b} \CS{\alpha \LA{p}{q}}{(p\setminus \textit{b}) \cup (q \cap \textit{a})}{(q \setminus \textit{a}) \cup (p \cap \textit{b})}
    \C{+}{(a \setminus q) \cup (b \cap p)}{(b \setminus p) \cup (a \cap q)}
    \mp \ETA{a, p}{b, q}
    \C{+}{a}{b} \CS{\alpha \LA{p}{q}}{p}{q} \C{\sigma \LA{a}{b}}{(a\setminus q) \cup (b \cap p)}{(b \setminus p) \cup (a \cap q)}
    \right] \GA{a}{b} \GA{p}{q}
    \\
    \xrightarrow{a \subseteq q \textrm{ and } b \subseteq p}
    &=
    i^{1+\Theta(-\sigma) + \sum_n\Theta(-\alpha_n)}
    \MU{\GAS{p}{q}}{\GA{p}{q}}
    \left[
    \C{\sigma \LA{a}{b}}{a}{b} \CS{\alpha \LA{p}{q}}{(p\setminus \textit{b}) \cup (q \cap \textit{a})}{(q \setminus \textit{a}) \cup (p \cap \textit{b})}
    \C{+}{b}{a}
    \mp \ETA{a, p}{b, q}
    \C{+}{a}{b} \CS{\alpha \LA{p}{q}}{p}{q} \C{\sigma \LA{a}{b}}{b}{a}
    \right] \GA{a}{b} \GA{p}{q}
    \\
    \overset{\eqref{eq:ConFus}}&{=}
    i^{1+\Theta(-\sigma) + \sum_n\Theta(-\alpha_n)}
    \MU{\GAS{p}{q}}{\GA{p}{q}}
    \left[
    \C{\sigma \alpha \LA{a}{b} \LA{p}{q} \MU{\GAS{p}{q}}{\GAS[\leftarrow]{p}{q}}}{(p \setminus b) \cup a}{(q \setminus a) \cup b}
    \mp \ETA{a, p}{b, q}
    \C{\sigma \alpha \LA{a}{b} \LA{p}{q} \MU{\GAS{p}{q}}{\GAS[\leftarrow]{p}{q}}}{p}{q}
    \right]
    \GA{a}{b} \GA{p}{q}
    \\
    \overset{\eqref{eq:ConSum1}}&{=}
    i^{1+\Theta(-\sigma) + \sum_n\Theta(-\alpha_n)}
    \MU{\GAS{p}{q}}{\GA{p}{q}}
    \MU{\GA{a}{b}\GA{p}{q}}{\GA{p \setminus b}{q \setminus a}}
    \C{\mp \ETA{a, p}{b, q}}{a}{b}
    \C{\mp \sigma \alpha \LA{a}{b} \LA{p}{q} \MU{\GAS{p}{q}}{\GAS[\leftarrow]{p}{q}} \ETA{a, p}{b, q}}{p \setminus b}{q \setminus a}
    \GA{p \setminus b}{q \setminus a}
    \\
    \overset{\eqref{eq:ConMajToExc}}&{=}
    i^{1+\Theta(-\sigma) + \sum_n\Theta(-\alpha_n) - \Theta(\pm \sigma \alpha \LA{a}{b} \LA{p}{q} \LA{p \setminus b}{q \setminus a} \MU{\GAS{p}{q}}{\GAS[\leftarrow]{p}{q}} \ETA{a, p}{b, q})}
    \MU{\GA{a}{b} \GAS{p}{q}}{\GA{p \setminus b}{q \setminus a}}
    \G{\mp \sigma \alpha \LA{a}{b} \LA{p}{q} \LA{p \setminus b}{q \setminus a} \MU{\GAS{p}{q}}{\GAS[\leftarrow]{p}{q}} \ETA{a, p}{b, q}}{p \setminus b}{q \setminus a}
    \C{\mp \ETA{a,p}{b,q}}{a}{b}
    \\
    \overset{\eqref{eq:SignRule}}&{=}
    i^{1+\Theta(-\sigma) + \sum_n\Theta(-\alpha_n) - \Theta(\mp \sigma \alpha \MU{\GAS{p}{q}}{\GAS[\leftarrow]{p}{q}})}
    \MU{\GA{a}{b} \GAS{p}{q}}{\GA{p \setminus b}{q \setminus a}}
    \G{\pm \sigma \alpha \MU{\GAS{p}{q}}{\GAS[\leftarrow]{p}{q}}}{p \setminus b}{q \setminus a}
    \C{\mp \ETA{a,p}{b,q}}{a}{b}.
\end{align*}

\textit{Case 2:}
The cross-overlapping observable is a control-string $H=\CS{\beta}{r}{s}$.
Consequently, we have $p=q=\varnothing$ such that the control- and Majorana-strings related to the excitation become identities, i.e.,~$\CS{\alpha \LA{p}{q}}{(p\setminus \textit{b}) \cup (q \cap \textit{a})}{(q \setminus \textit{a}) \cup (p \cap \textit{b})} = \CS{\alpha \LA{p}{q}}{p}{q} = \GA{p}{q} = \mathbbold{1}$, and the scalars become one, i.e.,~$i^{\sum_n\Theta(-\alpha_n)} = \MU{\GAS{p}{q}}{\GA{p}{q}} = -\ETA{a,p}{b,q} = 1$:
\begin{align*}
    i\left[\G{\sigma}{a}{b} \CS{\beta}{r}{s} \G{\sigma}{a}{b}, \G{\sigma}{a}{b} \right]_\pm
    &=
    i^{1+\Theta(-\sigma)}
    \left[
    \C{\sigma \LA{a}{b}}{a}{b}
    \CS{\beta}{(r\setminus \textit{b}) \cup (s \cap \textit{a})}{(s \setminus \textit{a}) \cup (r \cap \textit{b})}
    \C{+}{a}{b}
    \pm
    \C{+}{a}{b} \CS{\beta}{r}{s} \C{\sigma \LA{a}{b}}{a}{b}
    \right] \GA{a}{b}
    \\
    \overset{\eqref{eq:ConFus}}&{=}
    i^{1+\Theta(-\sigma)}
    \left[
    \C{\sigma \beta \LA{a}{b}}{a \cup (r \setminus b)}{b \cup (s \setminus a)}
    \pm \beta
    \C{\sigma \beta \LA{a}{b}}{a \cup s}{b \cup r}
    \right]
    \GA{a}{b}
    \\
    \overset{\eqref{eq:ConSum2}}&{=}
    i^{1+\Theta(-\sigma)}
    \C{\pm \beta}{r \setminus b}{s \setminus a}\C{\pm \sigma \LA{a}{b}}{a}{b}
    \GA{a}{b}
    \\
    \overset{\eqref{eq:ConMajToExc}}&{=}
    i^{1+\Theta(-\sigma)-\Theta(\mp \sigma)}
    \G{\pm \sigma}{a}{b}
    \C{\pm \beta}{r \setminus b}{s \setminus a}.
\end{align*}
\textit{Case 3:}
The cross-overlapping observable is an excitation-string $H=\GS{\alpha}{p}{q}$ or a control-excitation-string $H=\GS{\alpha}{p}{q}\CS{\beta}{r}{s}$, and the index sets of the excitation generator $\G{\sigma}{a}{b}$ are not fully contained within the excitation-string, i.e.,~$a \subsetneq q$ or $b \subsetneq p$.
For $H=\GS{\alpha}{p}{q}\CS{\beta}{r}{s}$ we find that
\begin{align*}
    &i\left[\G{\sigma}{a}{b} \GS{\alpha}{p}{q}  \CS{\beta}{r}{s} \G{\sigma}{a}{b}, \G{\sigma}{a}{b} \right]_\pm
    \xrightarrow{a \subsetneq q \textrm{ or } b \subsetneq p}
    \overset{\eqref{eq:ConFus}}{=} 0,
\end{align*}
where we applied the control-fusion rule to the two products of the type $\C{\sigma \LA{a}{b}}{a}{b} \C{+}{(a \setminus q) \cup (b \cap p)}{(b \setminus p) \cup (a \cap q)} = \C{+}{a}{b} \C{\sigma \LA{a}{b}}{(a\setminus q) \cup (b \cap p)}{(b \setminus p) \cup (a \cap q)} = 0$. These products can only be non-zero if $a\subseteq q$ and $b\subseteq p$, which we already covered in case 1. We note that the result only depends on the excitation-string part, hence it does not matter whether $H=\GS{\alpha}{p}{q}$ or $H=\GS{\alpha}{p}{q}\CS{\beta}{r}{s}$.
\end{proof}

\begin{theorem}[$\sin(\theta)$ Term]
Let $\G{\sigma}{a}{b}$ be an excitation generator and $H$ be an overlapping excitation-string $\GS{\alpha}{p}{q}$, an overlapping control-string $\CS{\beta}{r}{s}$, or an overlapping control-excitation-string $\GS{\alpha}{p}{q} \CS{\beta}{r}{s}$, oriented as above.
Then the $\sin(\theta)$ term of $e^{+i\theta \G{\sigma}{a}{b}} H e^{\pm i\theta \G{\sigma}{a}{b}}$ is given by
\begin{align}
    &i\left[
    \G{\sigma}{a}{b}, H
    \right]_\pm
    - i\left[
    \G{\sigma}{a}{b} H \G{\sigma}{a}{b}, \G{\sigma}{a}{b}
    \right]_\pm
    \\
    &=
    \begin{adjustbox}{width=0.95\linewidth}$
    \left\{
    \begin{array}{lll}
    0
    & \textrm{if $a \subseteq q$ and $b \subseteq p$},
    \nonumber
    \\
    0
    & \textrm{if $p = \varnothing$ and $q = \varnothing$},
    \\
    i^{1+\Theta(-\sigma) + \sum_n\Theta(-\alpha_n) - \Theta(\mp \sigma \alpha \MU{\GAS{p}{q}}{\GAS[\leftarrow]{p}{q}})}
    \MU{\GA{a}{b}\GAS{p}{q}}{\GA{(a \setminus q) \cup (p \setminus b)}{(b \setminus p) \cup (q \setminus a)}}
    \G{\pm \sigma \alpha \MU{\GAS{p}{q}}{\GAS[\leftarrow]{p}{q}}}{(a \setminus q) \cup (p \setminus b)}{(b \setminus p) \cup (q \setminus a)}
    \C{\mp \beta \ETA{a,p}{b,q}}{(a \cap q) \cup (r \setminus b)}{(b \cap p) \cup (s \setminus a)}
    & \textrm{else.}
    \end{array}
    \right\}
    $
    \end{adjustbox}
    .
\end{align}
If in the third case the observable is $H=\GS{\alpha}{p}{q}$, the solution is obtained using $r=s=\varnothing$ and $\beta=1$.
For particle number preserving excitation generators $\G{\sigma}{a}{b}$ and excitation-strings $\GS{\alpha}{p}{q}$, the result can be further simplified using $\MU{\GAS{p}{q}}{\GAS[\leftarrow]{p}{q}}=1$.
\end{theorem}

\begin{proof}
\textbf{The $i[G, H]_\pm$ term:} We start by deriving a general expression for the $i[G, H]_\pm$ term, which we then further simplify based on the three different cases. The expressions for the $i[GHG, G]_\pm$ are already known from the previous theorem. For a cross-pairing control-excitation-string, we can write:
\begin{align*}
    i\left[\G{\sigma}{a}{b}, \GS{\alpha}{p}{q}  \CS{\beta}{r}{s} \right]_\pm
    &=
    i
    \left[
    \G{\sigma}{a}{b}\GS{\alpha}{p}{q}  \CS{\beta}{r}{s}
    \pm
    \GS{\alpha}{p}{q}  \CS{\beta}{r}{s} \G{\sigma}{a}{b}
    \right]
    \\
    \overset{\eqref{eq:ExcToConMaj}}&{=}
    i^{1+\Theta(-\sigma) + \sum_n\Theta(-\alpha_n)}
    \left[
    \C{\sigma \LA{a}{b}}{a}{b} \GA{a}{b} \CS{\alpha \LA{p}{q}}{p}{q} \GAS{p}{q} \CS{\beta}{r}{s}
    \pm
    \CS{\alpha \LA{p}{q}}{p}{q}\GAS{p}{q} \CS{\beta}{r}{s} \C{\sigma \LA{a}{b}}{a}{b} \GA{a}{b}
    \right]
    \\
    \overset{\eqref{eq:MajConSwap}}&{=}
    i^{1+\Theta(-\sigma) + \sum_n\Theta(-\alpha_n)}
    \left[
    \C{\sigma \LA{a}{b}}{a}{b} \CS{\alpha \LA{p}{q}}{(p\setminus \textit{b}) \cup (q \cap \textit{a})}{(q \setminus \textit{a}) \cup (p \cap \textit{b})} \CS{\beta}{(r\setminus \textit{b}) \cup (s \cap \textit{a})}{(s \setminus \textit{a}) \cup (r \cap \textit{b})} \GA{a}{b} \GAS{p}{q}
    \pm
    \CS{\alpha \LA{p}{q}}{p}{q} \CS{\beta}{r}{s} \C{\sigma \LA{a}{b}}{(a\setminus q) \cup (b \cap p)}{(b \setminus p) \cup (a \cap q)} \GAS{p}{q} \GA{a}{b}
    \right]
    \\
    \overset{\eqref{eq:MajSwap}}&{=}
    i^{1+\Theta(-\sigma) + \sum_n\Theta(-\alpha_n)}
    \left[
    \C{\sigma \LA{a}{b}}{a}{b} \CS{\alpha \LA{p}{q}}{(p\setminus \textit{b}) \cup (q \cap \textit{a})}{(q \setminus \textit{a}) \cup (p \cap \textit{b})} \CS{\beta}{(r\setminus \textit{b}) \cup (s \cap \textit{a})}{(s \setminus \textit{a}) \cup (r \cap \textit{b})}
    \mp \ETA{a, p}{b, q}
    \CS{\alpha \LA{p}{q}}{p}{q} \CS{\beta}{r}{s} \C{\sigma \LA{a}{b}}{(a\setminus q) \cup (b \cap p)}{(b \setminus p) \cup (a \cap q)}
    \right]
    \GA{a}{b} \GAS{p}{q}
    \\
    \overset{\eqref{eq:majorana_parity}}&{=}
    i^{1+\Theta(-\sigma) + \sum_n\Theta(-\alpha_n)}
    \MU{\GAS{p}{q}}{\GA{p}{q}}
    \left[
    \C{\sigma \LA{a}{b}}{a}{b} \CS{\alpha \LA{p}{q}}{(p\setminus \textit{b}) \cup (q \cap \textit{a})}{(q \setminus \textit{a}) \cup (p \cap \textit{b})} \CS{\beta}{(r\setminus \textit{b}) \cup (s \cap \textit{a})}{(s \setminus \textit{a}) \cup (r \cap \textit{b})}
    \mp \ETA{a, p}{b, q}
    \CS{\alpha \LA{p}{q}}{p}{q} \CS{\beta}{r}{s} \C{\sigma \LA{a}{b}}{(a\setminus q) \cup (b \cap p)}{(b \setminus p) \cup (a \cap q)}
    \right]
    \GA{a}{b} \GA{p}{q}.
\end{align*}
\textit{Case 1:}
The cross-overlapping observable is an excitation-string $H=\GS{\alpha}{p}{q}$, and the index sets of the excitation generator $\G{\sigma}{a}{b}$ are fully contained within the excitation-string, i.e.,~$a \subseteq q$ and $b \subseteq p$.
Consequently, we have $r=s=\varnothing$ such that $\CS{\beta}{(r\setminus \textit{b}) \cup (s \cap \textit{a})}{(s \setminus \textit{a}) \cup (r \cap \textit{b})} = \CS{\beta}{r}{s} = \mathbbold{1}$:
\begin{align*}
    i\left[\G{\sigma}{a}{b}, \GS{\alpha}{p}{q} \right]_\pm
    &=
    i^{1+\Theta(-\sigma) + \sum_n\Theta(-\alpha_n)}
    \MU{\GAS{p}{q}}{\GA{p}{q}}
    \left[
    \C{\sigma \LA{a}{b}}{a}{b} \CS{\alpha \LA{p}{q}}{(p\setminus \textit{b}) \cup (q \cap \textit{a})}{(q \setminus \textit{a}) \cup (p \cap \textit{b})}
    \mp \ETA{a, p}{b, q}
    \CS{\alpha \LA{p}{q}}{p}{q} \C{\sigma \LA{a}{b}}{(a\setminus q) \cup (b \cap p)}{(b \setminus p) \cup (a \cap q)}
    \right]
    \GA{a}{b} \GA{p}{q}
    \\
    \xrightarrow{a \subseteq q \textrm{ and } b \subseteq p}
    &=
    i^{1+\Theta(-\sigma) + \sum_n\Theta(-\alpha_n)}
    \MU{\GAS{p}{q}}{\GA{p}{q}}
    \left[
    \C{\sigma \LA{a}{b}}{a}{b} \CS{\alpha \LA{p}{q}}{(p\setminus \textit{b}) \cup (q \cap \textit{a})}{(q \setminus \textit{a}) \cup (p \cap \textit{b})}
    \mp \ETA{a, p}{b, q}
    \CS{\alpha \LA{p}{q}}{p}{q} \C{\sigma \LA{a}{b}}{b}{a}
    \right]
    \GA{a}{b} \GA{p}{q}
    \\
    \overset{\eqref{eq:ConFus}}&{=}
    i^{1+\Theta(-\sigma) + \sum_n\Theta(-\alpha_n)}
    \MU{\GAS{p}{q}}{\GA{p}{q}}
    \left[
    \C{\sigma \alpha \LA{a}{b} \LA{p}{q} \MU{\GAS{p}{q}}{\GAS[\leftarrow]{p}{q}}}{a \cup (p \setminus b)}{b \cup (q \setminus a)}
    \mp \ETA{a, p}{b, q}
    \C{\sigma \alpha \LA{a}{b} \LA{p}{q} \MU{\GAS{p}{q}}{\GAS[\leftarrow]{p}{q}}}{p}{q}
    \right]
    \GA{a}{b} \GA{p}{q}
    \\
    \overset{\eqref{eq:ConSum1}, \eqref{eq:ConMajToExc}}&{=}
    i^{1+\Theta(-\sigma) + \sum_n\Theta(-\alpha_n) - \Theta(\mp \sigma \alpha \MU{\GAS{p}{q}}{\GAS[\leftarrow]{p}{q}})}
    \MU{\GAS{p}{q}}{\GA{p}{q}}
    \MU{\GA{a}{b}\GA{p}{q}}{\GA{p \setminus b}{q \setminus a}}
    \G{\pm \sigma \alpha \MU{\GAS{p}{q}}{\GAS[\leftarrow]{p}{q}}}{p \setminus b}{q \setminus a}
    \C{\mp \ETA{a, p}{b, q}}{a}{b}
    \\
    \overset{\eqref{eq:majorana_parity}}&{=}
    i^{1+\Theta(-\sigma) + \sum_n\Theta(-\alpha_n) - \Theta(\mp \sigma \alpha \MU{\GAS{p}{q}}{\GAS[\leftarrow]{p}{q}})}
    \MU{\GA{a}{b}\GAS{p}{q}}{\GA{p \setminus b}{q \setminus a}}
    \G{\pm \sigma \alpha \MU{\GAS{p}{q}}{\GAS[\leftarrow]{p}{q}}}{p \setminus b}{q \setminus a}
    \C{\mp \ETA{a, p}{b, q}}{a}{b}.
\end{align*}
\textit{Case 2:}
The cross-overlapping observable is a control-string $H=\CS{\beta}{r}{s}$.
Consequently, we have $p=q=\varnothing$ such that the control- and Majorana-strings related to the excitation become identities, i.e.,~$\CS{\alpha \LA{p}{q}}{(p\setminus \textit{b}) \cup (q \cap \textit{a})}{(q \setminus \textit{a}) \cup (p \cap \textit{b})} = \CS{\alpha \LA{p}{q}}{p}{q} = \GA{p}{q} = \mathbbold{1}$, and the scalars become one, i.e.,~$i^{\sum_n\Theta(-\alpha_n)} = \MU{\GAS{p}{q}}{\GA{p}{q}} = -\ETA{a,p}{b,q} = 1$:
\begin{align*}
    i\left[\G{\sigma}{a}{b}, \CS{\beta}{r}{s} \right]_\pm
    &=
    i^{1+\Theta(-\sigma)}
    \left[
    \C{\sigma \LA{a}{b}}{a}{b} \CS{\beta}{(r\setminus \textit{b}) \cup (s \cap \textit{a})}{(s \setminus \textit{a}) \cup (r \cap \textit{b})}
    \pm
    \CS{\beta}{r}{s} \C{\sigma \LA{a}{b}}{a}{b}
    \right]
    \GA{a}{b}
    \\
    \overset{\eqref{eq:ConFus}}&{=}
    i^{1+\Theta(-\sigma)}
    \left[
    \C{\sigma \beta \LA{a}{b}}{a \cup (r \setminus b)}{b \cup (s \setminus a)}
    \pm \beta
    \C{\sigma \beta \LA{a}{b}}{a \cup s}{b \cup r}
    \right]
    \GA{a}{b}
    \\
    \overset{\eqref{eq:ConSum2}, \eqref{eq:ConMajToExc}}&{=}
    i^{1+\Theta(-\sigma)-\Theta(\mp \sigma)}
    \G{\pm \sigma}{a}{b}
    \C{\pm \beta}{r \setminus b}{s \setminus a}.
\end{align*}
\textit{Case 3:}
The cross-overlapping observable is an excitation-string $H=\GS{\alpha}{p}{q}$ or a control-excitation-string $H=\GS{\alpha}{p}{q}\CS{\beta}{r}{s}$, and the index sets of the excitation generator $\G{\sigma}{a}{b}$ are not fully contained within the excitation-string, i.e.,~$a \subsetneq q$ or $b \subsetneq p$.
For $H=\GS{\alpha}{p}{q}\CS{\beta}{r}{s}$ we find that
\begin{align*}
    &i\left[\G{\sigma}{a}{b}, \GS{\alpha}{p}{q}  \CS{\beta}{r}{s} \right]_\pm
    \\
    \overset{\eqref{eq:majorana_parity}}&{=}
    i^{1+\Theta(-\sigma) + \sum_n\Theta(-\alpha_n)}
    \MU{\GAS{p}{q}}{\GA{p}{q}}
    \left[
    \C{\sigma \alpha \LA{a}{b} \LA{p}{q} \MU{\GAS{p}{q}}{\GAS[\leftarrow]{p}{q}}}{(p \setminus b) \cup a}{(q \setminus a) \cup b} \CS{\beta}{(r\setminus \textit{b}) \cup (s \cap \textit{a})}{(s \setminus \textit{a}) \cup (r \cap \textit{b})}
    \mp \ETA{a, p}{b, q}
    \C{\sigma \alpha \LA{a}{b} \LA{p}{q} \MU{\GAS{p}{q}}{\GAS[\leftarrow]{p}{q}}}{p \cup (a \setminus q)}{q \cup (b \setminus p)} \CS{\beta}{r}{s}
    \right]
    \GA{a}{b} \GA{p}{q}
    \\
    \overset{\eqref{eq:ConFus}}&{=}
    i^{1+\Theta(-\sigma) + \sum_n\Theta(-\alpha_n)}
    \MU{\GAS{p}{q}}{\GA{p}{q}}
    \left[
    \C{\sigma \alpha \beta \LA{a}{b} \LA{p}{q} \MU{\GAS{p}{q}}{\GAS[\leftarrow]{p}{q}}}{((p \cup r) \setminus b) \cup a}{((q \cup s) \setminus a) \cup b}
    \mp \beta \ETA{a, p}{b, q}
    \C{\sigma \alpha \beta \LA{a}{b} \LA{p}{q} \MU{\GAS{p}{q}}{\GAS[\leftarrow]{p}{q}}}{(p \cup s) \cup (a \setminus q)}{(q \cup r) \cup (b \setminus p)}
    \right]
    \GA{a}{b} \GA{p}{q}
    \\
    \overset{\eqref{eq:ConSum3}}&{=}
    i^{1+\Theta(-\sigma) + \sum_n\Theta(-\alpha_n)}
    \MU{\GAS{p}{q}}{\GA{p}{q}}
    \MU{\GA{a}{b}\GA{p}{q}}{\GA{(a \setminus q) \cup (p \setminus b)}{(b \setminus p) \cup (q \setminus a)}}
    \C{\mp \beta \ETA{a, p}{b, q}}{(a \cap q) \cup (r \setminus b)}{(b \cap p) \cup (s \setminus a)}
    \C{\mp \sigma \alpha \LA{a}{b} \LA{p}{q} \MU{\GAS{p}{q}}{\GAS[\leftarrow]{p}{q}} \ETA{a, p}{b, q}}{(a \setminus q) \cup (p \setminus b)}{(b \setminus p) \cup (q \setminus a)}
    \GA{(a \setminus q) \cup (p \setminus b)}{(b \setminus p) \cup (q \setminus a)}
    \\
    \overset{\eqref{eq:ConMajToExc}}&{=}
    i^{1+\Theta(-\sigma) + \sum_n\Theta(-\alpha_n) - \Theta(\mp \sigma \alpha \MU{\GAS{p}{q}}{\GAS[\leftarrow]{p}{q}})}
    \MU{\GA{a}{b}\GAS{p}{q}}{\GA{(a \setminus q) \cup (p \setminus b)}{(b \setminus p) \cup (q \setminus a)}}
    \G{\pm \sigma \alpha \MU{\GAS{p}{q}}{\GAS[\leftarrow]{p}{q}}}{(a \setminus q) \cup (p \setminus b)}{(b \setminus p) \cup (q \setminus a)}
    \C{\mp \beta \ETA{a,p}{b,q}}{(a \cap q) \cup (r \setminus b)}{(b \cap p) \cup (s \setminus a)}.
\end{align*}
We note that the result for $H=\GS{\alpha}{p}{q}$ is correctly obtained by setting $r=s=\varnothing$ and $\beta=1$ in the final result.
\\\\
\textbf{The composite $i[G, H]_\pm - i[GHG, G]_\pm$ term:} For the composite term, we simply combine the results from the previous and this proof. In case 1 and case 2 we find that $i[G, H]_\pm$ and $i[GHG, G]_\pm$ exactly cancel out, whereas for case 3 only the $i[G, H]_\pm$ contributes.
\\
\textit{Case 1:}
The cross-overlapping observable is an excitation-string $H=\GS{\alpha}{p}{q}$, and the index sets of the excitation generator $\G{\sigma}{a}{b}$ are fully contained within the excitation-string, i.e.,~$a \subseteq q$ and $b \subseteq p$:
\begin{align*}
    i\left[\G{\sigma}{a}{b}, \GS{\alpha}{p}{q} \right]_\pm -
    i\left[\G{\sigma}{a}{b} \GS{\alpha}{p}{q} \G{\sigma}{a}{b}, \G{\sigma}{a}{b} \right]_\pm
    &= 0.
\end{align*}
\textit{Case 2:}
The cross-overlapping observable is a control-string $H=\CS{\beta}{r}{s}$:
\begin{align*}
    i\left[\G{\sigma}{a}{b}, \CS{\beta}{r}{s} \right]_\pm -
    i\left[\G{\sigma}{a}{b} \CS{\beta}{r}{s} \G{\sigma}{a}{b}, \G{\sigma}{a}{b} \right]_\pm
    &= 0.
\end{align*}
\textit{Case 3:}
The cross-overlapping observable is an excitation-string $H=\GS{\alpha}{p}{q}$ or a control-excitation-string $H=\GS{\alpha}{p}{q}\CS{\beta}{r}{s}$, and the index sets of the excitation generator $\G{\sigma}{a}{b}$ are not fully contained within the excitation-string, i.e.,~$a \subsetneq q$ or $b \subsetneq p$.
\begin{align*}
    &i\left[\G{\sigma}{a}{b}, \GS{\alpha}{p}{q}  \CS{\beta}{r}{s} \right]_\pm -
    i\left[\G{\sigma}{a}{b} \GS{\alpha}{p}{q}  \CS{\beta}{r}{s} \G{\sigma}{a}{b}, \G{\sigma}{a}{b} \right]_\pm
    \\
    &= i^{1+\Theta(-\sigma) + \sum_n\Theta(-\alpha_n) - \Theta(\mp \sigma \alpha \MU{\GAS{p}{q}}{\GAS[\leftarrow]{p}{q}})}
    \MU{\GA{a}{b}\GAS{p}{q}}{\GA{(a \setminus q) \cup (p \setminus b)}{(b \setminus p) \cup (q \setminus a)}}
    \G{\pm \sigma \alpha \MU{\GAS{p}{q}}{\GAS[\leftarrow]{p}{q}}}{(a \setminus q) \cup (p \setminus b)}{(b \setminus p) \cup (q \setminus a)}
    \C{\mp \beta \ETA{a,p}{b,q}}{(a \cap q) \cup (r \setminus b)}{(b \cap p) \cup (s \setminus a)}.
\end{align*}
We once again note that the result for $H=\GS{\alpha}{p}{q}$ is correctly obtained by setting $r=s=\varnothing$ and $\beta=1$ in the final result.
\end{proof}

\begin{theorem}[$\cos(2\theta)-1$ Term] \label{thm:cos2}
Let $\G{\sigma}{a}{b}$ be an excitation generator and $H$ be an overlapping excitation-string $\GS{\alpha}{p}{q}$, an overlapping control-string $\CS{\beta}{r}{s}$, or an overlapping control-excitation-string $\GS{\alpha}{p}{q} \CS{\beta}{r}{s}$, oriented as above.
Then the $\cos(2\theta)-1$ term of $e^{+i\theta \G{\sigma}{a}{b}} H e^{\pm i\theta \G{\sigma}{a}{b}}$ is given by
\begin{align}
    &\frac{1}{2}\left(
    (\G{\sigma}{a}{b})^2 H (\G{\sigma}{a}{b})^2
    \pm
    \G{\sigma}{a}{b} H \G{\sigma}{a}{b}
    \right)
    \\
    &=
    \frac{1}{2}
    \left\{
    \begin{array}{lll}
    i^{\sum_n\Theta(-\alpha_n) - \Theta(\pm \sigma \ETA{a, p}{b, q}) - \Theta(\mp \sigma \alpha \MU{\GAS{p}{q}}{\GAS[\leftarrow]{p}{q}})}
    \MU{\GAS{p}{q}}{\GA{b}{a}\GA{p \setminus b}{q \setminus a}} &
    \G{\mp \sigma \ETA{a, p}{b, q}}{b}{a}
    \G{\pm \sigma \alpha \MU{\GAS{p}{q}}{\GAS[\leftarrow]{p}{q}}}{p \setminus b}{q \setminus a}
    & \textrm{if $a \subseteq q$ and $b \subseteq p$},
    \nonumber
    \\
    &
    \C{\pm}{b}{a}
    \C{\pm \beta}{r \setminus b}{s \setminus a}
    & \textrm{if $p = \varnothing$ and $q = \varnothing$},
    \\
    & 0
    & \textrm{else.}
    \end{array}
    \right\}
\end{align}
For particle number preserving excitation generators $\G{\sigma}{a}{b}$ and excitation-strings $\GS{\alpha}{p}{q}$, the result can be further simplified using $\MU{\GAS{p}{q}}{\GAS[\leftarrow]{p}{q}}=1$.
\end{theorem}

\begin{proof}
\par
\textbf{The $G^2 H G^2$ term:} We start by deriving a general expression for the $G^2 H G^2$ term, which we then further simplify based on the three different cases. For a cross-pairing control-excitation-string, we can write:
\begin{align*}
    (\G{\sigma}{a}{b})^2 \GS{\alpha}{p}{q}  \CS{\beta}{r}{s} (\G{\sigma}{a}{b})^2
    &=
    \C{+}{a}{b} \GS{\alpha}{p}{q}  \CS{\beta}{r}{s} \C{+}{a}{b}
    \\
    \overset{\eqref{eq:ExcToConMaj}}&{=}
    i^{\sum_n\Theta(-\alpha_n)}
    \C{+}{a}{b} \CS{\alpha \LA{p}{q}}{p}{q} \GAS{p}{q} \CS{\beta}{r}{s}  \C{+}{a}{b}
    \\
    \overset{\eqref{eq:MajConSwap}}&{=}
    i^{\sum_n\Theta(-\alpha_n)}
    \C{+}{a}{b} \CS{\alpha \LA{p}{q}}{p}{q}  \CS{\beta}{r}{s}  \C{+}{(a \setminus q) \cup (b \cap p)}{(b \setminus p) \cup (a \cap q)} \GAS{p}{q}
    \\
    \overset{\eqref{eq:majorana_parity}}&{=}
    i^{\sum_n\Theta(-\alpha_n)}
    \MU{\GAS{p}{q}}{\GA{p}{q}}
    \C{+}{a}{b} \CS{\alpha \LA{p}{q}}{p}{q}  \CS{\beta}{r}{s}  \C{+}{(a \setminus q) \cup (b \cap p)}{(b \setminus p) \cup (a \cap q)} \GA{p}{q}.
\end{align*}
\textit{Case 1:}
The cross-overlapping observable is an excitation-string $H=\GS{\alpha}{p}{q}$, and the index sets of the excitation generator $\G{\sigma}{a}{b}$ are fully contained within the excitation-string, i.e.,~$a \subseteq q$ and $b \subseteq p$.
Consequently, we have $r=s=\varnothing$ such that $\CS{\beta}{r}{s} = \mathbbold{1}$:
 \begin{align*}
    (\G{\sigma}{a}{b})^2 \GS{\alpha}{p}{q} (\G{\sigma}{a}{b})^2
    &=
    i^{\sum_n\Theta(-\alpha_n)}
    \MU{\GAS{p}{q}}{\GA{p}{q}}
    \C{+}{a}{b} \CS{\alpha \LA{p}{q}}{p}{q} \C{+}{(a \setminus q) \cup (b \cap p)}{(b \setminus p) \cup (a \cap q)} \GA{p}{q}
    \\
    \xrightarrow{a \subseteq q \textrm{ and } b \subseteq p}
    &=
    i^{\sum_n\Theta(-\alpha_n)}
    \MU{\GAS{p}{q}}{\GA{p}{q}}
    \C{+}{a}{b} \CS{\alpha \LA{p}{q}}{p}{q} \C{+}{b}{a}\GA{p}{q}
    \\
    \overset{\eqref{eq:ConFus}}&{=}
    i^{\sum_n\Theta(-\alpha_n)}
    \MU{\GAS{p}{q}}{\GA{p}{q}}
    \C{\alpha \LA{p}{q} \MU{\GAS{p}{q}}{\GAS[\leftarrow]{p}{q}}}{p}{q} \GA{p}{q}
    \\
    \overset{\eqref{eq:ConMajToExc}}&{=}
    i^{\sum_n\Theta(-\alpha_n) - \Theta(-\alpha \MU{\GAS{p}{q}}{\GAS[\leftarrow]{p}{q}})}
    \MU{\GAS{p}{q}}{\GA{p}{q}}
    \G{\alpha \MU{\GAS{p}{q}}{\GAS[\leftarrow]{p}{q}}}{p}{q}.
\end{align*}
\textit{Case 2:}
The cross-overlapping observable is a control-string $H=\CS{\beta}{r}{s}$.
Consequently, we have $p=q=\varnothing$ such that the control- and Majorana-strings related to the excitation become identities, i.e.,~$\CS{\alpha \LA{p}{q}}{p}{q} = \GA{p}{q} = \mathbbold{1}$, and the scalars become one, i.e.,~$i^{\sum_n\Theta(-\alpha_n)} = \MU{\GAS{p}{q}}{\GA{p}{q}} = 1$:
\begin{align*}
    (\G{\sigma}{a}{b})^2 \CS{\beta}{r}{s} (\G{\sigma}{a}{b})^2
    &=
    \C{+}{a}{b}   \CS{\beta}{r}{s} \C{+}{a}{b}
    \\
    \overset{\eqref{eq:ConFus}}&{=}
    \C{\beta}{b \cup r}{a \cup s}.
\end{align*}
\textit{Case 3:}
The cross-overlapping observable is an excitation-string $H=\GS{\alpha}{p}{q}$ or a control-excitation-string $H=\GS{\alpha}{p}{q}\CS{\beta}{r}{s}$, and the index sets of the excitation generator $\G{\sigma}{a}{b}$ are not fully contained within the excitation-string, i.e.,~$a \subsetneq q$ or $b \subsetneq p$.
For $H=\GS{\alpha}{p}{q}\CS{\beta}{r}{s}$ we find that
\begin{align*}
    (\G{\sigma}{a}{b})^2 \GS{\alpha}{p}{q}  \CS{\beta}{r}{s} (\G{\sigma}{a}{b})^2
    &=
    i^{\sum_n\Theta(-\alpha_n)}
    \MU{\GAS{p}{q}}{\GA{p}{q}}
    \C{+}{a}{b} \CS{\alpha \LA{p}{q}}{p}{q}  \CS{\beta}{r}{s}  \C{+}{(a \setminus q) \cup (b \cap p)}{(b \setminus p) \cup (a \cap q)} \GA{p}{q}
    \\
    \xrightarrow{a \subsetneq q \textrm{ or } b \subsetneq p}
    &= 0,
\end{align*}
where we applied the control-fusion rule to the product $\C{+}{a}{b} \C{+}{(a \setminus q) \cup (b \cap p)}{(b \setminus p) \cup (a \cap q)} = 0$. This product can only be non-zero if $a\subseteq q$ and $b\subseteq p$, which we already covered in case 1. We note that the result only depends on the excitation-string part, hence it does not matter whether $H=\GS{\alpha}{p}{q}$ or $H=\GS{\alpha}{p}{q}\CS{\beta}{r}{s}$.
\\ \\
\textbf{The $GHG$ term:} We next derive a general expression for the $GHG$ term, which we then further simplify based on the three different cases. For a cross-pairing control-excitation-string, we can write:
\begin{align*}
    \G{\sigma}{a}{b} \GS{\alpha}{p}{q}  \CS{\beta}{r}{s} \G{\sigma}{a}{b}
    \overset{\eqref{eq:ExcToConMaj}}&{=}
    i^{2\Theta(-\sigma) + \sum_n \Theta(-\alpha_n)}
    \C{\sigma \LA{a}{b}}{a}{b} \GA{a}{b} \CS{\alpha \LA{p}{q}}{p}{q} \GAS{p}{q} \CS{\beta}{r}{s} \C{\sigma \LA{a}{b}}{a}{b} \GA{a}{b}
    \\
    \overset{\eqref{eq:MajConSwap}}&{=}
    i^{\sum_n \Theta(-\alpha_n)}
    \sigma
    \C{\sigma \LA{a}{b}}{a}{b}  \CS{\alpha \LA{p}{q}}{(p \setminus \textit{b}) \cup (q \cap \textit{a})}{(q \setminus \textit{a}) \cup (p \cap \textit{b})}  \CS{\beta}{(r \setminus \textit{b}) \cup (s \cap \textit{a})}{(s \setminus \textit{a}) \cup (r \cap \textit{b})} \C{\sigma \LA{a}{b}}{(b \setminus p) \cup (a \cap q)}{(a \setminus q) \cup (b \cap p)}
    \GA{a}{b} \GAS{p}{q} \GA{a}{b}
    \\
    \overset{\eqref{eq:MajSwap}}&{=}
    -i^{\sum_n \Theta(-\alpha_n)}
    \LA{a}{b} \ETA{a, p}{b, q}
    \C{\sigma \LA{a}{b}}{a}{b}  \CS{\alpha \LA{p}{q}}{(p \setminus \textit{b}) \cup (q \cap \textit{a})}{(q \setminus \textit{a}) \cup (p \cap \textit{b})}  \CS{\beta}{(r \setminus \textit{b}) \cup (s \cap \textit{a})}{(s \setminus \textit{a}) \cup (r \cap \textit{b})} \C{\sigma \LA{a}{b}}{(a \setminus q) \cup (b \cap p)}{(b \setminus p) \cup (a \cap q)}
    \GAS{p}{q} (\GA{a}{b})^2
    \\
    \overset{(\GA{a}{b})^2 = \LA{a}{b}}&{=}
    -i^{\sum_n \Theta(-\alpha_n)}
    \ETA{a, p}{b, q}
    \C{\sigma \LA{a}{b}}{a}{b}
    \C{\sigma \LA{a}{b}}{(a \setminus q) \cup (b \cap p)}{(b \setminus p) \cup (a \cap q)}
    \CS{\alpha \LA{p}{q}}{(p \setminus \textit{b}) \cup (q \cap \textit{a})}{(q \setminus \textit{a}) \cup (p \cap \textit{b})}
    \CS{\beta}{(r \setminus \textit{b}) \cup (s \cap \textit{a})}{(s \setminus \textit{a}) \cup (r \cap \textit{b})}
    \GAS{p}{q}
    \\
    \overset{\eqref{eq:majorana_parity}}&{=}
    -i^{\sum_n \Theta(-\alpha_n)}
    \ETA{a, p}{b, q}
    \MU{\GAS{p}{q}}{\GA{p}{q}}
    \C{\sigma \LA{a}{b}}{a}{b}
    \C{\sigma \LA{a}{b}}{(a \setminus q) \cup (b \cap p)}{(b \setminus p) \cup (a \cap q)}
    \CS{\alpha \LA{p}{q}}{(p \setminus \textit{b}) \cup (q \cap \textit{a})}{(q \setminus \textit{a}) \cup (p \cap \textit{b})}
    \CS{\beta}{(r \setminus \textit{b}) \cup (s \cap \textit{a})}{(s \setminus \textit{a}) \cup (r \cap \textit{b})}
    \GA{p}{q}.
\end{align*}
\textit{Case 1:}
The cross-overlapping observable is an excitation-string $H=\GS{\alpha}{p}{q}$, and the index sets of the excitation generator $\G{\sigma}{a}{b}$ are fully contained within the excitation-string, i.e.,~$a \subseteq q$ and $b \subseteq p$.
Consequently, we have $r=s=\varnothing$ such that $\CS{\beta}{(r\setminus \textit{b}) \cup (s \cap \textit{a})}{(s \setminus \textit{a}) \cup (r \cap \textit{b})} = \mathbbold{1}$:
\begin{align*}
    \G{\sigma}{a}{b} \GS{\alpha}{p}{q} \G{\sigma}{a}{b}
    &=
    -i^{\sum_n \Theta(-\alpha_n)}
    \ETA{a, p}{b, q}
    \MU{\GAS{p}{q}}{\GA{p}{q}}
    \C{\sigma \LA{a}{b}}{a}{b}
    \C{\sigma \LA{a}{b}}{(a \setminus q) \cup (b \cap p)}{(b \setminus p) \cup (a \cap q)}
    \CS{\alpha \LA{p}{q}}{(p \setminus \textit{b}) \cup (q \cap \textit{a})}{(q \setminus \textit{a}) \cup (p \cap \textit{b})}
    \GA{p}{q}
    \\
    \xrightarrow{a \subseteq q \textrm{ and } b \subseteq p}
    &=
    -i^{\sum_n \Theta(-\alpha_n)}
    \ETA{a, p}{b, q}
    \MU{\GAS{p}{q}}{\GA{p}{q}}
    \C{\sigma \LA{a}{b}}{a}{b}
    \C{\sigma \LA{a}{b}}{b}{a}
    \CS{\alpha \LA{p}{q}}{(p \setminus \textit{b}) \cup (q \cap \textit{a})}{(q \setminus \textit{a}) \cup (p \cap \textit{b})}
    \GA{p}{q}
    \\
    \overset{\eqref{eq:ConFus}}&{=}
    -i^{\sum_n \Theta(-\alpha_n)}
    \MU{\GAS{p}{q}}{\GA{p}{q}}
    \sigma \LA{a}{b} \ETA{a, p}{b, q}
    \C{\alpha \LA{p}{q} \MU{\GAS{p}{q}}{\GAS[\leftarrow]{p}{q}}}{a \cup (p \setminus b)}{b \cup (q \setminus a)}
    \GA{p}{q}.
\end{align*}
\textit{Case 2:}
The cross-overlapping observable is a control-string $H=\CS{\beta}{r}{s}$.
Consequently, we have $p=q=\varnothing$ such that the control- and Majorana-strings related to the excitation become identities, i.e.,~$\CS{\alpha \LA{p}{q}}{(p\setminus \textit{b}) \cup (q \cap \textit{a})}{(q \setminus \textit{a}) \cup (p \cap \textit{b})} = \GA{p}{q} = \mathbbold{1}$, and the scalars become one, i.e.,~$i^{\sum_n\Theta(-\alpha_n)} = \MU{\GAS{p}{q}}{\GA{p}{q}} = -\ETA{a,p}{b,q} = 1$:
\begin{align*}
    \G{\sigma}{a}{b} \CS{\beta}{r}{s} \G{\sigma}{a}{b}
    &=
    \C{\sigma \LA{a}{b}}{a}{b}
    \C{\sigma \LA{a}{b}}{a}{b}
    \CS{\beta}{(r \setminus \textit{b}) \cup (s \cap \textit{a})}{(s \setminus \textit{a}) \cup (r \cap \textit{b})}
    \\
    \overset{\eqref{eq:ConFus}}&{=}
    \C{+}{a}{b}
    \CS{\beta}{(r \setminus \textit{b}) \cup (s \cap \textit{a})}{(s \setminus \textit{a}) \cup (r \cap \textit{b})}
    \\
    \overset{\eqref{eq:ConFus}}&{=}
    \C{\beta}{a \cup (r \setminus \textit{b})}{b \cup (s \setminus \textit{a})}.
\end{align*}
\textit{Case 3:}
The cross-overlapping observable is an excitation-string $H=\GS{\alpha}{p}{q}$ or a control-excitation-string $H=\GS{\alpha}{p}{q}\CS{\beta}{r}{s}$, and the index sets of the excitation generator $\G{\sigma}{a}{b}$ are not fully contained within the excitation-string, i.e.,~$a \subsetneq q$ or $b \subsetneq p$.
For $H=\GS{\alpha}{p}{q}\CS{\beta}{r}{s}$ we find that
\begin{align*}
    \G{\sigma}{a}{b} \GS{\alpha}{p}{q}  \CS{\beta}{r}{s} \G{\sigma}{a}{b}
    &=
    -i^{\sum_n \Theta(-\alpha_n)}
    \ETA{a, p}{b, q}
    \MU{\GAS{p}{q}}{\GA{p}{q}}
    \C{\sigma \LA{a}{b}}{a}{b}
    \C{\sigma \LA{a}{b}}{(a \setminus q) \cup (b \cap p)}{(b \setminus p) \cup (a \cap q)}
    \CS{\alpha \LA{p}{q}}{(p \setminus \textit{b}) \cup (q \cap \textit{a})}{(q \setminus \textit{a}) \cup (p \cap \textit{b})}
    \CS{\beta}{(r \setminus \textit{b}) \cup (s \cap \textit{a})}{(s \setminus \textit{a}) \cup (r \cap \textit{b})}
    \GA{p}{q}
    \\
    \\
    \xrightarrow{a \subsetneq q \textrm{ or } b \subsetneq p}
    &= 0,
\end{align*}
where we applied the control-fusion rule to the product $\C{\sigma \LA{a}{b}}{a}{b} \C{\sigma \LA{a}{b}}{(a \setminus q) \cup (b \cap p)}{(b \setminus p) \cup (a \cap q)} = 0$.
This product can only be non-zero if $a\subseteq q$ and $b\subseteq p$, which we already covered in case 1. We note that the result only depends on the excitation-string part, hence it does not matter whether $H=\GS{\alpha}{p}{q}$ or $H=\GS{\alpha}{p}{q}\CS{\beta}{r}{s}$.
\\\\
\textbf{The composite $G^2HG^2 \pm GHG$ term:}
For the composite term, we simply combine both results from this proof. In case 1 and case 2 we find that $G^2HG^2$ and $GHG$ do not cancel out, whereas for case 3 the composite term is zero since both individual terms are already zero.
\\
\textit{Case 1:}
The cross-overlapping observable is an excitation-string $H=\GS{\alpha}{p}{q}$, and the index sets of the excitation generator $\G{\sigma}{a}{b}$ are fully contained within the excitation-string, i.e.,~$a \subseteq q$ and $b \subseteq p$. We start by combining both results and factoring out the common parts:
\begin{align*}
    (\G{\sigma}{a}{b})^2 \GS{\alpha}{p}{q} (\G{\sigma}{a}{b})^2
    \pm
    \G{\sigma}{a}{b} \GS{\alpha}{p}{q} \G{\sigma}{a}{b}
    &= i^{\sum_n\Theta(-\alpha_n)}
    \MU{\GAS{p}{q}}{\GA{p}{q}}
    \left[
    \C{\alpha \LA{p}{q} \MU{\GAS{p}{q}}{\GAS[\leftarrow]{p}{q}}}{p}{q}
    \mp
    \sigma \LA{a}{b} \ETA{a, p}{b, q}
    \C{\alpha \LA{p}{q} \MU{\GAS{p}{q}}{\GAS[\leftarrow]{p}{q}}}{a \cup (p \setminus b)}{b \cup (q \setminus a)}
    \right]
    \GA{p}{q}
    \\
    \overset{\eqref{eq:ConSum1}}&{=}
    i^{\sum_n\Theta(-\alpha_n)}
    \MU{\GAS{p}{q}}{\GA{p}{q}}
    \C{\mp \sigma \LA{a}{b} \ETA{a, p}{b, q}}{b}{a}
    \C{\mp \sigma \alpha \LA{a}{b} \LA{p}{q} \MU{\GAS{p}{q}}{\GAS[\leftarrow]{p}{q}} \ETA{a, p}{b, q}}{p \setminus b}{q \setminus a}
    \GA{p}{q}
    \\
    &=
    i^{\sum_n\Theta(-\alpha_n)}
    \MU{\GAS{p}{q}}{\GA{p}{q}}
    \MU{\GA{p}{q}}{\GA{b}{a}\GA{p \setminus b}{q \setminus a}}
    \C{\mp \sigma \LA{a}{b} \ETA{a, p}{b, q}}{b}{a} \GA{b}{a}
    \C{\mp \sigma  \alpha \LA{a}{b} \LA{p}{q} \MU{\GAS{p}{q}}{\GAS[\leftarrow]{p}{q}} \ETA{a, p}{b, q}}{p \setminus b}{q \setminus a} \GA{p \setminus b}{q \setminus a}
    \\
    \overset{\eqref{eq:ConMajToExc}}&{=}
    i^{\sum_n\Theta(-\alpha_n) - \Theta(\pm \sigma \ETA{a, p}{b, q}) - \Theta(\pm \sigma \alpha \LA{a}{b} \LA{p}{q} \LA{p \setminus b}{q \setminus a} \MU{\GAS{p}{q}}{\GAS[\leftarrow]{p}{q}} \ETA{a, p}{b, q})}
    \MU{\GAS{p}{q}}{\GA{b}{a}\GA{p \setminus b}{q \setminus a}}
    \G{\mp \sigma \ETA{a, p}{b, q}}{b}{a}
    \G{\mp \sigma \alpha \LA{a}{b} \LA{p}{q} \LA{p \setminus b}{q \setminus a} \MU{\GAS{p}{q}}{\GAS[\leftarrow]{p}{q}} \ETA{a, p}{b, q}}{p \setminus b}{q \setminus a}
    \\
    \overset{\eqref{eq:SignRule}}&{=}
    i^{\sum_n\Theta(-\alpha_n) - \Theta(\pm \sigma \ETA{a, p}{b, q}) - \Theta(\mp \sigma \alpha \MU{\GAS{p}{q}}{\GAS[\leftarrow]{p}{q}})}
    \MU{\GAS{p}{q}}{\GA{b}{a}\GA{p \setminus b}{q \setminus a}}
    \G{\mp \sigma \ETA{a, p}{b, q}}{b}{a}
    \G{\pm \sigma \alpha \MU{\GAS{p}{q}}{\GAS[\leftarrow]{p}{q}}}{p \setminus b}{q \setminus a}.
\end{align*}
\textit{Case 2:}
The cross-overlapping observable is a control-string $H=\CS{\beta}{r}{s}$:
\begin{align*}
    (\G{\sigma}{a}{b})^2 \CS{\beta}{r}{s} (\G{\sigma}{a}{b})^2
    \pm
    \G{\sigma}{a}{b} \CS{\beta}{r}{s} \G{\sigma}{a}{b} &=
    \C{\beta}{b \cup r}{a \cup s}
    \pm
    \C{\beta}{a \cup (r \setminus b)}{b \cup (s \setminus a)}
    \\
    \overset{\eqref{eq:ConSum2}}&{=}
    \C{\pm}{b}{a}
    \C{\pm \beta}{r \setminus b}{s \setminus a}.
\end{align*}
\textit{Case 3:}
The cross-overlapping observable is an excitation-string $H=\GS{\alpha}{p}{q}$ or a control-excitation-string $H=\GS{\alpha}{p}{q}\CS{\beta}{r}{s}$, and the index sets of the excitation generator $\G{\sigma}{a}{b}$ are not fully contained within the excitation-string, i.e.,~$a \subsetneq q$ or $b \subsetneq p$:
\begin{align*}
    (\G{\sigma}{a}{b})^2 \GS{\alpha}{p}{q} \CS{\beta}{r}{s} (\G{\sigma}{a}{b})^2
    \pm
    \G{\sigma}{a}{b} \GS{\alpha}{p}{q} \CS{\beta}{r}{s} \G{\sigma}{a}{b} &= 0 \pm 0
    \\
    &= 0.
\end{align*}
\end{proof}


\begin{theorem}[$\cos(\theta)-1$ Term]
Let $\G{\sigma}{a}{b}$ be an excitation generator and $H$ be an overlapping excitation-string $\GS{\alpha}{p}{q}$, an overlapping control-string $\CS{\beta}{r}{s}$, or an overlapping control-excitation-string $\GS{\alpha}{p}{q} \CS{\beta}{r}{s}$, oriented as above.
Then the $\cos(\theta)-1$ term of $e^{+i\theta \G{\sigma}{a}{b}} H e^{\pm i\theta \G{\sigma}{a}{b}}$ is given by
\begin{align}
    &
    \left\{
    (\G{\sigma}{a}{b})^2,  H
    \right\}
    -
    2 (\G{\sigma}{a}{b})^2 H (\G{\sigma}{a}{b})^2
    \\
    &=
    \left\{
    \begin{array}{lll}
    0
    & \textrm{if $a \subseteq q$ and $b \subseteq p$},
    \nonumber
    \\
    0
    & \textrm{if $p = \varnothing$ and $q = \varnothing$},
    \\
    i^{\sum_n\Theta(-\alpha_n) - \Theta(-\alpha \MU{\GAS{p}{q}}{\GAS[\leftarrow]{p}{q}})}
    \MU{\GAS{p}{q}}{\GA{p}{q}}
    \G{\alpha \MU{\GAS{p}{q}}{\GAS[\leftarrow]{p}{q}}}{p}{q} \C{\beta}{(b \setminus p) \cup (r\setminus b)}{(a \setminus q) \cup (s \setminus a)}
    & \textrm{else.}
    \end{array}
    \right\}
\end{align}
If in the third case the observable is $H=\GS{\alpha}{p}{q}$, the solution is obtained using $r=s=\varnothing$ and $\beta=1$.
For particle number preserving excitation generators $\G{\sigma}{a}{b}$ and excitation-strings $\GS{\alpha}{p}{q}$, the result can be further simplified using $\MU{\GAS{p}{q}}{\GAS[\leftarrow]{p}{q}}=1$.
\end{theorem}

\begin{proof}
\textbf{The $\{G^2, H\}$ term:}
We start by deriving a general expression for the $\{G^2, H\}$ term, which we then further simplify based on the three different cases. The solutions for the $G^2 H G^2$ term are already known from the previous theorem's proof. For a cross-pairing control-excitation-string, we can write:
\begin{align*}
     \{(\G{\sigma}{a}{b})^2, \GS{\alpha}{p}{q}  \CS{\beta}{r}{s}\}
     &= \C{+}{a}{b} \GS{\alpha}{p}{q}  \CS{\beta}{r}{s}
     +
     \GS{\alpha}{p}{q}  \CS{\beta}{r}{s} \C{+}{a}{b}
     \\
     \overset{\eqref{eq:ExcToConMaj}}&{=}
     i^{\sum_n\Theta(-\alpha_n)}
     \left[
     \C{+}{a}{b} \CS{\alpha \LA{p}{q}}{p}{q} \GAS{p}{q} \CS{\beta}{r}{s}
     +
     \CS{\alpha \LA{p}{q}}{p}{q} \GAS{p}{q} \CS{\beta}{r}{s} \C{+}{a}{b}
     \right]
     \\
     \overset{\eqref{eq:MajConSwap}}&{=}
     i^{\sum_n\Theta(-\alpha_n)}
     \left[
     \C{+}{a}{b} \CS{\alpha \LA{p}{q}}{p}{q} \CS{\beta}{r}{s}
     +
     \CS{\alpha \LA{p}{q}}{p}{q} \CS{\beta}{r}{s} \C{+}{(a \setminus q)\cup (b \cap p)}{(b \setminus p) \cup (a \cap q)}
     \right]
     \GAS{p}{q}
     \\
     \overset{\eqref{eq:majorana_parity}}&{=}
     i^{\sum_n\Theta(-\alpha_n)}
     \MU{\GAS{p}{q}}{\GA{p}{q}}
     \left[
     \C{+}{a}{b} \CS{\alpha \LA{p}{q}}{p}{q} \CS{\beta}{r}{s}
     +
     \CS{\alpha \LA{p}{q}}{p}{q} \CS{\beta}{r}{s} \C{+}{(a \setminus q)\cup (b \cap p)}{(b \setminus p) \cup (a \cap q)}
     \right]
     \GA{p}{q}.
\end{align*}
\textit{Case 1:}
The cross-overlapping observable is an excitation-string $H=\GS{\alpha}{p}{q}$, and the index sets of the excitation generator $\G{\sigma}{a}{b}$ are fully contained within the excitation-string, i.e.,~$a \subseteq q$ and $b \subseteq p$.
Consequently, we have $r=s=\varnothing$ such that $\CS{\beta}{r}{s} = \mathbbold{1}$:
\begin{align*}
    \{(\G{\sigma}{a}{b})^2, \GS{\alpha}{p}{q} \}
    &=
    i^{\sum_n\Theta(-\alpha_n)}
    \MU{\GAS{p}{q}}{\GA{p}{q}}
    \left[
    \C{+}{a}{b} \CS{\alpha \LA{p}{q}}{p}{q}
    +
    \CS{\alpha \LA{p}{q}}{p}{q} \C{+}{(a \setminus q)\cup (b \cap p)}{(b \setminus p) \cup (a \cap q)}
    \right]
    \GA{p}{q}
    \\
    \xrightarrow{a \subseteq q \textrm{ and } b \subseteq p}
    &=
    i^{\sum_n\Theta(-\alpha_n)}
    \MU{\GAS{p}{q}}{\GA{p}{q}}
    \left[
    \C{+}{a}{b} \CS{\alpha \LA{p}{q}}{p}{q}
    +
    \CS{\alpha \LA{p}{q}}{p}{q} \C{+}{b}{a}
    \right]
    \GA{p}{q}
    \\
    \overset{\eqref{eq:ConFus}}&{=}
    2 i^{\sum_n\Theta(-\alpha_n)}
    \MU{\GAS{p}{q}}{\GA{p}{q}}
    \C{\alpha \LA{p}{q} \MU{\GAS{p}{q}}{\GAS[\leftarrow]{p}{q}}}{p}{q}
    \GA{p}{q}
    \\
    \overset{\eqref{eq:ConMajToExc}}&{=}
    2 i^{\sum_n\Theta(-\alpha_n) - \Theta(-\alpha \MU{\GAS{p}{q}}{\GAS[\leftarrow]{p}{q}})}
    \MU{\GAS{p}{q}}{\GA{p}{q}}
    \G{\alpha \MU{\GAS{p}{q}}{\GAS[\leftarrow]{p}{q}}}{p}{q}.
\end{align*}
\textit{Case 2:}
The cross-overlapping observable is a control-string $H=\CS{\beta}{r}{s}$.
Consequently, we have $p=q=\varnothing$ such that the control- and Majorana-strings related to the excitation become identities, i.e.,~$\CS{\alpha \LA{p}{q}}{p}{q} = \GA{p}{q} = \mathbbold{1}$, and the scalars become one, i.e.,~$i^{\sum_n\Theta(-\alpha_n)} = \MU{\GAS{p}{q}}{\GA{p}{q}} = 1$:
\begin{align*}
    \{(\G{\sigma}{a}{b})^2, \CS{\beta}{r}{s} \}
    &=
    \C{+}{a}{b} \CS{\beta}{r}{s}
    +
    \CS{\beta}{r}{s} \C{+}{a}{b}
    \\
    \overset{\eqref{eq:ConFus}}&{=}
    2 \C{\beta}{b \cup r}{a \cup s}.
\end{align*}
\textit{Case 3:}
The cross-overlapping observable is an excitation-string $H=\GS{\alpha}{p}{q}$ or a control-excitation-string $H=\GS{\alpha}{p}{q}\CS{\beta}{r}{s}$, and the index sets of the excitation generator $\G{\sigma}{a}{b}$ are not fully contained within the excitation-string, i.e.,~$a \subsetneq q$ or $b \subsetneq p$.
For $H=\GS{\alpha}{p}{q}\CS{\beta}{r}{s}$ we find that:
\begin{align*}
     \{(\G{\sigma}{a}{b})^2, \GS{\alpha}{p}{q}  \CS{\beta}{r}{s}\}
     \overset{\eqref{eq:ConFus}}&{=}
     i^{\sum_n\Theta(-\alpha_n)}
     \MU{\GAS{p}{q}}{\GA{p}{q}}
     \left[
     \C{\alpha \beta \LA{p}{q} \MU{\GAS{p}{q}}{\GAS[\leftarrow]{p}{q}}}{b \cup p \cup r}{a \cup q \cup s}
     +
     \beta
     \C{\alpha \beta \LA{p}{q} \MU{\GAS{p}{q}}{\GAS[\leftarrow]{p}{q}}}{(a \setminus q) \cup p \cup s}{(b \setminus p) \cup q \cup r}
     \right]
     \GA{p}{q}
     \\
     \overset{\eqref{eq:ConSum4}}&{=}
     i^{\sum_n\Theta(-\alpha_n)}
     \MU{\GAS{p}{q}}{\GA{p}{q}}
     \C{\beta}{(b \setminus p) \cup (r\setminus b)}{(a \setminus q) \cup (s \setminus a)}
     \C{\alpha \LA{p}{q} \MU{\GAS{p}{q}}{\GAS[\leftarrow]{p}{q}}}{p}{q} \GA{p}{q}
     \\
     \overset{\eqref{eq:ConMajToExc}}&{=}
     i^{\sum_n\Theta(-\alpha_n) - \Theta(-\alpha \MU{\GAS{p}{q}}{\GAS[\leftarrow]{p}{q}})}
     \MU{\GAS{p}{q}}{\GA{p}{q}}
     \G{\alpha \MU{\GAS{p}{q}}{\GAS[\leftarrow]{p}{q}}}{p}{q} \C{\beta}{(b \setminus p) \cup (r\setminus b)}{(a \setminus q) \cup (s \setminus a)}.
\end{align*}
We note that the result for $H=\GS{\alpha}{p}{q}$ is correctly obtained by setting $r=s=\varnothing$ and $\beta=1$ in the final result.
\\\\
\textbf{The composite $\{G^2, H\} - 2 G^2 H G^2$ term:}
For the composite term, we simply combine the results from the previous and this proof. In case 1 and case 2 we find that $\{G^2, H\}$ and $2 G^2 H G^2$ exactly cancel out, whereas for case 3 only the $\{G^2, H\}$ term contributes.
\\
\textit{Case 1:}
The cross-overlapping observable is an excitation-string $H=\GS{\alpha}{p}{q}$, and the index sets of the excitation generator $\G{\sigma}{a}{b}$ are fully contained within the excitation-string, i.e.,~$a \subseteq q$ and $b \subseteq p$:
\begin{align*}
    \{(\G{\sigma}{a}{b})^2, \GS{\alpha}{p}{q}\}
    -2
    (\G{\sigma}{a}{b})^2 \GS{\alpha}{p}{q} (\G{\sigma}{a}{b})^2
    &=
    0.
\end{align*}
\textit{Case 2:}
The cross-overlapping observable is a control-string $H=\CS{\beta}{r}{s}$.
\begin{align*}
    \{(\G{\sigma}{a}{b})^2, \CS{\beta}{r}{s}\}
    -2
    (\G{\sigma}{a}{b})^2 \CS{\beta}{r}{s} (\G{\sigma}{a}{b})^2
    &=
    0.
\end{align*}
\textit{Case 3:}
The cross-overlapping observable is an excitation-string $H=\GS{\alpha}{p}{q}$ or a control-excitation-string $H=\GS{\alpha}{p}{q}\CS{\beta}{r}{s}$, and the index sets of the excitation generator $\G{\sigma}{a}{b}$ are not fully contained within the excitation-string, i.e.,~$a \subsetneq q$ or $b \subsetneq p$:
\begin{align*}
    \{(\G{\sigma}{a}{b})^2, \GS{\alpha}{p}{q}  \CS{\beta}{r}{s}\}
    -2
    (\G{\sigma}{a}{b})^2 \GS{\alpha}{p}{q}  \CS{\beta}{r}{s} (\G{\sigma}{a}{b})^2
    = i^{\sum_n\Theta(-\alpha_n) - \Theta(-\alpha \MU{\GAS{p}{q}}{\GAS[\leftarrow]{p}{q}})}
    \MU{\GAS{p}{q}}{\GA{p}{q}}
     \G{\alpha \MU{\GAS{p}{q}}{\GAS[\leftarrow]{p}{q}}}{p}{q} \C{\beta}{(b \setminus p) \cup (r\setminus b)}{(a \setminus q) \cup (s \setminus a)}.
\end{align*}
We once again note that the result for $H=\GS{\alpha}{p}{q}$ is correctly obtained by setting $r=s=\varnothing$ and $\beta=1$ in the final result.
\end{proof}
\section{Sizes of the Fermionic Operator Bases} \label{app:BasisSizes}

In this Appendix, we derive the basis set sizes of the various fermionic operator bases introduced and used throughout this work.
We always start by counting the basis set size for spinless systems, and then derive further reductions imposed by the $S_Z$ symmetry for spinful systems in Appendix~\ref{sec:SpinZ}, and the additional reductions for real-valued Hamiltonians in Appendix~\ref{sec:Real} which appear when using real-valued basis sets for the one- and two-electron integrals, as well as the combination of both.
We further consider the impact of the filling which imposes further restrictions on which fermionic operators can have non-zero contributions. The proofs are ordered by simplicity, starting from the easiest one to compute.

We start with some general definitions and remarks that apply to all following sections. We denote the total number of spin-orbitals by $N$, and the total number of electrons by $M$.
When spin is involved, we assume that $N$ and $M$ are even, both spin-sectors have the same size $N/2$, and both spin-sectors have the same number of electrons $M/2$.
Consequently an identical electron filling $\nu\coloneqq M/N$ is assumed across both spin-sectors.

For the operator counting, for some fixed index sets $p, q$ and symmetry $\alpha=\pm 1$, we count the two excitations $\G{\alpha}{p}{q}$ and $\G{\alpha}{q}{p}$ as one since they are equal up to a sign. The same holds for two controls $\C{\alpha}{p}{q}$ and $\C{\alpha}{q}{p}$. Two excitations/controls with identical index sets (up to swap), but different symmetry labels, are counted as distinct operators.
An exception is only made at $p=q=\varnothing$, since we have $\G{+}{\varnothing}{\varnothing}=\C{+}{\varnothing}{\varnothing}=2\cdot \mathbbold{1}$, whereas $\G{-}{\varnothing}{\varnothing}=\C{-}{\varnothing}{\varnothing}=0$. Here, $\G{+}{\varnothing}{\varnothing}$ and $\C{+}{\varnothing}{\varnothing}$ count as the same operator (identity), and terms with $\G{-}{\varnothing}{\varnothing}$ or $\C{-}{\varnothing}{\varnothing}$ are not counted as they vanish by definition. In addition, a control on a single spin-orbital $i$ with positive symmetry, $\C{+}{\{i\}}{\varnothing}=n_i+\bar{n}_i=\mathbbold{1}$, is the identity and is not counted separately, whereas $\C{-}{\{i\}}{\varnothing}=-\C{-}{\varnothing}{\{i\}}=\mathbbold{1} -2n_i = Z_i$ is a distinct operator.

For real-valued Hamiltonians, we can use that only symmetric $\G{+}{p}{q}$ operators can appear. For the ternary tree basis this generalizes to excitation-strings $\GS{\alpha}{p}{q}$ with an even symmetry parity: $(\sum_l \frac{1-\alpha_l}{2}) \bmod{2} = 0$.

Under the assumption that the fermionic system is in some arbitrary $M=\nu N$-electron state, we can further remove operators based on the number of electrons/holes they must consume in order to have a non-zero contribution. For instance, an $m$-electron excitation ($|p|=|q|=m$) can only act if there are at least $M \geq m$ electrons and $N-M \geq m$ holes in the system. A control $\C{\pm}{r}{s}$ (where the size of both index sets can differ, $|r|\neq |s|$), can only have a non-zero contribution if there are at least $M \geq |r|$ electrons and $N-M \geq |s|$ holes, or $N-M \geq |r|$ holes and $M \geq |s|$ electrons in the system. For particle number strings $\mathcal{N}^s$ with $m=|s|$, there must be at least $m$ electrons in the system. Since each operator in a string consumes electrons and/or holes, and all index sets are disjoint, the remaining operators in a string may only consume the remaining electrons/holes. More details are provided separately for the operator bases in the following sections.
We refer to this removal as the filling restriction.

Table~\ref{tab:BasisSizes} summarizes the asymptotic sizes $D_{\mathrm{asym}}(N,M)$ derived below, and Appendix~\ref{sec:BasisSizeFigures} illustrates them.
Except for the ternary tree basis, all of them have the form $D_{\mathrm{asym}}(N,M)=c\,N^{-p}x^N$, where the base $x$, the power $p$ and the prefactor $c$ depend on the filling only through $\mu=\min(\nu,1-\nu)$.
Each of these forms holds in a phase, i.e., in a range of fillings, and we call a filling at which the asymptotic form changes a phase transition, or a transition for short.
The Fock, minimal and Majorana-string bases grow at most as $4^N$.
For the Fock and minimal $G\mathcal{N}/G\bar{\mathcal{N}}$ bases, the base grows with the filling and reaches $x=4$ only at half filling, where the minimal $G\mathcal{N}/G\bar{\mathcal{N}}$ basis has a transition, whereas the Fock basis has none.
The minimal $G\mathcal{Z}$ and Majorana-string bases share a larger base, which already reaches $x=4$ at their transition at quarter filling and keeps $x=4$ for all fillings above, $\frac{1}{4}<\mu\leq\frac{1}{2}$.
At a transition, the power $p$ decreases by $\frac{1}{2}$, and the relative error is of order $N^{-1/2}$ instead of $N^{-1}$.
Below its transition, the minimal $G\mathcal{N}/G\bar{\mathcal{N}}$ basis is larger than the Fock basis only by the factor $\frac{(1-\mu)^2}{1-2\mu}$, whereas the Majorana-string basis is larger than the minimal $G\mathcal{Z}$ basis by a factor of order $\sqrt{N}$ at every filling.
The quinary tree basis has a larger base than all of these bases, which grows up to $x=5$ at its transition at $\mu=\frac{2}{5}$, with the same change of the power and of the relative error.
The ternary tree basis grows faster than exponentially, and its filling only enters through the base $x$ of the number $\binom{N}{M}$ of Slater determinants.
At every fixed filling, the sizes are hence ordered as Fock $<$ minimal $G\mathcal{N}/G\bar{\mathcal{N}}$ $<$ minimal $G\mathcal{Z}$ $<$ Majorana-string $<$ quinary tree $GC$ $<$ ternary tree $\mathcal{G}\mathcal{C}$ for large $N$.
The $S_Z$ symmetry keeps the base and doubles the power $p$ (Appendix~\ref{sec:SpinZ}), and real-valued Hamiltonians approximately halve the sizes (Appendix~\ref{sec:Real}).

\begin{table}[htbp]
\centering
\small
\newcommand{\cellstack}[1]{{\renewcommand{\arraystretch}{1.1}\begin{tabular}[c]{@{}l@{}}#1\end{tabular}}}
\renewcommand{\arraystretch}{2.2}
\begin{tabular}{@{}l@{\hspace{1em}}l@{\hspace{1em}}l@{\hspace{1em}}l@{\hspace{1em}}l@{}}
\hline
Basis & Filling & $D_{\mathrm{asym}}(N,M)$ & Rel.\ error $\epsilon$ & Base \\
\hline
\cellstack{Minimal $G\mathcal{N}/G\bar{\mathcal{N}}$\\ Theorem~\ref{thm:GNSizeAsymptotic}} & $0<\mu<\frac{1}{2}$ & $\dfrac{1-\mu}{2\pi\mu(1-2\mu)}\,\dfrac{x^N}{N}$ & $\mathcal{O}(N^{-1})$ & \cellstack{$x=\mu^{-2\mu}(1-\mu)^{-2(1-\mu)}$\\ $1<x<4$} \\
& $\mu=\frac{1}{2}$ & $\dfrac{1}{2\sqrt{\pi}}\,\dfrac{x^N}{\sqrt{N}}$ & $\mathcal{O}(N^{-1/2})$ & $x=4$ \\
\hline
\cellstack{Minimal $G\mathcal{Z}$\\ Theorem~\ref{thm:GZSizeAsymptotic}} & $0<\mu<\frac{1}{4}$ & $\dfrac{(1-2\mu)^{3/2}}{2\pi\mu(1-4\mu)}\,\dfrac{x^N}{N}$ & $\mathcal{O}(N^{-1})$ & \cellstack{$x=\mu^{-2\mu}\left(\frac{1}{2}-\mu\right)^{-(1-2\mu)}$\\ $2<x<4$} \\
& $\mu=\frac{1}{4}$ & $\dfrac{1}{2\sqrt{\pi}}\,\dfrac{x^N}{\sqrt{N}}$ & $\mathcal{O}(N^{-1/2})$ & $x=4$ \\
& $\frac{1}{4}<\mu\leq\frac{1}{2}$ & $\dfrac{1}{\sqrt{\pi}}\,\dfrac{x^N}{\sqrt{N}}$ & $\mathcal{O}(N^{-1})$ & $x=4$ \\
\hline
\cellstack{Quinary $GC$\\ Theorem~\ref{thm:GCSizeAsymptotic}} & $0<\mu<\frac{2}{5}$ & $\dfrac{1-2\mu+s}{\pi\mu(1-6\mu+s)\sqrt{s}}\,\dfrac{x^N}{N}$ & $\mathcal{O}(N^{-1})$ & \cellstack{$x=\tfrac{1+2\mu+s}{4}\,\mu^{-2\mu}\left(\tfrac{1-2\mu+s}{4}\right)^{-2(1-\mu)}$\\ $2<x<5$} \\
& $\mu=\frac{2}{5}$ & $\left(\dfrac{3}{4}+\dfrac{\arcsin(3/7)}{2\pi}\right)\dfrac{\sqrt{5}}{2\sqrt{\pi}}\,\dfrac{x^N}{\sqrt{N}}$ & $\mathcal{O}(N^{-1/2})$ & $x=5$ \\
& $\frac{2}{5}<\mu\leq\frac{1}{2}$ & $\dfrac{\sqrt{5}}{2\sqrt{\pi}}\,\dfrac{x^N}{\sqrt{N}}$ & $\mathcal{O}(N^{-1})$ & $x=5$ \\
\hline
\cellstack{Ternary $\mathcal{G}\mathcal{C}$\\ Theorem~\ref{thm:GsCsSizeAsymptotic}} & $0\leq\mu\leq\frac{1}{2}$ & $x^N\left(\dfrac{N}{e\ln N}\right)^N$ & $\mathcal{O}\left(\frac{\ln\ln N}{\ln N}\right)$ & \cellstack{$x=\mu^{-\mu}(1-\mu)^{-(1-\mu)}$\\ $1\leq x\leq 2$} \\
\hline
\cellstack{Fock $|\bm{n}\rangle\langle\bm{m}|$\\ Theorem~\ref{thm:FockSizeAsymptotic}} & $0<\mu\leq\frac{1}{2}$ & $\dfrac{1}{2\pi\mu(1-\mu)}\,\dfrac{x^N}{N}$ & $\mathcal{O}(N^{-1})$ & \cellstack{$x=\mu^{-2\mu}(1-\mu)^{-2(1-\mu)}$\\ $1<x\leq 4$} \\
\hline
\cellstack{Majorana $\bm{\gamma}$\\ Theorem~\ref{thm:MajoranaSizeAsymptotic}} & $0<\mu<\frac{1}{4}$ & $\dfrac{(1-2\mu)^{3/2}}{2(1-4\mu)\sqrt{\pi\mu}}\,\dfrac{x^N}{\sqrt{N}}$ & $\mathcal{O}(N^{-1})$ & \cellstack{$x=\mu^{-2\mu}\left(\frac{1}{2}-\mu\right)^{-(1-2\mu)}$\\ $2<x<4$} \\
& $\mu=\frac{1}{4}$ & $\dfrac{1}{4}\,x^N$ & $\mathcal{O}(N^{-1/2})$ & $x=4$ \\
& $\frac{1}{4}<\mu\leq\frac{1}{2}$ & $\dfrac{1}{2}\,x^N$ & $\mathcal{O}\left(\left(\frac{x'}{4}\right)^N\right)$ & \cellstack{$x=4$\\ $x'=\mu^{-2\mu}\left(\frac{1}{2}-\mu\right)^{-(1-2\mu)}$} \\
\hline
\end{tabular}
\caption{Asymptotic sizes $D_{\mathrm{asym}}(N,M)$ of the operator bases for $N\to\infty$ at a fixed filling $\nu=M/N$, with $\mu\coloneqq\min(\nu,1-\nu)$ and the relative error $\epsilon=\left|D(N,M)/D_{\mathrm{asym}}(N,M)-1\right|$.
For the quinary tree basis, $s\coloneqq\sqrt{1+4\mu(1-\mu)}$.
Theorem~\ref{thm:GsCsSizeAsymptotic} fixes the size of the ternary tree basis only up to a factor $e^{\mathcal{O}(N\ln\ln N/\ln N)}$, so its error is the relative error $\epsilon=\frac{1}{N}\ln\frac{D(N,M)}{D_{\mathrm{asym}}(N,M)}$ of the base $D^{1/N}$.}
\label{tab:BasisSizes}
\end{table}

\subsection{Size of the Fock basis}

As a reference for the operator bases, we first count the operators of the Fock basis, i.e., the operators
\begin{align*}
    |\bm{n}\rangle\langle\bm{m}|+|\bm{m}\rangle\langle\bm{n}|
    \quad\textrm{and}\quad
    i\left(|\bm{n}\rangle\langle\bm{m}|-|\bm{m}\rangle\langle\bm{n}|\right),
\end{align*}
where $|\bm{n}\rangle$ and $|\bm{m}\rangle$ are any two $M$-electron Slater determinants of $N$ spin-orbitals.
These operators span all hermitian operators that act within the $M$-electron states.
As for the excitations, swapping $\bm{n}$ and $\bm{m}$ only changes the sign of the second operator, so we count every pair once.
For $\bm{n}=\bm{m}$, the first operator is $2|\bm{n}\rangle\langle\bm{n}|$ and the second one vanishes, as for $\G{\pm}{\varnothing}{\varnothing}$.

\begin{theorem}[Size of the Fock Basis]
\label{thm:FockSize}
In an $M$-electron state of $N$ spin-orbitals, the number of Fock basis operators that can have a non-zero contribution is given by
\begin{align}
    D_{\mathrm{Fock}}(N,M) = \binom{N}{M}^2.
    \label{eq:FockSize}
\end{align}
\end{theorem}

\begin{proof}
An $M$-electron Slater determinant is fixed by its $M$ occupied spin-orbitals, so there are $d\coloneqq\binom{N}{M}$ of them.
Every one of the $\binom{d}{2}$ pairs $\bm{n}\neq\bm{m}$ contributes two operators, and every one of the $d$ diagonal elements $\bm{n}=\bm{m}$ contributes one operator, which gives
\begin{align*}
    D_{\mathrm{Fock}}(N,M) = 2\binom{d}{2}+d = d(d-1)+d = d^2.
\end{align*}
\end{proof}

The missing operators on the diagonal hence exactly compensate the factor of two of the pairs, and $d^2$ is the dimension of the real vector space of the hermitian operators on the $M$-electron states.

\begin{theorem}[Asymptotic Size of the Fock Basis]
\label{thm:FockSizeAsymptotic}
In an $M$-electron state of $N$ spin-orbitals, the asymptotic form of Eq.~\eqref{eq:FockSize} for $N\to\infty$ at a fixed filling fraction $\nu=M/N$ is given by
\begin{align}
    D_{\mathrm{Fock}}(N,M) = \frac{x^N}{2\pi\mu(1-\mu)N}\left(1+\mathcal{O}(N^{-1})\right),
    \label{eq:FockSizeAsymptotic}
\end{align}
where $K\coloneqq\min(M,N-M)$ and $\mu\coloneqq\min(\nu,1-\nu)=K/N$ with $0<\mu\leq\frac{1}{2}$, and the base is $x\coloneqq\mu^{-2\mu}(1-\mu)^{-2(1-\mu)}$.
The base increases from $x\to 1$ for $\mu\to 0$ to $x=4$ at half filling.
At half filling, this gives
\begin{align}
    D_{\mathrm{Fock}}(N,N/2) = \frac{2\cdot 4^N}{\pi N}\left(1+\mathcal{O}(N^{-1})\right).
    \label{eq:FockSizeAsymptoticFull}
\end{align}
\end{theorem}

\begin{proof}
Since $\binom{N}{M}=\binom{N}{K}$, we use Stirling's formula $n!=\sqrt{2\pi n}\,(n/e)^n\left(1+\mathcal{O}(n^{-1})\right)$ for $N!$, $K!=(\mu N)!$ and $(N-K)!=((1-\mu)N)!$.
At a fixed $0<\mu\leq\frac{1}{2}$, the relative errors $\mathcal{O}((\mu N)^{-1})$ and $\mathcal{O}(((1-\mu)N)^{-1})$ are both $\mathcal{O}(N^{-1})$, and we have
\begin{align}
    \binom{N}{K}
    = \frac{N!}{K!\,(N-K)!}
    &= \frac{\sqrt{2\pi N}}{\sqrt{2\pi\mu N}\sqrt{2\pi(1-\mu)N}}\,
    \frac{N^Ne^{-N}}{(\mu N)^{\mu N}e^{-\mu N}\left((1-\mu)N\right)^{(1-\mu)N}e^{-(1-\mu)N}}
    \left(1+\mathcal{O}(N^{-1})\right)
    \nonumber\\
    &= \frac{1}{\sqrt{2\pi\mu(1-\mu)N}}\,\mu^{-\mu N}(1-\mu)^{-(1-\mu)N}\left(1+\mathcal{O}(N^{-1})\right),
    \label{eq:FockStirling}
\end{align}
where the exponentials cancel, since $e^{-\mu N}e^{-(1-\mu)N}=e^{-N}$, and so do the powers of $N$, since $N^{\mu N}N^{(1-\mu)N}=N^N$.
Squaring Eq.~\eqref{eq:FockStirling} and using $\mu^{-2\mu N}(1-\mu)^{-2(1-\mu)N}=x^N$ gives Eq.~\eqref{eq:FockSizeAsymptotic}.
The logarithm of the base, $\ln x=-2\mu\ln\mu-2(1-\mu)\ln(1-\mu)$, has the derivative $\frac{\mathrm{d}\ln x}{\mathrm{d}\mu}=2\ln\frac{1-\mu}{\mu}>0$ for $0<\mu<\frac{1}{2}$, so $x$ increases from $x\to 1$ for $\mu\to 0$ up to its maximum $x=4$ at $\mu=\frac{1}{2}$.
Inserting $\mu=\frac{1}{2}$, i.e., $2\pi\mu(1-\mu)N=\frac{\pi N}{2}$, into Eq.~\eqref{eq:FockSizeAsymptotic} gives Eq.~\eqref{eq:FockSizeAsymptoticFull}.
\end{proof}

Unlike the operator bases below, the Fock basis has no transition, and its prefactor decays as $N^{-1}$ at every filling.
Below half filling, the $G\mathcal{N}/G\bar{\mathcal{N}}$ basis has the same base $x$, and comparing with Theorem~\ref{thm:GNSizeAsymptotic} gives $D_{G\mathcal{N}/G\bar{\mathcal{N}}}(N,M)=\frac{1}{1-r}D_{\mathrm{Fock}}(N,M)\left(1+\mathcal{O}(N^{-1})\right)$, since the last summand $\binom{N}{K}^2$ of Eq.~\eqref{eq:GNSizeMin} is $D_{\mathrm{Fock}}(N,M)$.
At half filling, the $G\mathcal{N}/G\bar{\mathcal{N}}$ basis is larger by a factor of $\frac{\sqrt{\pi N}}{4}\left(1+\mathcal{O}(N^{-1/2})\right)$.

\subsection{Size of the \texorpdfstring{$G\mathcal{N}$}{GNs} minimal basis}

\begin{lemma}[Surviving Operators of the $G\mathcal{N}$ and $G\bar{\mathcal{N}}$ Bases]
\label{lem:GNSurvival}
In an $M$-electron state of $N$ spin-orbitals, the sets of $G\mathcal{N}$ and $G\bar{\mathcal{N}}$ basis operators that can have a non-zero contribution are
\begin{align}
    &\{\G{\pm}{p}{q} \mathcal{N}^s~|~|p|=|q|\leq N-M,~|p|+|s|\leq M,~(p\cup q)\cap s = \varnothing\},
    \label{eq:GNSurvival}
    \\
    &\{\G{\pm}{p}{q} \bar{\mathcal{N}}^s~|~|p|=|q|\leq M,~|p|+|s|\leq N-M,~(p\cup q)\cap s = \varnothing\},
    \label{eq:GNbarSurvival}
\end{align}
where $p\cap q = \varnothing$ by definition of the excitation, and $\bar{\mathcal{N}}^s\coloneqq\prod_{i\in s}\bar{n}_i$ is the hole number string with $\bar{n}_i=\mathbbold{1}-n_i$.
\end{lemma}

\begin{proof}
The particle-number string $\mathcal{N}^s$ annihilates a determinant unless all spin-orbitals in $s$ are occupied, in which case it acts as the identity.
The particle-number preserving excitation $\G{\pm}{p}{q}$ (with $m=|p|=|q|$) can only act if there are at least $m$ electrons and $m$ holes, i.e., it consumes $m$ electrons and $m$ holes. Then for the particle-number string $\mathcal{N}^s$, only $M-m$ electrons are left, which can only be satisfied if $|s|\leq M-m$. Hence the survival condition for $\{\G{\pm}{p}{q} \mathcal{N}^s\}$ operators is $m+|s|\leq M$.
For $\bar{\mathcal{N}}^s$, the spin-orbitals in $s$ must be unoccupied instead, which gives $|s|\leq N-M-m$, i.e., $m+|s|\leq N-M$.
\end{proof}

\begin{theorem}[Size of the $G\mathcal{N}$ and $G\bar{\mathcal{N}}$ Bases]
\label{thm:GNSize}
In an $M$-electron state of $N$ spin-orbitals, the number of $G\mathcal{N}$ basis operators that can have a non-zero contribution is given by
\begin{align}
    D_{G\mathcal{N}}(N,M) &= \sum_{k=0}^{M}
    \binom{N}{k}^2
    - \sum_{k=0}^{M}
    \binom{N}{k}
    \sum_{m=N-M+1}^k \binom{k}{m} \binom{N-k}{m},
    \label{eq:GNSize}
\end{align}
and for the $G\bar{\mathcal{N}}$ basis, we have $D_{G\bar{\mathcal{N}}}(N,M)=D_{G\mathcal{N}}(N,N-M)$.
Unlike the Fock basis, the $G\mathcal{N}$ and $G\bar{\mathcal{N}}$ bases are not invariant under particle-hole exchange ($M \leftrightarrow N-M$).
The $G\mathcal{N}$ is smaller below half filling ($M<N/2$), whereas the $G\bar{\mathcal{N}}$ is smaller above half filling ($M > N/2$).
When only considering the smaller basis for a specific filling, we can further simplify
\begin{align}
    D_{G\mathcal{N}/G\bar{\mathcal{N}}}(N,M)
    \coloneqq
    \min(D_{G\mathcal{N}}(N,M), D_{G\bar{\mathcal{N}}}(N,M)) = \sum_{k=0}^{K} \binom{N}{k}^2,
    \label{eq:GNSizeMin}
\end{align}
where $K\coloneqq\min(M,N-M)$.
\end{theorem}

\begin{proof}
For the $G\mathcal{N}$ basis, we enumerate the operators $\G{\pm}{p}{q}\mathcal{N}^s$ by choosing the $2m$ spin-orbitals of $p$ and $q$ out of all $N$, then one of the $\binom{2m}{m}$ bipartitions of these $2m$ spin-orbitals into the $m$ spin-orbitals of $p$ and the $m$ spin-orbitals of $q$, and finally the $k$ spin-orbitals of $s$ out of the remaining $N-2m$.
This overcounts every excitation by a factor of 2, as $(p,q)$ and $(q,p)$ are counted as two bipartitions, but every excitation comes with the two symmetries $\alpha=\pm 1$, so both factors cancel out.
For $m=0$, the swap is trivial and only $\G{+}{\varnothing}{\varnothing}=2\cdot\mathbbold{1}$ is counted, so the count is again one.
By Lemma~\ref{lem:GNSurvival}, the $k$ spin-orbitals in $\mathcal{N}^s$ have to be occupied, so $k$ only runs up to $M-m$.
This upper limit never exceeds the $N-2m$ remaining spin-orbitals, since $m\leq N-M$.
We then replace $k$ by $k-m$, such that $k$ is the total number of electrons consumed by the operator, and interchange the two sums,
\begin{align*}
    D_{G\mathcal{N}}(N,M)
    &=
    \sum_{m=0}^{\min(M, N-M)} \binom{N}{2m}\binom{2m}{m}
    \sum_{k=0}^{M-m}\binom{N-2m}{k}
    \\
    &=
    \sum_{m=0}^{\min(M, N-M)}\sum_{k=m}^{M} \binom{N}{2m}\binom{2m}{m}
    \binom{N-2m}{k-m}
    \\
    &=
    \sum_{k=0}^{M}\sum_{m=0}^{\min(k, N-M)} \binom{N}{2m}\binom{2m}{m}
    \binom{N-2m}{k-m}
    \\
    &=
    \sum_{k=0}^{M} \binom{N}{k}
    \sum_{m=0}^{\min(k, N-M)} \binom{k}{m} \binom{N-k}{m}
    \\
    &=
    \sum_{k=0}^{M} \binom{N}{k}
    \left[
    \sum_{m=0}^{k} \binom{k}{m} \binom{N-k}{m}
    - \sum_{m=N-M+1}^k \binom{k}{m} \binom{N-k}{m}
    \right]
    \\
    &=
    \sum_{k=0}^{M}
    \binom{N}{k}^2
    - \sum_{k=0}^{M}
    \binom{N}{k}
    \sum_{m=N-M+1}^k \binom{k}{m} \binom{N-k}{m}
    .
\end{align*}
In the last step, we used Vandermonde's identity $\sum_{m=0}^k\binom{k}{m}\binom{N-k}{m}=\binom{N}{k}$.
For the $G\bar{\mathcal{N}}$ basis, the $k$ spin-orbitals in $\bar{\mathcal{N}}^s$ now have to be unoccupied, so $k$ only runs up to $N-M-m$. Therefore $D_{G\bar{\mathcal{N}}}(N,M)=D_{G\mathcal{N}}(N,N-M)$.

It remains to show Eq.~\eqref{eq:GNSizeMin}.
In the first line of the derivation, the outer sum runs up to $\min(M,N-M)$ for both $D_{G\mathcal{N}}(N,M)$ and $D_{G\bar{\mathcal{N}}}(N,M)=D_{G\mathcal{N}}(N,N-M)$, whereas the inner sum runs up to $M-m$ and $N-M-m$, respectively.
Since all summands are non-negative, $D_{G\mathcal{N}}(N,M)\leq D_{G\bar{\mathcal{N}}}(N,M)$ for $M\leq N/2$, and $D_{G\bar{\mathcal{N}}}(N,M)\leq D_{G\mathcal{N}}(N,M)$ for $M\geq N/2$.
For $M\leq N/2$, the second sum in the last line is empty, since $k\leq M<N-M+1$, and hence
\begin{align*}
    \min(D_{G\mathcal{N}}(N,M), D_{G\bar{\mathcal{N}}}(N,M))
    = D_{G\mathcal{N}}(N,M)
    = \sum_{k=0}^{M}\binom{N}{k}^2.
\end{align*}
For $M\geq N/2$, the same argument applies to $D_{G\bar{\mathcal{N}}}(N,M)=D_{G\mathcal{N}}(N,N-M)$ with $M$ replaced by $N-M$, which gives Eq.~\eqref{eq:GNSizeMin}.
\end{proof}

\begin{theorem}[Asymptotic Size of the $G\mathcal{N}/G\bar{\mathcal{N}}$ Basis]
\label{thm:GNSizeAsymptotic}
In an $M$-electron state of $N$ spin-orbitals, the asymptotic form of Eq.~\eqref{eq:GNSizeMin} for $N\to\infty$ at a fixed filling fraction $\nu=M/N$ is given by
\begin{align}
    D_{G\mathcal{N}/G\bar{\mathcal{N}}}(N,M) =
    \begin{cases}
        \dfrac{x^N}{2\pi\mu(1-\mu)(1-r)N}\left(1+\mathcal{O}(N^{-1})\right), & \mu<\frac{1}{2}, \\[3ex]
        \dfrac{4^N}{2\sqrt{\pi N}}\left(1+\mathcal{O}(N^{-1/2})\right), & \mu=\frac{1}{2},
    \end{cases}
    \label{eq:GNSizeAsymptotic}
\end{align}
where $K\coloneqq\min(M,N-M)$ and $\mu\coloneqq\min(\nu,1-\nu)=K/N$ with $0<\mu\leq\frac{1}{2}$, the base is $x\coloneqq\mu^{-2\mu}(1-\mu)^{-2(1-\mu)}$, and $r\coloneqq\left(\frac{\mu}{1-\mu}\right)^2$.
The base is the one of the Fock basis and increases from $x\to 1$ for $\mu\to 0$ to $x=4$ at the transition at half filling, where $r\to 1$.
\end{theorem}

\begin{proof}
We denote the summands of Eq.~\eqref{eq:GNSizeMin} by $b_m\coloneqq\binom{N}{m}^2$ and their ratio by
\begin{align*}
    R_m \coloneqq \frac{b_{m-1}}{b_m} = \left(\frac{m}{N-m+1}\right)^2.
\end{align*}

\textbf{Below the transition, $\mu<\frac{1}{2}$.}
We factor out the last summand $b_K=\binom{N}{K}^2$ and write the ratios of the remaining summands as telescoping products, i.e., as products of the ratios of consecutive summands, in which all intermediate summands cancel,
\begin{align}
    D_{G\mathcal{N}/G\bar{\mathcal{N}}}(N,M) = \binom{N}{K}^2\sum_{k=0}^{K}\frac{b_{K-k}}{b_K},
    \qquad
    \frac{b_{K-k}}{b_K}=\prod_{j=0}^{k-1}\frac{b_{K-j-1}}{b_{K-j}}=\prod_{j=0}^{k-1}R_{K-j}.
    \label{eq:GNFactorOut}
\end{align}
With $K=\mu N$ and $N-K=(1-\mu)N$, every factor of the product can be written as
\begin{gather*}
    R_{K-j}
    = \left(\frac{K-j}{N-K+j+1}\right)^2
    = \left(\frac{K}{N-K}\right)^2\left(\frac{1-\frac{j}{K}}{1+\frac{j+1}{N-K}}\right)^2
    = r \varphi_j,
    \\
    r\coloneqq\left(\frac{\mu}{1-\mu}\right)^2,
    \quad
    \varphi_j\coloneqq\left(\frac{1-\frac{j}{K}}{1+\frac{j+1}{N-K}}\right)^2,
\end{gather*}
where $0 < r < 1$ for $0 <\mu<\frac{1}{2}$, and $0<\varphi_j\leq 1$ for $j=0,\dots,K-1$, since the numerator of the bracket in $\varphi_j$ is at most one and its denominator is at least one.
Hence, the summands are
\begin{align}
    \frac{b_{K-k}}{b_K} = r^k\prod_{j=0}^{k-1}\varphi_j,
    \label{eq:GNRatioExact}
\end{align}
and the sum in Eq.~\eqref{eq:GNFactorOut} is a geometric series with corrections $\varphi_j$, which we bound from above and below.

\emph{Upper bound by the geometric series.}
Since $\varphi_j\leq 1$, every summand in Eq.~\eqref{eq:GNRatioExact} is at most $r^k$, and we extend the finite sum to the full geometric series,
\begin{align*}
    \sum_{k=0}^{K}\frac{b_{K-k}}{b_K}
    \leq \sum_{k=0}^{K}r^k
    \leq \sum_{k=0}^{\infty}r^k
    = \frac{1}{1-r},
\end{align*}
such that the upper bound is
\begin{align*}
    D_{G\mathcal{N}/G\bar{\mathcal{N}}}(N,M) = \binom{N}{K}^2\sum_{k=0}^{K}\frac{b_{K-k}}{b_K} \leq \frac{1}{1-r} \binom{N}{K}^2.
\end{align*}

\emph{Lower bound including the corrections $\varphi_j$.}
With $\frac{1}{1+y}\geq 1-y$ for $y\geq 0$, and then $y^2\geq 2y-1$, which holds since $(y-1)^2\geq 0$, every correction is bounded from below by
\begin{align*}
    \varphi_j
    \geq \left(1-\frac{j}{K}\right)^2\left(1-\frac{j+1}{N-K}\right)^2
    \geq 2\left(1-\frac{j}{K}\right)\left(1-\frac{j+1}{N-K}\right)-1
    \geq 1-\frac{2j}{K}-\frac{2(j+1)}{N-K}.
\end{align*}
In the first step, we may square the bound, since $1-\frac{j+1}{N-K}>0$ for $j+1\leq K<N-K$, and in the last step, we dropped the non-negative term $\frac{2j(j+1)}{K(N-K)}$.
Since $0<\varphi_j\leq 1$, we can apply the Weierstrass product inequality $\prod_{j}(1-y_j)\geq 1-\sum_{j}y_j$ for $0\leq y_j\leq 1$ directly to $y_j=1-\varphi_j$, which yields
\begin{align*}
    \prod_{j=0}^{k-1}\varphi_j
    &\geq 1-\sum_{j=0}^{k-1}\left(1-\varphi_j\right)
    \geq 1-\sum_{j=0}^{k-1}\left(\frac{2j}{K}+\frac{2(j+1)}{N-K}\right)
    \\
    &= 1-\frac{k(k-1)}{K}-\frac{k(k+1)}{N-K}
    \geq 1-k(k+1)\left(\frac{1}{K}+\frac{1}{N-K}\right)
    \\
    &= 1-\frac{k(k+1)}{\mu(1-\mu)N},
\end{align*}
where we used $\sum_{j=0}^{k-1}j=\frac{k(k-1)}{2}$, $\sum_{j=0}^{k-1}(j+1)=\frac{k(k+1)}{2}$, and $\frac{1}{K}+\frac{1}{N-K}=\frac{N}{K(N-K)}=\frac{1}{\mu(1-\mu)N}$.
Inserting this into Eq.~\eqref{eq:GNRatioExact} and extending the second sum to infinity, we obtain
\begin{align*}
    \sum_{k=0}^{K}\frac{b_{K-k}}{b_K}
    &\geq \sum_{k=0}^{K}r^k-\frac{1}{\mu(1-\mu)N}\sum_{k=0}^{K}k(k+1)r^k
    \geq \sum_{k=0}^{K}r^k-\frac{1}{\mu(1-\mu)N}\sum_{k=0}^{\infty}k(k+1)r^k
    \\
    &= \frac{1-r^{K+1}}{1-r}-\frac{1}{\mu(1-\mu)N}\frac{2r}{(1-r)^3}
    \\
    &= \frac{1}{1-r}\left(1-r^{K+1}-\frac{2\sqrt{r}}{(1-\sqrt{r})^2N}\right).
\end{align*}
Here, we used the finite geometric series, and the second series follows from differentiating the geometric series twice, which is allowed within the radius of convergence $|r|<1$,
\begin{align*}
    \sum_{k=0}^{\infty}k(k+1)r^k
    = r\sum_{k=0}^{\infty}\frac{\mathrm{d}^2}{\mathrm{d}r^2}r^{k+1}
    = r\frac{\mathrm{d}^2}{\mathrm{d}r^2}\frac{r}{1-r}
    = \frac{2r}{(1-r)^3}.
\end{align*}

In the last step, we inserted $\mu=\frac{\sqrt{r}}{1+\sqrt{r}}$ and $1-\mu=\frac{1}{1+\sqrt{r}}$, i.e., $\mu(1-\mu)=\frac{\sqrt{r}}{(1+\sqrt{r})^2}$, and $1-r=(1-\sqrt{r})(1+\sqrt{r})$, such that $\frac{1}{\mu(1-\mu)}\frac{2r}{(1-r)^2}=\frac{2r(1+\sqrt{r})^2}{\sqrt{r}(1-\sqrt{r})^2(1+\sqrt{r})^2}=\frac{2\sqrt{r}}{(1-\sqrt{r})^2}$.

\emph{Asymptotic form of the sum.}
Combining both bounds with Eq.~\eqref{eq:GNFactorOut}, we have
\begin{align}
    1-r^{K+1}-\frac{2\sqrt{r}}{(1-\sqrt{r})^2N}
    \leq
    (1-r)\binom{N}{K}^{-2}D_{G\mathcal{N}/G\bar{\mathcal{N}}}(N,M)
    \leq 1.
    \label{eq:GNSandwich}
\end{align}
The sandwich only uses $0<K<\frac{N}{2}$, and not that $\mu$ is fixed.
Since $r^{K+1}$ decays exponentially in $N$, the lower bound deviates from one by $\mathcal{O}(N^{-1})$, which proves that
\begin{align}
    D_{G\mathcal{N}/G\bar{\mathcal{N}}}(N,M) = \frac{1}{1-r}\binom{N}{K}^2\left(1+\mathcal{O}(N^{-1})\right).
    \label{eq:GNSizeAsymptoticLast}
\end{align}
With Stirling's formula $n!=\sqrt{2\pi n}\,(n/e)^n\left(1+\mathcal{O}(n^{-1})\right)$, we have
\begin{align*}
    \binom{N}{K} &= \frac{\sqrt{2\pi N}}{\sqrt{2\pi\mu N}\sqrt{2\pi(1-\mu)N}}\frac{N^N}{(\mu N)^{\mu N}\left((1-\mu)N\right)^{(1-\mu)N}}\left(1+\mathcal{O}(N^{-1})\right)
    \\
    &= \frac{1}{\sqrt{2\pi\mu(1-\mu)N}}\,\mu^{-\mu N}(1-\mu)^{-(1-\mu)N}\left(1+\mathcal{O}(N^{-1})\right)
    \\
    &= \frac{x^{N/2}}{\sqrt{2\pi\mu(1-\mu)N}}\left(1+\mathcal{O}(N^{-1})\right).
\end{align*}
Here, the factors $e^{-n}$ cancel since $K+(N-K)=N$, the powers of $N$ cancel in the same way, and the three relative errors $\mathcal{O}(N^{-1})$, $\mathcal{O}((\mu N)^{-1})$ and $\mathcal{O}(((1-\mu)N)^{-1})$ combine to $\mathcal{O}(N^{-1})$ at fixed $\mu$.
In the last step, we used $\mu^{-\mu N}(1-\mu)^{-(1-\mu)N}=x^{N/2}$.
Squaring $\binom{N}{K}$ and inserting it into Eq.~\eqref{eq:GNSizeAsymptoticLast}
gives the first case of Eq.~\eqref{eq:GNSizeAsymptotic}.
Since $x$ is the base of the Fock basis, it increases from $x\to 1$ for $\mu\to 0$ to $x=4$ at half filling by the proof of Theorem~\ref{thm:FockSizeAsymptotic}, so $x<4$ below half filling.

\textbf{At the transition, $\mu=\frac{1}{2}$.}
Now $K=N/2$ is the center of the symmetric sequence $b_m=b_{N-m}$, and Vandermonde's identity gives $\sum_{m=0}^{N}b_m=\binom{2N}{N}$.
Hence, the sum is exactly
\begin{align}
    D_{G\mathcal{N}/G\bar{\mathcal{N}}}(N,N/2)
    = \frac{1}{2}\left(\sum_{m=0}^{N}b_m + b_{N/2}\right)
    = \frac{1}{2}\left(\binom{2N}{N}+\binom{N}{N/2}^2\right).
    \label{eq:GNSizeHalf}
\end{align}
Stirling's formula gives $\binom{2N}{N}=\frac{4^N}{\sqrt{\pi N}}\left(1+\mathcal{O}(N^{-1})\right)$ and $\binom{N}{N/2}^2=\frac{2\cdot 4^N}{\pi N}\left(1+\mathcal{O}(N^{-1})\right)$.
Inserting both into Eq.~\eqref{eq:GNSizeHalf} gives
\begin{align*}
    D_{G\mathcal{N}/G\bar{\mathcal{N}}}(N,N/2)
    = \frac{1}{2}\left(\frac{4^N}{\sqrt{\pi N}}+\frac{2\cdot 4^N}{\pi N}\right)\left(1+\mathcal{O}(N^{-1})\right)
    = \frac{4^N}{2\sqrt{\pi N}}\left(1+\frac{2}{\sqrt{\pi N}}\right)\left(1+\mathcal{O}(N^{-1})\right),
\end{align*}
which is the second case of Eq.~\eqref{eq:GNSizeAsymptotic}, since $\frac{2}{\sqrt{\pi N}}=\mathcal{O}(N^{-1/2})$.

\end{proof}

\subsection{Size of the \texorpdfstring{$G\mathcal{Z}$}{GZs} minimal basis}

\begin{lemma}[Surviving Operators of the $G\mathcal{Z}$ Basis]
\label{lem:GZSurvival}
In an $M$-electron state of $N$ spin-orbitals, the set of $G\mathcal{Z}$ basis operators that can have a non-zero contribution is
\begin{align}
    \{\G{\pm}{p}{q} \mathcal{Z}^s~|~|p|=|q|\leq\min(M,N-M),~(p\cup q)\cap s = \varnothing\},
    \label{eq:GZSurvival}
\end{align}
where $p\cap q = \varnothing$ by definition of the excitation.
\end{lemma}

\begin{proof}
A $\G{\pm}{p}{q} \mathcal{Z}^s$ operator has a non-zero contribution in an $M$-electron state of $N$ spin-orbitals if and only if it does not annihilate at least one $M$-electron determinant.
For any Slater determinant $|\bm{n}\rangle$ with occupations $n_i\in\{0,1\}$ we have $Z_i|\bm{n}\rangle=(-1)^{n_i}|\bm{n}\rangle$.
The string $\mathcal{Z}^s$ only changes the sign of a determinant and can never annihilate it, it therefore suffices to consider the excitation operator.
As in the proof of Lemma~\ref{lem:GNSurvival}, the particle-number preserving excitation $\G{\pm}{p}{q}$ (with $m=|p|=|q|$) consumes $m$ electrons and $m$ holes, which requires $m\leq M$ and $m\leq N-M$.
For $m=0$, the excitation is proportional to the identity, and the condition holds trivially.
\end{proof}

\begin{theorem}[Size of the $G\mathcal{Z}$ Basis]
In an $M$-electron state of $N$ spin-orbitals, the number of $G\mathcal{Z}$ basis operators that can have a non-zero contribution is given by
\begin{align}
    D_{G\mathcal{Z}}(N,M) = \sum_{m=0}^{K}\binom{N}{2m}\binom{2m}{m}2^{N-2m},
    \label{eq:GZSize}
\end{align}
where $K\coloneqq\min(M,N-M)$.
At half filling, $K=\lfloor N/2\rfloor$, this basis size simplifies to
\begin{align}
    D_{G\mathcal{Z}}(N,\lfloor N/2\rfloor) = \binom{2N}{N}.
    \label{eq:GZSizeFull}
\end{align}
\end{theorem}

\begin{proof}
We enumerate the operators $\G{\pm}{p}{q}\mathcal{Z}^s$ as the operators $\G{\pm}{p}{q}\mathcal{N}^s$ in the proof of Theorem~\ref{thm:GNSize}, where every excitation is again counted once.
Since the $\mathcal{Z}$-strings do not restrict the survival of the operators, the $k$ spin-orbitals of $s$ can be any of the remaining $N-2m$, and only $m$ is restricted, running up to $K$, which gives
\begin{align*}
    D_{G\mathcal{Z}}(N, M)
    &=
    \sum_{m=0}^{K} \binom{N}{2m}\binom{2m}{m}
    \sum_{k=0}^{N-2m} \binom{N-2m}{k}
    \\
    &=
    \sum_{m=0}^{K} \binom{N}{2m}\binom{2m}{m}
    2^{N-2m},
\end{align*}
where we used the binomial theorem $\sum_{k=0}^{n}\binom{n}{k}=(1+1)^n=2^n$. At half filling, we insert $K=\lfloor N/2\rfloor$ into the first line of the derivation, i.e., before we use the binomial theorem, and obtain
\begin{align}
    D_{G\mathcal{Z}}(N,\lfloor N/2\rfloor)
    &= \sum_{m=0}^{\lfloor N/2\rfloor}\binom{N}{2m}\binom{2m}{m}\sum_{k=0}^{N-2m}\binom{N-2m}{k}
    = \sum_{m=0}^{\lfloor N/2\rfloor}\sum_{k=m}^{N-m}\binom{N}{2m}\binom{2m}{m}\binom{N-2m}{k-m}
    \nonumber\\
    &= \sum_{k=0}^{N}\binom{N}{k}\sum_{m=0}^{\min(k,N-k)}\binom{k}{m}\binom{N-k}{m}
    = \sum_{k=0}^{N}\binom{N}{k}^2
    = \binom{2N}{N}.
\end{align}
\end{proof}

\begin{theorem}[Asymptotic Size of the $G\mathcal{Z}$ Basis]
\label{thm:GZSizeAsymptotic}
In an $M$-electron state of $N$ spin-orbitals, the asymptotic form of Eq.~\eqref{eq:GZSize} for $N\to\infty$ at a fixed filling fraction $\nu=M/N$ is given by
\begin{align}
    D_{G\mathcal{Z}}(N,M) =
    \begin{cases}
        \dfrac{x^N}{2\pi\mu\sqrt{1-2\mu}\,(1-r)N}\left(1+\mathcal{O}(N^{-1})\right), & \mu<\frac{1}{4}, \\[3ex]
        \dfrac{4^N}{2\sqrt{\pi N}}\left(1+\mathcal{O}(N^{-1/2})\right), & \mu=\frac{1}{4}, \\[3ex]
        \dfrac{4^N}{\sqrt{\pi N}}\left(1+\mathcal{O}(N^{-1})\right), & \frac{1}{4}<\mu\leq\frac{1}{2},
    \end{cases}
    \label{eq:GZSizeAsymptotic}
\end{align}
where $K\coloneqq\min(M,N-M)$ and $\mu\coloneqq\min(\nu,1-\nu)=K/N$ with $0<\mu\leq\frac{1}{2}$, the base is $x\coloneqq\mu^{-2\mu}\left(\frac{1}{2}-\mu\right)^{-(1-2\mu)}$, and $r\coloneqq\left(\frac{\mu}{1/2-\mu}\right)^2$.
The base increases from $x\to 2$ for $\mu\to 0$ to $x=4$ at the transition at quarter filling, where $r\to 1$.
\end{theorem}

\begin{proof}
We denote the summands of Eq.~\eqref{eq:GZSize} by
\begin{align*}
    a_m\coloneqq\binom{N}{2m}\binom{2m}{m}2^{N-2m}=\frac{N!}{m!\,m!\,(N-2m)!}2^{N-2m}
\end{align*}
and their ratio by
\begin{align*}
    R_m \coloneqq \frac{a_{m-1}}{a_m} = \frac{4m^2}{(N-2m+2)(N-2m+1)},
\end{align*}
which increases in $m$.

\textbf{Below the transition, $\mu<\frac{1}{4}$.}
As for the $G\mathcal{N}/G\bar{\mathcal{N}}$ basis in the proof of Theorem~\ref{thm:GNSizeAsymptotic}, we factor out the last summand and write the ratios of the remaining summands as telescoping products,
\begin{align*}
    D_{G\mathcal{Z}}(N,M) = a_K\sum_{k=0}^{K}\frac{a_{K-k}}{a_K},
    \quad\textrm{where }\quad
    \frac{a_{K-k}}{a_K}= \frac{a_{K-k}}{a_{K-k+1}} \frac{a_{K-k+1}}{a_{K-k+2}} \cdots \frac{a_{K-1}}{a_K} = \prod_{j=0}^{k-1} R_{K-j}.
\end{align*}
Every factor of the product can be written as
\begin{align*}
    R_{K-j}
    &= \frac{4(K-j)^2}{(N-2K+2j+2)(N-2K+2j+1)}
    \\
    &= \left(\frac{2K}{N-2K}\right)^2 \frac{\left(1-\frac{j}{K}\right)^2}{\left(1+\frac{2(j+1)}{N-2K}\right)\left(1+\frac{2(j+1/2)}{N-2K}\right)}
    = r\varphi_j,
\end{align*}
where $r= \left(\frac{2K}{N-2K}\right)^2<1$ for $\mu<\frac{1}{4}$ is the $r$ of Theorem~\ref{thm:GZSizeAsymptotic}, and
\begin{align*}
     \varphi_j\coloneqq{}\frac{\left(1-\frac{j}{K}\right)^2}{\left(1+\frac{2(j+1)}{N-2K}\right)\left(1+\frac{2(j+1/2)}{N-2K}\right)}
    \leq
    \frac{\left(1-\frac{j}{K}\right)^2}{\left(1+\frac{2(j+1/2)}{N-2K}\right)^2} \leq 1.
\end{align*}

\emph{Upper bound by the geometric series.}
We can hence compute an upper bound using the geometric series in $r$, which yields
\begin{align*}
    D_{G\mathcal{Z}}(N,M) &= a_K\sum_{k=0}^{K} \prod_{j=0}^{k-1} R_{K-j} \leq a_K\sum_{k=0}^{K} r^k \leq a_K\sum_{k=0}^{\infty} r^k = a_K \frac{1}{1-r}.
\end{align*}

\emph{Lower bound including the corrections $\varphi_j$.}
For the lower bound, we use that
\begin{align*}
     \varphi_j
    &\geq
    \left(\frac{1-\frac{j}{K}}{1+\frac{2(j+1)}{N-2K}}
    \right)^2
    \geq
    2 \frac{1-\frac{j}{K}}{1+\frac{2(j+1)}{N-2K}} - 1
    \geq
    2 \left(1-\frac{j}{K}\right) \left(1 - \frac{2(j+1)}{N-2K}\right) - 1
    \\
    &\geq 1-\frac{2j}{K} - \frac{4(j+1)}{N-2K}
    \geq 1-2(j+1)\left(\frac{1}{K} + \frac{2}{N-2K}\right)
    = 1 - (j+1) \frac{2N}{K(N-2K)}
    \\
    &=
    1 - (j+1) \frac{\sqrt{r}}{\mu K},
\end{align*}
where we used $1-\frac{j}{K}\geq 0$, $\frac{1}{1+y}\geq 1-y$ for $y\geq 0$, and $\frac{N}{K(N-2K)}=\frac{1}{K}\frac{N}{2K}\frac{2K}{N-2K}=\frac{\sqrt{r}}{2\mu K}$, i.e., $0\leq 1-\varphi_j\leq (j+1)\frac{\sqrt{r}}{\mu K}$.
This lower bound becomes negative for large $j$, so we do not multiply the bounds of the individual factors, but apply the Weierstrass product inequality $\prod_{j}(1-y_j)\geq 1-\sum_{j}y_j$ for $0\leq y_j\leq 1$ directly to $y_j=1-\varphi_j$.
This yields
\begin{align*}
    \sum_{k=0}^{K} \prod_{j=0}^{k-1} R_{K-j}
    &=  \sum_{k=0}^{K} r^k \prod_{j=0}^{k-1} \varphi_j
    \geq
    \sum_{k=0}^{K} r^k \left(1 - \sum_{j=0}^{k-1}(1-\varphi_j)\right)
    \\
    &\geq
    \sum_{k=0}^{K} r^k \left(1 - \sum_{j=0}^{k-1} (j+1)\frac{\sqrt{r}}{\mu K}\right)
    \\
    &=
    \sum_{k=0}^{K} r^k \left(1 - \frac{\sqrt{r}}{\mu K} \frac{k(k+1)}{2}\right)
    \geq
    \sum_{k=0}^{K} r^k - \frac{\sqrt{r}}{2\mu K} \sum_{k=0}^{\infty} k(k+1) r^k
    \\
    &= \frac{1-r^{K+1}}{1-r} - \frac{\sqrt{r}}{2\mu K} \frac{2r}{(1-r)^3}
    = \frac{1}{1-r}\left(1-r^{K+1} - \frac{r^{3/2}}{\mu (1-r)^2 K}\right).
\end{align*}

\emph{Asymptotic form of the sum.}
Together with the upper bound, we obtain the sandwich
\begin{align*}
    1-r^{K+1}-\frac{r^{3/2}}{\mu (1-r)^2 K}
    \leq
    \frac{1-r}{a_K}D_{G\mathcal{Z}}(N,M)
    \leq 1.
\end{align*}
Since $r^{K+1}$ decays exponentially in $N$, the lower bound deviates from one by $\mathcal{O}(N^{-1})$, which proves that
\begin{align}
    D_{G\mathcal{Z}}(N,M) = \frac{a_K}{1-r}\left(1+\mathcal{O}(N^{-1})\right).
    \label{eq:GZSizeAsymptoticLast}
\end{align}
With Stirling's formula $n!=\sqrt{2\pi n}\,(n/e)^n\left(1+\mathcal{O}(n^{-1})\right)$ for $N!$, $K!$ and $(N-2K)!$, we have
\begin{align}
    a_K &= \frac{\sqrt{2\pi N}}{2\pi\mu N\sqrt{2\pi(1-2\mu)N}}\frac{N^N}{(\mu N)^{2\mu N}\left((1-2\mu)N\right)^{(1-2\mu)N}}2^{(1-2\mu)N}\left(1+\mathcal{O}(N^{-1})\right)
    \nonumber\\
    &= \frac{1}{2\pi\mu\sqrt{1-2\mu}\,N}\,\mu^{-2\mu N}\left(\frac{1-2\mu}{2}\right)^{-(1-2\mu)N}\left(1+\mathcal{O}(N^{-1})\right)
    \nonumber\\
    &= \frac{x^N}{2\pi\mu\sqrt{1-2\mu}\,N}\left(1+\mathcal{O}(N^{-1})\right),
    \label{eq:GZLastStirling}
\end{align}
where, as for $\binom{N}{K}$ in the proof of Theorem~\ref{thm:GNSizeAsymptotic}, the factors $e^{-n}$ and the powers of $N$ cancel since $2K+(N-2K)=N$, and the relative errors combine to $\mathcal{O}(N^{-1})$ at fixed $\mu<\frac{1}{2}$.
Inserting Eq.~\eqref{eq:GZLastStirling} into Eq.~\eqref{eq:GZSizeAsymptoticLast} gives the first case of Eq.~\eqref{eq:GZSizeAsymptotic}.
The logarithm of the base, $\ln x=-2\mu\ln\mu-(1-2\mu)\ln\left(\frac{1}{2}-\mu\right)$, has the derivative $\frac{\mathrm{d}\ln x}{\mathrm{d}\mu}=2\ln\frac{1/2-\mu}{\mu}>0$ for $0<\mu<\frac{1}{4}$, so $x$ increases from $x\to 2$ for $\mu\to 0$ to $x=4$ at $\mu=\frac{1}{4}$.

\textbf{Above the transition, $\frac{1}{4}<\mu\leq\frac{1}{2}$.}
Above quarter filling, our previous construction with the geometric series fails as $r > 1$ is outside the radius of convergence. The trick then lies in identifying a geometric series in $1/r < 1$ and repeating the same procedure.
Instead of directly computing the operator count, we consider the difference to the operator count at half filling, which we know exactly (cf.~Eq.~\eqref{eq:GZSizeFull}):
\begin{align*}
    D_{G\mathcal{Z}}(N,\lfloor N/2\rfloor) - D_{G\mathcal{Z}}(N,M)
    &= \sum_{m=K+1}^{\lfloor N/2\rfloor} a_m
    = \sum_{k=1}^{\lfloor N/2\rfloor-K} a_{K+k}
    = a_{K} \sum_{k=1}^{\lfloor N/2\rfloor-K} \frac{a_{K+k}}{a_K}
    \\
    &= a_{K} \sum_{k=1}^{\lfloor N/2\rfloor-K} \frac{a_{K+1}}{a_K} \frac{a_{K+2}}{a_{K+1}}\cdots \frac{a_{K+k}}{a_{K+k-1}}
    = a_{K} \sum_{k=1}^{\lfloor N/2\rfloor-K} \prod_{j=0}^{k-1} R_{K+1+j}^{-1}.
\end{align*}
For the upper bound on this difference, we may now use that
\begin{align*}
    R_{K+1+j}^{-1}
    &= \frac{(N-2K-2j)(N-2K-2j-1)}{4(K+1+j)^2}
    \\
    &= \left(\frac{N-2K}{2K}\right)^2 \frac{\left(1-\frac{2j}{N-2K}\right)\left(1-\frac{2(j+1/2)}{N-2K}\right)}{\left(1+\frac{j+1}{K}\right)^2}
    = r^{-1} \psi_j,
\end{align*}
where $\psi_j \leq 1$, since both factors in its numerator are at most one, and its denominator is at least one. Hence for the products we have $\prod_{j=0}^{k-1} R_{K+1+j}^{-1} \leq r^{-k}$, which yields
\begin{align*}
    \sum_{k=1}^{\lfloor N/2\rfloor-K} \prod_{j=0}^{k-1} R_{K+1+j}^{-1} \leq \sum_{k=1}^{\lfloor N/2\rfloor-K} r^{-k} \leq \sum_{k=1}^{\infty} r^{-k} = \frac{r^{-1}}{1-r^{-1}} = \frac{1}{r-1}.
\end{align*}
We then obtain the bounds
\begin{align*}
    \binom{2N}{N}\left(1-\frac{1}{r-1}\frac{a_K}{\binom{2N}{N}}\right)\leq D_{G\mathcal{Z}}(N,M) \leq \binom{2N}{N}.
\end{align*}
At half filling, $K=\lfloor N/2\rfloor$, the tail is empty and $D_{G\mathcal{Z}}(N,M)=\binom{2N}{N}$ exactly.
For $\mu<\frac{1}{2}$, Eq.~\eqref{eq:GZLastStirling} and Stirling's formula $\binom{2N}{N}=\frac{4^N}{\sqrt{\pi N}}\left(1+\mathcal{O}(N^{-1})\right)$ give
\begin{align*}
    \frac{a_K}{\binom{2N}{N}}=\frac{1}{2\sqrt{\pi}\,\mu\sqrt{1-2\mu}\sqrt{N}}\left(\frac{x}{4}\right)^N\left(1+\mathcal{O}(N^{-1})\right).
\end{align*}
By the weighted inequality of arithmetic and geometric means with weights $2\mu$ and $1-2\mu$, i.e., $y_1^{w_1}y_2^{w_2}\leq w_1y_1+w_2y_2$ for $y_1,y_2\geq 0$ and $w_1,w_2\geq 0$ with $w_1+w_2=1$,
\begin{align*}
    \frac{x}{4}
    = \left(\frac{1}{4\mu}\right)^{2\mu}\left(\frac{1}{2-4\mu}\right)^{1-2\mu}
    \leq 2\mu\frac{1}{4\mu}+(1-2\mu)\frac{1}{2-4\mu}
    = 1,
\end{align*}
with equality only for $4\mu=2-4\mu$, i.e., $\mu=\frac{1}{4}$.
This inequality follows from the concavity of the logarithm, $\ln(w_1y_1+w_2y_2)\geq w_1\ln y_1+w_2\ln y_2$, with equality only for $y_1=y_2$.
Hence, $x<4$ for $\mu>\frac{1}{4}$, the tail decays exponentially relative to $\binom{2N}{N}$, and
\begin{align*}
    D_{G\mathcal{Z}}(N,M)=\binom{2N}{N}\left(1+\mathcal{O}(N^{-1})\right)=\frac{4^N}{\sqrt{\pi N}}\left(1+\mathcal{O}(N^{-1})\right),
\end{align*}
which is the third case of Eq.~\eqref{eq:GZSizeAsymptotic}.

\textbf{At the transition, $\mu=\frac{1}{4}$.}
Here, we have $K=N/4$ with $N$ divisible by $4$, i.e., $r=1$, and the geometric series in $r$ and $\frac{1}{r}$ that we have used for the other two phases break down. Now $K=N/4$ is close to the maximum of the summands, and we compare the summands on both sides of it. The operator basis size at quarter filling is
\begin{align*}
    D_{G\mathcal{Z}}(N,N/4) = \sum_{m=0}^{K} a_m = a_K + \sum_{k=1}^{K} a_{K-k},
\end{align*}
whereas the operator basis size at half filling can be written as
\begin{align*}
    D_{G\mathcal{Z}}(N,N/2) = a_K + \sum_{k=1}^{K} \left(a_{K-k} + a_{K+k}\right).
\end{align*}
We may now consider the construction
\begin{align*}
    2 D_{G\mathcal{Z}}(N,N/4) - D_{G\mathcal{Z}}(N,N/2) &= a_K + \sum_{k=1}^{K} \left(a_{K-k} - a_{K+k}\right)
    \\
    &= a_K + \sum_{k=1}^{K} a_{K-k} \left(1 - \frac{a_{K+k}}{a_{K-k}}\right).
\end{align*}
We can rewrite the quotients as
\begin{align*}
    \frac{a_{K+k}}{a_{K-k}} &= \frac{a_{K-k+1}}{a_{K-k}} \frac{a_{K-k+2}}{a_{K-k+1}} \cdots \frac{a_{K+k}}{a_{K+k-1}} = \prod_{j=-k+1}^k R_{K+j}^{-1},
\end{align*}
where
\begin{align*}
    R_{K+j}^{-1} = \frac{(N-2K-2j+2)(N-2K-2j+1)}{4(K+j)^2} = \frac{(2K-2j+2)(2K-2j+1)}{4(K+j)^2},
\end{align*}
such that
\begin{align*}
    \frac{a_{K+k}}{a_{K-k}}
    = \prod_{j=-k+1}^{k}\frac{1}{R_{K+j}}
    = \underbrace{
    \prod_{j=-k+1}^{k}\frac{K-j+1}{K+j}
    }_{=1}
    \prod_{j=-k+1}^{k}\frac{2(K-j)+1}{2(K+j)}
    = \prod_{j=-k+1}^{k}\frac{2(K+j)-1}{2(K+j)}
    = \prod_{j=-k+1}^{k}\left(1-\frac{1}{2(K+j)}\right).
\end{align*}
Here, the first product is one, since its numerators and denominators both run over $K-k+1,K-k+2,\dots,K+k$, and in the second product we replaced $j$ by $1-j$ in the numerator.
All factors lie in $(0,1)$, since $2(K+j)\geq 2(K-k+1)\geq 2$, so $a_{K+k}\leq a_{K-k}$.
With the Weierstrass product inequality, we have
\begin{align*}
    \frac{a_{K+k}}{a_{K-k}} &= \prod_{j=-k+1}^{k}\left(1-\frac{1}{2(K+j)}\right) \geq 1 - \sum_{j=-k+1}^{k} \frac{1}{2(K+j)}
    \\
    &\geq 1 - \frac{2k}{2(K+1-k)} = 1 - \frac{k}{K-k+1},
\end{align*}
since the sum has $2k$ summands, of which the one at $j=-k+1$ is the largest.
For $k\leq\frac{K}{2}$, we have $K-k+1>\frac{K}{2}$, i.e., $\frac{k}{K-k+1}\leq\frac{2k}{K}$, and for $k>\frac{K}{2}$, the bound $1-\frac{a_{K+k}}{a_{K-k}}\leq 1<\frac{2k}{K}$ holds trivially, so
\begin{align*}
    0\leq a_{K-k}-a_{K+k}\leq\frac{2k}{K}a_{K-k},\qquad k=1,\dots,K.
\end{align*}
Inserting this into the construction above, with $D_{G\mathcal{Z}}(N,N/2)=\binom{2N}{N}$, gives
\begin{align*}
    0
    \leq D_{G\mathcal{Z}}(N,N/4)-\frac{1}{2}\binom{2N}{N}
    = \frac{a_K}{2}+\frac{1}{2}\sum_{k=1}^{K}\left(a_{K-k}-a_{K+k}\right)
    \leq \frac{a_K}{2}+\frac{1}{K}\sum_{k=1}^{K}k\,a_{K-k}.
\end{align*}
The last sum can be solved exactly. We use the definition of the ratios $R_m$ once more.

With $N-2(K-k)=2K+2k$, the ratio $R_{K-k}=\frac{a_{K-k-1}}{a_{K-k}}=\frac{4(K-k)^2}{(2K+2k+2)(2K+2k+1)}$ can be written as
\begin{align*}
    (2K+2k+2)(2K+2k+1)\,a_{K-k-1}-4(K-k)^2\,a_{K-k}=0,\qquad k=0,\dots,K-1.
\end{align*}
We sum this over $k$, replace $k+1$ by $k$ in the first part, and in the second part split off the term $k=0$ and add the vanishing term $k=K$, such that both parts run over $k=1,\dots,K$,
\begin{align*}
    0
    &= \sum_{k=0}^{K-1}\left[(2K+2k+2)(2K+2k+1)\,a_{K-k-1}-4(K-k)^2\,a_{K-k}\right]
    \\
    &= \sum_{k=1}^{K}(2K+2k)(2K+2k-1)\,a_{K-k}-\sum_{k=1}^{K}4(K-k)^2\,a_{K-k}-4K^2a_K
    \\
    &= \sum_{k=1}^{K}\left[2(8K-1)\,k-2K\right]a_{K-k}-4K^2a_K.
\end{align*}
In the last step, the quadratic terms cancel, since $(2K+2k)(2K+2k-1)=4(K+k)^2-2(K+k)$.
With $\sum_{k=1}^{K}a_{K-k}=D_{G\mathcal{Z}}(N,N/4)-a_K$, we can isolate the sum we are after,
\begin{gather*}
    2(8K-1)\sum_{k=1}^{K}k\,a_{K-k}=2K\left(D_{G\mathcal{Z}}(N,N/4)-a_K\right)+4K^2a_K,
    \quad\textrm{i.e.,}
    \\
    \frac{1}{K}\sum_{k=1}^{K}k\,a_{K-k}=\frac{D_{G\mathcal{Z}}(N,N/4)+(2K-1)\,a_K}{8K-1}.
\end{gather*}
Inserting this above and using $\frac{2K-1}{8K-1}\leq\frac{1}{4}$, we obtain
\begin{gather*}
    0\leq D_{G\mathcal{Z}}(N,N/4)-\frac{1}{2}\binom{2N}{N}\leq\frac{3}{4}a_K+\frac{D_{G\mathcal{Z}}(N,N/4)}{8K-1},
    \quad\textrm{i.e.,}
    \\
    \frac{1}{2}\binom{2N}{N}\leq D_{G\mathcal{Z}}(N,N/4)\leq\frac{8K-1}{8K-2}\left(\frac{1}{2}\binom{2N}{N}+\frac{3}{4}a_K\right).
\end{gather*}
By Eq.~\eqref{eq:GZLastStirling} with $x=4$ at $\mu=\frac{1}{4}$, $a_K=\frac{2\sqrt{2}\,4^N}{\pi N}\left(1+\mathcal{O}(N^{-1})\right)=\binom{2N}{N}\mathcal{O}(N^{-1/2})$.
Hence, both bounds agree up to a factor $1+\mathcal{O}(N^{-1/2})$, and $D_{G\mathcal{Z}}(N,M)=\frac{1}{2}\binom{2N}{N}\left(1+\mathcal{O}(N^{-1/2})\right)$, which is the second case of Eq.~\eqref{eq:GZSizeAsymptotic}.

The $G\mathcal{Z}$ basis thus has a transition at quarter filling.
Below it, the sum is dominated by its last summand, as for the $G\mathcal{N}/G\bar{\mathcal{N}}$ basis, and grows as $x^N$ with $x<4$.
Above it, the filling restriction only removes an exponentially small fraction of the operators, and the size approaches $\binom{2N}{N}=\sum_{k}\binom{N}{k}^2$, which is the dimension of the space of particle-number preserving operators, and is reached exactly at half filling.
There, the $G\mathcal{Z}$ basis is about twice as large as the $G\mathcal{N}/G\bar{\mathcal{N}}$ basis, since $D_{G\mathcal{N}/G\bar{\mathcal{N}}}(N,N/2)=\frac{1}{2}\binom{2N}{N}\left(1+\mathcal{O}(N^{-1/2})\right)$ by Eq.~\eqref{eq:GNSizeHalf}.
At quarter filling, numerically we find $D_{G\mathcal{Z}}(N,N/4)=\frac{1}{2}\binom{2N}{N}\left(1+\frac{5}{\sqrt{2\pi N}}+\mathcal{O}(N^{-1})\right)$, where $\frac{4}{\sqrt{2\pi N}}$ stems from the central summand $a_K$, and the remaining $\frac{1}{\sqrt{2\pi N}}$ from the asymmetry of the summands around $K$.

\end{proof}

\subsection{Size of the Majorana-string basis}

Every spin-orbital $p$ carries the two Majorana operators $\gamma_{2p}$ and $\gamma_{2p+1}$, which are linear combinations of $a_p^\dagger$ and $a_p$, and vice versa.
A Majorana-string is a product of Majorana operators, in which every spin-orbital $p$ appears as $\mathbbold{1}$, $\gamma_{2p}$, $\gamma_{2p+1}$, or $\gamma_{2p}\gamma_{2p+1}$, where the latter is proportional to $Z_p$.
The $4^N$ Majorana-strings form a basis of all operators on $N$ spin-orbitals.
Unlike the even Majorana-strings used for the propagation rule, which only contain the even-indexed $\gamma_{2p}$, they contain both Majorana operators of every spin-orbital.
We call the spin-orbitals on which a Majorana-string acts with a single Majorana operator unpaired, and those on which it acts with $\gamma_{2p}\gamma_{2p+1}$ paired.

\begin{lemma}[Majorana-Strings of the Surviving Operators]
\label{lem:MajoranaSurvival}
In an $M$-electron state of $N$ spin-orbitals, the set of Majorana-strings that are needed for the particle-number preserving operators with a non-zero contribution is
\begin{align}
    \Bigl\{\prod_{p\in u}\gamma_{2p+t_p}\prod_{i\in s}\gamma_{2i}\gamma_{2i+1}~\Big|~|u|=2m,~m\leq\min(M,N-M),~t_p\in\{0,1\},~u\cap s=\varnothing\Bigr\},
    \label{eq:MajoranaSurvival}
\end{align}
i.e., the Majorana-strings with an even number $2m\leq 2\min(M,N-M)$ of unpaired spin-orbitals.
\end{lemma}

\begin{proof}
The particle-number preserving operators are spanned by the operators $\G{\pm}{p}{q}\mathcal{Z}^s$ of the $G\mathcal{Z}$ basis, so it suffices to expand these into Majorana-strings.
Every spin-orbital of $p\cup q$ appears in exactly one creation or annihilation operator of $\G{\pm}{p}{q}$, which is a linear combination of $\gamma_{2p}$ and $\gamma_{2p+1}$.
The excitation therefore expands into Majorana-strings with exactly one Majorana operator on every spin-orbital of $u=p\cup q$, i.e., with $|u|=|p|+|q|=2m$ unpaired spin-orbitals, and the string $\mathcal{Z}^s$ adds the paired spin-orbitals in $s$, since $Z_i\propto\gamma_{2i}\gamma_{2i+1}$.
Conversely, both $a_p^\dagger$ and $a_p$ contain $\gamma_{2p}$ and $\gamma_{2p+1}$ with non-zero coefficients, so each of the $2^{2m}$ choices of the $t_p$ appears in the first term $\prod_{p}a_p^\dagger\prod_{q}a_q$ of $\G{\pm}{p}{q}$ with a non-zero coefficient $c$.
The second term is, up to a sign, the hermitian conjugate of the first, and every Majorana-string is hermitian up to a sign, so the same Majorana-string appears in the second term with the coefficient $\pm c^*$.
In $\G{+}{p}{q}$ and $\G{-}{p}{q}$, its coefficients are thus $c\pm c^*$ and $c\mp c^*$, which cannot both vanish, since their sum is $2c\neq 0$.
Since $u$ fixes $m=|u|/2$, a Majorana-string with $2m$ unpaired spin-orbitals only appears in excitations with $|p|=|q|=m$, which by Lemma~\ref{lem:GZSurvival} have a non-zero contribution if and only if $m\leq\min(M,N-M)$, whereas $\mathcal{Z}^s$ never restricts the survival.
This gives Eq.~\eqref{eq:MajoranaSurvival}.
\end{proof}

\begin{theorem}[Size of the Majorana-String Basis]
\label{thm:MajoranaSize}
In an $M$-electron state of $N$ spin-orbitals, the number of Majorana-strings in Eq.~\eqref{eq:MajoranaSurvival} is given by
\begin{align}
    D_{\gamma}(N,M) = \sum_{m=0}^{K}\binom{N}{2m}2^{2m}2^{N-2m} = 2^N\sum_{m=0}^{K}\binom{N}{2m},
    \label{eq:MajoranaSize}
\end{align}
where $K\coloneqq\min(M,N-M)$.
At half filling, $K=\lfloor N/2\rfloor$, this basis size simplifies to
\begin{align}
    D_{\gamma}(N,\lfloor N/2\rfloor) = 2^{2N-1} = \frac{4^N}{2},
    \label{eq:MajoranaSizeFull}
\end{align}
for $N\geq 1$, i.e., particle-number preservation alone halves the $4^N$ Majorana-strings.
\end{theorem}

\begin{proof}
We choose the $2m$ unpaired spin-orbitals out of all $N$, then one of the two Majorana operators for each of them, and for each of the remaining $N-2m$ spin-orbitals either $\mathbbold{1}$ or the pair $\gamma_{2i}\gamma_{2i+1}$.
Every Majorana-string of Eq.~\eqref{eq:MajoranaSurvival} is counted exactly once, which gives the first expression of Eq.~\eqref{eq:MajoranaSize}, and $2^{2m}2^{N-2m}=2^N$ gives the second.
At half filling, the sum runs over all even indices, and the binomial theorem gives
\begin{align*}
    \sum_{m=0}^{\lfloor N/2\rfloor}\binom{N}{2m}
    = \frac{1}{2}\left(\sum_{k=0}^{N}\binom{N}{k}+\sum_{k=0}^{N}\binom{N}{k}(-1)^k\right)
    = \frac{1}{2}\left((1+1)^N+(1-1)^N\right)
    = 2^{N-1}
\end{align*}
for $N\geq 1$, which gives Eq.~\eqref{eq:MajoranaSizeFull}.
\end{proof}

Compared to the $G\mathcal{Z}$ basis, Eq.~\eqref{eq:GZSize}, the $\binom{2m}{m}$ excitations on $2m$ spin-orbitals are replaced by the $2^{2m}$ Majorana-strings on them.

\begin{theorem}[Asymptotic Size of the Majorana-String Basis]
\label{thm:MajoranaSizeAsymptotic}
In an $M$-electron state of $N$ spin-orbitals, the asymptotic form of Eq.~\eqref{eq:MajoranaSize} for $N\to\infty$ at a fixed filling fraction $\nu=M/N$ is given by
\begin{align}
    D_{\gamma}(N,M) =
    \begin{cases}
        \dfrac{x^N}{2\sqrt{\pi\mu(1-2\mu)N}\,(1-r)}\left(1+\mathcal{O}(N^{-1})\right), & \mu<\frac{1}{4}, \\[3ex]
        \dfrac{4^N}{4}\left(1+\mathcal{O}(N^{-1/2})\right), & \mu=\frac{1}{4}, \\[3ex]
        \dfrac{4^N}{2}\left(1+\mathcal{O}\left(\left(\dfrac{x}{4}\right)^N\right)\right), & \frac{1}{4}<\mu\leq\frac{1}{2},
    \end{cases}
    \label{eq:MajoranaSizeAsymptotic}
\end{align}
where $K\coloneqq\min(M,N-M)$ and $\mu\coloneqq\min(\nu,1-\nu)=K/N$ with $0<\mu\leq\frac{1}{2}$, and the base $x=\mu^{-2\mu}\left(\frac{1}{2}-\mu\right)^{-(1-2\mu)}$ and $r=\left(\frac{\mu}{1/2-\mu}\right)^2$ are those of Theorem~\ref{thm:GZSizeAsymptotic}.
As for the $G\mathcal{Z}$ basis, the base increases from $x\to 2$ for $\mu\to 0$ to $x=4$ at the transition at quarter filling, and above the transition, $x<4$ in the error term.
\end{theorem}

\begin{proof}
We follow the proof of Theorem~\ref{thm:GZSizeAsymptotic}, and only the summands and their ratios change.
We denote the summands of Eq.~\eqref{eq:MajoranaSize} by $c_m\coloneqq\binom{N}{2m}$, such that $D_{\gamma}(N,M)=2^N\sum_{m=0}^{K}c_m$, and their ratio by
\begin{align*}
    R_m\coloneqq\frac{c_{m-1}}{c_m}=\frac{2m(2m-1)}{(N-2m+2)(N-2m+1)},
\end{align*}
which increases in $m$.

\textbf{Below the transition, $\mu<\frac{1}{4}$.}
As for the $G\mathcal{Z}$ basis, we factor out the last summand, $D_{\gamma}(N,M)=2^Nc_K\sum_{k=0}^{K}\prod_{j=0}^{k-1}R_{K-j}$, and write every factor of the product as
\begin{align*}
    R_{K-j}
    &= \frac{2(K-j)(2K-2j-1)}{(N-2K+2j+2)(N-2K+2j+1)}
    \\
    &= \left(\frac{2K}{N-2K}\right)^2\frac{\left(1-\frac{j}{K}\right)\left(1-\frac{2j+1}{2K}\right)}{\left(1+\frac{2(j+1)}{N-2K}\right)\left(1+\frac{2j+1}{N-2K}\right)}
    = r\varphi_j,
\end{align*}
where $\varphi_j\leq 1$ for $j=0,\dots,K-1$, since both factors in its numerator are at most one and both factors in its denominator are at least one.

\emph{Lower bound including the corrections $\varphi_j$.}
For the lower bound, we use $\frac{1}{1+y}\geq 1-y$ for $y\geq 0$ in the denominator of $\varphi_j$, and then the Weierstrass product inequality for the resulting four factors,
\begin{align*}
    \varphi_j
    &\geq \left(1-\frac{j}{K}\right)\left(1-\frac{2j+1}{2K}\right)\left(1-\frac{2(j+1)}{N-2K}\right)\left(1-\frac{2j+1}{N-2K}\right)
    \\
    &\geq 1-\frac{4j+1}{2K}-\frac{4j+3}{N-2K}
    \geq 1-2(j+1)\left(\frac{1}{K}+\frac{2}{N-2K}\right)
    = 1-(j+1)\frac{\sqrt{r}}{\mu K},
\end{align*}
where all four factors lie in $[0,1]$, since $2(j+1)\leq 2K<N-2K$, and the last step uses $\frac{N}{K(N-2K)}=\frac{\sqrt{r}}{2\mu K}$ as for the $G\mathcal{Z}$ basis.

\emph{Asymptotic form of the sum.}
This is the same bound $0\leq 1-\varphi_j\leq(j+1)\frac{\sqrt{r}}{\mu K}$ as in the proof of Theorem~\ref{thm:GZSizeAsymptotic}, and the remaining steps there only use this bound and $0\leq\varphi_j\leq 1$, so they give the same sandwich with $a_K$ replaced by $2^Nc_K$,
\begin{align*}
    1-r^{K+1}-\frac{r^{3/2}}{\mu(1-r)^2K}
    \leq
    \frac{1-r}{2^Nc_K}D_{\gamma}(N,M)
    \leq 1,
    \quad\textrm{i.e.,}\quad
    D_{\gamma}(N,M)=\frac{2^N}{1-r}\binom{N}{2K}\left(1+\mathcal{O}(N^{-1})\right).
\end{align*}
With Stirling's formula for $N!$, $(2K)!$ and $(N-2K)!$, we have
\begin{align*}
    \binom{N}{2K}
    &= \frac{\sqrt{2\pi N}}{\sqrt{2\pi\cdot 2\mu N}\sqrt{2\pi(1-2\mu)N}}\frac{N^N}{(2\mu N)^{2\mu N}\left((1-2\mu)N\right)^{(1-2\mu)N}}\left(1+\mathcal{O}(N^{-1})\right)
    \\
    &= \frac{1}{2\sqrt{\pi\mu(1-2\mu)N}}\,(2\mu)^{-2\mu N}(1-2\mu)^{-(1-2\mu)N}\left(1+\mathcal{O}(N^{-1})\right)
    \\
    &= \frac{1}{2\sqrt{\pi\mu(1-2\mu)N}}\left(\frac{x}{2}\right)^N\left(1+\mathcal{O}(N^{-1})\right),
\end{align*}
where the factors $e^{-n}$ and the powers of $N$ cancel as in Eq.~\eqref{eq:GZLastStirling}, and we used $(2\mu)^{-2\mu}(1-2\mu)^{-(1-2\mu)}=2^{-2\mu}2^{-(1-2\mu)}\mu^{-2\mu}\left(\frac{1}{2}-\mu\right)^{-(1-2\mu)}=\frac{x}{2}$.
Multiplying with $\frac{2^N}{1-r}$ gives the first case of Eq.~\eqref{eq:MajoranaSizeAsymptotic}.

\textbf{Above the transition, $\frac{1}{4}<\mu\leq\frac{1}{2}$.}
As for the $G\mathcal{Z}$ basis, we consider the difference to the basis size at half filling, Eq.~\eqref{eq:MajoranaSizeFull}, which consists of the summands beyond $K$,
\begin{align*}
    D_{\gamma}(N,\lfloor N/2\rfloor)-D_{\gamma}(N,M)
    = 2^N\sum_{k=1}^{\lfloor N/2\rfloor-K}c_{K+k}
    = 2^Nc_K\sum_{k=1}^{\lfloor N/2\rfloor-K}\prod_{j=0}^{k-1}R_{K+1+j}^{-1}.
\end{align*}
Every factor of the product can be written as
\begin{align*}
    R_{K+1+j}^{-1}
    = \frac{(N-2K-2j)(N-2K-2j-1)}{(2K+2j+2)(2K+2j+1)}
    = \left(\frac{N-2K}{2K}\right)^2\frac{\left(1-\frac{2j}{N-2K}\right)\left(1-\frac{2j+1}{N-2K}\right)}{\left(1+\frac{j+1}{K}\right)\left(1+\frac{2j+1}{2K}\right)}
    = r^{-1}\psi_j,
\end{align*}
where $\psi_j\leq 1$, since both factors in its numerator are at most one and both factors in its denominator are at least one.
Hence, $\prod_{j=0}^{k-1}R_{K+1+j}^{-1}\leq r^{-k}$, and with the geometric series in $\frac{1}{r}<1$,
\begin{align*}
    0
    \leq D_{\gamma}(N,\lfloor N/2\rfloor)-D_{\gamma}(N,M)
    \leq 2^Nc_K\sum_{k=1}^{\infty}r^{-k}
    = \frac{2^Nc_K}{r-1}.
\end{align*}
By the binomial theorem, $\binom{N}{2K}(2\mu)^{2K}(1-2\mu)^{N-2K}\leq\sum_{k}\binom{N}{k}(2\mu)^k(1-2\mu)^{N-k}=1$, i.e., $c_K\leq(2\mu)^{-2\mu N}(1-2\mu)^{-(1-2\mu)N}=\left(\frac{x}{2}\right)^N$, so that
\begin{align*}
    0\leq 1-\frac{D_{\gamma}(N,M)}{4^N/2}\leq\frac{2}{r-1}\left(\frac{x}{4}\right)^N.
\end{align*}
In the proof of Theorem~\ref{thm:GZSizeAsymptotic}, we have shown $x<4$ for $\mu\neq\frac{1}{4}$, so the relative difference is exponentially small, which gives the third case of Eq.~\eqref{eq:MajoranaSizeAsymptotic}.

\textbf{At the transition, $\mu=\frac{1}{4}$.}
Here, $K=N/4$ with $N$ divisible by $4$.
Unlike for the $G\mathcal{Z}$ basis, the summands are symmetric around $m=K$, $c_m=\binom{N}{2m}=\binom{N}{N-2m}=c_{N/2-m}$, such that the sum up to $K$ contains half of all even-indexed binomial coefficients plus half of the central one,
\begin{align*}
    D_{\gamma}(N,N/4)
    = 2^N\sum_{m=0}^{N/4}c_m
    = \frac{2^N}{2}\left(\sum_{m=0}^{N/2}c_m+c_{N/4}\right)
    = \frac{2^N}{2}\left(2^{N-1}+\binom{N}{N/2}\right)
    = \frac{4^N}{4}\left(1+\frac{2}{2^N}\binom{N}{N/2}\right).
\end{align*}
With Stirling's formula, $\binom{N}{N/2}=2^N\sqrt{\frac{2}{\pi N}}\left(1+\mathcal{O}(N^{-1})\right)$, the correction is $\frac{2}{2^N}\binom{N}{N/2}=\frac{2\sqrt{2}}{\sqrt{\pi N}}\left(1+\mathcal{O}(N^{-1})\right)=\mathcal{O}(N^{-1/2})$, which gives the second case of Eq.~\eqref{eq:MajoranaSizeAsymptotic}.
\end{proof}

The Majorana-string basis thus has a transition at quarter filling, with the same $r$ and the same base $x$ as the $G\mathcal{Z}$ basis.
Below quarter filling, the sum is again dominated by its last summand, but the prefactor only decays as $N^{-1/2}$ instead of $N^{-1}$, since $\binom{N}{2K}$ has one factorial less in its denominator than the summand $a_K$ of the $G\mathcal{Z}$ basis.
Above quarter filling, the filling restriction only removes an exponentially small fraction of the $\frac{4^N}{2}$ particle-number preserving Majorana-strings, so the size grows as $4^N$ without a power of $N$ in the prefactor.

\subsection{Size of the \texorpdfstring{$GC$}{GC} quinary tree basis}

\begin{lemma}[Surviving Operators of the $GC$ Basis]
\label{lem:GCSurvival}
In an $M$-electron state of $N$ spin-orbitals, the set of $GC$ basis operators that can have a non-zero contribution is
\begin{align}
    \bigl\{\G{\alpha}{p}{q} \C{\beta}{r}{s}~\big|~
    &|p|=|q|=m,~
    \left(m+|r|\leq M ~\text{and}~ m+|s|\leq N-M\right)
    \nonumber\\
    &\text{or}~
    \left(m+|s|\leq M ~\text{and}~ m+|r|\leq N-M\right)\bigr\},
    \label{eq:GCSurvival}
\end{align}
where $p,q,r,s$ are pairwise disjoint by definition, and $\alpha, \beta \in \{\pm 1\}$.
\end{lemma}

\begin{proof}
A control $\C{\beta}{r}{s}$ maps a determinant onto itself if all spin-orbitals in $s$ are occupied and all in $r$ are unoccupied, onto $\beta$ times itself in the opposite case, and annihilates it otherwise.
For $r=s=\varnothing$, the control is proportional to the identity.
As in the proof of Lemma~\ref{lem:GNSurvival}, the particle-number preserving excitation $\G{\pm}{p}{q}$ (with $m=|p|=|q|$) already consumes $m$ electrons and $m$ holes.
In order for the control $\C{\beta}{r}{s}$ to not annihilate the determinant, there must therefore remain $|s| \leq M-m$ electrons and $|r| \leq N-M-m$ holes, or $|s| \leq N-M-m$ holes and $|r| \leq M-m$ electrons.
The first case is then rewritten as
$m+|s|\leq M$ and $m+|r|\leq N-M$.
The second case follows by interchanging $r$ and $s$, which gives Eq.~\eqref{eq:GCSurvival}.
\end{proof}

\begin{theorem}[Size of the $GC$ Basis]
\label{thm:GCSize}
In an $M$-electron state of $N$ spin-orbitals, the number of $GC$ basis operators that can have a non-zero contribution is given by
\begin{align}
    D_{GC}(N,M) = \sum_{n=0}^{N}\binom{N}{n}\left(S_n-c_n\right),
    \qquad
    S_n\coloneqq\sum_{\substack{0\leq e\leq n:\\ \min(e,n-e)\leq K,\\ \max(e,n-e)\leq N-K}}\binom{n}{e}^2,
    \label{eq:GCSize}
\end{align}
where $K\coloneqq\min(M,N-M)$, the support size $n=|p|+|q|+|r|+|s|$ is the number of spin-orbitals an operator acts on, and $c_n\coloneqq n\binom{n-1}{(n-1)/2}$ for odd $n\leq 2K+1$ and $c_n\coloneqq 0$ otherwise compensates the double counting of the single-index controls.
\end{theorem}

\begin{proof}

The particle-hole exchange $n_i\leftrightarrow\bar{n}_i$ maps $\C{\beta}{r}{s}$ onto $\C{\beta}{s}{r}$ and every excitation onto itself up to a sign, so the $GC$ basis is invariant under $M\leftrightarrow N-M$, like the $G\mathcal{Z}$ basis.

Due to the particle-hole symmetry, we can assume $M\leq N/2$, i.e., $K=M$.
We enumerate the operators by choosing the $2m$ spin-orbitals of $p$ and $q$ and their bipartitions as previously, then the $a$ spin-orbitals of $r$ out of the remaining $N-2m$, and the $b$ spin-orbitals of $s$ out of the remaining $N-2m-a$.
As for the excitations, the swap $(r,s)\to(s,r)$ and the two symmetries $\beta=\pm1$ cancel out, and for $r=s=\varnothing$ only the identity is counted once.
For $a+b=1$, however, this counts both $\C{+}{i}{\varnothing}$ and $\C{-}{i}{\varnothing}$, so we subtract one operator for each of the $N-2m$ remaining spin-orbitals, which never violates Eq.~\eqref{eq:GCSurvival}.
By Lemma~\ref{lem:GCSurvival}, the sums over $a$ and $b$ run over the union of the two conditions in Eq.~\eqref{eq:GCSurvival}, which we resolve by inclusion-exclusion. The intersection of the conditions reduces to $a,b\leq M-m$ for $M\leq N-M$, which we must subtract.
\begin{align*}
    D_{GC}(N,M)
    &=
    \sum_{m=0}^{M}\binom{N}{2m}\binom{2m}{m}
    \left[
    \sum_{a=0}^{M-m}\sum_{b=0}^{N-M-m} \binom{N-2m}{a}\binom{N-2m-a}{b}
    +
    \sum_{a=0}^{N-M-m}\sum_{b=0}^{M-m} \binom{N-2m}{a}\binom{N-2m-a}{b}
    \right.
    \\
    &
    \left.
    -
    \sum_{a=0}^{M-m}\sum_{b=0}^{M-m} \binom{N-2m}{a}\binom{N-2m-a}{b}
    - (N-2m)\right]
    \\
    &=
    2\sum_{m=0}^{M}\sum_{a=0}^{M-m}\sum_{b=0}^{N-M-m}\binom{N}{2m}\binom{2m}{m}\binom{N-2m}{a}\binom{N-2m-a}{b}
    \\
    &\quad
    -\sum_{m=0}^{M}\sum_{a=0}^{M-m}\sum_{b=0}^{M-m}\binom{N}{2m}\binom{2m}{m}\binom{N-2m}{a}\binom{N-2m-a}{b}
    -\sum_{m=0}^{M}\binom{N}{2m}\binom{2m}{m}(N-2m).
\end{align*}
The product of binomials in the first two terms is the multinomial coefficient
\begin{align*}
    \binom{N}{2m}\binom{2m}{m}\binom{N-2m}{a}\binom{N-2m-a}{b}
    = \frac{N!}{m!\,m!\,a!\,b!\,(N-2m-a-b)!}.
\end{align*}
We replace $a$ by $e-m$ and $b$ by $h-m$, such that $e=|q|+|r|$ and $h=|p|+|s|$ are the electrons and holes consumed if the spin-orbitals in $r$ are occupied and those in $s$ are unoccupied, and interchange the sums,
\begin{align*}
    \sum_{m=0}^{M}\sum_{a=0}^{M-m}\sum_{b=0}^{N-M-m}\frac{N!}{m!\,m!\,a!\,b!\,(N-2m-a-b)!}
    &=
    \sum_{e=0}^{M}\sum_{h=0}^{N-M}\sum_{m=0}^{\min(e,h)}\frac{N!}{m!\,m!\,(e-m)!\,(h-m)!\,(N-e-h)!}
    \\
    &=
    \sum_{e=0}^{M}\sum_{h=0}^{N-M}\frac{N!}{e!\,h!\,(N-e-h)!}\sum_{m=0}^{\min(e,h)}\frac{e!}{m!\,(e-m)!}\frac{h!}{m!\,(h-m)!}
    \\
    &=
    \sum_{e=0}^{M}\sum_{h=0}^{N-M}\binom{N}{e+h}\binom{e+h}{e}\sum_{m=0}^{\min(e,h)}\binom{e}{m}\binom{h}{h-m}
    \\
    &=
    \sum_{e=0}^{M}\sum_{h=0}^{N-M}\binom{N}{e+h}\binom{e+h}{e}\sum_{m=0}^{h}\binom{e}{m}\binom{h}{h-m}
    \\
    &=
    \sum_{e=0}^{M}\sum_{h=0}^{N-M}\binom{N}{e+h}\binom{e+h}{e}^2,
\end{align*}
where we used Vandermonde's identity $\sum_{m=0}^h \binom{e}{m}\binom{h}{h-m}=\binom{e+h}{h}=\binom{e+h}{e}$ in the last step.
The upper limit $\min(e,h)$ of the sum over $m$ does not matter, since $\binom{e}{m}=0$ for $m>e$ and $\binom{h}{h-m}=0$ for $m>h$, so the sum may equally run over all $m=0,\dots,h$, as in Vandermonde's identity.
The second term follows in the same way with the upper limit $M$ instead of $N-M$ for $h$, that is
\begin{align*}
    \sum_{m=0}^{M}\sum_{a=0}^{M-m}\sum_{b=0}^{M-m}\frac{N!}{m!\,m!\,a!\,b!\,(N-2m-a-b)!} = \sum_{e=0}^{M}\sum_{h=0}^{M} \binom{N}{e+h}\binom{e+h}{e}^2,
\end{align*}
and the last term simplifies with $\binom{N}{2m}(N-2m)=N\binom{N-1}{2m}$, which gives
\begin{align}
    D_{GC}(N,M) = 2\sum_{e=0}^{K}\sum_{h=0}^{N-K} T_{e,h} - \sum_{e=0}^{K}\sum_{h=0}^{K} T_{e,h} - N\sum_{m=0}^{K}\binom{N-1}{2m}\binom{2m}{m},
    \qquad
    T_{e,h}\coloneqq\binom{N}{e+h}\binom{e+h}{e}^2,
    \label{eq:GCSizeEH}
\end{align}
with $T_{e,h}=0$ for $e+h>N$.
By the symmetry $T_{e,h}=T_{h,e}$, the first sum of Eq.~\eqref{eq:GCSizeEH} is also the sum over the mirrored region $\{h\leq K,~e\leq N-K\}$, which stems from the second case of Eq.~\eqref{eq:GCSurvival}, and the second sum runs over the intersection $\{e\leq K,~h\leq K\}$ of both regions for $K\leq N-K$.
The first two terms of Eq.~\eqref{eq:GCSizeEH} are therefore the sum of the $T_{e,h}$ over the union of both regions, i.e., over all $e,h$ with $\min(e,h)\leq K$ and $\max(e,h)\leq N-K$, which is the survival condition Eq.~\eqref{eq:GCSurvival} in terms of the consumed electrons $e$ and holes $h$.
With the support size $n=e+h$, we have $T_{e,h}=\binom{N}{n}\binom{n}{e}^2$, and collecting the terms with equal $n$ gives the sum over the $S_n$.
The last term of Eq.~\eqref{eq:GCSizeEH} stems from the operators with $a+b=1$, whose support size is $n=2m+1$, and with $N\binom{N-1}{2m}=(2m+1)\binom{N}{2m+1}$, it is
\begin{align*}
    N\sum_{m=0}^{K}\binom{N-1}{2m}\binom{2m}{m}
    = \sum_{m=0}^{K}\binom{N}{2m+1}(2m+1)\binom{2m}{m}
    = \sum_{n=0}^{N}\binom{N}{n}c_n,
\end{align*}
which gives Eq.~\eqref{eq:GCSize}.
\end{proof}

\begin{theorem}[Asymptotic Size of the $GC$ Basis]
\label{thm:GCSizeAsymptotic}
In an $M$-electron state of $N$ spin-orbitals, the asymptotic form of Eq.~\eqref{eq:GCSize} for $N\to\infty$ at a fixed filling fraction $\nu=M/N$ is given by
\begin{align}
    D_{GC}(N,M) =
    \begin{cases}
        \dfrac{(\mu+\xi)\,x^N}{\pi\mu\xi\sqrt{s}\,(1-\rho)N}\left(1+\mathcal{O}(N^{-1})\right), & \mu<\frac{2}{5}, \\[3ex]
        \left(\dfrac{3}{4}+\dfrac{\arcsin(3/7)}{2\pi}\right)\dfrac{\sqrt{5}\cdot 5^N}{2\sqrt{\pi N}}\left(1+\mathcal{O}(N^{-1/2})\right), & \mu=\frac{2}{5}, \\[3ex]
        \dfrac{\sqrt{5}\cdot 5^N}{2\sqrt{\pi N}}\left(1+\mathcal{O}(N^{-1})\right), & \frac{2}{5}<\mu\leq\frac{1}{2},
    \end{cases}
    \label{eq:GCSizeAsymptotic}
\end{align}
where $K\coloneqq\min(M,N-M)$ and $\mu\coloneqq\min(\nu,1-\nu)=K/N$ with $0<\mu\leq\frac{1}{2}$, the base is $x\coloneqq(\mu+\xi)\,\mu^{-2\mu}\xi^{-2(1-\mu)}$, and $s\coloneqq\sqrt{1+4\mu(1-\mu)}$, $\xi\coloneqq\frac{1}{4}(1-2\mu+s)$ and $\rho\coloneqq\left(\frac{\mu}{\xi}\right)^2$.
The base increases from $x\to 2$ for $\mu\to 0$ to $x=5$ at the transition at $\mu=\frac{2}{5}$, where $\xi\to\frac{2}{5}$ and $\rho\to 1$, and $\rho<1$ below it.
\end{theorem}

\begin{proof}
By Eq.~\eqref{eq:GCSize}, the size of the $GC$ basis is
\begin{align*}
    D_{GC}(N,M)=\sum_{n=0}^{N}\binom{N}{n}S_n\left(1-\frac{c_n}{S_n}\right)=\sum_{n=0}^{N}v_n\left(1-\frac{c_n}{S_n}\right),\qquad v_n\coloneqq\binom{N}{n}S_n.
\end{align*}
We first show that the corrections $c_n$ for the overcounting of single-index control terms are exponentially suppressed, i.e., that the size is given by
\begin{align*}
    \tilde{D}(N, M) \coloneqq\sum_{n=0}^{N}\binom{N}{n}S_n
\end{align*}
up to an exponentially small relative error. The statement is captured in the following auxiliary lemma.
\begin{lemma}[Exponential Suppression of Single-Index Controls]
\label{lem:GCDropC}
For all $N$ and $M$, the size of Eq.~\eqref{eq:GCSize} satisfies
\begin{align}
    \left(1-(N+1)^4 2^{-n'}\right)\tilde{D}
    \leq D_{GC}(N,M)
    \leq \tilde{D},
    \qquad
    n'\coloneqq 2\min\left(K,\left\lfloor\tfrac{N}{3}\right\rfloor\right)+1\geq\min\left(2\mu,\tfrac{2}{3}\right)N-1.
    \label{eq:GCDropC}
\end{align}
\end{lemma}
\begin{proof}
Since $0\leq c_n\leq S_n$, we have the upper bound $D_{GC}(N,M)\leq\tilde{D}$.
For the lower bound, only the odd $n=2m+1\leq 2K+1$ have $c_n\neq 0$, so
\begin{align*}
    D_{GC}(N,M)
    = \tilde{D}-\sum_{m=0}^{K}\beta_m,
    \qquad
    \beta_m\coloneqq\binom{N}{2m+1}c_{2m+1}=\binom{N}{2m+1}(2m+1)\binom{2m}{m},
\end{align*}
where $\sum_{m}\beta_m$ is the last term of Eq.~\eqref{eq:GCSizeEH}.
We show that this sum is exponentially small compared to $\tilde{D}$.
The idea is to compare each $\beta_m$ with the summand $v_{2m+1}$ of $\tilde{D}$ of the same support size, which works as soon as $\frac{c_n}{S_n}$ is small.
This is only the case for large $n$, e.g., $c_1=1$ and $S_1=2$ give $\beta_0=\frac{1}{2}v_1$.
We therefore split the sum at $m'\coloneqq\min(K,\lfloor\frac{N}{3}\rfloor)$,
\begin{align}
    \sum_{m=0}^{K}\beta_m
    = \sum_{m=0}^{m'-1}\beta_m+\sum_{m=m'}^{K}\beta_m,
    \label{eq:GCBetaSplit}
\end{align}
bound the first sum by its last summand $\beta_{m'}$, and bound the second sum, including $\beta_{m'}$, by the $v_{2m+1}$.

\emph{Small support sizes, $m<m'$.}
We use the ratios of its summands,
\begin{align*}
    \frac{\beta_{m-1}}{\beta_m}
    &= \frac{\binom{N}{2m-1}}{\binom{N}{2m+1}}\cdot\frac{2m-1}{2m+1}\cdot\frac{\binom{2m-2}{m-1}}{\binom{2m}{m}}
    \\
    &= \frac{(2m+1)2m}{(N-2m+1)(N-2m)}\cdot\frac{2m-1}{2m+1}\cdot\frac{m}{2(2m-1)}
    = \frac{m^2}{(N-2m+1)(N-2m)}.
\end{align*}
For $1\leq m\leq m'$, we have $N-2m\geq m$, so the ratios are at most $\frac{m^2}{(m+1)m}=\frac{m}{m+1}\leq 1$, i.e., the $\beta_m$ increase up to $m'$.
Since these bounds approach one, they do not give a geometric series with a fixed ratio $r<1$ as for the other bases.
The monotonicity alone suffices, however, since each of the $m'$ summands of the first sum is at most $\beta_{m'}$,
\begin{align*}
    \sum_{m=0}^{m'-1}\beta_m
    \leq m'\beta_{m'}.
\end{align*}
The factor $m'$ only grows polynomially and does not matter below.

\emph{Large support sizes, $m\geq m'$.}
We now bound the $\beta_m$ by the $v_{2m+1}$.
For $n\leq 2K+1$, the central $e=\lfloor\frac{n}{2}\rfloor$ lies in the set of the sum $S_n$, since $\min(e,n-e)\leq\frac{n}{2}$ gives $\min(e,n-e)\leq K$, and $\max(e,n-e)=\lceil\frac{n}{2}\rceil\leq\lceil\frac{N}{2}\rceil\leq N-K$.
We bound $S_n$ from below by elementary bounds on binomial coefficients.
The $\binom{n}{e}$ increase up to the center and decrease afterwards, since $\binom{n}{e+1}/\binom{n}{e}=\frac{n-e}{e+1}\geq 1$ for $e\leq\frac{n-1}{2}$, so the central one is the largest.
Hence, each of the $n+1$ summands of Vandermonde's identity $\sum_{e=0}^{n}\binom{n}{e}^2=\binom{2n}{n}$ is at most $\binom{n}{\lfloor n/2\rfloor}^2$, and each of the $2n+1$ summands of the binomial theorem $\sum_{k=0}^{2n}\binom{2n}{k}=(1+1)^{2n}=4^n$ is at most $\binom{2n}{n}$.
A sum is at most its number of summands times the largest one, and since $S_n$ contains the central $e$ and all its summands are non-negative, we obtain
\begin{align*}
    S_n
    \geq \binom{n}{\lfloor n/2\rfloor}^2
    \geq \frac{1}{n+1}\binom{2n}{n}
    \geq \frac{4^n}{(n+1)(2n+1)},
    \qquad
    n\leq 2K+1.
\end{align*}
Conversely, a single summand of the binomial theorem $\sum_{k=0}^{n-1}\binom{n-1}{k}=2^{n-1}$ is at most the sum, $\binom{n-1}{(n-1)/2}\leq 2^{n-1}$, and with $2^{n-1}=2^{-n-1}4^n$ and the lower bound on $S_n$, we thus have
\begin{align}
    c_n
    \leq n2^{n-1}
    \leq n(n+1)(2n+1)2^{-n-1}S_n.
    \label{eq:GCcnBound}
\end{align}
Multiplying by $\binom{N}{n}$ with $n=2m+1$ gives the upper bound on the $\beta_m$,
\begin{align}
    \beta_m
    \leq n(n+1)(2n+1)2^{-n-1}v_n,
    \qquad
    n=2m+1\leq\min(2K+1,N),
    \label{eq:GCBetaBound}
\end{align}
where $\beta_m=0$ for $2m+1>N$.
Its prefactor is exponentially small for large $n$, which is why we only apply it to the second sum.
For $m\geq m'$, we have $n\geq n'\coloneqq 2m'+1$, and with $n(n+1)(2n+1)\leq N(N+1)(2N+1)\leq 2(N+1)^3$, Eq.~\eqref{eq:GCBetaBound} gives $\beta_m\leq(N+1)^3 2^{-n'}v_{2m+1}$.
Inserting both bounds into Eq.~\eqref{eq:GCBetaSplit}, and since $\beta_{m'}$ is a summand of the second sum,
\begin{align*}
    \sum_{m=0}^{K}\beta_m
    &\leq m'\beta_{m'}+\sum_{m=m'}^{K}\beta_m
    \leq (m'+1)\sum_{m=m'}^{K}\beta_m
    \\
    &\leq (m'+1)(N+1)^3 2^{-n'}\sum_{m=m'}^{K}v_{2m+1}
    \leq (N+1)^4 2^{-n'}\tilde{D},
\end{align*}
where we used $m'+1\leq N+1$ and that the $v_{2m+1}$ are summands of $\tilde{D}$,
and hence Eq.~\eqref{eq:GCDropC}.
Here, the bound on $n'$ follows from $\lfloor\frac{N}{3}\rfloor\geq\frac{N-2}{3}$.
\end{proof}
For every fixed $\mu>0$, the relative error is exponentially small and does not affect Eq.~\eqref{eq:GCSizeAsymptotic}, so it remains to find the asymptotic form of $\tilde{D}$.

For the following calculations, it is convenient to first count the $GC$ operators without the filling restriction, i.e., all $GC$ operators on $N$ spin-orbitals, regardless of the survival condition of Eq.~\eqref{eq:GCSurvival}.
Then the sum over $e$ in $S_n$ runs over all $0\leq e\leq n$, and Vandermonde's identity gives the unrestricted counterpart of $S_n$,
\begin{align*}
    \bar{S}_n\coloneqq\sum_{e=0}^{n}\binom{n}{e}^2=\binom{2n}{n}.
\end{align*}
The total number of $GC$ operators without the filling restriction is therefore
\begin{align*}
    F\coloneqq\sum_{n=0}^{N}t_n,
    \qquad
    t_n\coloneqq\binom{N}{n}\bar{S}_n=\binom{N}{n}\binom{2n}{n},
\end{align*}
where the $t_n$ are the unrestricted counterparts of the summands $v_n$ of $\tilde{D}$.
The factor $\binom{N}{n}$, which counts the supports of size $n$, does not affect which operators survive, but it determines at which support size the summands are largest, which is why we keep it in $t_n$.
To evaluate $F$ and, below the transition, the sum over the support sizes $n>2K$, we use Laplace's method for sums in the following form.
\begin{lemma}[Laplace's Method for Sums]
\label{lem:Laplace}
Let $a_n\geq 0$ for the integers $n$ in a range $I_N\subseteq\{0,\dots,N\}$, and let $0<\nu^*<1$, $\delta_0>0$ and $p,q\geq 0$ be fixed.
Suppose that
\begin{enumerate}
    \item[(i)] all $n$ with $|\frac{n}{N}-\nu^*|\leq\delta_0$ lie in $I_N$, and for these $n$, uniformly in $n$,
    \begin{align*}
        a_n=N^{-p}g\left(\tfrac{n}{N}\right)e^{NL(n/N)}\left(1+\mathcal{O}(N^{-1})\right),
    \end{align*}
    where $g>0$ is twice and $L$ is four times continuously differentiable on $[\nu^*-\delta_0,\nu^*+\delta_0]$,
    \item[(ii)] $L'(\nu^*)=0$ and $L''<0$ on $[\nu^*-\delta_0,\nu^*+\delta_0]$,
    \item[(iii)] for every $0<\delta\leq\delta_0$, there is an $\varepsilon>0$ such that $a_n\leq N^qe^{N(L(\nu^*)-\varepsilon)}$ for all $n\in I_N$ with $|\frac{n}{N}-\nu^*|>\delta$.
\end{enumerate}
Then
\begin{align}
    \sum_{n\in I_N}a_n
    = N^{-p}g(\nu^*)e^{NL(\nu^*)}\sqrt{\frac{2\pi N}{|L''(\nu^*)|}}\left(1+\mathcal{O}(N^{-1})\right).
    \label{eq:GCLaplace}
\end{align}
\end{lemma}
\begin{proof}
By (ii), $L$ is strictly concave on $[\nu^*-\delta_0,\nu^*+\delta_0]$ with its only maximum at $\nu^*$.
We split the sum into the window $W\coloneqq\{n:|\frac{n}{N}-\nu^*|\leq\delta\}$ around the maximum and the remaining summands, for a fixed $0<\delta\leq\delta_0$ that does not depend on $N$.
The window in general cannot cover the whole range $I_N$, since the form (i) typically only holds away from the ends of the range, e.g., where Stirling's formula applies.
The precise value of $\delta$ does not matter, since the summands are concentrated in a region of width of order $N^{-1/2}$ in $\frac{n}{N}$ around $\nu^*$, which lies inside the window for large $N$.

First, by (iii), the at most $N+1$ summands outside the window sum to at most $(N+1)N^qe^{N(L(\nu^*)-\varepsilon)}$, which is exponentially small compared to the right-hand side of Eq.~\eqref{eq:GCLaplace}, which is of the order $N^{-p+1/2}e^{NL(\nu^*)}$.

Second, by (i), the summands in the window sum to $N^{-p}\sum_{n\in W}f(n)\left(1+\mathcal{O}(N^{-1})\right)$ with $f(x)\coloneqq g(\frac{x}{N})e^{NL(x/N)}$, and we replace this sum by an integral.
For integers $\alpha\leq\beta$, the Euler--Maclaurin formula to second order gives $\sum_{n=\alpha}^{\beta}f(n)=\int_\alpha^\beta f(x)\,\mathrm{d}x+B+R$, where the boundary terms $B$ contain $f$ and $f'$ at $\alpha$ and $\beta$, and $|R|\leq\frac{1}{12}\int_\alpha^\beta|f''(x)|\,\mathrm{d}x$.
We need the second order, since the remainder $\frac{1}{2}\int|f'|\,\mathrm{d}x$ of the first order is only $\mathcal{O}(N^{-1/2})$ relative to the sum.
At the ends of the window, $L(\nu)<L(\nu^*)$, so the boundary terms are exponentially small compared to $e^{NL(\nu^*)}$.
With $x=N\nu$, every derivative with respect to $x$ gives a factor $N^{-1}$, and
\begin{align*}
    \int_\alpha^\beta\left|f''(x)\right|\mathrm{d}x
    = \frac{1}{N}\int\left|g''+2Ng'L'+g\left(N^2L'^2+NL''\right)\right|e^{NL}\,\mathrm{d}\nu.
\end{align*}
Since $L'(\nu^*)=0$, we have $N^2L'^2=\mathcal{O}\left(N^2(\nu-\nu^*)^2\right)$, and the factor $e^{NL}$ restricts $\nu-\nu^*$ to the order $N^{-1/2}$, so the bracket is of the order $N$ under the integral.
The remainder is therefore of the order $\int e^{NL}\mathrm{d}\nu$, i.e., $\mathcal{O}(N^{-1})$ relative to the integral $N\int g\,e^{NL}\mathrm{d}\nu$, and with the substitution $x=N\nu$,
\begin{align}
    \sum_{n\in W}g\left(\tfrac{n}{N}\right)e^{NL(n/N)}
    = N\int_{\nu^*-\delta}^{\nu^*+\delta}g(\nu)e^{NL(\nu)}\,\mathrm{d}\nu\left(1+\mathcal{O}(N^{-1})\right),
    \label{eq:GCSumInt}
\end{align}
where the difference between the integration limits and the integers $\alpha$ and $\beta$ is also exponentially small.

Third, Laplace's method for integrals~\cite{Laplace1986Memoir, deBruijn1981asymptotic} gives
\begin{align*}
    N\int_{\nu^*-\delta}^{\nu^*+\delta}g(\nu)e^{NL(\nu)}\,\mathrm{d}\nu
    = g(\nu^*)e^{NL(\nu^*)}\sqrt{\frac{2\pi N}{|L''(\nu^*)|}}\left(1+\mathcal{O}(N^{-1})\right).
\end{align*}
Here, the second-order Taylor expansion of $L$ around $\nu^*$ turns the integrand into a Gaussian of width $(N|L''(\nu^*)|)^{-1/2}$, whose integral gives the square root.
The first corrections stem from $g'(\nu^*)$ and $L'''(\nu^*)$ and are odd in $\nu-\nu^*$, so they cancel in the symmetric Gaussian, which is why the relative error is $\mathcal{O}(N^{-1})$ and not $\mathcal{O}(N^{-1/2})$.
Together with the first two steps, this proves Eq.~\eqref{eq:GCLaplace}.
\end{proof}
\begin{lemma}[Total Number of $GC$ Operators]
\label{lem:GCTotal}
The total number of $GC$ operators without the filling restriction, i.e., without the survival condition of Eq.~\eqref{eq:GCSurvival}, is
\begin{align}
    F
    = 5^N\left(\frac{4\pi N}{5}\right)^{-1/2}\left(1+\mathcal{O}(N^{-1})\right)
    = \frac{\sqrt{5}\cdot 5^N}{2\sqrt{\pi N}}\left(1+\mathcal{O}(N^{-1})\right),
    \label{eq:GCTotal}
\end{align}
and its summands satisfy, for $0<n=\nu N<N$,
\begin{align}
    t_n
    \leq \binom{N}{n}4^n
    \leq (5\theta_\nu)^N,
    \qquad
    \theta_\nu\coloneqq\left(\frac{4}{5\nu}\right)^{\nu}\left(\frac{1}{5(1-\nu)}\right)^{1-\nu}\leq 1,
    \label{eq:GCtBound}
\end{align}
with equality only for $\nu=\frac{4}{5}$.
\end{lemma}
\begin{proof}
We apply Lemma~\ref{lem:Laplace} to $F=\sum_{n=0}^{N}t_n$ with $I_N=\{0,\dots,N\}$, $\nu^*=\frac{4}{5}$ and $p=1$, and check its prerequisites.

First, for prerequisite (i), we insert Stirling's formula for $n=\nu N$ with $|\nu-\frac{4}{5}|\leq\delta_0$ for a fixed $0<\delta_0<\frac{1}{5}$.
As for $\binom{N}{K}$ in the proof of Theorem~\ref{thm:GNSizeAsymptotic}, with $\nu$ in place of $\mu$, we have $\binom{N}{n}=\frac{\nu^{-\nu N}(1-\nu)^{-(1-\nu)N}}{\sqrt{2\pi\nu(1-\nu)N}}\left(1+\mathcal{O}(N^{-1})\right)$, and with $\binom{2n}{n}=4^n(\pi n)^{-1/2}\left(1+\mathcal{O}(n^{-1})\right)$,
\begin{align*}
    t_n
    = \frac{\nu^{-\nu N}(1-\nu)^{-(1-\nu)N}}{\sqrt{2\pi\nu(1-\nu)N}}\cdot\frac{4^{\nu N}}{\sqrt{\pi\nu N}}\left(1+\mathcal{O}(N^{-1})\right)
    = \frac{g(\nu)}{N}e^{NL(\nu)}\left(1+\mathcal{O}(N^{-1})\right),
\end{align*}
with
\begin{align*}
    g(\nu)\coloneqq\frac{1}{\pi\nu\sqrt{2(1-\nu)}},
    \qquad
    L(\nu)\coloneqq\nu\ln 4-\nu\ln\nu-(1-\nu)\ln(1-\nu)=\ln(5\theta_\nu).
\end{align*}
Here, the relative errors of Stirling's formula for $N!$, $n!$ and $(N-n)!$ are $\mathcal{O}(N^{-1})$, $\mathcal{O}(n^{-1})$ and $\mathcal{O}((N-n)^{-1})$, and the one of $\binom{2n}{n}$ is $\mathcal{O}(n^{-1})$.
Since $n\geq(\frac{4}{5}-\delta_0)N$ and $N-n\geq(\frac{1}{5}-\delta_0)N$ grow linearly in $N$, all of them are $\mathcal{O}(N^{-1})$ uniformly in $n$, which is how the errors in $n$ add up to the error $\mathcal{O}(N^{-1})$ in $N$.
For prerequisite (iii), we also need a bound for all $n$, including those near $n=0$ and $n=N$, where $n$ or $N-n$ is not large, and the exponential part $e^{NL(\nu)}$ provides it.
We have $\binom{2n}{n}\leq\sum_{k=0}^{2n}\binom{2n}{k}=4^n$ by the binomial theorem, and the binomial theorem with the weights $\nu=\frac{n}{N}$ and $1-\nu$ gives
\begin{align*}
    \binom{N}{n}\nu^n(1-\nu)^{N-n}
    \leq \sum_{k=0}^{N}\binom{N}{k}\nu^k(1-\nu)^{N-k}
    = 1,
    \quad\textrm{i.e.,}\quad
    \binom{N}{n}
    \leq \nu^{-\nu N}(1-\nu)^{-(1-\nu)N},
\end{align*}
so $t_n\leq\binom{N}{n}4^n\leq e^{NL(\nu)}=(5\theta_\nu)^N$, which also holds for $n=0$ and $n=N$.

Second, for prerequisite (ii), the exponent has the derivatives
\begin{align*}
    L'(\nu)=\ln\frac{4(1-\nu)}{\nu},
    \qquad
    L''(\nu)=-\frac{1}{\nu}-\frac{1}{1-\nu}=-\frac{1}{\nu(1-\nu)}\leq -4,
\end{align*}
so $L$ is strictly concave with its only maximum $L(\frac{4}{5})=\ln 5$ at $\nu=\frac{4}{5}$, where $L'$ vanishes, and the curvature $L''(\frac{4}{5})=-\frac{25}{4}$ there.
In particular, $L(\nu)<\ln 5$, i.e., $\theta_\nu<1$, for $\nu\neq\frac{4}{5}$, which together with the first step proves Eq.~\eqref{eq:GCtBound}.

Third, for prerequisite (iii), Taylor's theorem with $L'(\frac{4}{5})=0$ and $L''\leq -4$ gives $L(\nu)\leq\ln 5-2(\nu-\frac{4}{5})^2$, i.e., for all $0\leq n\leq N$,
\begin{align}
    t_n
    \leq 5^Ne^{-2N(\nu-4/5)^2}.
    \label{eq:GCtQuad}
\end{align}
For $|\nu-\frac{4}{5}|>\delta$, this gives $t_n\leq e^{N(\ln 5-2\delta^2)}$, i.e., prerequisite (iii) with $q=0$ and $\varepsilon=2\delta^2$.

With $g(\frac{4}{5})=\frac{5}{4\pi}\sqrt{\frac{5}{2}}$ and $|L''(\frac{4}{5})|=\frac{25}{4}$, Lemma~\ref{lem:Laplace} then gives
\begin{align*}
    F
    = \frac{1}{N}\cdot\frac{5}{4\pi}\sqrt{\frac{5}{2}}\,5^N\sqrt{\frac{8\pi N}{25}}\left(1+\mathcal{O}(N^{-1})\right)
    = 5^N\left(\frac{4\pi N}{5}\right)^{-1/2}\left(1+\mathcal{O}(N^{-1})\right),
\end{align*}
which proves Eq.~\eqref{eq:GCTotal}.
\end{proof}

\emph{Surviving fraction $f_n$.}
The restricted summands $v_n$ differ from the unrestricted ones $t_n$ by the surviving fraction
\begin{align*}
    f_n\coloneqq\frac{S_n}{\bar{S}_n},
    \qquad
    v_n=t_n f_n,
\end{align*}
i.e., the fraction of the $\bar{S}_n$ operators on a fixed support of $n$ spin-orbitals that survive the filling restriction.

We first determine the surviving fraction in the ranges of the support size that are set by the two conditions of the sum $S_n$, and then show that it is at most one for all $n$.
For $n\leq 2K+1$, the condition $\min(e,n-e)\leq K$ always holds, and for $n\leq N-K$, the condition $\max(e,n-e)\leq N-K$ always holds.
Hence for $n \leq \min(2K+1, N-K)$ both conditions always hold, and we have $f_n = 1$.
For $N-K<n\leq 2K+1$, only the first condition always holds, and the second one keeps only the $e$ with $e\leq N-K$ and $n-e\leq N-K$, i.e., $n-N+K\leq e\leq N-K$.
For $2K+1<n\leq N-K$, only the second condition always holds, and the first one keeps only the $e$ with $e\leq K$ and those with $n-e\leq K$.
For $n>\max(2K+1,N-K)$, neither condition always holds: the first one again keeps only the $e$ with $e\leq K$ and those with $n-e\leq K$, and for $e\leq K$, the second one additionally requires $n-e\leq N-K$, i.e., $e\geq n-N+K$, and likewise for the mirror image.
In the last two ranges, the kept $e$ form two sets which are mirror images of each other under $e\mapsto n-e$, and since $\binom{n}{e}=\binom{n}{n-e}$, both sets contribute equally to $S_n$.
The two sets are disjoint, since $e\leq K$ and $n-e\leq K$ would require $n\leq 2K$.
This mirror argument gives the factors $2$ in
\begin{align}
    f_n
    =
    \begin{cases}
        1, & n\leq\min(2K+1,N-K), \\[1ex]
        \dfrac{1}{\bar{S}_n}\displaystyle\sum_{e=n-N+K}^{N-K}\binom{n}{e}^2, & N-K<n\leq 2K+1, \\[3ex]
        \dfrac{2}{\bar{S}_n}\displaystyle\sum_{e=0}^{K}\binom{n}{e}^2, & 2K+1<n\leq N-K, \\[3ex]
        \dfrac{2}{\bar{S}_n}\displaystyle\sum_{e=n-N+K}^{K}\binom{n}{e}^2, & n>\max(2K+1,N-K).
    \end{cases}
    \label{eq:GCSurvFrac}
\end{align}
The second range only exists for $N<3K+1$, i.e., roughly for $\mu>\frac{1}{3}$, and the third one only for $N>3K+1$.
At $n=2K+1$, every $e$ satisfies exactly one of $e\leq K$ and $n-e\leq K$, so the mirror argument also gives $f_{2K+1}=\frac{2}{\bar{S}_n}\sum_{e=\max(0,n-N+K)}^{K}\binom{n}{e}^2$, i.e., the form of the last two cases.

Moreover, $S_n$ is a partial sum of $\bar{S}_n$ with non-negative summands, so $f_n\leq 1$, i.e., $v_n\leq t_n$, for all $n$.
For $n\geq 2K+2$, only the $e\leq K$ and the $e\geq n-K$ survive, i.e., the two tails of the weights $\binom{n}{e}^2/\bar{S}_n$ of $e$, which are largest at $e=\frac{n}{2}$, so the surviving fraction becomes small once $K$ lies far below $\frac{n}{2}$.

\emph{Origin of the transition at $\mu=\frac{2}{5}$.}
Before we prove the three cases, we explain why the transition lies at $\mu=\frac{2}{5}$.
By the surviving fraction, the restricted summands $v_n$ agree with the unrestricted $t_n$ for $n\leq\min(2K+1,N-K)$, and $v_n\leq t_n$ beyond.
The filling restriction therefore only removes operators with a support size $n>2K+1$ or $n>N-K$, and it matters whether the $t_n$ are largest below or above this cut-off.
The ratios of the $t_n$ are
\begin{align*}
    R_n\coloneqq\frac{t_{n-1}}{t_n}
    = \frac{n}{N-n+1}\cdot\frac{n}{2(2n-1)}
    = \frac{n^2}{2(2n-1)(N-n+1)},
\end{align*}
where the first factor stems from $\binom{N}{n}$ and the second from $\bar{S}_n$.
The ratios $R_n$ of the unrestricted summands increase in $n$, since $(n+1)^2(2n-1)-n^2(2n+1)=2n^2-1>0$ and $\frac{1}{N-n+1}$ increases.
At $n=\nu N$, they approach $\frac{\nu}{4(1-\nu)}$, so the $t_n$ increase up to $n\approx\frac{4}{5}N$ and decrease afterwards: without the filling restriction, a typical $GC$ operator distributes its spin-orbitals evenly over the five roles $p$, $q$, $r$, $s$ and none, four of which belong to the support.
At the cut-off, where the filling restriction comes into play, they satisfy
\begin{align*}
    R_{2K+1}
    = \frac{(2K+1)^2}{2(4K+1)(N-2K)}
    \geq \frac{K}{2(N-2K)}
    \eqqcolon r
    = \frac{\mu}{2(1-2\mu)},
\end{align*}
since $(2K+1)^2-K(4K+1)=3K+1>0$, and we have $r<1$ for $\mu<\frac{2}{5}$ and $r>1$ for $\mu>\frac{2}{5}$.

For $\mu>\frac{1}{3}$, the second cut-off $N-K$ lies below $2K$, but it only removes the exponentially small fraction of the operators with $\max(e,h)>N-K$ (see below).

Hence, the transition of the $GC$ basis is where the cut-off $2K$ passes the maximum $\frac{4}{5}N$ of the $t_n$, as the transition of the $G\mathcal{Z}$ basis is where $K$ passes the maximum $\frac{N}{4}$ of its summands.
Above the transition, $r>1$, the maximum survives, and the operators with $n>2K$ form a geometric tail in $\frac{1}{r}$, which we bound as for the $G\mathcal{Z}$ basis above quarter filling.
Below the transition, $r<1$, the $t_n$ still increase at the cut-off, and the maximum of the restricted summands lies beyond $2K$, where we need the sums $S_n$ explicitly.

\textbf{Above the transition, $\frac{2}{5}<\mu\leq\frac{1}{2}$.}
As for the $G\mathcal{Z}$ basis above quarter filling, we consider the difference to an operator count that we know.
For the $G\mathcal{Z}$ basis, this was the count $\binom{2N}{N}$ at half filling, which is at the same time the number of all particle-number preserving operators.
For the $GC$ basis, these two counts differ.
The count at half filling still contains the condition $\max(e,h)\leq\frac{N}{2}$ and has no closed form, and it is even smaller than the count slightly below half filling, since the operators with $\frac{N}{2}<\max(e,h)\leq N-K$ only survive below half filling.
We therefore use the count $F$ without filling restriction, which plays the role of $\binom{2N}{N}$, and is known from Eq.~\eqref{eq:GCTotal}.
Its difference to $\tilde{D}$ is
\begin{align*}
    F-\tilde{D}
    = \sum_{n=0}^{N}\left(t_n-v_n\right)
    = \sum_{n=0}^{N}\binom{N}{n}\left[\binom{2n}{n}-S_n\right],
\end{align*}
where each term is non-negative.
For $n\geq 2K+2$, we use $\binom{2n}{n}-S_n\leq\binom{2n}{n}$, and with $R_{2K+1+j}\geq R_{2K+1}\geq r$, the tail is a geometric series in $\frac{1}{r}<1$,
\begin{align*}
    \sum_{n=2K+2}^{N}t_n
    \leq \sum_{k=1}^{N-2K}t_{2K+k}
    = t_{2K}\sum_{k=1}^{N-2K}\prod_{j=0}^{k-1}R_{2K+1+j}^{-1}
    \leq t_{2K}\sum_{k=1}^{\infty}r^{-k}
    = \frac{t_{2K}}{r-1}.
\end{align*}
At half filling, $2K=N$, and this tail is empty.

It remains to show that the summand $t_{2K}$ at the cut-off is exponentially small compared to $F$.
This is the case since the cut-off $2K$ lies above the maximum $\frac{4}{5}N$ of the $t_n$: by Eq.~\eqref{eq:GCtBound} of Lemma~\ref{lem:GCTotal} with $\nu=2\mu$,
\begin{align*}
    t_{2K}
    \leq (5\theta)^N,
    \qquad
    \theta\coloneqq\theta_{2\mu}<1
    \quad\textrm{for}\quad
    \mu\neq\frac{2}{5}.
\end{align*}

By the first two cases of Eq.~\eqref{eq:GCSurvFrac}, operators with $n\leq 2K+1$ are only missing in the second range $N-K<n\leq 2K+1$, which exists above the transition, since $\mu>\frac{2}{5}$ gives $3K>N$.
There, the missing $e$ are those with $e<n-N+K$ and those with $e>N-K$, which are mirror images of each other under $e\mapsto n-e$, and disjoint, since $n\leq N\leq 2(N-K)$.
As in the mirror argument for Eq.~\eqref{eq:GCSurvFrac}, this gives $\binom{2n}{n}-S_n=2\sum_{e>N-K}\binom{n}{e}^2$.
Only for these exponentially few operators, we drop the condition $|p|=|q|$, i.e., we use $\binom{n}{e}^2\leq\binom{n}{e}2^n$ and $\binom{N}{n}\binom{n}{e}=\binom{N}{e}\binom{N-e}{n-e}$, such that the binomial theorem gives
\begin{align*}
    \sum_{n=0}^{2K+1}\binom{N}{n}\left[\binom{2n}{n}-S_n\right]
    \leq 2\sum_{e>N-K}\binom{N}{e}\sum_{n}\binom{N-e}{n-e}2^n
    = 2\sum_{e>N-K}w_e,
    \qquad
    w_e\coloneqq\binom{N}{e}2^e3^{N-e}.
\end{align*}
For $e\geq N-K+1$, the ratios $\frac{w_e}{w_{e-1}}=\frac{2(N-e+1)}{3e}\leq\frac{2K}{3(N-K+1)}<\frac{2}{3}$ give the geometric series $\sum_{e>N-K}w_e\leq w_{N-K}\sum_{k=1}^{\infty}\left(\frac{2}{3}\right)^k=2w_{N-K}$, and as for Eq.~\eqref{eq:GCtBound},
\begin{align*}
    w_{N-K}
    = \binom{N}{K}3^K2^{N-K}
    \leq \left(\frac{3}{\mu}\right)^{\mu N}\left(\frac{2}{1-\mu}\right)^{(1-\mu)N}
    = (5\theta')^N,
    \qquad
    \theta'
    \coloneqq \left(\frac{3}{5\mu}\right)^{\mu}\left(\frac{2}{5(1-\mu)}\right)^{1-\mu}
    \leq 1,
\end{align*}
with equality only for $\mu=\frac{3}{5}$, so $\theta'<1$.
Altogether, with Eq.~\eqref{eq:GCTotal},
\begin{align*}
    0
    \leq 1-\frac{\tilde{D}}{F}
    \leq \frac{1}{F}\left(\frac{(5\theta)^N}{r-1}+4(5\theta')^N\right)
    = \mathcal{O}\left(\sqrt{N}\theta^N+\sqrt{N}\theta'^N\right),
\end{align*}
which is exponentially small, and Eqs.~\eqref{eq:GCDropC} and~\eqref{eq:GCTotal} give the third case of Eq.~\eqref{eq:GCSizeAsymptotic}.

\textbf{Below the transition, $\mu<\frac{2}{5}$.}
For a support size $n>2K$, the surviving fraction is given by the last two cases of Eq.~\eqref{eq:GCSurvFrac}, which also hold for $n=2K+1$, where at most one of $e$ and $h=n-e$ is at most $K$.
With $v_n=t_nf_n=\binom{N}{n}\bar{S}_nf_n$, we obtain
\begin{align}
    \tilde{D}
    = \sum_{n=0}^{2K}v_n+2\sum_{n=2K+1}^{N}\binom{N}{n}S'_n,
    \qquad
    S'_n\coloneqq\sum_{e=\max(0,n-N+K)}^{K}\binom{n}{e}^2,
    \label{eq:GCSupportSplit}
\end{align}
where the lower limit of $S'_n$ is the condition $h\leq N-K$.
We proceed in three steps: the sum over $e$ at a fixed $n$ in the $R$ direction, the sum over $n$, and the remaining terms.

First, for $n>2K$, we have $K<\frac{n}{2}$, and $S'_n$ is the sum of Eq.~\eqref{eq:GNSizeMin} with $N$ replaced by $n$, restricted to its $I_n+1$ largest summands, where $I_n\coloneqq K-\max(0,n-N+K)=\min(K,N-n)$.
Its ratios are those of the $G\mathcal{N}/G\bar{\mathcal{N}}$ basis with $N$ replaced by $n$,
\begin{align*}
    \frac{\binom{n}{K-j-1}^2}{\binom{n}{K-j}^2}
    = \left(\frac{K-j}{n-K+j+1}\right)^2
    = \rho_n\left(\frac{1-\frac{j}{K}}{1+\frac{j+1}{n-K}}\right)^2,
    \qquad
    \rho_n\coloneqq\left(\frac{K}{n-K}\right)^2<1,
\end{align*}
and the derivation of the sandwich Eq.~\eqref{eq:GNSandwich} holds for the sum up to $I_n$, if we replace $r^{K+1}$ by $\rho_n^{I_n+1}$, i.e.,
\begin{align}
    1-\rho_n^{I_n+1}-\frac{2\sqrt{\rho_n}}{(1-\sqrt{\rho_n})^2n}
    \leq (1-\rho_n)\binom{n}{K}^{-2}S'_n
    \leq 1.
    \label{eq:GCInnerSandwich}
\end{align}
In terms of the surviving fraction, $f_n\approx\frac{2}{1-\rho_n}\binom{n}{K}^2\binom{2n}{n}^{-1}$ decays exponentially in this region, since $\bar{S}_n=\binom{2n}{n}$.
Second, we restate the sum over $n>2K$ in Eq.~\eqref{eq:GCSupportSplit} with this sandwich.
Wherever $\rho_n$ stays away from one and $I_n$ grows linearly in $N$, the term $\rho_n^{I_n+1}$ is exponentially small and the term $\propto n^{-1}$ is $\mathcal{O}(N^{-1})$, since $n>2K$, so Eq.~\eqref{eq:GCInnerSandwich} gives
\begin{align}
    \binom{N}{n}S'_n
    = \frac{u_n}{1-\rho_n}\left(1+\mathcal{O}(N^{-1})\right),
    \qquad
    u_n\coloneqq\binom{N}{n}\binom{n}{K}^2=T_{K,n-K}.
    \label{eq:GCSandwichSum}
\end{align}
As for $F$ in the proof of Lemma~\ref{lem:GCTotal}, we evaluate the sum over these summands with Lemma~\ref{lem:Laplace} for $I_N=\{2K+1,\dots,N\}$ and $p=\frac{3}{2}$, and check its prerequisites: the form (i) with Stirling's formula, the concavity (ii) of the exponent, and the global bound (iii).
The factor $\frac{1}{1-\rho_n}$ becomes part of the prefactor $g$, since $\rho_n=\left(\frac{K}{n-K}\right)^2$ depends on $n$ only through $\frac{n}{N}$ and does not grow exponentially in $N$.
Hence, the location of the maximum is determined by the exponential growth of $u_n$ alone, and $\frac{1}{1-\rho_n}$ only enters the result through its value at the maximum.

For $h=n-K=\eta N$ with fixed $\eta>0$ and $\mu+\eta<1$, Stirling's formula for the five factorials in $u_n=T_{K,h}=\frac{N!\,(K+h)!}{K!^2\,h!^2\,(N-K-h)!}$ gives, as for Eq.~\eqref{eq:GZLastStirling},
\begin{align}
    T_{K,h}=\frac{\sqrt{\mu+\eta}}{(2\pi N)^{3/2}\mu\eta\sqrt{1-\mu-\eta}}\,X(\eta)^N\left(1+\mathcal{O}(N^{-1})\right),
    \qquad
    X(\eta)\coloneqq\frac{(\mu+\eta)^{\mu+\eta}}{\mu^{2\mu}\eta^{2\eta}(1-\mu-\eta)^{1-\mu-\eta}}.
    \label{eq:GCStirling}
\end{align}
With $\rho_n=\left(\frac{\mu}{\eta}\right)^2$, Eqs.~\eqref{eq:GCSandwichSum} and~\eqref{eq:GCStirling} bring the summands into the form of Laplace's method in the variable $\eta=\frac{n}{N}-\mu$,
\begin{align}
    \binom{N}{n}S'_n
    = N^{-3/2}g(\eta)X(\eta)^N\left(1+\mathcal{O}(N^{-1})\right),
    \qquad
    g(\eta)\coloneqq\frac{\sqrt{\mu+\eta}}{(2\pi)^{3/2}\mu\eta\sqrt{1-\mu-\eta}\left(1-\frac{\mu^2}{\eta^2}\right)},
    \label{eq:GCLaplaceForm}
\end{align}
wherever Eq.~\eqref{eq:GCSandwichSum} holds and $h$ and $N-n$ grow linearly in $N$.
This form only holds in a window around the maximum, which we determine below, and not near the ends of the range $2K<n\leq N$, since $\rho_n\to 1$ for $n\to 2K$, and $N-n$ and $I_n$ vanish for $n\to N$.
For prerequisite (iii), we therefore also need a bound that holds for all $n$, and as for Eq.~\eqref{eq:GCtBound}, the exponential part provides it.
We write $u_n=\frac{N!}{K!\,h!\,(N-n)!}\binom{n}{K}$, and the multinomial theorem with the weights $\mu$, $\eta$ and $1-\mu-\eta$ and the binomial theorem with the weights $\frac{K}{n}$ and $\frac{h}{n}$ give, for all $K\leq n\leq N$,
\begin{align}
    u_n
    \leq \frac{1}{\mu^{\mu N}\eta^{\eta N}(1-\mu-\eta)^{(1-\mu-\eta)N}}\cdot\frac{(\mu+\eta)^{(\mu+\eta)N}}{\mu^{\mu N}\eta^{\eta N}}
    = X(\eta)^N,
    \label{eq:GCuBound}
\end{align}
with $0^0=1$.
The logarithm of the base has the derivatives
\begin{align*}
    \frac{\mathrm{d}}{\mathrm{d}\eta}\ln X=\ln\frac{(\mu+\eta)(1-\mu-\eta)}{\eta^2},
    \qquad
    \frac{\mathrm{d}^2}{\mathrm{d}\eta^2}\ln X=\frac{1}{\mu+\eta}-\frac{1}{1-\mu-\eta}-\frac{2}{\eta},
\end{align*}
so its maximum lies at $\eta^2=(\mu+\eta)(1-\mu-\eta)$, i.e., at $\eta=\xi$.
Since $\frac{1}{\mu+\eta}<\frac{2}{\eta}$, the second derivative is negative, so $\ln X$ is strictly concave and this maximum is unique.
With $\xi^{2\xi}=(\mu+\xi)^\xi(1-\mu-\xi)^\xi$ and $1-\mu-\xi=\frac{\xi^2}{\mu+\xi}$, the maximum simplifies to
\begin{align*}
    X(\xi)
    = \frac{(\mu+\xi)^{\mu}}{\mu^{2\mu}(1-\mu-\xi)^{1-\mu}}
    = (\mu+\xi)\,\mu^{-2\mu}\xi^{-2(1-\mu)}
    = x,
\end{align*}
and with $(\mu+\xi)(1-\mu-\xi)=\xi^2$ and $1-2\mu-4\xi=-s$, the curvature is
\begin{align*}
    \frac{\mathrm{d}^2}{\mathrm{d}\eta^2}\ln X(\xi)
    = \frac{(1-\mu-\xi)-(\mu+\xi)-2\xi}{\xi^2}
    = -\frac{s}{\xi^2}.
\end{align*}
We have $\xi>\mu$, which is equivalent to $s>6\mu-1$ and holds for $\mu<\frac{2}{5}$, so the maximum at $n=(\mu+\xi)N$ lies beyond the cut-off $2K$, and there $\rho_n=\left(\frac{\mu}{\xi}\right)^2=\rho<1$.
We now check the prerequisites of Lemma~\ref{lem:Laplace} with $\nu=\frac{n}{N}=\mu+\eta$, $\nu^*=\mu+\xi$, $L(\nu)=\ln X(\nu-\mu)$ and $g$ of Eq.~\eqref{eq:GCLaplaceForm} evaluated at $\eta=\nu-\mu$.
We fix $\delta_0>0$ with $\delta_0<\xi-\mu$ and $\delta_0<1-\mu-\xi$, so that the window stays away from both ends of the range, i.e., from $n=2K$, where $\rho_n\to 1$ and the factor $\frac{1}{1-\rho_n}$ in $g$ diverges, and from $n=N$, where $N-n$ and $I_n$ vanish.
For $|n/N-(\mu+\xi)|\leq\delta_0$, we then have $\sqrt{\rho_n}\leq\frac{\mu}{\xi-\delta_0}<1$ and $I_n\geq\min(\mu,1-\mu-\xi-\delta_0)N$, so Eq.~\eqref{eq:GCLaplaceForm} holds uniformly in $n$, with a smooth and positive $g$, which is prerequisite (i).
Prerequisite (ii) is the strict concavity of $\ln X$ with its maximum at $\eta=\xi$.
For prerequisite (iii), we have $\binom{N}{n}S'_n\leq(K+1)u_n\leq NX(\eta)^N$, since $\binom{n}{e}\leq\binom{n}{K}$ for $e\leq K<\frac{n}{2}$, by Eq.~\eqref{eq:GCuBound}.
For $|\eta-\xi|>\delta$, the concavity of $\ln X$ gives $X(\eta)\leq\max\left(X(\xi-\delta),X(\xi+\delta)\right)<x$, i.e., prerequisite (iii) with $q=1$ and $\varepsilon=\ln x-\ln\max\left(X(\xi-\delta),X(\xi+\delta)\right)>0$.

Lemma~\ref{lem:Laplace} with $|L''(\nu^*)|=\frac{s}{\xi^2}$, $p=\frac{3}{2}$ and $g$ of Eq.~\eqref{eq:GCLaplaceForm} at $\eta=\xi$, then gives
\begin{align*}
    \sum_{n=2K+1}^{N}\binom{N}{n}S'_n
    &= N\,\frac{\sqrt{\mu+\xi}}{(2\pi N)^{3/2}\mu\xi\sqrt{1-\mu-\xi}}\,\frac{x^N}{1-\rho}\sqrt{\frac{2\pi\xi^2}{sN}}\left(1+\mathcal{O}(N^{-1})\right)
    \\
    &= \frac{(\mu+\xi)\,x^N}{2\pi\mu\xi\sqrt{s}\,(1-\rho)N}\left(1+\mathcal{O}(N^{-1})\right),
\end{align*}
with $\sqrt{1-\mu-\xi}=\frac{\xi}{\sqrt{\mu+\xi}}$ in the second step.

By Eq.~\eqref{eq:GCtBound}, we have $u_n\leq t_n\leq(5\theta_\nu)^N$ with $\theta_\nu<1$ for $n=\nu N$ with $\nu\neq\frac{4}{5}$.
For $\mu<\frac{2}{5}$, we have $\mu+\xi<\frac{4}{5}$, since this is equivalent to $s<\frac{11}{5}-2\mu$, i.e., to $0<\left(\frac{11}{5}-2\mu\right)^2-s^2=8\left(\frac{2}{5}-\mu\right)\left(\frac{6}{5}-\mu\right)$, so $x\leq 5\theta_{\mu+\xi}<5$.
Since $\eta=\xi$ maximizes $\ln X$, the derivative of $\ln x=\ln X(\xi)$ with respect to $\mu$ is the partial derivative $\frac{\partial}{\partial\mu}\ln X=\ln\frac{(\mu+\eta)(1-\mu-\eta)}{\mu^2}$ at $\eta=\xi$, i.e., $\frac{\mathrm{d}\ln x}{\mathrm{d}\mu}=2\ln\frac{\xi}{\mu}>0$, so $x$ increases from $x\to 2$ for $\mu\to 0$, where $\xi\to\frac{1}{2}$, to $x\to 5$ for $\mu\to\frac{2}{5}$.

Third, the summands of Eq.~\eqref{eq:GCSupportSplit} with $n\leq 2K$ satisfy $v_n=t_nf_n\leq t_n$.
For $n\leq 2K$, the ratios of the $t_n$ are
\begin{align*}
    R_n=\frac{n^2}{2(2n-1)(N-n+1)}\leq\frac{n+1}{4(N-n+1)}\leq\frac{2K+1}{4(N-2K+1)}\eqqcolon q,
\end{align*}
since $2n^2\leq(n+1)(2n-1)$ for $n\geq 1$, and $q$ approaches $r<1$, so with the geometric series in $q$,
\begin{align*}
    \sum_{n=0}^{2K}v_n
    \leq \sum_{n=0}^{2K}t_n
    = t_{2K}\sum_{k=0}^{2K}\prod_{j=0}^{k-1}R_{2K-j}
    \leq \frac{t_{2K}}{1-q}.
\end{align*}
By Vandermonde's identity, $\binom{4K}{2K}=\sum_{e}\binom{2K}{e}^2\leq(2K+1)\binom{2K}{K}^2$, i.e., $t_{2K}\leq(2K+1)u_{2K}$.
As in Lemma~\ref{lem:GCDropC}, we have bounded the sum by a polynomial factor times a single summand, and it remains to compare this summand with the dominant terms of the same type, i.e., $u_{2K}$ with the $u_n$ at their maximum.
By Eq.~\eqref{eq:GCuBound} with $h=K$, i.e., $\eta=\mu$, the summand $u_{2K}=T_{K,K}$ is at most $X(\mu)^N$, whereas the sum over $n>2K$ grows as $x^N/N$.
Since $\ln X$ is strictly concave with its only maximum at $\eta=\xi$, $\xi>\mu$ gives $X(\mu)<X(\xi)=x$.
Altogether,
\begin{align*}
    \sum_{n=0}^{2K}v_n
    \leq \frac{2K+1}{1-q}\,u_{2K}
    = \mathcal{O}\left(N^2\left(\frac{X(\mu)}{x}\right)^N\right)\sum_{n=2K+1}^{N}\binom{N}{n}S'_n,
\end{align*}
which is exponentially small, since $q\to r<1$.
Hence, $\tilde{D}=2\sum_{n>2K}\binom{N}{n}S'_n\left(1+\mathcal{O}(N^{-1})\right)$, and Eq.~\eqref{eq:GCDropC} gives the first case of Eq.~\eqref{eq:GCSizeAsymptotic}.

\textbf{At the transition, $\mu=\frac{2}{5}$.}
Here, $K=\frac{2}{5}N$ with $N$ divisible by $5$, so the cut-off $2K=\frac{4}{5}N$ lies exactly at the maximum of the $t_n$, where $\theta_{2\mu}=1$ in Eq.~\eqref{eq:GCtBound}.
Neither the geometric tail above the transition nor the dominance of $e=K$ below it applies, since $r\to 1$ and $\rho\to 1$.
As at quarter filling for the $G\mathcal{Z}$ basis, we therefore compare the summands on both sides of the maximum, and split
\begin{align}
    \tilde{D}
    = \sum_{n=0}^{2K}v_n+\sum_{n=2K+1}^{N}v_n.
    \label{eq:GCTransitionSplit}
\end{align}
We show that the first sum is $\frac{1}{2}F$ and the second one is $\left(\frac{1}{2}-\frac{1}{\pi}\arctan\sqrt{2/5}\right)F$, both up to relative corrections $\mathcal{O}(N^{-1/2})$.
Both sums are evaluated with the Gaussian form of the summands that underlies Laplace's method, Lemma~\ref{lem:Laplace}.
Since the sums now only run over one side of the maximum, the odd corrections no longer cancel, and they give the relative error $\mathcal{O}(N^{-1/2})$.

\emph{Gaussian approximation of $t_n$ near $n=2K$.}
We write $n=2K+k$, i.e., $\nu-\frac{4}{5}=\frac{k}{N}$.
By the first step of the proof of Lemma~\ref{lem:GCTotal}, we have $t_n=\frac{g(\nu)}{N}e^{NL(\nu)}\left(1+\mathcal{O}(N^{-1})\right)$ for $|k|\leq N^{3/5}$.
By its second step, the Taylor expansions around $\nu=\frac{4}{5}$ are $NL(\nu)=N\ln 5-\frac{25}{8}\frac{k^2}{N}+\mathcal{O}\left(\frac{|k|^3}{N^2}\right)$ and $g(\nu)=g(\frac{4}{5})\left(1+\mathcal{O}\left(\frac{|k|}{N}\right)\right)$, and with Eq.~\eqref{eq:GCTotal}, we obtain
\begin{align}
    \frac{t_{2K+k}}{F}
    = \frac{1}{\sqrt{2\pi}\,\sigma}e^{-k^2/(2\sigma^2)}\left(1+\mathcal{O}\left(\frac{|k|}{N}+\frac{|k|^3}{N^2}\right)\right),
    \qquad
    \sigma^2\coloneqq\frac{N}{|L''(4/5)|}=\frac{4}{25}N,
    \label{eq:GCtGauss}
\end{align}
where $\frac{|k|^3}{N^2}\leq N^{-1/5}$ is small.
For $|k|>N^{3/5}$, Eq.~\eqref{eq:GCtQuad} gives $t_n\leq 5^Ne^{-2k^2/N}\leq 5^Ne^{-2N^{1/5}}$.
These summands are smaller than $F$ times any power of $N^{-1}$, and we drop them below.

\emph{Support sizes $n\leq 2K$.}
For $n\leq 2K$, the surviving fraction is one, except for the operators with $\max(e,h)>N-K$ in the second case of Eq.~\eqref{eq:GCSurvFrac}.
As above the transition, these contribute at most $4(5\theta')^N$ with $\theta'<1$, i.e., an exponentially small fraction of $F$, so it suffices to consider the $t_n$.
As at quarter filling for the $G\mathcal{Z}$ basis, we compare the summands at equal distances $k$ from the maximum,
\begin{align*}
    2\sum_{n=0}^{2K}t_n-F
    = t_{2K}+\sum_{k=1}^{2K}\left(t_{2K-k}-t_{2K+k}\right),
\end{align*}
where $t_{2K+k}=0$ for $2K+k>N$.
The Gaussian of Eq.~\eqref{eq:GCtGauss} is symmetric in $k$, so its leading terms cancel in $t_{2K-k}-t_{2K+k}$, and only the corrections remain,
\begin{align*}
    \left|t_{2K-k}-t_{2K+k}\right|
    = \frac{F}{\sqrt{2\pi}\,\sigma}e^{-k^2/(2\sigma^2)}\,\mathcal{O}\left(\frac{k}{N}+\frac{k^3}{N^2}\right).
\end{align*}
With $\sum_{k\geq 1}k^je^{-k^2/(2\sigma^2)}=\mathcal{O}(\sigma^{j+1})$ for $j=1,3$, and $t_{2K}=\frac{F}{\sqrt{2\pi}\,\sigma}\left(1+\mathcal{O}(N^{-1})\right)$, the right-hand side above is $F\,\mathcal{O}\left(\sigma^{-1}+\frac{\sigma}{N}+\frac{\sigma^3}{N^2}\right)=F\,\mathcal{O}(N^{-1/2})$, and hence
\begin{align*}
    \sum_{n=0}^{2K}v_n
    = \frac{F}{2}\left(1+\mathcal{O}(N^{-1/2})\right).
\end{align*}

\emph{Support sizes $n>2K$.}
For $n>2K=\frac{4}{5}N$, we have $n>N-K=\frac{3}{5}N$, so the last case of Eq.~\eqref{eq:GCSurvFrac} applies,
\begin{align*}
    f_n
    = 2\sum_{e=n-N+K}^{K}\omega_{n,e},
    \qquad
    \omega_{n,e}\coloneqq\frac{\binom{n}{e}^2}{\bar{S}_n},
\end{align*}
where the weights $\omega_{n,e}$ of $e$ sum to one by Vandermonde's identity and are largest at $e=\frac{n}{2}$.
We bring them into a Gaussian form in the same way as the $t_n$.
With $e=\frac{n}{2}-j$, Stirling's formula for the factorials of $\binom{n}{e}$ and its Taylor expansion in $j$, which only contains even powers of $j$ since $\binom{n}{e}=\binom{n}{n-e}$, together with $\bar{S}_n=\binom{2n}{n}=4^n(\pi n)^{-1/2}\left(1+\mathcal{O}(n^{-1})\right)$, give
\begin{align*}
    \omega_{n,e}
    = \frac{1}{\sqrt{2\pi}\,s_n}e^{-j^2/(2s_n^2)}\left(1+\mathcal{O}\left(\frac{1}{n}+\frac{j^4}{n^3}\right)\right),
    \qquad
    s_n^2\coloneqq\frac{n}{8},
\end{align*}
for $|j|\leq n^{3/5}$.
The variance $s_n^2$ is half the variance $\frac{n}{4}$ of the binomial weights $\binom{n}{e}2^{-n}$, since squaring $\binom{n}{e}$ doubles the curvature of its logarithm.
Beyond $|j|=n^{3/5}$, the $\omega_{n,e}$ decrease monotonically, since the $\binom{n}{e}$ increase up to the center, as shown in the proof of Lemma~\ref{lem:GCDropC}.
Hence, they are at most $e^{-4n^{1/5}}$, and they do not contribute.
In particular, the lower limit $e\geq n-N+K$ only removes such summands, since $\frac{n}{2}-(n-N+K)=\frac{3}{5}N-\frac{n}{2}\geq\frac{N}{10}$.
With $\frac{n}{2}-K=\frac{k}{2}$, the sum over $e\leq K$ is the sum of the Gaussian over $j\geq\frac{k}{2}$.
This Gaussian decreases in $j$, so its sum differs from its integral over $j>\frac{k}{2}$ by at most twice its maximum, which is $\mathcal{O}(n^{-1/2})$, and its correction terms contribute $\mathcal{O}(n^{-1})$.
With the standard normal density $\varphi(z)\coloneqq\frac{1}{\sqrt{2\pi}}e^{-z^2/2}$ and its integral $\Phi(z)\coloneqq\int_{-\infty}^{z}\varphi(w)\,\mathrm{d}w$, we thus have
\begin{align*}
    f_{2K+k}
    = 2\,\Phi\left(-\frac{k}{2s_n}\right)+\mathcal{O}(N^{-1/2}),
    \qquad
    2s_n=\sqrt{\frac{n}{2}},
\end{align*}
uniformly in $n$.
We may replace $2s_n$ by its value $\tau\coloneqq\sqrt{K}=\sqrt{2N/5}$ at $n=2K$, since $|\Phi(-a)-\Phi(-b)|\leq|a-b|\varphi(0)$ and $\frac{k}{2s_n}-\frac{k}{\tau}=\mathcal{O}\left(\frac{k^2}{N^{3/2}}\right)$, which, summed with the Gaussian weights of Eq.~\eqref{eq:GCtGauss}, gives $\mathcal{O}\left(\frac{\sigma^2}{N^{3/2}}\right)=\mathcal{O}(N^{-1/2})$.
With Eq.~\eqref{eq:GCtGauss}, whose corrections contribute $\mathcal{O}(N^{-1/2})$ as for the first sum, the second sum is
\begin{align*}
    \sum_{n=2K+1}^{N}v_n
    = F\left[\sum_{k\geq 1}\frac{2}{\sqrt{2\pi}\,\sigma}e^{-k^2/(2\sigma^2)}\,\Phi\left(-\frac{k}{\tau}\right)+\mathcal{O}(N^{-1/2})\right]
    = F\left[2\int_{0}^{\infty}\varphi(z)\,\Phi(-cz)\,\mathrm{d}z+\mathcal{O}(N^{-1/2})\right],
\end{align*}
with $c\coloneqq\frac{\sigma}{\tau}=\sqrt{\frac{2}{5}}$.
In the second step, we replaced the sum over $k\geq 1$ by the integral over $k>0$, which differs from it by at most the summand at $k=0$, i.e., by $\mathcal{O}(\sigma^{-1})=\mathcal{O}(N^{-1/2})$, since the summand decreases in $k$; unlike in Eq.~\eqref{eq:GCSumInt}, this boundary term lies at the maximum and is not small, and we substituted $k=\sigma z$.

The remaining integral is an elementary two-dimensional Gaussian integral.
We insert the definition of $\Phi$, i.e., we integrate $2\varphi(z)\varphi(w)=\frac{1}{\pi}e^{-(z^2+w^2)/2}$ over the wedge $z>0$, $w<-cz$.
In polar coordinates $z=\varrho\cos\alpha$ and $w=\varrho\sin\alpha$, this wedge is $-\frac{\pi}{2}<\alpha<-\arctan c$, and the radial integral is $\int_0^\infty e^{-\varrho^2/2}\varrho\,\mathrm{d}\varrho=1$, so
\begin{align*}
    2\int_{0}^{\infty}\varphi(z)\,\Phi(-cz)\,\mathrm{d}z
    = \frac{1}{\pi}\left(\frac{\pi}{2}-\arctan c\right)
    = \frac{1}{2}-\frac{1}{\pi}\arctan\sqrt{\frac{2}{5}}.
\end{align*}
Altogether, with Eq.~\eqref{eq:GCTransitionSplit},
\begin{align*}
    \tilde{D}
    = \left(1-\frac{1}{\pi}\arctan\sqrt{\frac{2}{5}}\right)F\left(1+\mathcal{O}(N^{-1/2})\right)
    = \left(\frac{3}{4}+\frac{\arcsin(3/7)}{2\pi}\right)F\left(1+\mathcal{O}(N^{-1/2})\right).
\end{align*}
In the last step, we used that $a\coloneqq\arctan\sqrt{2/5}$ satisfies $\cos(2a)=\frac{1-\tan^2a}{1+\tan^2a}=\frac{3}{7}$, i.e., $2a=\frac{\pi}{2}-\arcsin\frac{3}{7}$.
Together with Eqs.~\eqref{eq:GCDropC} and~\eqref{eq:GCTotal}, this gives the second case of Eq.~\eqref{eq:GCSizeAsymptotic}.

\end{proof}

\subsection{Size of the \texorpdfstring{$\mathcal{G}\mathcal{C}$}{GsCs} ternary tree basis}

\begin{lemma}[Surviving Operators of the $\mathcal{G}\mathcal{C}$ Basis]
\label{lem:GsCsSurvival}
In an $M$-electron state of $N$ spin-orbitals, the set of $\mathcal{G}\mathcal{C}$ basis operators that can have a non-zero contribution is
\begin{align}
    \Bigl\{\GS{\alpha}{p}{q}\CS{\beta}{r}{s}~\Big|~0\leq M-m-\textstyle\sum_{l=1}^{L'}o_l\leq f~\text{for some}~o_l\in\{|r_l|,|s_l|\}\Bigr\},
    \label{eq:GsCsSurvival}
\end{align}
where the excitation-string $\GS{\alpha}{p}{q}$ consists of $L$ excitations $\G{\alpha_l}{p_l}{q_l}$ with $|p_l|=|q_l|\geq 1$ and $m\coloneqq\sum_{l=1}^{L}|p_l|$, the control-string $\CS{\beta}{r}{s}$ consists of $L'$ controls $\C{\beta_l}{r_l}{s_l}$ with $r_l\cup s_l\neq\varnothing$, all index sets are pairwise disjoint, and $f\coloneqq N-2m-\sum_{l=1}^{L'}(|r_l|+|s_l|)$ is the number of spin-orbitals that are not contained in any index set.
\end{lemma}

\begin{proof}
As in the proof of Lemma~\ref{lem:GCSurvival}, a control $\C{\beta_l}{r_l}{s_l}$ does not annihilate a determinant if and only if all spin-orbitals in $s_l$ are occupied and all in $r_l$ are unoccupied, or vice versa, i.e., the determinant has $o_l=|s_l|$ or $o_l=|r_l|$ electrons on $r_l\cup s_l$.
Likewise, an excitation $\G{\alpha_l}{p_l}{q_l}$ does not annihilate it if and only if all spin-orbitals in $p_l$ are occupied and all in $q_l$ are unoccupied, or vice versa, so the excitations require $m$ electrons and $m$ holes on their index sets.
Since all index sets are disjoint, these conditions are independent of each other, and the remaining $M-m-\sum_l o_l$ electrons have to be placed on the $f$ remaining spin-orbitals.
Such an $M$-electron determinant exists if and only if $0\leq M-m-\sum_l o_l\leq f$ for at least one choice of the $o_l$, which gives Eq.~\eqref{eq:GsCsSurvival}.
\end{proof}

For a single control, $L'=1$, we have $f=N-2m-|r|-|s|$, and Eq.~\eqref{eq:GsCsSurvival} reduces to Eq.~\eqref{eq:GCSurvival}.
A remaining spin-orbital $i$ can carry $o_i\in\{0,1\}$ electrons, as if it were the omitted control $\C{+}{\{i\}}{\varnothing}=\mathbbold{1}$.
If we include these $f$ trivial controls in the control-string, the survival condition simply states that the controls carry exactly the $M-m$ electrons that are not on the excitations, $M-m=\sum_l o_l$ for some $o_l\in\{|r_l|,|s_l|\}$.

\begin{theorem}[Size of the $\mathcal{G}\mathcal{C}$ Basis]
\label{thm:GsCsSize}
In an $M$-electron state of $N$ spin-orbitals, the number of $\mathcal{G}\mathcal{C}$ basis operators that can have a non-zero contribution is given by
\begin{align}
    D_{\mathcal{G}\mathcal{C}}(N,M) = \sum_{m=0}^{K}\binom{N}{2m}X_m\,Y_{N-2m}(M-m),
    \label{eq:GsCsSize}
\end{align}
where $K\coloneqq\min(M,N-M)$.
Here,
\begin{align}
    X_m = \binom{2m}{m}\sum_{\pi\in\Pi_m}\frac{m!}{\prod_{A\in\pi}|A|!}
    \label{eq:GsCsExcitations}
\end{align}
is the number of excitation-strings on $2m$ fixed spin-orbitals, and
\begin{align}
    Y_n(k) = \sum_{\pi\in\Pi_n}\left|\Bigl\{c\in\{0,1\}^n~\Big|~k=\textstyle\sum_{A\in\pi}o_A~\text{for some}~o_A\in\{|c_A|,|A|-|c_A|\}\Bigr\}\right|
    \label{eq:GsCsControls}
\end{align}
is the number of control-strings within $n$ fixed spin-orbitals that can carry exactly $k$ electrons on them.
$\Pi_n$ denotes the set of partitions of $n$ spin-orbitals into non-empty, disjoint blocks $A$, and $|c_A|\coloneqq\sum_{i\in A}c_i$ is the number of ones of the binary string $c$ on the block $A$.
\end{theorem}

\begin{proof}
We recall that the number of partitions of $n$ spin-orbitals into $L$ blocks is the Stirling number of the second kind $\stirling{n}{L}$, and the number of all partitions is the Bell number $B_n=|\Pi_n|=\sum_{L=0}^{n}\stirling{n}{L}$.
We enumerate the operators by first choosing the $2m$ spin-orbitals of the excitation-string out of all $N$, then the excitation-string on these $2m$ spin-orbitals, and finally the control-string on the remaining $n=N-2m$ spin-orbitals.

As in the derivation of Eq.~\eqref{eq:GZSize}, the swap $(p_l,q_l)\to(q_l,p_l)$ and the two symmetries $\alpha_l=\pm1$ of every excitation cancel out, so we may count every excitation as an ordered pair $(p_l,q_l)$ without a symmetry label.
An excitation-string on $2m$ fixed spin-orbitals is then determined by the $m$ spin-orbitals of $p=\bigcup_l p_l$, which gives $\binom{2m}{m}$, a partition $\pi\in\Pi_m$ of these $m$ spin-orbitals into the blocks $p_l$, and a distribution of the other $m$ spin-orbitals onto the $q_l$ with $|q_l|=|p_l|$, which gives the multinomial coefficient $m!/\prod_l|p_l|!$.
Without the multinomial coefficient, the sum over all partitions into $L$ excitations would give the Stirling number $\stirling{m}{L}$, whereas here every partition of $p$ is weighted by the number of matching partitions of $q$,
\begin{align*}
    X_m
    = \binom{2m}{m}\sum_{L=0}^{m}\sum_{\substack{\pi\in\Pi_m\\|\pi|=L}}\frac{m!}{\prod_{A\in\pi}|A|!}
    = \binom{2m}{m}\sum_{\pi\in\Pi_m}\frac{m!}{\prod_{A\in\pi}|A|!}.
\end{align*}

For the control-string, we include each remaining spin-orbital $i$ as the trivial control $\C{+}{\{i\}}{\varnothing}=\mathbbold{1}$, as discussed after Lemma~\ref{lem:GsCsSurvival}.
The index sets $A_l=r_l\cup s_l$ of the controls then form a partition $\pi\in\Pi_n$ of the $n$ spin-orbitals.
Again, the swap $(r_l,s_l)\to(s_l,r_l)$ and the two symmetries $\beta_l=\pm1$ cancel out, so each control on a block $A_l$ is an ordered split $(r_l,s_l)$ of $A_l$, which we encode in a binary string $c$ with $c_i=1$ for $i\in s_l$ and $c_i=0$ for $i\in r_l$.
This also holds for a block of a single spin-orbital, where the two strings $c_i=0$ and $c_i=1$ correspond to the two operators $\C{+}{\{i\}}{\varnothing}=\mathbbold{1}$ and $\C{-}{\{i\}}{\varnothing}=Z_i$.
Hence, every control-string together with its remaining spin-orbitals corresponds to exactly one pair $(\pi,c)$ of a partition $\pi\in\Pi_n$ and a binary string $c\in\{0,1\}^n$, and the control on the block $A$ carries $o_A\in\{|s_l|,|r_l|\}=\{|c_A|,|A|-|c_A|\}$ electrons.
By Lemma~\ref{lem:GsCsSurvival}, the operator survives if and only if $M-m=\sum_{A\in\pi}o_A$ for some choice of the $o_A$, so the number of surviving control-strings is $Y_{N-2m}(M-m)$.
Altogether, we obtain
\begin{align*}
    D_{\mathcal{G}\mathcal{C}}(N,M)
    &=
    \sum_{m=0}^{\lfloor N/2\rfloor}\binom{N}{2m}
    \left[\binom{2m}{m}\sum_{\pi\in\Pi_m}\frac{m!}{\prod_{A\in\pi}|A|!}\right]
    \\
    &\qquad\times
    \left[\sum_{\pi\in\Pi_{N-2m}}\left|\Bigl\{c\in\{0,1\}^{N-2m}~\Big|~M-m=\textstyle\sum_{A\in\pi}o_A~\text{for some}~o_A\in\{|c_A|,|A|-|c_A|\}\Bigr\}\right|\right]
    \\
    &=
    \sum_{m=0}^{\lfloor N/2\rfloor}\binom{N}{2m}X_m\,Y_{N-2m}(M-m)
    \\
    &=
    \sum_{m=0}^{K}\binom{N}{2m}X_m\,Y_{N-2m}(M-m).
\end{align*}
In the last step, we used that $0\leq\sum_{A}o_A\leq n$, so $Y_n(k)=0$ for $k<0$ and for $k>n$, i.e., the summands with $m>M$ or $m>N-M$ vanish.
\end{proof}

Eq.~\eqref{eq:GsCsControls} makes the role of the Stirling and Bell numbers explicit.
Without the filling restriction, every binary string is allowed, which gives $2^n$ control-strings per partition, and hence
\begin{align*}
    Y_n = \sum_{\pi\in\Pi_n}2^n = 2^n\sum_{L=0}^{n}\stirling{n}{L} = 2^nB_n.
\end{align*}
The total number of $\mathcal{G}\mathcal{C}$ operators is therefore $\sum_{m=0}^{\lfloor N/2\rfloor}\binom{N}{2m}X_m2^{N-2m}B_{N-2m}$, which grows faster than exponentially in $N$.
In the vacuum, $M=0$, only $m=0$ contributes, and $o_A=0$ requires $c_A$ to be either all zeros or all ones, i.e., two strings per block, so
\begin{align*}
    D_{\mathcal{G}\mathcal{C}}(N,0) = Y_N(0) = \sum_{\pi\in\Pi_N}2^{|\pi|} = \sum_{L=0}^{N}\stirling{N}{L}2^L.
\end{align*}
Flipping all bits of $c$ maps $o_A$ onto $|A|-o_A$, so $Y_n(k)=Y_n(n-k)$.
With $n-k=N-M-m$ for $n=N-2m$ and $k=M-m$, the $\mathcal{G}\mathcal{C}$ basis is hence invariant under particle-hole exchange, $D_{\mathcal{G}\mathcal{C}}(N,M)=D_{\mathcal{G}\mathcal{C}}(N,N-M)$, like the $G\mathcal{Z}$ and $GC$ bases.
For the excitations, the multinomial weight in Eq.~\eqref{eq:GsCsExcitations} cannot be removed, since every partition of $p$ admits several matching partitions of $q$.
At a fixed filling, the condition in Eq.~\eqref{eq:GsCsControls} asks whether $k$ is a sum of one out of two given numbers per block, which is a variant of the subset-sum problem, so we do not expect a closed expression for $Y_n(k)$.
Both $X_m$ and the unrestricted $Y_n$ are sums over partitions with a weight $w_{|A|}$ per block, $\sum_{\pi}\prod_{A\in\pi}w_{|A|}$, i.e., complete Bell polynomials, which reduce to the Bell numbers for $w_k=1$.
Equivalently to Eq.~\eqref{eq:GsCsExcitations}, $X_m=\sum_{\pi\in\Pi_{2m}}\prod_{A\in\pi}w_{|A|}$ with $w_k=\binom{k}{k/2}$ for even $k$ and $w_k=0$ for odd $k$, i.e., every excitation is a block of even size with a balanced bipartition.

Without the filling restriction, the size of the $\mathcal{G}\mathcal{C}$ basis is thus governed by the Bell numbers.
For the filling restriction, we also need the sums $T_N(y)\coloneqq\sum_{\pi\in\Pi_N}y^{|\pi|}=\sum_{L=0}^{N}\stirling{N}{L}y^L$, i.e., the Touchard polynomials, which count the partitions with a weight $y$ per block, such that $T_N(1)=B_N$ and $D_{\mathcal{G}\mathcal{C}}(N,0)=T_N(2)$.
Their growth follows from an elementary argument, which we give for completeness.

\begin{lemma}[Growth of the Bell Numbers and Touchard Polynomials]
\label{lem:Bell}
For $N\geq 3$ and $y\geq 1$, the Bell numbers $B_N=|\Pi_N|$ and the Touchard polynomials $T_N(y)$ satisfy
\begin{align}
    -\ln N-1
    &\leq
    \ln B_N-\left(N\ln N-N\ln\ln N-N\right)
    \leq
    \ln T_N(y)-\left(N\ln N-N\ln\ln N-N\right)
    \nonumber\\
    &\leq
    \frac{N\left(2\ln\ln N+y\right)}{\ln N}+\ln N,
    \label{eq:Bell}
\end{align}
i.e., $\ln B_N$ and $\ln T_N(y)$ are both $N\ln N-N\ln\ln N-N+\mathcal{O}\left(\frac{N\ln\ln N}{\ln N}\right)$.
\end{lemma}

\begin{proof}
We first show Dobinski's formula $T_N(y)=e^{-y}\sum_{k=0}^{\infty}\frac{k^Ny^k}{k!}$, which for $y=1$ gives $B_N=e^{-1}\sum_{k=0}^{\infty}\frac{k^N}{k!}$.
There are $k^N$ maps from the $N$ spin-orbitals into a set of $k$ labels.
The preimages of the labels that are used form a partition $\pi\in\Pi_N$, and conversely, a partition with $L$ blocks is obtained from exactly $\frac{k!}{(k-L)!}$ maps, i.e., one for every assignment of distinct labels to its blocks, which vanishes for $L>k$.
Hence, $k^N=\sum_{L=0}^{N}\stirling{N}{L}\frac{k!}{(k-L)!}$, and since all terms are non-negative, we may exchange the sums,
\begin{align*}
    \sum_{k=0}^{\infty}\frac{k^Ny^k}{k!}
    = \sum_{L=0}^{N}\stirling{N}{L}y^L\sum_{k=L}^{\infty}\frac{y^{k-L}}{(k-L)!}
    = e^y\sum_{L=0}^{N}\stirling{N}{L}y^L
    = e^y\,T_N(y).
\end{align*}
The middle inequality of Eq.~\eqref{eq:Bell} follows from $y^{|\pi|}\geq 1$ for $y\geq 1$.
For the lower bound, we keep a single term of Dobinski's formula for $B_N$ and use $k!\leq k^k$, which gives $\ln B_N\geq(N-k)\ln k-1$ for every $1\leq k\leq N$.
We choose $k=\lceil N/\ln N\rceil$, which lies between $\frac{N}{\ln N}$ and $\frac{N}{\ln N}+1\leq N$ for $N\geq 3$, so
\begin{align*}
    \ln B_N
    \geq \left(N-\frac{N}{\ln N}-1\right)\left(\ln N-\ln\ln N\right)-1
    \geq N\ln N-N\ln\ln N-N-\ln N-1,
\end{align*}
where we dropped the positive term $\frac{N\ln\ln N}{\ln N}$ and used $\ln N-\ln\ln N\leq\ln N$.
For the upper bound, we use $e^{uk}\geq\frac{(uk)^N}{N!}$ for $u>0$, i.e., $k^N\leq N!\,u^{-N}e^{uk}$, in every term of Dobinski's formula, which gives
\begin{align*}
    T_N(y)\leq\frac{N!}{e^y\,u^N}\sum_{k=0}^{\infty}\frac{\left(ye^u\right)^k}{k!}=N!\,u^{-N}\exp\left(y\left(e^u-1\right)\right).
\end{align*}
We choose $u=\ln\frac{N}{\ln N}>0$, i.e., $e^u=\frac{N}{\ln N}$, which is close to the minimum of the bound at $ue^u=N$ for $y=1$.
With $\ln N!=\sum_{k=2}^{N}\ln k\leq\int_{1}^{N}\ln z\,\mathrm{d}z+\ln N=N\ln N-N+1+\ln N$ and $1-y\leq 0$, we obtain
\begin{align*}
    \ln T_N(y)
    \leq N\ln N-N+\ln N-N\ln\left(\ln N-\ln\ln N\right)+\frac{yN}{\ln N}.
\end{align*}
Finally, $\ln\left(\ln N-\ln\ln N\right)=\ln\ln N+\ln(1-z)$ with $z=\frac{\ln\ln N}{\ln N}\in\left[0,\frac{1}{e}\right]$, and $-\ln(1-z)\leq\frac{z}{1-z}\leq 2z$ for these $z$, which gives the upper bound of Eq.~\eqref{eq:Bell}.
\end{proof}

\begin{theorem}[Asymptotic Size of the $\mathcal{G}\mathcal{C}$ Basis]
\label{thm:GsCsSizeAsymptotic}
In an $M$-electron state of $N$ spin-orbitals, the asymptotic form of Eq.~\eqref{eq:GsCsSize} for $N\to\infty$ at a fixed filling fraction $\nu=M/N$ is given by
\begin{align}
    \ln D_{\mathcal{G}\mathcal{C}}(N,M)&=N\ln N-N\ln\ln N-N+N\ln x+\mathcal{O}\left(\frac{N\ln\ln N}{\ln N}\right),
    \label{eq:GsCsSizeAsymptoticLog}
\end{align}
or, equivalently,
\begin{align}
    D_{\mathcal{G}\mathcal{C}}(N,M)&=\left(\frac{xN}{e\ln N}\right)^{N}e^{\mathcal{O}(N\ln\ln N/\ln N)},
    \label{eq:GsCsSizeAsymptotic}
\end{align}
where $K\coloneqq\min(M,N-M)$ and $\mu\coloneqq\min(\nu,1-\nu)=K/N$ with $0\leq\mu\leq\frac{1}{2}$, and the base is $x\coloneqq\mu^{-\mu}(1-\mu)^{-(1-\mu)}$.
The base increases from $x=1$ at $\mu=0$ to $x=2$ at half filling without a transition, and $\lim_{N\to\infty}\left(D_{\mathcal{G}\mathcal{C}}(N,M)/B_N\right)^{1/N}=x$.
\end{theorem}

\begin{proof}
We first show that, for all $N\geq 1$ and $0\leq M\leq N$,
\begin{align}
    \binom{N}{M}B_N\leq D_{\mathcal{G}\mathcal{C}}(N,M)\leq\binom{N}{M}T_N(4).
    \label{eq:GsCsBounds}
\end{align}
By Lemma~\ref{lem:GsCsSurvival}, an operator string has a non-zero contribution if and only if it does not annihilate at least one $M$-electron determinant.
As in its proof, a determinant with the set $S$ of occupied spin-orbitals does not annihilate the string if and only if, for every excitation and control, one of its two index sets lies in $S$ and the other one outside of $S$.
We call the index sets $A=r_l\cup s_l$ of the controls, $A=p_l\cup q_l$ of the excitations, and the remaining single spin-orbitals the blocks of the string, which form a partition $\pi\in\Pi_N$.

For the lower bound, we construct $\binom{N}{M}B_N$ distinct strings with a non-zero contribution.
Given a set $S$ of $M$ spin-orbitals and a partition $\pi\in\Pi_N$, we place the control $\C{\beta}{A\cap S}{A\setminus S}$ on every block $A\in\pi$ with $|A|\geq 2$, with $\beta=+1$ if the smallest spin-orbital of $A$ lies in $S$ and $\beta=-1$ otherwise, and $Z_i$ on every block $\{i\}$ with $i\in S$, whereas the blocks $\{i\}$ with $i\notin S$ remain without an operator.
The determinant with the occupied set $S$ does not annihilate this string, since $Z_i$ never annihilates a determinant.
The string also determines $(S,\pi)$, since its blocks give $\pi$, the symmetry $\beta$ of each control tells whether the index set containing the smallest spin-orbital of $A$ is $A\cap S$, and $Z_i$ appears if and only if $i\in S$.
The construction is thus injective, which gives the lower bound.

For the upper bound, we count the strings that a given $M$-electron determinant with the occupied set $S$ does not annihilate.
Such a string is determined by its partition $\pi$ into blocks and, on every block, by the operator that acts on it.
On a block $A$ with $|A|\geq 2$, the index sets of this operator have to be $A\cap S$ and $A\setminus S$, so only the type, control or excitation, and the symmetry $\pm1$ remain, i.e., at most four operators.
A single spin-orbital $\{i\}$ either carries $Z_i$ or no operator.
Hence, at most $\sum_{\pi\in\Pi_N}4^{|\pi|}=T_N(4)$ strings are not annihilated by the given determinant, and summing over the $\binom{N}{M}$ determinants gives the upper bound.

Taking the logarithm of Eq.~\eqref{eq:GsCsBounds}, Lemma~\ref{lem:Bell} gives $\ln D_{\mathcal{G}\mathcal{C}}(N,M)=\ln\binom{N}{M}+N\ln N-N\ln\ln N-N+\mathcal{O}\left(\frac{N\ln\ln N}{\ln N}\right)$, since both bounds differ only by $\ln T_N(4)-\ln B_N=\mathcal{O}\left(\frac{N\ln\ln N}{\ln N}\right)$.
For $0<\nu<1$, Eq.~\eqref{eq:FockStirling} with $\binom{N}{M}=\binom{N}{K}$ gives $\ln\binom{N}{M}=N\ln x+\mathcal{O}(\ln N)$, since $\mu^{-\mu}(1-\mu)^{-(1-\mu)}=\nu^{-\nu}(1-\nu)^{-(1-\nu)}=x$, and for $\nu\in\{0,1\}$, we have $\binom{N}{M}=1=x^N$.
Since $x$ is the square root of the base of Theorem~\ref{thm:FockSizeAsymptotic}, it increases from $x=1$ at $\mu=0$ to $x=2$ at $\mu=\frac{1}{2}$.
This gives Eq.~\eqref{eq:GsCsSizeAsymptoticLog}, and since $N\ln N-N\ln\ln N-N+N\ln x=N\ln\frac{xN}{e\ln N}$, exponentiating gives Eq.~\eqref{eq:GsCsSizeAsymptotic}, and Lemma~\ref{lem:Bell} for $\ln B_N$ gives the limit.
\end{proof}

Unlike for the other bases, the filling hence does not enter the leading order of the $\mathcal{G}\mathcal{C}$ basis size, which is set by the number $B_N$ of ways to split the $N$ spin-orbitals into blocks.
The filling enters only at the order $N$, through the number $\binom{N}{M}$ of $M$-electron Slater determinants, whose base $x$ is the square root of the base of the Fock basis in Theorem~\ref{thm:FockSizeAsymptotic}.
Up to a factor $e^{\mathcal{O}(N\ln\ln N/\ln N)}$, a $\mathcal{G}\mathcal{C}$ string with a non-zero contribution is thus a partition into blocks together with an occupation of the spin-orbitals.
In the language of the other bases, the effective base $D_{\mathcal{G}\mathcal{C}}(N,M)^{1/N}=\frac{xN}{e\ln N}\left(1+\mathcal{O}\left(\frac{\ln\ln N}{\ln N}\right)\right)$ grows without bound, so the $\mathcal{G}\mathcal{C}$ basis grows faster than any exponential.

\subsection{\texorpdfstring{Spin-$Z$ symmetry}{Spin-Z symmetry}}
\label{sec:SpinZ}

We now count the operators of a spinful system with $S_Z$ symmetry.
As in the introduction, the $N$ spin-orbitals form two spin sectors $\sigma\in\{\uparrow,\downarrow\}$ of size $\frac{N}{2}$, each with $\frac{M}{2}$ electrons.
If the Hamiltonian commutes with $S_Z$ and with the total particle number, it conserves the particle numbers $N_\uparrow$ and $N_\downarrow$ of both sectors, and only operators that conserve both of them appear.
For an excitation $\G{\pm}{p}{q}$, this requires $|p_\sigma|=|q_\sigma|$ in both sectors, where $p_\sigma$ and $q_\sigma$ are the spin-orbitals of $p$ and $q$ in the sector $\sigma$.
An excitation may hence still act on both sectors, such as $a^\dagger_{i\uparrow}a^\dagger_{j\downarrow}a_{k\downarrow}a_{l\uparrow}$, as long as it conserves the number of electrons in each of them.
Controls, particle-number strings and $Z_i$ are diagonal and always conserve $S_Z$.
We denote by $D^{S_Z}(N,M)$ the number of $S_Z$-conserving operators of a basis that do not annihilate at least one determinant with $\frac{M}{2}$ electrons in each sector.
Every such determinant is a pair of $\frac{M}{2}$-electron determinants of the two sectors.

As in the derivations of Eqs.~\eqref{eq:GZSize}, \eqref{eq:GNSize} and~\eqref{eq:GCSize}, the two symmetries $\pm$ of an excitation or a control compensate the swap of its two index sets.
An operator of the $G\mathcal{Z}$, $G\mathcal{N}$, $G\bar{\mathcal{N}}$ or $GC$ basis is therefore fixed by the index set to which every spin-orbital belongs, e.g., $p$, $q$, $s$ or none of them for $\G{\pm}{p}{q}\mathcal{Z}^s$.
Restricted to one sector, this assignment is an operator of the same basis on $\frac{N}{2}$ spin-orbitals.

\begin{theorem}[Size of the Bases with $S_Z$ Symmetry]
\label{thm:SpinZSize}
In an $M$-electron state of $N$ spin-orbitals with $\frac{M}{2}$ electrons in each spin sector, the asymptotic number of $S_Z$-conserving operators with a non-zero contribution in the Fock, minimal $G\mathcal{Z}$, Majorana-string, minimal $G\mathcal{N}/G\bar{\mathcal{N}}$ and quinary tree $GC$ bases for $N\to\infty$ at a fixed filling fraction $\nu=M/N$ is given by
\begin{align}
    D^{S_Z}(N,M)=\Theta\left(D\left(\tfrac{N}{2},\tfrac{M}{2}\right)^2\right).
    \label{eq:SpinZSize}
\end{align}
For the Fock, $G\mathcal{Z}$, Majorana-string and $G\mathcal{N}/G\bar{\mathcal{N}}$ bases, it holds exactly for all $N$ and $M$, i.e., $D^{S_Z}(N,M)=D(\frac{N}{2},\frac{M}{2})^2$.
\end{theorem}

\begin{proof}
For the Fock basis, the $d=\binom{N/2}{M/2}^2$ determinants of the sector give $D^{S_Z}_{\mathrm{Fock}}(N,M)=d^2=D_{\mathrm{Fock}}(\frac{N}{2},\frac{M}{2})^2$, as in the proof of Theorem~\ref{thm:FockSize}.
An operator $\G{\pm}{p}{q}\mathcal{Z}^s$ conserves $S_Z$ if and only if it is a pair of particle-number preserving operators of the two sectors, and since its excitation consumes $|p_\sigma|$ electrons and $|p_\sigma|$ holes in the sector $\sigma$, it has a non-zero contribution if and only if both of them have one in their sector, as in the proof of Lemma~\ref{lem:GZSurvival}.
This gives $D^{S_Z}_{G\mathcal{Z}}(N,M)=D_{G\mathcal{Z}}(\frac{N}{2},\frac{M}{2})^2$, and in the same way for the $G\mathcal{N}/G\bar{\mathcal{N}}$ basis with Lemma~\ref{lem:GNSurvival}, where both sectors have the same filling and hence the same smaller basis.
Every Majorana-string is, up to a phase, a product of Majorana-strings of the two sectors, and by the proof of Lemma~\ref{lem:MajoranaSurvival}, the strings needed for the $S_Z$-conserving operators are the products of needed strings of the sectors.

For the $GC$ basis, a control may act on both sectors, and the same case of Eq.~\eqref{eq:GCSurvival} then has to hold in both of them.
We count the assignments of the spin-orbitals to $p$, $q$, $r$, $s$ or none of them that satisfy one of the cases, whose number is $\tilde{D}$ of Lemma~\ref{lem:GCDropC}.
With $S_Z$ symmetry, such an assignment is a pair of assignments of the sectors, and it satisfies a case if and only if both of them satisfy it, so $\tilde{D}^{S_Z}\leq\tilde{D}(\frac{N}{2},\frac{M}{2})^2$.
If we split the assignments of a sector into the $n_1$ that satisfy the first case and the $n_2$ that only satisfy the second one, all pairs within each group survive, so $\tilde{D}^{S_Z}\geq n_1^2+n_2^2\geq\frac{1}{2}\tilde{D}(\frac{N}{2},\frac{M}{2})^2$.
The assignments with a control on a single spin-orbital, which count an operator twice, are at most $2(\tilde{D}-D_{GC})\tilde{D}$ at $(\frac{N}{2},\frac{M}{2})$, an exponentially small fraction by Lemma~\ref{lem:GCDropC}, which gives Eq.~\eqref{eq:SpinZSize}.
\end{proof}

Since $\frac{N}{2}$ spin-orbitals with $\frac{M}{2}$ electrons have the same filling, a phase $D(N,M)=c\,N^{-p}x^N\left(1+\epsilon\right)$ of the asymptotic theorems gives $D^{S_Z}(N,M)=\Theta\left(N^{-2p}x^N\right)$.
The $S_Z$ symmetry hence keeps the base $x$ and the transitions and doubles the power $p$ of $N$, i.e., it reduces the size only by a polynomial factor $\Theta(N^{-p})$, whereas the prefactor depends on the basis and the phase.
We omit the ternary tree basis $\mathcal{G}\mathcal{C}$ here, since the $S_Z$ symmetry would only enter its prefactor, which Eq.~\eqref{eq:GsCsSizeAsymptotic} does not resolve.

\subsection{Real-valued Hamiltonians}
\label{sec:Real}

As stated in the introduction, only the symmetric operators appear for a real-valued Hamiltonian.
These are the operators with $\G{+}{p}{q}$ in the $G\mathcal{Z}$, $G\mathcal{N}$, $G\bar{\mathcal{N}}$ and $GC$ bases, the excitation-strings with an even symmetry parity in the $\mathcal{G}\mathcal{C}$ basis, the operators $|\bm{n}\rangle\langle\bm{m}|+|\bm{m}\rangle\langle\bm{n}|$ of the Fock basis, and the Majorana-strings that are needed for the symmetric operators $\G{+}{p}{q}\mathcal{Z}^s$.
We denote the number of symmetric operators with a non-zero contribution by $D^{\mathbb{R}}(N,M)$.

\begin{theorem}[Size of the Bases for Real-Valued Hamiltonians]
\label{thm:RealSize}
In an $M$-electron state of $N$ spin-orbitals, the asymptotic number of symmetric operators with a non-zero contribution in the Fock, minimal $G\mathcal{Z}$, Majorana-string, minimal $G\mathcal{N}/G\bar{\mathcal{N}}$ and quinary tree $GC$ bases for $N\to\infty$ at a fixed filling fraction $0<\nu<1$ is given by
\begin{align}
    D^{\mathbb{R}}(N,M)=\frac{1}{2}D(N,M)\left(1+\mathcal{O}\left(e^{-cN}\right)\right),
    \label{eq:RealSize}
\end{align}
where $c>0$ is a constant that depends on the filling.
\end{theorem}

\begin{proof}
The diagonal operators, i.e., $\G{+}{\varnothing}{\varnothing}$ times a particle-number string, a $\mathcal{Z}$-string or a control, and the operators $|\bm{n}\rangle\langle\bm{n}|$, are all symmetric.
Every other operator contains an excitation, and flipping its symmetry, which does not change the index sets and hence the survival, maps a symmetric operator onto an antisymmetric one and vice versa, as do the two operators of a pair $\bm{n}\neq\bm{m}$ of the Fock basis.
For the Majorana-string basis, a string with $2m\geq 2$ unpaired spin-orbitals appears in $\G{\pm}{p}{q}\mathcal{Z}^s$ with the coefficient $c\pm c^*$, respectively, by the proof of Lemma~\ref{lem:MajoranaSurvival}, where $c$ is real or imaginary, since $\gamma_{2p}$ and $\gamma_{2p+1}$ enter $a_p^\dagger$ and $a_p$ with a real and an imaginary coefficient, so the string is needed for exactly one symmetry.
Exchanging $\gamma_{2p}$ and $\gamma_{2p+1}$ on the smallest unpaired spin-orbital switches this symmetry, and the remaining $2^N$ $\mathcal{Z}$-strings are needed for $\G{+}{\varnothing}{\varnothing}\mathcal{Z}^s$.
With the number $D_0$ of diagonal operators with a non-zero contribution, we thus have $D^{\mathbb{R}}=D_0+\frac{1}{2}(D-D_0)=\frac{1}{2}D\left(1+D_0/D\right)$, and it remains to show that $D_0/D$ is exponentially small.

For the Fock basis, $D_0/D=\binom{N}{M}^{-1}$.
For the $G\mathcal{Z}$ and Majorana-string bases, $D_0=2^N$ is the summand with $m=0$ of Eqs.~\eqref{eq:GZSize} and~\eqref{eq:MajoranaSize}, and the summand with $m=\min(K,\lfloor N/4\rfloor)$ and $\binom{2m}{m}\geq\frac{4^m}{2m+1}$ give $D_0/D\leq(2m+1)\binom{N}{2m}^{-1}$.
For the $G\mathcal{N}/G\bar{\mathcal{N}}$ basis, the $D_0=\sum_{k=0}^{K}\binom{N}{k}\leq(K+1)\binom{N}{K}$ particle-number strings and the last summand $\binom{N}{K}^2$ of Eq.~\eqref{eq:GNSizeMin} give $D_0/D\leq(K+1)\binom{N}{K}^{-1}$.
For the $GC$ basis, the diagonal operators are the terms with $m=0$ in the proof of Theorem~\ref{thm:GCSize}, so $D_0\leq 2(N+1)^2\max_{a\leq K,\,b\leq N-K}w_{a,b}$ with $w_{a,b}\coloneqq\frac{N!}{a!\,b!\,(N-a-b)!}$.
Since $w_{a,b}=\binom{N}{a}\binom{N-a}{b}$ is largest at $b=\lfloor\frac{N-a}{2}\rfloor$ for a fixed $a$, and this maximum increases with $a$ for $a\leq\frac{N-2}{3}$, since the ratio of consecutive maxima is at least $\frac{N-a}{2(a+1)}$ by $\binom{n-1}{\lfloor (n-1)/2\rfloor}\geq\frac{1}{2}\binom{n}{\lfloor n/2\rfloor}$, the maximum lies at an $a^*\geq a_0\coloneqq\min\left(K,\lfloor\frac{N+1}{3}\rfloor\right)$ and $b^*=\lfloor\frac{N-a^*}{2}\rfloor\geq\lfloor\frac{N}{4}\rfloor$, in the first case of Eq.~\eqref{eq:GCSurvival}.
Compared with $T_{a^*,b^*}=w_{a^*,b^*}\binom{a^*+b^*}{a^*}\leq\tilde{D}$ of Eq.~\eqref{eq:GCSizeEH}, this gives $D_0\leq 2(N+1)^2\,2^{-\min(a_0,\lfloor N/4\rfloor)}\,\tilde{D}$, which is exponentially small compared with $D_{GC}$ by Lemma~\ref{lem:GCDropC}.
\end{proof}

With $S_Z$ symmetry, the flip does not change the sectors of the index sets, so the same pairing applies.
Since $D_0^{S_Z}\leq D_0$ and $D^{S_Z}=D\,\Theta(N^{-p})$ by Theorem~\ref{thm:SpinZSize}, Eq.~\eqref{eq:RealSize} also holds for $D^{S_Z}$.
For the ternary tree basis $\mathcal{G}\mathcal{C}$, flipping the symmetry of the excitation with the smallest spin-orbital likewise halves the strings with excitations, so $\frac{1}{2}D\leq D^{\mathbb{R}}\leq D$, and as for the $S_Z$ symmetry, this factor only enters the prefactor that Eq.~\eqref{eq:GsCsSizeAsymptotic} does not resolve.

\section{Numerical illustration of the basis sizes}
\label{sec:BasisSizeFigures}

\begin{figure}[htbp]
\centering
\includegraphics[width=\textwidth]{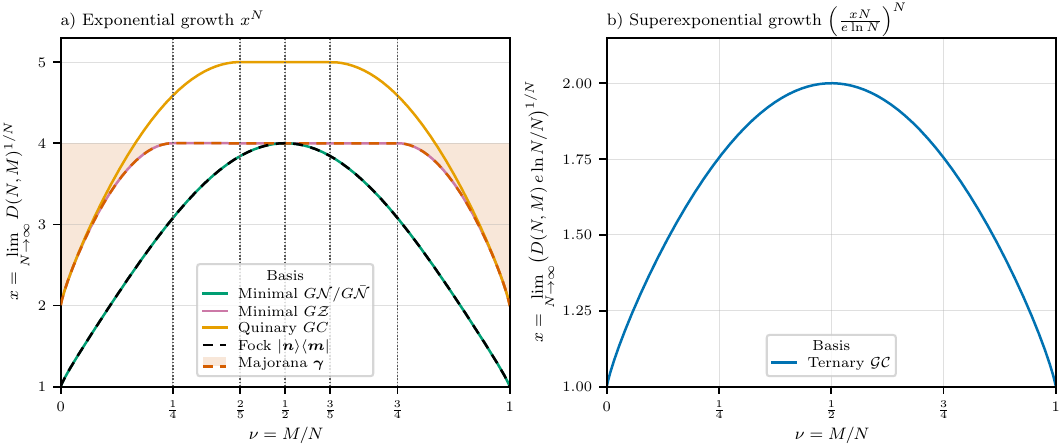}
\caption{Base of the exponential growth of the basis sizes against the filling fraction $\nu=M/N$.
Panel a) shows the base $x=\lim_{N\to\infty}D(N,M)^{1/N}$ of the exponentially growing bases, and b) the base of the superexponentially growing ternary tree basis. The dotted vertical lines mark phase transitions.  
In a), the $G\mathcal{N}/G\bar{\mathcal{N}}$ basis and the Fock basis have the same base $x$ that ranges from $1 < x \leq 4$ with its maximum at half-filling. These two operator bases undergo no phase transition within the exponent, but only the prefactor at $\nu=1/2$.
The $G\mathcal{Z}$ basis has the same base as the Majorana-string basis, which ranges from $2 < x \leq 4$ and undergoes a phase transition at $\nu=1/4$ and $\nu=3/4$, with a plateau at $x=4$ in between. 
The shaded range between the base of the Majorana-string basis and $x=4$ is the range that the Majorana-strings can reach with symmetry violations, namely up to all $4^N$ strings. 
The base of the quinary tree basis ranges from $2 < x \leq 5$, with a phase transitions at $\nu=2/5$ and $\nu=3/5$, and a plateau at $x=5$ in between.
In b), the base of the $\mathcal{G}\mathcal{C}$ basis is taken relative to the superexponential factor of Eq.~\eqref{eq:GsCsSizeAsymptotic}, $x=\lim_{N\to\infty}\left(D(N,M)\,e\ln N/N\right)^{1/N}=\nu^{-\nu}(1-\nu)^{-(1-\nu)}$, which has no transition in the base. 
Note that the base $x$ in b) is precisely the square root of the base observed for the $G\mathcal{N}/G\bar{\mathcal{N}}$ and Fock bases in a).}
\label{fig:BasisBase}
\end{figure}

\begin{figure}[htbp]
\centering
\includegraphics[width=\textwidth]{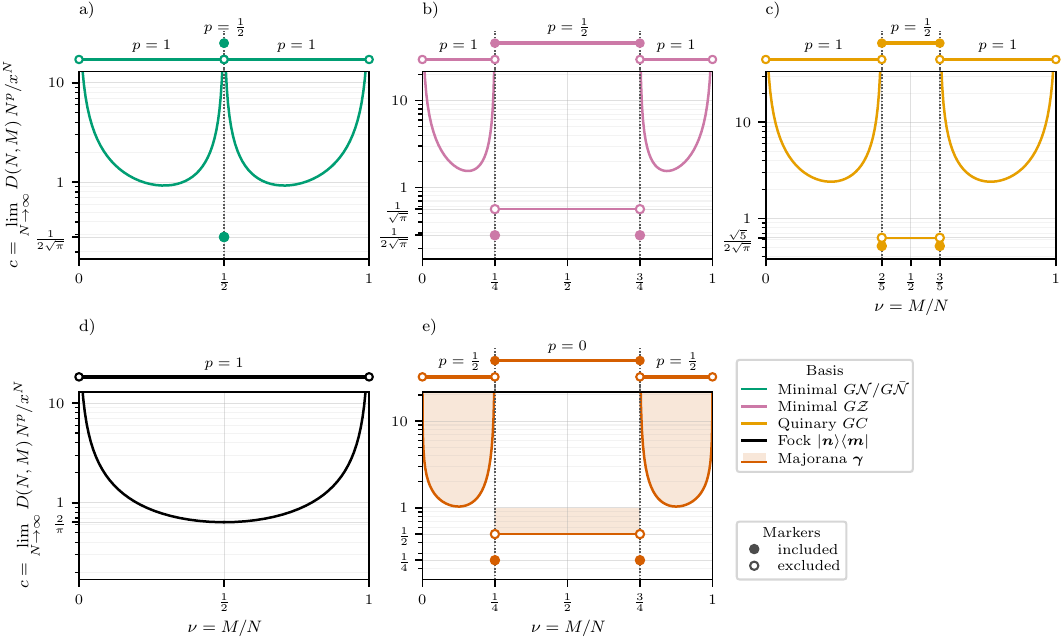}
\caption{Prefactor of the asymptotic basis sizes against the filling fraction $\nu=M/N$.
The panels show the prefactor $c=\lim_{N\to\infty}D(N,M)\,N^p/x^N$ of a) the $G\mathcal{N}/G\bar{\mathcal{N}}$ basis, b) the $G\mathcal{Z}$ basis, c) the $GC$ basis, d) the Fock basis and e) the Majorana-string basis, whereas for the $\mathcal{G}\mathcal{C}$ basis we have not computed a prefactor of this form.
The operator bases in a column have the same base $x$, and their panels share the $y$ range.
The strip above each panel gives the power $p$ from the asymptotic $1/N^p$ scaling of each phase.
We use filled markers to indicate that a filling fraction $\nu$ is included in the phase (transition), and open markers to indicate that $\nu$ is excluded.
On the curves, filled circles are the constants at the transitions, and open circles mark the ends of the inner plateaus, whose value is not attained at the transition.
In a), the inner phase is the single point at half filling $\nu=\frac{1}{2}$.
The additional $y$ ticks are the exact constants of the flat phases and of the transitions, except for the constant $\left(\frac{3}{4}+\frac{\arcsin(3/7)}{2\pi}\right)\frac{\sqrt{5}}{2\sqrt{\pi}}\approx0.518$ at the $GC$ transition, which we omitted for spacing reasons.
In e), the shading is the range up to all $4^N$ strings.}
\label{fig:BasisPrefactor}
\end{figure}

\begin{figure}[htbp]
\centering
\includegraphics[width=\textwidth]{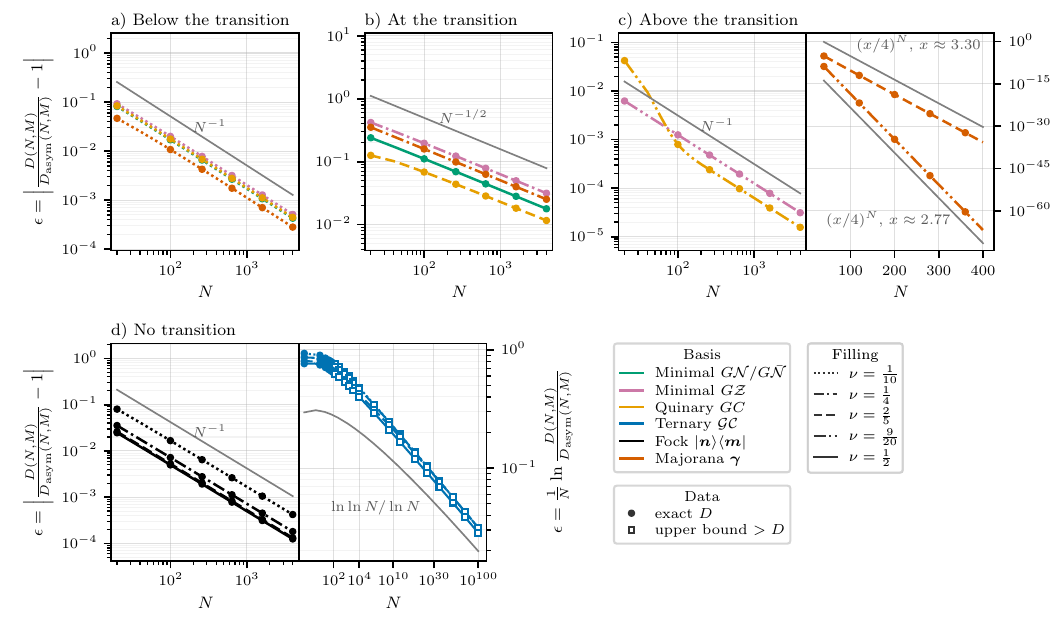}
\caption{Relative error of the asymptotic basis sizes against the number $N$ of spin-orbitals.
The panels group the phases a) below the transition, b) at the transition, c) above the transition, and d) of the bases either have no transition (Fock), or where our asymptotics cannot resolve it (ternary $\mathcal{G}\mathcal{C}$).
Colors mark the bases, line styles the filling $\nu=M/N$, filled circles the exact sizes, and gray lines the leading orders from Table~\ref{tab:BasisSizes}.
In a), b) and the left parts of c) and d), the relative error $\epsilon=\left|D(N,M)/D_{\mathrm{asym}}(N,M)-1\right|$ is shown on a log-log scale together with the orders $N^{-1}$ and, at the transitions, $N^{-1/2}$.
The right part of c) shows the Majorana-string basis above quarter filling, whose error is $\mathcal{O}\left((x/4)^N\right)$ with $x=\nu^{-2\nu}\left(\frac{1}{2}-\nu\right)^{-(1-2\nu)}$, i.e., $x\approx3.30$ at $\nu=\frac{2}{5}$ and $x\approx2.77$ at $\nu=\frac{9}{20}$, and is shown against a linear $N$ axis, where it decays along a straight line.
The right part of d) shows the $\mathcal{G}\mathcal{C}$ basis, for which Eq.~\eqref{eq:GsCsSizeAsymptotic} fixes the size only up to the factor $e^{\mathcal{O}(N\ln\ln N/\ln N)}$, so we show $\epsilon=\frac{1}{N}\ln\frac{D(N,M)}{D_{\mathrm{asym}}(N,M)}$ with $D_{\mathrm{asym}}(N,M)=\left(\frac{xN}{e\ln N}\right)^N$, i.e., the relative error of the base $D^{1/N}$, together with the order $\frac{\ln\ln N}{\ln N}$, on a double-logarithmic scale in $N$.
The data are the exact sizes for $N\leq 88$ (filled circles) and, for larger $N$, a computationally cheaper upper bound is used (open squares).}
\label{fig:BasisError}
\end{figure}

Figures~\ref{fig:BasisBase}, \ref{fig:BasisPrefactor} and~\ref{fig:BasisError} illustrate the asymptotic sizes of Table~\ref{tab:BasisSizes} without the $S_Z$ symmetry.
Except for the $\mathcal{G}\mathcal{C}$ basis, every phase has the form
\begin{align*}
    D(N,M)=c\,N^{-p}x^N\left(1+\epsilon\right),
\end{align*}
where the base $x$, the power $p$ and the prefactor $c$ depend on the filling $\nu=M/N$ through $\mu=\min(\nu,1-\nu)$.
Figure~\ref{fig:BasisBase} shows the base, Fig.~\ref{fig:BasisPrefactor} the prefactor, and Fig.~\ref{fig:BasisError} the relative error $\epsilon$ against the exact sizes of Eqs.~\eqref{eq:FockSize}, \eqref{eq:GZSize}, \eqref{eq:MajoranaSize}, \eqref{eq:GNSizeMin}, \eqref{eq:GCSize} and~\eqref{eq:GsCsSize}.
We checked these exact sizes against a brute-force count of the operators with a non-zero contribution, constructed as matrices in the Jordan-Wigner representation, for $N\leq 6$ ($N\leq 4$ for the Majorana-strings), and the size of the $\mathcal{G}\mathcal{C}$ basis against an explicit enumeration of all strings for $N\leq 6$.

We evaluate the exact size of the ternary tree basis by a dynamic programming that adds the blocks by their size and $\min(|r_b|,|s_b|)$ and tracks the numbers of electrons that the remaining blocks still have to carry, up to $N=88$ at the fillings of Fig.~\ref{fig:BasisError}.
For larger $N$, the subset-sum structure of Lemma~\ref{lem:GsCsSurvival} makes the exact count too expensive, and we show an upper bound instead.
It is the number $I(N,K)$ of strings whose blocks satisfy $\sum_b\min(|r_b|,|s_b|)\leq K$, where an excitation contributes $|p_b|$, and a remaining spin-orbital or $Z_i$ contributes zero.
Every string with a non-zero contribution satisfies this condition, since its blocks consume at least $\sum_b\min(|r_b|,|s_b|)$ electrons and as many holes, so $D_{\mathcal{G}\mathcal{C}}(N,M)\leq I(N,K)$.
We evaluate $I(N,K)$ exactly up to $N=2400$ with the exponential generating function of the blocks, and for larger $N$ with a saddle-point bound on its coefficients, which exceeds $I(N,K)$ only by a factor polynomial in $N$.

Figure~\ref{fig:BasisBase} orders the bases by their exponential growth.
At every filling $0<\mu<\frac{1}{2}$, the base of the quinary tree basis lies above the common base of the $G\mathcal{Z}$ and Majorana-string bases, which in turn lies above the common base of the $G\mathcal{N}/G\bar{\mathcal{N}}$ and Fock bases.
The bases with a transition reach their largest base $x=4$ or $x=5$ at the transition and keep it at all fillings closer to half filling, which gives the plateaus in Fig.~\ref{fig:BasisBase}a), whereas the bases without a transition only reach their largest base at half filling.

Figure~\ref{fig:BasisPrefactor} shows the prefactors $c$ and the powers $p$ of all phases.
Below a transition, the prefactor diverges towards the transition, since $r\to 1$ or $\rho\to 1$, and towards $\nu\to 0$, since $\mu\to 0$, so the asymptotic form of this phase only applies at a fixed distance from both.
At the transition, the power $p$ drops by $\frac{1}{2}$, and the prefactor takes a finite value, which differs from the value of the plateau above the transition.
For the Majorana-string basis above quarter filling, $p=0$, since a fixed fraction $\frac{1}{2}$ of all $4^N$ Majorana-strings survives.

Figure~\ref{fig:BasisError} confirms the relative errors of Table~\ref{tab:BasisSizes}.
Away from the transitions, the errors decay as $N^{-1}$, at the transitions as $N^{-1/2}$, and for the Majorana-string basis above quarter filling exponentially, as $\left(\frac{x}{4}\right)^N$.
For the ternary tree basis, the relative error of the base decays only as $\frac{\ln\ln N}{\ln N}$, so that $D_{\mathrm{asym}}$ fixes the size only on a logarithmic scale, even for large $N$.

\end{document}